\documentclass[aps,prx,onecolumn,10pt,amsmath,amssymb,nofootinbib,notitlepage]{revtex4-2}
\def\ReadingEdition{}
\usepackage[T1]{fontenc}
\usepackage{lmodern}
\usepackage[utf8]{inputenc}
\usepackage{amsmath,amssymb,amsthm,mathtools,microtype,xcolor,tikz,enumitem}
\usepackage[colorlinks=true,urlcolor=black,linkcolor=black,citecolor=black]{hyperref}
\hypersetup{pdftitle={What Entanglement Costs Is What It Can Save}}
\usetikzlibrary{arrows.meta}
\definecolor{ink}{gray}{0.1}

\newtheorem{theorem}{Theorem}
\newtheorem{corollary}[theorem]{Corollary}
\newtheorem{lemma}[theorem]{Lemma}
\newtheorem{proposition}{Proposition}
\theoremstyle{remark}

\newcommand{\EC}{\hyperref[thm:save]{E_{\mathrm C}}}
\newcommand{\Esq}{E_{\mathrm{sq}}}
\newcommand{\Tr}{\operatorname{Tr}}

\newcommand{\E}{\mathbb E}
\newcommand{\F}{\mathbb F}
\newcommand{\id}{\mathrm{id}}
\newcommand{\e}{\mathrm e}

\newcommand{\T}{\mathsf T}

\newcommand{\norm}[1]{\left\lVert #1\right\rVert}
\newcommand{\abs}[1]{\left| #1\right|}
\providecommand{\ket}[1]{|#1\rangle}
\providecommand{\bra}[1]{\langle #1|}
\newcommand{\proj}[1]{|#1\rangle\langle #1|}

\newcommand{\dd}{\,\mathrm d}
\newcommand{\ii}{\mathrm i}
\newcommand{\cH}{\mathcal H}
\newcommand{\supp}{\operatorname{supp}}
\newcommand{\eps}{\varepsilon}

\usepackage{geometry}
\usetikzlibrary{decorations.pathreplacing}
\hypersetup{pdfauthor={Anubhav Chaturvedi},bookmarksopen=true,bookmarksopenlevel=1,bookmarksnumbered=true,pdfdisplaydoctitle=true}
\newcommand{\CC}{C_{\rm cl}}
\newcommand{\EF}{E_{\rm F}}
\newcommand{\ED}{E_{\mathrm D}}
\newcommand{\gM}{\hyperref[thm:save]{g_M}}

\newcommand{\NN}{\mathcal N}

\newcommand{\fronttitle}{What Entanglement Costs Is What It Can Save}

\ifdefined\ReadingEdition
\fi
\newcommand{\resultspace}[1]{\par\ifdim\dimexpr\pagegoal-\pagetotal\relax<#1\baselineskip\relax\penalty-9500\relax\fi}
\begin{document}
\title{\fronttitle}
\author{Anubhav Chaturvedi}
\affiliation{Institute of Theoretical Physics and Astrophysics, Faculty of Mathematics, Physics and Informatics, University of Gda\'nsk, 80-308 Gda\'nsk, Poland\\\href{mailto:anubhav.chaturvedi@ug.edu.pl}{\normalfont anubhav.chaturvedi@ug.edu.pl}}
\begin{abstract}
If a bipartite state $y$ costs $c$ Bell pairs per copy to prepare, it can reduce the communication needed for quantum error correction by up to $c$ qubits per copy. This holds even when no Bell pairs can be distilled from $y$. Alice and Bob each hold part of a quantum memory and want to recover its contents at Alice's laboratory. Classical messages are free. We compare how many qubits they must exchange with and without one independent copy of $y$ per stored register. Over long blocks the saving per register can approach $c$ but cannot exceed it. On any connected network, the most the laboratories can save by receiving $y$ instead of another state $x$ is exactly the cost of converting $x$ into $y$ copy for copy. This holds for both vanishing and exponentially small block error. For fixed dimensions and any prescribed tolerance, we construct one memory for each $y$. Its decoder recovers every input exactly without knowing $x$. On sufficiently long blocks the mean number of qubits sent per register gives the conversion cost to within that tolerance for every $x$. Can one encoding approach each state's full saving over unaided recovery if only the decoder knows $y$? This is possible to arbitrary accuracy in every fixed dimension if and only if unassisted classical capacities always add when two quantum channels are used together.
\end{abstract}
\maketitle
\linespread{1.00}\selectfont
\setlength{\abovedisplayskip}{5pt plus 2pt minus 1pt}
\setlength{\belowdisplayskip}{5pt plus 2pt minus 1pt}
\setlength{\abovedisplayshortskip}{2pt plus 2pt}
\setlength{\belowdisplayshortskip}{4pt plus 2pt minus 1pt}
\section{The question in Montr\'eal}

Asher Peres and William Wootters disagreed about what two people could learn over the telephone~\cite{PW,LissMor}. A source sends one photon to Alice and one to Bob, who work in separate laboratories. Both photons are polarized in the same direction. Alice and Bob can measure their own photons and talk as long as they like. Can they learn as much about the direction as one person holding both photons? Peres thought not. Wootters found a way round each example until Peres proposed three equally likely polarizations, $120^\circ$ apart. For guessing the direction, Chitambar and Hsieh proved in 2013 that even unlimited conversation falls short of a joint measurement~\cite{ChitambarHsieh}.

In 1992 Wootters described the problem at the Universit\'e de Montr\'eal. As Gilles Brassard recalls it, Charles Bennett raised his hand and asked, \lq\lq What difference would it make if the two participants shared an EPR pair?\rq\rq{}~\cite{LissMor} After the talk Bennett and Wootters joined Brassard, Claude Cr\'epeau and Richard Jozsa in Brassard's office. By the next morning they had their answer. By spending the pair and sending two classical bits, Alice could transfer the state of her photon to Bob, who could then measure both photons together. Peres joined by email, and the six called the procedure teleportation~\cite{Bennett}.

Alice can make an Einstein--Podolsky--Rosen (EPR) pair, also called a Bell pair, by preparing two maximally entangled qubits and sending Bob one. In teleportation the pair saves sending one qubit, exactly what it cost. If they spend their pairs to make another state $x$, how many can they get back?

With local operations and classical communication (LOCC), the least number of Bell pairs needed per copy to prepare $x$ is its \emph{entanglement cost} $\EC(x)$~\cite{HHT}. The greatest yield of Bell pairs per copy in the reverse direction is its \emph{distillable entanglement} $\ED(x)$~\cite{HashBell}. Both rates refer to many copies and vanishing error. The two agree for pure states~\cite{Pure}. In Gda\'nsk in 1998, however, Micha\l, Pawe\l{} and Ryszard Horodecki showed that some entangled states yield no Bell pairs at all~\cite{Horo}, although making them still costs Bell pairs~\cite{YangCost}.

Such \emph{bound entanglement} cannot teleport a qubit perfectly, since teleporting half of a locally made pair would give Alice and Bob the very pair they could never distil. Combined with a suitable second state it can improve teleportation~\cite{Activation}, and shared among four laboratories it can gather in one of them a qubit spread over the other three~\cite{MV}. Suppose instead that the qubit is already in Alice's laboratory and something has happened to it. How much can bound entanglement save in putting it right?

By choosing the register, the error and its record, we can save arbitrarily close to $\EC(x)$ qubits per copy of any bipartite state $x$, including one with $\ED(x)=0$. At a sufficiently high unaided rate, the loss from requiring one encoding for two states equals the saving from preparing them together. We construct channels for which the gain from coding jointly approaches that same difference per site.

\section{The record of no error}

Alice stores a qubit overnight. A fair coin leaves it intact on heads and produces a phase flip $Z$ on tails, $\alpha\ket0+\beta\ket1\mapsto\alpha\ket0-\beta\ket1$. If Alice learns it was tails, she applies $Z$ again.

In quantum error correction this bit is called the \emph{syndrome}~\cite{KL}. Gregoratti and Werner studied when a classical record of the error is enough to undo it~\cite{GW}.

\newpage
The coin leaves a record, part with Alice and part with Bob. As in quantum data hiding~\cite{TDL,DHT}, someone holding both parts can read it perfectly, whereas no LOCC outcome on a single record identifies the toss with certainty. Yet Alice and Bob can always tell whether \emph{two} records agree. Give them a spare copy of the record for heads, which they can have the evening before the toss. The spare tells them nothing about the future, but the next morning a disagreement will tell Alice to reverse the sign of the second amplitude.

In the record Alice holds two qubits and Bob a three-level system. Let $X$ interchange $\ket0$ and $\ket1$. A joint observable $Q$ distinguishes the records $\omega_+$ for heads and $\omega_-$ for tails by its sign. With Alice's qubits first we write the records in terms of a shift $\mathsf D$,
\begin{equation}\label{eq:records}
\begin{aligned}
 \omega_\pm&=\tfrac1{12}(I\pm Q),\qquad
 Q=\ket1\bra0\otimes\mathsf D+\ket0\bra1\otimes\mathsf D^\dagger,\\
 \mathsf D&= I\otimes\ket1\bra0+X\otimes\ket2\bra1+Z\otimes\ket0\bra2 .
\end{aligned}
\end{equation}
Each step of $\mathsf D$ moves Bob's label round the circle $0,1,2$ and applies $I$, $X$ or $Z$ to Alice's second qubit. Thus $\mathsf D$ is unitary and $Q^2=I$. Since $Q$ flips the first qubit it has trace zero, and the two records in \eqref{eq:records} are uniform on the two six-dimensional sign spaces of $Q$.

Neither space contains a product vector $\ket a_A\ket b_B$, since going once round the circle would require a common eigenvector of $X$ and $Z$ (Appendix~\ref{sec:threecase}). An outcome that identified the toss with certainty would have a positive operator supported on just one of the two spaces, which is impossible because LOCC allows only sums of positive product operators, whose supports are spanned by product vectors.

The eigenvalue of $Q\otimes Q$ is $+1$ precisely when the records agree. Since $Q\otimes Q$ flips both first qubits, Alice can measure their parity without disturbing this eigenvalue. She tells Bob whether his labels move together or in opposite directions, so he can measure their difference or sum modulo three. When both labels move together from the same point, $X\otimes X$ and $Z\otimes Z$ commute because interchanging them gives two minus signs. For other starting points the same cancellation holds for the relative operations. This lets them measure the product of the signs (Appendix~\ref{sec:threecase}).

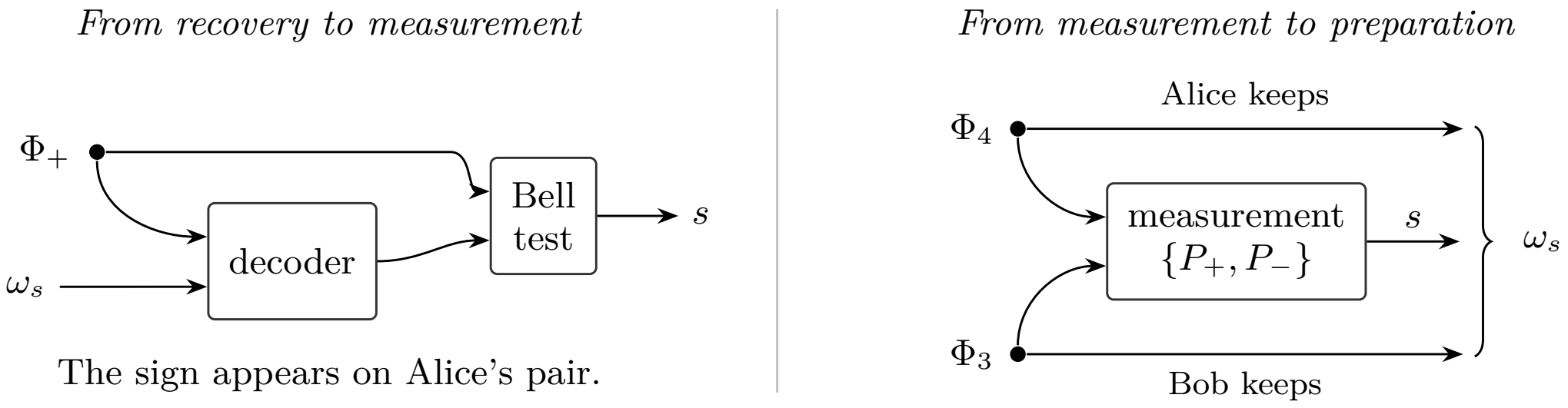
\begin{figure}[!ht]
\centering
\begin{tikzpicture}[font=\small,>={Stealth[length=1.8mm]},
 device/.style={draw=black!80,rounded corners=1.6pt,minimum height=10mm,align=center,inner sep=5pt},
 pair/.style={circle,fill=black,inner sep=1.35pt},every path/.style={line width=.55pt}]
 \begin{scope}
 \node at (0,1.86) {\textit{From recovery to measurement}};
 \node[device] (dec) at (-.32,-.17) {decoder};
 \node[device] (bell) at (1.84,.22) {Bell\\test};
 \node[pair] (a) at (-2,.77) {};
 \node[left=3pt] at (a) {$\Phi_+$};
 \draw[->] (a) -- (1.04,.77) to[out=0,in=180] ([yshift=6pt]bell.west);
 \draw[->] (a) to[out=-90,in=180] ([yshift=6pt]dec.west);
 \draw[->] (-2.32,-.39) node[left] {$\omega_s$} -- ([yshift=-6.25pt]dec.west);
 \draw[->] (dec.east) to[out=0,in=180] ([yshift=-6pt]bell.west);
 \draw[->] (bell.east) -- (3,.22) node[right] {$s$};
 \node at (0,-1.15) {The sign appears on Alice's pair.};
 \end{scope}
 \draw[black!25] (3.85,-1.3)--(3.85,2.0);
 \begin{scope}[xshift=7.8cm]
 \node at (0,1.86) {\textit{From measurement to preparation}};
 \node[device] (m) at (0,0) {measurement\\$\{P_+,P_-\}$};
 \node[pair] (b) at (-1.88,.97) {};
 \node[pair] (c) at (-1.88,-.97) {};
 \node[left=2.5pt] at (b) {$\Phi_4$};
 \node[left=2.5pt] at (c) {$\Phi_3$};
 \draw[->] (b) -- (1.95,.97) node[midway,above=1pt,font=\footnotesize] {Alice keeps};
 \draw[->] (c) -- (1.95,-.97) node[midway,below=1pt,font=\footnotesize] {Bob keeps};
 \draw[->] (b) to[out=-90,in=180] ([yshift=6pt]m.west);
 \draw[->] (c) to[out=90,in=180] ([yshift=-6pt]m.west);
 \draw[->] (m.east) -- (1.92,0) node[above,midway] {$s$};
 \draw[decorate,decoration={brace,amplitude=4pt}] (2.05,.99)--(2.05,-.99);
 \node at (2.64,0) {$\omega_s$};
 \end{scope}
\end{tikzpicture}
\caption{Each dot represents a locally prepared maximally entangled pair, $\Phi_+$ for qubits, $\Phi_4$ for four-level systems and $\Phi_3$ for three-level systems. On the left, a perfect decoder acting on half a fresh Bell pair lets Alice read the sign. On the right, a perfect reader acting on half of each local pair prepares $\omega_s$ on the retained halves when it reports $s$.}%
\label{fig:reverse}
\end{figure}

The memory $M_{\rm coin}$ returns the qubit together with its record. For an input state $\rho$ the output is
\begin{equation}\label{eq:qec}
        M_{\rm coin}(\rho)=\tfrac12\rho\otimes\omega_+
                   +\tfrac12 Z\rho Z\otimes\omega_- .
\end{equation}
The \emph{decoder} tries to restore the input. To test it, Alice stores half a Bell pair in \eqref{eq:qec} and keeps the other half, the reference, out of the decoder's reach. Afterwards she projects the output and reference onto the original Bell state, and the probability of success is the \emph{recovery fidelity}. We now turn the decoder into a reader of the record and the reader into a source of spares (Fig.~\ref{fig:reverse}).
\par\penalty-9000\relax
\noindent First give the decoder the record and an unflipped half of a \emph{fresh} pair $\ket{\Phi_+}=(\ket{00}+\ket{11})/\sqrt2$. On tails a perfect decoder now introduces the phase flip, so Alice can read the sign. For any decoder a flip on the stored half of $\Phi_+$ in the original test is equivalent to one on the reference, where it can wait until after decoding. Testing for $\Phi_+$ after the flip amounts to testing for $\Phi_-=(\ket{00}-\ket{11})/\sqrt2$ before it. If Alice measures in the Bell basis and guesses on the other two outcomes, her chance of getting the sign right is at least the recovery fidelity. Conversely, a guess of the sign lets her correct the qubit with a fidelity equal to the probability that the guess is right, since a wrong guess leaves an orthogonal pair.

Next replace the record. Each reader makes a local maximally entangled pair and feeds one half to the apparatus, which sees the same average state as before, $(\omega_++\omega_-)/2=I/12$. Let $F$ be the effect of one answer, so that its probability on input $\sigma$ is $\Tr(F\sigma)$. For combined input dimension $d$ the retained halves have unnormalized state $F^\T/d$, so
\begin{equation}\label{eq:steer}
     \Pr(F)\rho_{\mid F}=F^\T/d,\qquad \Pr(F)=\Tr F/d,\qquad \rho_{\mid F}=F^\T/\Tr F .
\end{equation}
Here $F\ne0$, $d=12$ and the $ij$ entry before normalization is $\bra jF\ket i/12$. This is Schr\"odinger's steering in the Einstein--Podolsky--Rosen experiment~\cite{EPR,Schr}.

A perfect reader must measure the projectors $P_\pm=6\omega_\pm$, since the two spaces span the whole input. Transposition leaves both real projectors unchanged, so \eqref{eq:steer} gives $\omega_+$ or $\omega_-$, and in the latter case Alice applies $Z$ to her first record qubit. The apparatus built to do without the spare copy has just made one.

\newpage
At every block length, with any independent supply and qubit budget, the best recovery fidelity equals the best fidelity for making one spare per toss (Appendix~\ref{sec:prepare-records}). With vanishing block error the spare saves the full unaided cost, $\EC(\omega_+)$ qubits per toss.

Comparison also explains why the spare yields no Bell pairs. Suppose LOCC allows perfect comparison of two records uniform on complementary subspaces but no perfect reading of one record. Let $Q$ have eigenvalues $+1$ and $-1$ on the two subspaces. A product vector in either space would give the readers a locally preparable spare, so both records are entangled. Since the effect $(I-Q\otimes Q)/2$ for disagreement is separable, transposing Bob's shares (denoted by $\Gamma$) gives $Q^\Gamma\otimes Q^\Gamma\le I$. If $\lambda$ is an eigenvalue of $Q^\Gamma$, the tensor square has eigenvalue $\lambda^2$, so $|\lambda|\le1$ and both $I\pm Q^\Gamma$ are positive, ruling out distillation~\cite{Horo}. Both records must be bound entangled, and four by three is the smallest space that will do (Theorem~\ref{thm:comparison}).
\section{Replacing one shared state by another}\label{sec:conversion}

Can any shared state play the part of the spare? A full-rank state $y$ has no orthogonal partner. It contains a locally preparable uniform mixture with positive weight, so any decoder always right with $y$ must also work with that mixture. In $n$ copies, however, the weight of the term with $n$ such mixtures falls exponentially.

Vrana~\cite{Vrana} varied the conversion ratio at vanishing communication rate. We fix it at one. Readers with $x$ can first make $y$ and then decode. Can starting with $y$ save the full cost of this conversion, as it does for the spare?

\begin{theorem}[Replacement]\label{thm:order}
Let $x,y$ be finite-dimensional states shared by two or more laboratories on a connected network. Classical messages are free. Count each qubit once per link crossed. The rate is the infimum of $\limsup_n T_n/n$, where $T_n$ bounds the total on every branch. The \emph{conversion cost} $C(x\to y)$ is the rate for turning $x^{\otimes n}$ into $y^{\otimes n}$ with vanishing trace distance, the largest difference in acceptance probability over all yes-or-no tests.\par A \emph{memory} $M$ is a finite-dimensional channel that distributes a register among the laboratories. A decoder $\mathcal D$ with all the shares can recover every input exactly, $\mathcal D\circ M=\id$. Each use is a cell. Store half a maximally entangled pair in each of $n$ cells. The readers may process all $n$ cells together using an independent supply $x^{\otimes n}$. Test each output at Alice and its untouched half against the original pair. For $0<u\le1$, let $R_u^x(M)$ be the rate for passing at least a fraction $u$ of the tests with probability tending to one. Write $R^x=R_1^x$ for whole blocks.\par For every target $y$ there are memories $M_m$ depending only on $y$, valid on every connected graph on these laboratories. At fixed $m$, readers with $y$ send no qubits and have exponentially small block error. With $x$ the rate approaches the conversion cost as $m\to\infty$,
\[
 \boxed{\quad R^x(M_m)\longrightarrow C(x\to y)\qquad\text{for every state }x.\quad}
\]
Let $\mathcal F_u(y)$ consist of memories for which $y$ meets the threshold without sending qubits on any branch. At each fixed $u$, the supremum saving over finite memories equals the conversion cost,
\begin{equation}\label{eq:ordinaryprice}
 C(x\to y)=\sup_M\big[R_u^x(M)-R_u^y(M)\big]=\sup_{M\in\mathcal F_u(y)} R_u^x(M).
\end{equation}
The same conclusions hold for $R_{u,\exp}^x$ and $R_{\exp}^x=R_{1,\exp}^x$ when failure must be at most $Ae^{-cn}$ with $A,c>0$ independent of $n$, including in $\mathcal F_u(y)$.
\end{theorem}

For Alice and Bob a Bell pair pays for one transmission and one transmission can distribute a pair. With $0$ denoting no supply, $C(0\to x)=\EC(x)$. For the coin $R^x(M_{\rm coin})=C(x\to\omega_+)$ by Appendix~\ref{sec:prepare-records}.

\begin{corollary}[Entanglement cost and saving]\label{thm:save}
The \emph{entanglement cost} $E_{\mathrm C}(x)$ is the least number of Bell pairs per copy needed to prepare a bipartite state $x$ by LOCC with vanishing error. For a memory $M$, let $H=R^0(M)$ be the whole-block rate without assistance and $R^x(M)$ the rate with one independent copy of $x$ per cell. The \emph{saving} in qubits per cell is $g_M(x)=H-R^x(M)$. Its supremum over finite memories equals the entanglement cost,
\begin{equation}\label{eq:single}
                    \sup_M \gM(x)=\EC(x).
\end{equation}
For every $0\le H<\EC(x)$ one finite memory of unaided rate $H$ can be corrected with $x$ at vanishing block error without sending a qubit.
\end{corollary}

Every entangled state helps distinguish some pair of channels~\cite{PianiWatrous}, among other uses~\cite{Masanes,Brandao,BWY}. Equation~\eqref{eq:single} also holds for reading a word in orthogonal shared states (Appendix~\ref{sec:prepare-records}). For earlier work on the cost of distinguishing shared states see Refs.~\cite{Cohen,BBKW,BHN}.

For $0\le r<H<\EC(x)$ we can choose a memory of unaided rate $H$ whose readers with $x$ are always right and send no qubits except with exponentially small probability. Without assistance, recovering the whole block while spending at most $nr$ qubits is exponentially unlikely. Since unaided readers could first prepare $x$ and then use the assisted decoder, this gives the exponential strong converse for dilution~\cite{Schmitt,Wyderka,Parentin} (Appendix~\ref{sec:less}).
\newpage
\section{What the decoder leaves behind}\label{sec:why}

In Fig.~\ref{fig:reverse} a decoder for Alice's coin lets us make a spare. We now prescribe any state $y$. First we show how readers with $y$ find the correction. Then we give the same task to readers with $x$ and use what they leave behind to make $y$. By Theorem~\ref{th:meanmain} it suffices to obtain $y$ in the mean over the output sites.

We could ask the readers to measure their copies and report whether the frequencies agree with those of $y$, but anyone can report a pass. Instead we let a pass tell them where to find the correction.

For large $m$ the encoder selects cells independently with probability just below $1/m$ and announces which ones, so the readers can usually pool $m$ copies of $y$ per selected cell. There the encoder flips random bits of Alice's register and records the string $t$ on a shared \emph{page}. Each piece has two lines, zero and one. Reading one locally can spoil the other, though a joint measurement reads both. Ordinarily both carry the piece. With probability $\delta$ the page is \emph{special}. A hidden address selects one line for each piece and the other is independently random (Fig.~\ref{fig:page}).

On a special page the encoder represents each share by qubits and privately draws local Pauli observables and random signs. Each laboratory receives a \emph{hint}, the uniform state on the chosen eigenspace of the transposed observable. Local Bell measurements on the hints and the $m$ copies give a word $h$ of $w$ bits. As in teleportation, $h$ determines which signs to reverse to reproduce the statistics of $y$ (Appendix~\ref{sec:primary}). The readers need never learn the signs.

\begin{center}
\begin{minipage}{.99\linewidth}
\centering
\refstepcounter{figure}\label{fig:page}
\begin{tikzpicture}[x=1cm,y=1cm,>=Stealth,font=\small,line width=.5pt,
 box/.style={draw=black!65,rounded corners=1.6pt,align=center,inner sep=4pt,minimum height=8mm}]
 \node[anchor=west] at (0,1.53) {\emph{Reading one piece of the record}};
 \node[box] (supply) at (1.55,.59) {hint and $m$\\copies of $y$};
 \node[box] (test) at (5.0,.59) {Bell outcomes $h$\\select checks};
 \draw[->] (supply)--(test);
 \draw[->] (test.east)--(8.35,.59) node[midway,above] {address};
 \node at (9.74,1.53) {ordinary};
 \node at (12.44,1.53) {special};
 \foreach \x in {9.74,12.44}{
  \draw[black!65] (\x-.97,.66) rectangle (\x+.97,1.17);
  \draw[black!65,fill=black!7] (\x-.97,.02) rectangle (\x+.97,.53);}
 \node at (9.74,.91) {$t_j$}; \node at (9.74,.27) {$t_j$};
 \node at (12.44,.91) {random}; \node at (12.44,.27) {$t_j$};
 \node at (8.47,.91) {$0$};\node at (8.47,.27) {$1$};
 \draw[black!30] (0,-.17)--(13.6,-.17);
 \node[anchor=west] at (0,-.52) {\emph{Preparing output sites on an ordinary page}};
 \node[box] (pair) at (1.55,-1.47) {local pairs};
 \node[box] (read) at (5,-1.47) {reader with $x$};
 \node[box] (infer) at (9.03,-1.47) {compare list\\with checks};
 \node[box] (out) at (12.44,-1.47) {correct the\\hint halves};
 \draw[->] (pair)--node[above,font=\footnotesize]{halves}(read);
 \draw[->] (read)--node[above,font=\footnotesize]{transcript}(infer);
 \draw[->] (infer)--node[above]{$\hat h$}(out);
 \draw[->] (pair.south)--(1.55,-2.36)-|node[pos=.25,below,font=\footnotesize]{retained check halves}(infer.south);
 \draw[->] ([xshift=-6pt]pair.south)--(1.34,-2.99)-|node[pos=.43,above,font=\footnotesize]{retained hint halves}(out.south);
\end{tikzpicture}\par
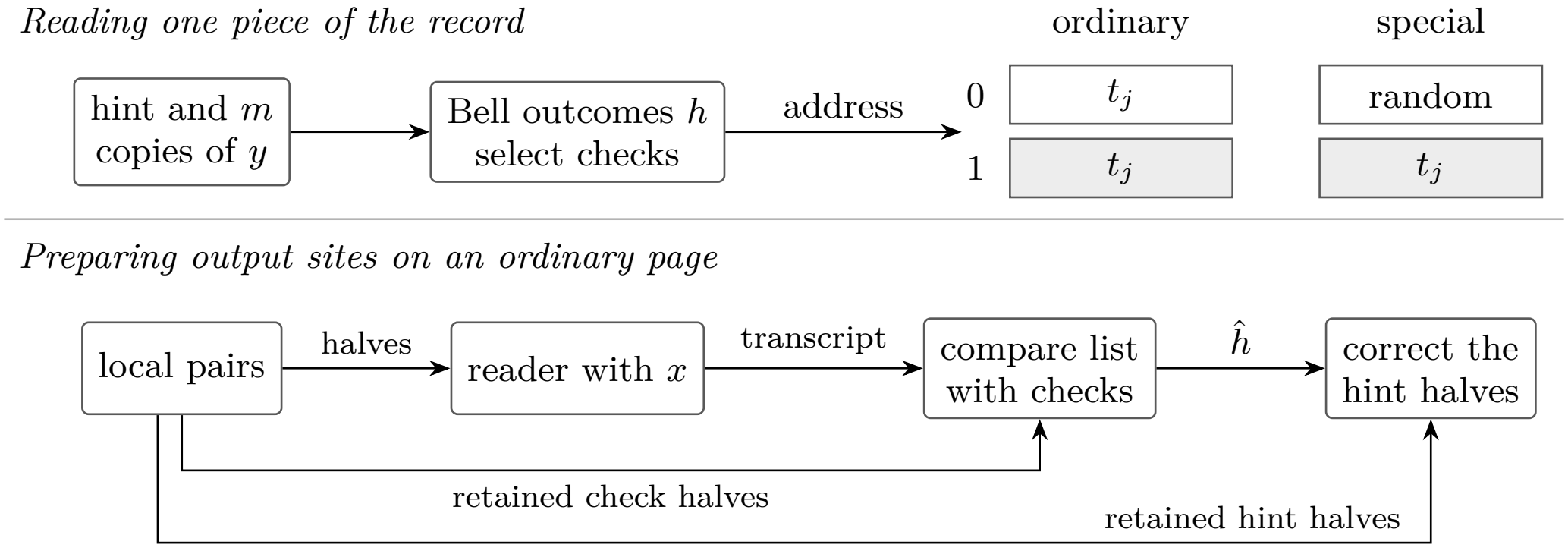
\raggedright\small FIG.~\thefigure. Above, an address bit of $1$ selects the shaded line. Below, we give the reader halves of local pairs. The other halves let us infer the corrections and prepare output sites whose mean approaches $y$.
\end{minipage}
\end{center}

The address has $w+1$ symbols of $b$ bits each. Each address bit selects a line carrying a piece of $t$. The encoder hides the first symbol in a formula written on pairs of lines. A public rule says which bit of $h$ selects a line in each pair and how to combine the entries. The result is the first symbol if the frequency of a privately chosen outcome agrees with $y$ within tolerance, and zero otherwise. For each remaining symbol the encoder uses two pairs of lines, one carrying formula entries as well. The check entries on the two zero lines sum to that symbol, as do those on the two one lines. The corresponding bit of $h$ selects which sum, or \emph{check}, to read.

If the formula gives zero, even on a pass, the readers gather a reserve copy of the address by pooling the Bell pairs supplied by the encoding, one per selected cell. They abort if the pairs run out, an exponentially rare event with $y$. On ordinary pages the formula, checks, reserve and hints are maximally mixed, but every address works.

Now give a decoder $x$ and let us prepare the pages, keeping our choices private. As in Fig.~\ref{fig:reverse}, fresh Bell pairs turn the decoder into a reader who guesses the flips. On ordinary pages we supply the maximally mixed registers as halves of local pairs. Since every address works, the reader need never choose one. How can we tell which corrections to apply to the hint halves we kept?

Suppose we knew $h$. We would apply the corresponding Pauli corrections and test the retained halves. By \eqref{eq:steer} a pass acts on the hint input of dimension $d$ as $F_h/d$, with $0\le F_h\le I$. On a special page, averaging the hints over the encoder's private choices and counting only passes for this $h$ gives the same operator $P_h=F_h/d$ by \eqref{eq:hint}. We can therefore weight failures by $1<\zeta\le1/(1-\delta)$. Omitting $1/d$ gives
\[
  \underbrace{(1-\delta)[F_h+\zeta(I-F_h)]}_{\text{ordinary}}
      +\underbrace{\delta F_h}_{\text{special}}= I-\big[1-(1-\delta)\zeta\big](I-F_h)\le I .
\]

This bound, Eq.~\eqref{eq:pay} in the proof, needs the same $h$ in both terms. The reader's messages and local outcomes form a transcript. At bounded communication rate Lemma~\ref{lem:transcript-list} gives a short list of address sequences per transcript. On maximally mixed input the omitted reply projections have exponentially small total weight summed over transcripts.

We read the zero-line checks on the retained halves and count each sequence's matches with these sums over all ordinary pages. The highest count wins. On each ordinary page put $\hat h_j=0$ if the winner matches the $j$th sum and $\hat h_j=1$ otherwise.

\newpage
Making one page special can change the winner everywhere. We expand an upper bound on the ordinary reply operators into address assignments and signed remainders.

We mark pages with signed remainders, bound their factors in absolute value and keep marked ordinary pages in the score. We set aside a small positive remainder on special pages. Fix the marked set, sum over transcripts and factor out the bounds on the marked pages. Two exceptions then have exponentially small weight. Either no listed sequence fits all unmarked addresses, or two listed sequences, possibly the same, match the zero and one sums respectively at too many common checks outside the marked and set-aside pages.

Fix a listed sequence that fits. A page is consistent if some $h$ gives the assigned address through its formula and checks. The zero-line rule applied to this sequence reproduces every check on a consistent page, even if a tie changes the formula. When the winner gains a match on a consistent unmarked ordinary page, the listed symbol missed the zero lines and matched the one lines. This is a double match.

Count gains and losses on consistent unmarked ordinary pages. The winner gains at most $a$ matches, the bound on double matches per pair. Losses can exceed gains by at most $wc$, since each of the $c$ inconsistent or marked pages can offset at most $w$ losses. Each gain or loss changes one inferred bit, so at most $2a+wc$ bits change on the pages counted, whatever the choice of special pages (Eq.~\eqref{eq:change-count}). Switching a page to the listed test costs at most a factor $\zeta$, since ordinary factors lie between $(1-\delta)I$ and $(1-\delta)\zeta I$. Both kinds of page now use the same test. After separating the remainders, only ordinary pages can be inconsistent. Each pays for all $w$ changes if $(1-\delta)\zeta^{w+1}\le1$. Appendix~\ref{sec:moment} bounds the full signed sum for the same marked set by partial transposition before excluding either exception. Reading the whole block correctly while failing many tests is exponentially unlikely.

We keep every run. For a reliable reader the mean failure fraction vanishes as the block length grows and then $m$ grows. The frequencies determine the mean state, which approaches $y$ as the tolerance shrinks. The copies can still be correlated. Write each fair coin toss on two slips and shuffle them. Each slip is fair, yet the number of heads is always even.

\begin{theorem}[Independent copies]\label{th:meanmain}
On a connected network with free classical communication, let $x,y$ be finite-dimensional states. Start with $x^{\otimes n}$. The least asymptotic qubit rate per site, counting each link crossed on the worst branch, is the same for two tasks. One asks for any state $\rho$ whose mean marginal $\frac1n\sum_i\rho_i$ tends to $y$ in trace distance. The other requires exponentially small trace distance from $y^{\otimes n}$.
\end{theorem}

For Bell inputs the vanishing-error result is known~\cite{Schmitt,Wyderka,Parentin,Lami,MRS}. Wyderka et al.~\cite{Wyderka} asked about mixed states. For two laboratories Zhu's decoupling theorem~\cite{Zhu} also gives the vanishing-error result (Appendix~\ref{sec:fresh}).

A Gaussian probe measures the totals of a basis of observables. Its noise contributes half the independent-copy variance in each direction. Robertson's uncertainty relation limits the disturbance to the other half (Eqs.~\eqref{eq:read}--\eqref{eq:noise}). We subtract the readings, add the missing fluctuations and mix in fresh copies. For exponential accuracy we repeat the preparation, filter whole blocks and search overlapping groups for failures (Lemma~\ref{lem:repair}).

Pages and pairs cost $O(1/m)$ extra qubits per cell. Each ordinary page gives $m$ sites, so the missing fraction vanishes and $\liminf_m R^x(M_m)\ge C(x\to y)$. In fixed dimensions the largest saving over polynomially many memories chosen in advance approximates every $C(x\to y)$ within $O(((\log m)/m)^{1/4})$ (Appendix~\ref{sec:finish}). For $0<u<1$ we prove \eqref{eq:ordinaryprice} with a memory for each rate below $C(x\to y)$ (Appendix~\ref{sec:price}).

The readers sample the supply to choose a decoder. Any address works on an ordinary page. On a special page the Bell outcomes give the address or point to the reserve. If the pairs run out, the readers send the missing shares. A wrong estimate can cost qubits, but the correction is always right.

\begin{theorem}[Exact recovery without knowing the supply]\label{thm:exact}
Fix a connected network with free classical communication, local supply spaces, a target $y$ on these spaces and $\eps>0$. Let $C(x\to y)$ be the conversion cost in qubits per copy. One finite memory has decoders chosen before $x$ is known, one per block length. They recover every input exactly for any supply independent of the data and encoding, even with correlations across cells. With $n$ independent copies of $x$ the total $T$ of qubit transmissions over all links satisfies
\[
  \Pr_{x^{\otimes n}}\!\left\{\abs{T/n-C(x\to y)}>\eps\right\}\le A\e^{-cn},
  \qquad \Pr_{y^{\otimes n}}\{T>0\}\le A\e^{-cn},
\]
with $A,c>0$ independent of $x$. For this memory every reader exact on $x^{\otimes n}$, even one told $x$, sends at least $C(x\to y)-\eps$ qubits per cell on average.
\end{theorem}

\section{How much can one memory save?}\label{sec:number}

Divide the cells into $k$ equal groups. Starting with $z$ in every cell, readers can prepare $x_1,\ldots,x_k$ jointly and decode the groups separately. At threshold $u$ the total saving is bounded by the cost of making the list,
\begin{equation}\label{eq:purchase}
    \sum_{i=1}^k\big[R_u^z(M)-R_u^{x_i}(M)\big]
       \le C\Big(z^{\otimes k}\to\bigotimes_i x_i\Big).
\end{equation}
At $u=1$, Bob transfers three qubits to Alice by sending two if they share one Bell pair, three with none and zero with three pairs. Relative to one pair the savings $-1$ and $2$ add to one, the cost of turning two pairs into three.

\newpage
The spare costs Bell pairs but yields none. No single measure can give both conversion costs by subtraction. Each measure below gives a lower bound on the cost in \eqref{eq:purchase}. The best bound is exact.

\begin{theorem}[Conversion]\label{thm:duality}
On a connected network let $C(x\to y)$ be the least asymptotic qubit rate per copy needed to convert $x$ to $y$ with vanishing trace distance. Count every link crossed on the worst branch. Classical messages are free.\par A \emph{measure} $E$ is continuous in fixed dimensions, cannot increase under LOCC, adds on independent states and satisfies $E(\sigma_{12})\ge E(\sigma_1)+E(\sigma_2)$ for sites with marginals $\sigma_1,\sigma_2$. A Bell pair counts for at most one on each link and exactly one on some link. With $[a]_+=\max\{a,0\}$, maximize the increase in $E$ and take its positive part,
\begin{equation}\label{eq:value}
          C(x\to y)=\max_E [E(y)-E(x)]_+ .
\end{equation}
\end{theorem}

To prove \eqref{eq:value}, borrow a state and return it independently after each block. Reuse makes its initial cost negligible. Only net changes in copy numbers matter. Separate preparation of two lists makes the cost convex in these changes. At the chosen counts a linear lower bound meets the cost. Its coefficients give $E$, and Theorem~\ref{th:meanmain} gives the inequality for correlated sites (Appendix~\ref{sec:enough}). This lets us subtract the borrowed state's value even if it returns correlated with the output (Appendix~\ref{sec:borrowed}). For Bell inputs see Refs.~\cite{Schmitt,Wyderka,Parentin}.

Fritz obtained a related formula for ordered resources~\cite{Fritz}. For two laboratories one can add Bell pairs to the input in Vrana's formula for copy ratios~\cite{Vrana}. The values $E(x)$ fill $[\ED(x),\EC(x)]$ (Appendix~\ref{sec:ends}). On pure states all equal the von Neumann entropy $S$ of either half, in bits.

For the coin at $u=1$, any supply that suffices without sending qubits lets the readers make one spare per toss. How little entanglement suffices for other memories?
\begin{theorem}[Recovery]\label{thm:measure}%
\leavevmode\pdfbookmark[2]{The value of a memory}{measureresult}\ignorespaces
Fix a jointly reversible memory $M$ in two laboratories. Classical messages are free. With one independent copy of $x$ per cell let $R_u^x(M)$ be the qubits per cell needed to pass at least a fraction $u\in(0,1]$ of the pair tests with probability tending to one. A state $y$ \emph{suffices} if the readers can do this with $y$ and send no qubits on any branch. Write $\mathcal F_u(y)$ for such memories. For each measure $E$ in Theorem~\ref{thm:duality} take the infimum over sufficient states of any finite dimensions,
\[
  E_u(M)=\inf_{y:\,M\in\mathcal F_u(y)} E(y),\qquad E(M)=E_1(M).
\]
The rate is the largest shortfall of $E(x)$ below $E_u(M)$, counting only the positive part $[a]_+=\max\{0,a\}$,
\begin{equation}\label{eq:worth}
 \boxed{\quad R_u^x(M)=\max_E [E_u(M)-E(x)]_+ .\quad}
\end{equation}
For $R_{u,\exp}^x$ require exponentially small failure also for sufficient states. For ordinary whole blocks any $E$ attaining $H=\max_E E(M)$ gives a bound on the saving, $\gM(x)=H-R^x(M)\le E(x)$.

On a family of bounded dimensions the functions uniformly approximable by whole-block rates $R^x(M)=R_1^x(M)$ are precisely
\[
             r(x)=\sup_j [h_j-E_j(x)]_+ ,
\]
for measures $E_j$ and bounded $h_j\ge0$. At each accuracy $\eps>0$ the memory can have exact decoders independent of $x$. On $x^{\otimes n}$ the number $T$ of transmissions satisfies $\Pr\{|T/n-r(x)|>\eps\}\le Ae^{-cn}$ with $A,c>0$ independent of $x$. At every zero of $r$ even one transmission is exponentially unlikely.
\end{theorem}

Write $q=R_u^x(M)$. Supplement $x$ by a pure pair of entropy just above $q$. Distilling the pairs pays for teleporting every transmission except on an exponentially rare shortage. Thus $E_u(M)\le E(x)+q$. Conversely, set $z=x$ in \eqref{eq:purchase} and choose any $k$ sufficient states $y_i$. Their rates vanish, so for $q>0$ Eq.~\eqref{eq:value} gives a measure with
\[
             \sum_i [E(y_i)-E(x)]\ge kq .
\]
If no single measure worked for all sufficient $y$, separation would give a weighted list violating this inequality. Repetitions handle rational weights (Appendix~\ref{sec:onemeasure}).

The largest extra cost of memory $B$ over $A$ can be approached with supplies sufficient for $A$ (Eq.~\eqref{eq:taskcomparison}).

To realize $r$, give each $y$ a pure pair of entropy $r(y)$. Since $E_j(y)+r(y)\ge h_j$, making any list of enlarged states from $x$ costs at least $r(x)$ per entry. Keeping $x$ and making its pair attains this. Section~\ref{sec:why} works with a finite choice of targets, one close to each $y$ (Appendix~\ref{sec:profiles}).

Can one memory approach equality in \eqref{eq:purchase} even with negative savings?

\begin{theorem}[One memory, separate experiments]\label{thm:list}
Fix states $z,x_1,\ldots,x_k$ on a connected network. Classical messages are free. With supply $x$ let $R_u^x(M)$ be the qubits per cell needed to pass at least a fraction $u\in(0,1]$ of the pair tests with probability tending to one. Taking the supremum of the total saving over one common memory gives the joint conversion cost,
\begin{equation}\label{eq:sum}
 \sup_M\sum_{i=1}^k\big[R_u^z(M)-R_u^{x_i}(M)\big]
               = C\Big(z^{\otimes k}\to\bigotimes_{i=1}^k x_i\Big).
\end{equation}
The equality also holds for exponentially small failure probability.
\end{theorem}

For positive cost take a maximizing measure in \eqref{eq:value}. Its differences $p_i=E(x_i)-E(z)$ sum to the cost. Give each $x_i$ a pure pair of entropy $H-p_i$ for large $H$ on a link where a Bell pair counts for one. Each enlarged state has value $E(z)+H$, so any list costs at least $H$ per entry starting with $z$. The given list costs exactly $\sum_i p_i+\sum_i(H-p_i)=kH$. Lemma~\ref{lem:record} gives one memory free with each enlarged state and costing nearly $H$ with $z$. Readers with $x_i$ need only make its pair, saving at least $p_i$ up to arbitrarily small error. Equation~\eqref{eq:purchase} forces each saving to approach $p_i$. At zero cost leave the register with Alice. For whole blocks \eqref{eq:sum} also holds at mean cost under exact recovery for every supply on the specified registers (Appendix~\ref{sec:total-saving}).

For two laboratories prescribe a saving $0\le p(x)\le H$ for each known state $x$ of bounded dimensions. For every $\eps>0$ one memory of unaided rate $H$ can save at least $p(x)-\eps$ for every $x$ precisely when
\[
             \sum_i p(x_i)\le\EC\Bigl(\bigotimes_i x_i\Bigr)
\]
for every list, including repetitions (Corollary~\ref{thm:many}).

We can also estimate entanglement by counting the qubits that a memory needs. On states of bounded dimensions set $r(x)=H-\Esq(x)$ with $H$ large enough, where squashed entanglement $\Esq$ is half the infimum of conditional mutual information over extensions~\cite{CW,AF}. Then $H-T/n$ estimates $\Esq(x)$ to any prescribed accuracy without knowing $x$. Squashed entanglement is positive on every entangled state~\cite{BCY}.

Suppose Alice and Bob know only how often each pair of outcomes occurs for each choice of measurements in a Bell experiment~\cite{Moroder}. If local responses with shared randomness can explain the statistics, the source might supply no entanglement. Otherwise the statistics are \emph{nonlocal} and guarantee a positive saving from fresh copies of the state. The guaranteed saving is uniform over all finite dimensions, although the memory and decoder depend on a bound on the dimension (Corollary~\ref{cor:bell}).

\section{What forgetting does}\label{sec:forget}

For the coin $E(M_{\rm coin})=E(\omega_+)$ by Fig.~\ref{fig:reverse}, and the measures range from zero to $\EC(\omega_+)$. If the encoder discards nothing they all agree, as we now show by counting how many Bell pairs recovery returns.

Encode half a maximally entangled pair of rank $d$, giving $\tau_{RAB}$ with reference $R$, Alice's share $A$ and Bob's share $B$. Write $A{:}BR$ for the split between $A$ and $BR$. Imagine putting $R$ in Bob's laboratory, still out of reach. Recovery leaves a shared pair worth $L=\log_2 d$, so every sufficient $y$ satisfies $E(y)+E(\tau_{A:BR})\ge L$. Conversely, by state merging~\cite{HOW} Bob can transfer $B$ to Alice while preserving correlations with $A$, $R$ and everything the encoder discarded. This costs $S(AB)-S(A)$ Bell pairs per copy, with a negative cost meaning that the readers gain pairs. Alice then inverts the encoding. With arbitrarily small slack in the supply of pairs, the two bounds on $E(M)$ are
\begin{equation}\label{eq:memorybounds}
 [L-E(\tau_{A:BR})]_+\le E(M)\le [S(AB)-S(A)]_+ .
\end{equation}
An isometry preserves inner products and discards nothing. The encoded test is then pure, so $S(AB)=L$ and $E(\tau_{A:BR})=S(A)$. Both bounds in \eqref{eq:memorybounds} give $E(M)=H$ for every measure. In \eqref{eq:worth} only $E(x)$ can vary, and its least value is $\ED(x)$. Thus
\[
                       R^x(M)=[H-\ED(x)]_+ .
\]
An isometric encoding with the same unaided rate as the coin leaves the spare $\omega_+$ useless. The formula also holds for a random isometry if the readers can copy its label without disturbing the state (Appendix~\ref{sec:yield}).

Let $W$ contain what the encoder discarded. Its entropy bounds both the saving beyond distillation and the extra rate that exponential accuracy might require (Appendix~\ref{sec:environment}). It remains open whether recovering a whole block from a fixed memory can cost more at exponentially small error than at vanishing error. The rates agree if each logical Pauli $P$ has local representatives on the full encoding isometry $V$, so that $(U_A\otimes U_B\otimes I_W)V=VP$ (Proposition~\ref{prop:rotations}).

Even for the same four equally likely Pauli errors, whether bound entanglement can help depends on the record. If we record each error by applying it to half a shared Bell pair, repairing the qubit is equivalent to bringing it across from Bob, and only distillable entanglement saves qubits. If instead we write the error as $X^u Z^v$ up to phase, tell Alice $u$ and record $v$ in $\omega_\pm$, then undoing $X^u$ leaves her with the coin (Appendix~\ref{sec:bellrecords}).

At fixed $H$, varying the encoding lets us approach every saving from $\min\{H,\ED(x)\}$ to $\min\{H,\EC(x)\}$ on one register chosen for the desired accuracy (Appendix~\ref{sec:path}). For $H\ge\EC(x)$ the width of this interval is $\EC(x)-\ED(x)$, the irreversibility of making $x$~\cite{VC,HOH}.

We have so far allowed the encoding to depend on the state. Suppose we must choose it before learning whether $x_1$ or $x_2$ will arrive. At a fixed $H\ge\max_i\EC(x_i)$, the loss in total saving from this restriction is exactly the number of Bell pairs saved by preparing the two states together,
\begin{equation}\label{eq:loss}
       \Delta=\EC(x_1)+\EC(x_2)-\EC(x_1\otimes x_2).
\end{equation}
\section{One number in four experiments}\label{sec:four-main}

\par\smallskip\noindent\begin{minipage}[c]{.535\linewidth}
With a separate memory for each state we can approach both preparation costs. With one memory, \eqref{eq:sum} bounds the total saving by the joint cost. Choose a measure attaining that cost and set $p(x_i)=E(x_i)$. Every list meets the bound of Corollary~\ref{thm:many}, so we can approach both promises at this $H$. In Fig.~\ref{fig:line} the line of promises touches the curve at equal weights. Twice the gap there is $\Delta$.
\end{minipage}\hfill
\begin{minipage}[c]{.45\linewidth}
\centering
\begin{tikzpicture}[x=.90cm,y=1.04cm,font=\footnotesize,>={Stealth[length=1.3mm]},line cap=round]
\draw[thin] (1,.48)--(6.2,.48);
\draw[densely dashed] (1,1.97)--(6.2,2.30);
\draw[very thick] (1,1.97) --(3.08,1.542) .. controls (3.42667,1.47067) and (3.77333,1.49267) .. (4.12,1.608)-- (6.2,2.30);
\draw[thin] (1,1.34)--(6.2,1.67);
\draw[<->] (3.6,1.505)--(3.6,2.135);
\node[right,inner sep=2pt] at (3.62,1.884){$\Delta/2$};
\node[left] at (1,1.97){$\EC(x_2)$};
\node[right] at (6.2,2.30){$\EC(x_1)$};
\node[left] at (1,1.34){$E(x_2)$};
\node[right] at (6.2,1.67){$E(x_1)$};
\foreach \x/\y in {1/1.97,6.2/2.30,3.6/1.505,1/1.34,6.2/1.67}{\fill (\x,\y) circle(1.25pt);}
\foreach \x/\lab in {1/0,3.6/{1/2},6.2/1}{\draw (\x,.53)--(\x,.43) node[below,inner sep=1pt]{$\lab$};}
\node at (3.6,2.77){Bell pairs per entry};
\node at (3.6,-.10){Fraction of $x_1$};
\end{tikzpicture}\par
\refstepcounter{figure}\label{fig:line}
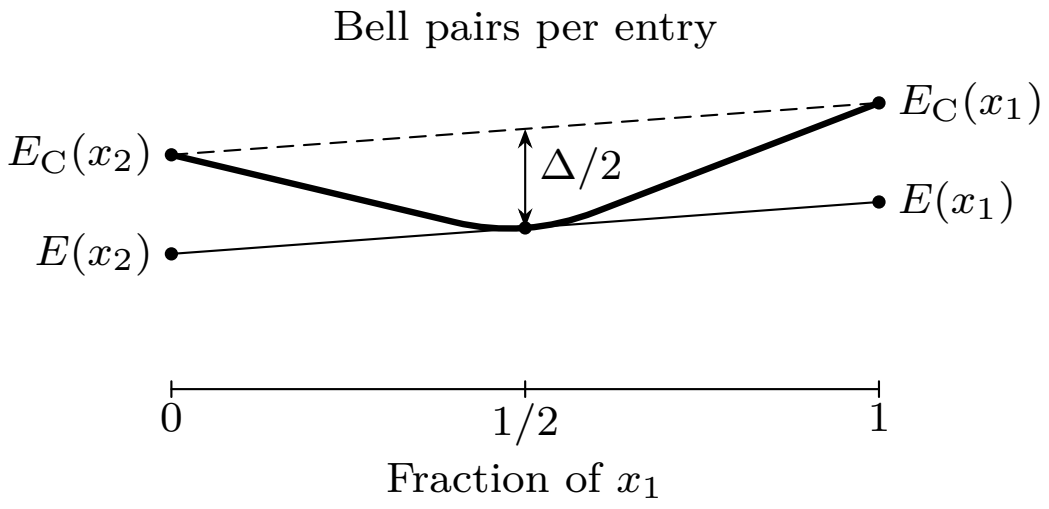
{\raggedright\small FIG.~\thefigure. Separate preparation (dashed), joint preparation (thick curve) and limiting savings of a common memory (thin line). Schematic.\par}
\end{minipage}

Give Claire the system purifying $x$. She and Alice use copies of their reduced state $\bar x$ to generate shared random bits. Only Claire sends messages. Deducting the bits she sends gives the net rate. With $x_A$ Alice's marginal, the optimal rate $D_\leftarrow(\bar x)$ of Devetak and Winter~\cite{DW} satisfies the Koashi--Winter identity~\cite{KW},
\begin{equation}\label{eq:kw}
                 D_\leftarrow(\bar x)= S(x_A)-\EC(x).
\end{equation}
Alice's entropies add in \eqref{eq:kw}, so joint processing earns exactly $\Delta$ extra random bits.

Now let Claire send messages over two channels. Can she send more bits per round by coding across both? The unassisted classical capacity $\CC$ counts reliable bits per use, allowing arbitrarily many rounds even for the separate codes.

In one round the Holevo information is the entropy of the average output less the mean output entropy. Hastings's counterexample~\cite{Hastings} and Shor's equivalence~\cite{Shor} show that joint coding can increase its maximum. Does any gain survive for arbitrarily long codes?

By measuring her purification Claire can realize any pure ensemble of $x$~\cite{HJW}, but she cannot choose the outcome. Let her instead choose pure signals on $AB$ and deliver $A$ alone. For average $x$ the largest Holevo information is $S(x_A)$ less the least mean entanglement of the signals~\cite{MSW}, and for average $x^{\otimes n}$ this entanglement tends per copy to $\EC(x)$~\cite{HHT}. An ordinary sender, however, can change the average.

The channel $T_{x,j}$ tests a random sample of its $n_j$ input pairs, with $n_j\to\infty$. If the frequencies agree with $x$ within tolerance, it replaces the sample by fresh copies of $x$. Otherwise it replaces the whole block. Before discarding $B$ this preserves $x^{\otimes n_j}$ exactly and forces the mean pair close to $x$ for every input. For the intended ensemble the test costs $o(n_j)$ bits.

Each measure bounds the joint entanglement below by the sum of its values on the sites. Convexity lets us replace each channel's sites by their mean. Maximizing over one common measure gives the joint cost (Appendix~\ref{sec:four}). For any finite list of states $x_i$, the joint capacity per site tends to the net rate of shared random bits,
\begin{equation}\label{eq:rates-match}
 \lim_{j\to\infty}\frac{\CC(\bigotimes_i T_{x_i,j})}{n_j}
   =D_\leftarrow\Bigl(\bigotimes_i \bar x_i\Bigr)
   =\sum_i S((x_i)_A)-\EC\Bigl(\bigotimes_i x_i\Bigr).
\end{equation}
Subtracting the separate rates cancels Alice's entropies and leaves $\Delta$.
\par\penalty-8500\relax
\begin{theorem}[One number in four experiments]\label{thm:four}%
\leavevmode\pdfbookmark[2]{The four equal differences}{fourresult}\ignorespaces
For bipartite states $x_i$, $i=1,2$, let $\bar x_i$ be Alice's joint state with the party purifying $x_i$. The four differences below equal the saving in entanglement cost $\Delta=\EC(x_1)+\EC(x_2)-\EC(x_1\otimes x_2)$ in \eqref{eq:loss}. Optimize whole-block savings at fixed unaided rate $H\ge\max_i\EC(x_i)$.
\par\smallskip
\noindent\normalfont\renewcommand{\arraystretch}{1.1}\begin{tabular}{@{}l@{\hspace{1.5em}}l@{}}
Preparation & reduction in Bell pairs on making the states together\\
Recovery & loss of total saving on requiring a common encoding\\
Common randomness & extra net bits from processing $\bar x_1,\bar x_2$ together, with messages to Alice only\\
Communication & gain in unassisted classical capacity per site for $T_{x_i,j}$ in the limit \eqref{eq:rates-match}
\end{tabular}
\end{theorem}

Schmitt and Lami et al.~\cite{Schmitt,Lami} expressed one channel's capacity through $\EC$. For two, we minimize the sum of the capacity bounds over a common measure (Theorem~\ref{thm:capacity}). If $\EC$ is a measure it minimizes both at once.
\par\penalty-8500\relax
\begin{corollary}[Additivity of cost and capacity]\label{thm:one}
Entanglement cost $\EC$ is additive on all bipartite states if and only if unassisted classical capacity is additive on all channels. Equivalently, $\EC$ is a measure as in Theorem~\ref{thm:duality}. These conditions hold exactly when for any fixed local dimensions and $\eps>0$ one memory saves at least $\EC(x)-\eps$ qubits per cell for every known $x$ of those dimensions.
\end{corollary}

Schmitt~\cite[Eq.~(44)]{Schmitt} proved that additive cost implies additive capacity. The converse also follows by adapting Lami et al.~\cite{Lami} to two channels (Appendix~\ref{sec:additive}). Brand\~ao et al.~\cite{BHPV} linked additivity of cost to monotonicity on average under LOCC. Wang reports counterexamples to both additivity statements~\cite{WangCap,WangCost}. If $\Delta>0$, any common memory falls short of the full saving by at least $\Delta/2$ on at least one state.

\section{Back to Alice's qubit}\label{sec:back}

Alice and Bob can dispense with the spare if we change one letter in the record. In the last step round Bob's circle in \eqref{eq:records} replace $Z$ by $X$, keeping the phase flip on Alice's stored qubit. Call the modified memory $M'$.

The three operations on Alice's second record qubit are now $I,X,X$. By measuring in the $X$ basis and telling Bob the result she fixes the signs in his cyclic shift. He measures the shift and reports its eigenvalue. Alice now knows how to measure her first qubit to decide whether to apply $Z$.

Yet no three outputs reveal the change. By \eqref{eq:proper}, $24(M_{\rm coin}-M')(\rho)$ equals
\[
   (\rho-Z\rho Z)\otimes
   \bigl(\ket1\bra0\otimes(Z-X)\otimes\ket0\bra2+\text{adjoint}\bigr).
\]
Every factor is traceless. Discard \emph{any} output and the two memories agree, even with a reference,
\[
  \Tr_j\circ M_{\rm coin}=\Tr_j\circ M'\quad(j=1,\ldots,4),\qquad
  R^0(M_{\rm coin})=\EC(\omega_+)>0=R^0(M').
\]
With labelled shares we can even vary the saving over the entire interval of Sec.~\ref{sec:forget} to any accuracy while keeping the channel to every proper subset of the enlarged shares fixed (Appendix~\ref{sec:same-marginals}).

Return to the original record, and let Alice correct the retained halves in Fig.~\ref{fig:reverse} according to her guesses. A joint measurement of their signs then gives exactly the distribution of her errors, including correlations between tosses (Appendix~\ref{sec:puterrors}). Recovering a fraction $u$ of the qubits therefore costs as much as making a noisy spare. For $1/2\le u\le1$,
\begin{equation}\label{eq:coinprice}
 R_{u,\exp}^x(M_{\rm coin})=R_u^x(M_{\rm coin})=C\bigl(x\to u\omega_++(1-u)\omega_-\bigr).
\end{equation}
Without assistance or quantum communication the best probability of reading one record is $p_*=(1+\sqrt{2/3})/2$. Reading the records separately gets about $np_*$ signs right. The best probability of getting \emph{all} $n$ right is exactly $p_*^n$, even if each reader works on all the records at once (Theorem~\ref{thm:bounds}). The mixture in \eqref{eq:coinprice} is separable up to $u=p_*$. With classical communication alone the readers can therefore restore any fraction below $p_*$ with probability tending to one. Above $p_*$ the success probability with classical communication alone falls exponentially. Equation~\eqref{eq:coin-tail} gives the exponent and shows why a positive rate is necessary.

So far Alice and Bob have trusted the sign on their spare. Suppose they must correct every error even with the wrong spare. The coin has no reserve to consult as in Theorem~\ref{thm:exact}. If recovery must be exact for every string of spare signs, every run costs at least as much as perfect unaided correction, even when every spare is right (Appendix~\ref{sec:wrongspare}).

The reason is that readers without a spare gain nothing by giving up on some runs. Without shared assistance, however rarely they declare success, their best conditional fidelity equals the best unconditional fidelity at the same budget (Appendix~\ref{sec:postselect}).

Now give them spares with independent fair signs, whose average is maximally mixed and locally preparable. If the readers ever finished below the perfect unaided budget, selecting just those runs would certify a perfect answer at that lower budget, which is impossible. This rules out early completion even on the string with every spare right, since it too has positive probability.

Without assistance, certifying perfect recovery with any positive probability requires at least $\log_2(3/2)$ qubits per toss. With exponentially small error a strictly lower rate suffices (Appendices~\ref{sec:threecase} and~\ref{sec:purity}),
\[
  \log_2\frac{8}{5+2\sqrt{2/3}} \ \le\ \EC(\omega_+)\ \le\ \frac{129}{250}\ <\ \log_2\frac32 .
\]
The three numbers are approximately $0.270$, $0.516$ and $0.585$.

We do not know the exact cost of the spare, but we can measure it in three ways. The first counts the Bell pairs spent per copy to prepare $\omega_+$. The second uses the six-dimensional space for heads to encode a classical message and delivers only Bob's three-level system. By \eqref{eq:record-cap}, the shortfall of this channel's capacity from $\log_2 3$ bits per use is $\EC(\omega_+)$. The lower bound above comes from an exact property of the channel. Even for inputs entangled across $n$ uses, the largest output purity is $\bigl((5+2\sqrt{2/3})/8\bigr)^n$, attained by independent inputs (Appendix~\ref{sec:purity}).

The third takes us back to Peres and Wootters. What must two people send when they can talk for free? Toss a fair coin for each copy of $\omega_+$ and reverse the sign on tails. To read the whole string with vanishing error, Alice and Bob must exchange as many qubits per toss as it cost them in Bell pairs to make the records before the coins were tossed.
\par\bigskip
\noindent\textit{Use of AI tools.} I developed the ideas, derivations and proofs with the assistance of ChatGPT and Codex (OpenAI) and Claude (Anthropic), which I also used for literature searches and writing. I verified the entire manuscript, including every derivation, proof and reference. I take full responsibility for its contents.
\par
\clearpage
\ifdefined\ReadingEdition\renewcommand{\baselinestretch}{0.94}\selectfont\fi

\clearpage
\linespread{0.982}\selectfont
\setlength{\abovedisplayskip}{4.25pt plus 2pt minus 1.5pt}
\setlength{\belowdisplayskip}{4.25pt plus 2pt minus 1.5pt}
\setlength{\abovedisplayshortskip}{2pt plus 2pt}
\setlength{\belowdisplayshortskip}{4pt plus 2pt minus 1pt}
\appendix
\setcounter{secnumdepth}{3}
\makeatletter
\def\p@subsection{\thesection.}
\def\p@subsubsection{\thesection.\thesubsection.}
\makeatother
\pdfbookmark[1]{Guide to the proofs}{proofmap}
\hypertarget{proofguide}{}%
\newcommand{\proofheading}[3]{%
 \ifnum\value{page}>\getpagerefnumber{#1}\relax
  \def\currentproof{\hyperref[#1]{\ref*{#1}\enspace #2}}%
 \fi
 \ifnum\value{page}=\getpagerefnumber{#1}\relax
  \ifnum\value{page}=\getpagerefnumber{#3}\relax
   \def\nextproof{\enspace\textcolor{black!45}{/}\enspace\hyperref[#1]{\ref*{#1}\enspace #2}}%
  \else
   \def\currentproof{\hyperref[#1]{\ref*{#1}\enspace #2}}%
  \fi
 \fi}
\AddToHook{shipout/foreground}{%
 \ifnum\value{page}>\getpagerefnumber{sec:exactI}\relax
 \begingroup
 \def\currentproof{}\def\nextproof{}%
 \proofheading{sec:exactI}{The coin}{sec:exactI}%
 \proofheading{sec:fresh}{Independent copies}{end:A}%
 \proofheading{sec:measures}{Measures of entanglement}{end:B}%
 \proofheading{sec:total}{Channel capacity}{end:C}%
 \proofheading{sec:fullproof}{The output of the decoder}{end:D}%
 \proofheading{sec:joint}{Values of a memory}{end:E}%
 \proofheading{sec:environment}{The range of savings}{end:F}%
 \proofheading{sec:order}{Partial recovery}{end:G}%
 \proofheading{sec:purity}{Purity of the coin}{end:H}%
 \put(56,-40.25){\makebox[0pt][l]{\normalfont\small\itshape\hypersetup{linkcolor=black!70}\hyperlink{proofguide}{Proof guide}\enspace\textcolor{black!45}{/}\enspace\currentproof\nextproof}}%
 \endgroup
 \fi}

{\centering\large\bfseries Proofs\par}
\smallskip
\noindent
To check the equivalence of the two additivity statements, read Appendices~B, C and D in order. The proof uses no recovery construction. For the common-memory statement, the same conversion formula bounds the saving. Appendices~E and F construct memories that approach the bound.

\medskip
\noindent\begin{tabular*}{\linewidth}{@{}l@{\extracolsep{\fill}}lr@{}}
\hline
\textit{Proof} & \textit{Subject} & \textit{Page}\\
\hline
\hyperref[sec:exactI]{A. The coin} & Comparison and the cost of a spare & \pageref{sec:exactI}\\
\hyperref[sec:fresh]{B. Independent copies} & From a mean state to a product & \pageref{sec:fresh}\\
\hyperref[sec:measures]{C. Measures of entanglement} & Conversion and supporting measures & \pageref{sec:measures}\\
\hyperref[sec:total]{D. Channel capacity} & The capacity formula and joint coding & \pageref{sec:total}\\
\hyperref[sec:fullproof]{E. The output of the decoder} & From the mean state to exact recovery & \pageref{sec:fullproof}\\
\hyperref[sec:joint]{F. Values of a memory} & Rates, lists and Bell experiments & \pageref{sec:joint}\\
\hyperref[sec:environment]{G. The range of savings} & State merging and the environment & \pageref{sec:environment}\\
\hyperref[sec:order]{H. Partial recovery} & Single trials, thresholds and the coin & \pageref{sec:order}\\
\hyperref[sec:purity]{I. Purity of the coin} & A lower bound at every block length & \pageref{sec:purity}\\
\hline
\end{tabular*}

\medskip
\noindent\textit{Where each result is proved}\par\smallskip
\noindent\begin{tabular*}{\linewidth}{@{}l@{\extracolsep{\fill}}lr@{}}
\hline
\textit{Main result} & \textit{Steps in the proof} & \textit{Pages}\\
\hline
\hyperref[thm:order]{Theorem~\ref*{thm:order}. Replacement} & Lemma~\ref{lem:record}, whole blocks, then $0<u<1$ & \pageref{lem:record}, \pageref{sec:finish}, \pageref{sec:price}\\
\hyperref[thm:save]{Corollary~\ref*{thm:save}. The largest saving} & Fixing the unaided rate & \pageref{sec:prescribe}\\
\hyperref[th:meanmain]{Theorem~\ref*{th:meanmain}. Independent copies} & Removing correlations and repairing errors & \pageref{fl:block}, \pageref{lem:repair}\\
\hyperref[thm:exact]{Theorem~\ref*{thm:exact}. Exact recovery} & Sampling the supply and using the reserve & \pageref{sec:unknown}\\
\hyperref[thm:duality]{Theorem~\ref*{thm:duality}. Conversion} & Lower bound and a measure attaining it & \pageref{sec:certify}, \pageref{sec:enough}\\
\hyperref[thm:measure]{Theorem~\ref*{thm:measure}. Recovery} & A given memory and a prescribed rate function & \pageref{sec:onemeasure}, \pageref{sec:profiles}\\
\hyperref[thm:list]{Theorem~\ref*{thm:list}. A list of states} & Attaining the joint bound & \pageref{sec:total-saving}\\
\hyperref[thm:four]{Theorem~\ref*{thm:four}. Four experiments} & Sampling, shared random bits and recovery & \pageref{sec:four}, \pageref{sec:bits}, \pageref{sec:loss}\\
\hyperref[thm:one]{Corollary~\ref*{thm:one}. Additivity} & Capacity and a common memory & \pageref{sec:additive}, \pageref{sec:loss}\\
Section~VIII. Alice's coin & Wrong spares, error distribution and purity & \pageref{sec:wrongspare}, \pageref{sec:puterrors}, \pageref{sec:purity}\\
\hline
\end{tabular*}

\medskip
\noindent\emph{The two recovery arguments.}
For a whole block, start with the experiment on p.~\pageref{sec:experiment}. The list on p.~\pageref{sec:list} and the checks on p.~\pageref{sec:primary} determine how to correct the retained halves. The proof on p.~\pageref{sec:moment} bounds their mean error. For $0<u<1$ the proof starts with a single trial (Appendices~\ref{sec:question}--\ref{sec:orthogonal}) and uses the mean fraction of correct answers (Appendices~\ref{sec:price}--\ref{sec:collective-reader}).

\smallskip
\noindent\emph{Other consequences.}
Propositions~\ref{prop:choi} and~\ref{prop:rotations} give two classes of memories for which ordinary and exponential recovery have the same rate. Proposition~\ref{prop:budgets} treats separate link budgets and Corollary~\ref{cor:bell} gives the saving certified by Bell statistics.

\smallskip
\noindent\emph{What is guaranteed.}
For the coin, the readers must trust the sign of the spare. The reserve in Theorem~\ref{thm:exact} lets them correct every input even when they know nothing about the supply.
\begin{center}
\small
\renewcommand{\arraystretch}{1.15}
\begin{tabular*}{\linewidth}{@{}l@{\extracolsep{\fill}}ll@{}}
\hline
\textit{Memory and supply} & \textit{Required recovery} & \textit{Qubits sent}\\
\hline
One coin, one $\omega_+$ & Exact & None\\
Coins, spare signs unknown & Exact for every string & At least the unaided cost of exact recovery\\
Coins, no spare & Vanishing block error & Rate $\EC(\omega_+)$\\
Theorem~\ref{thm:exact}, supply correlated across cells & Exact & Bounded cost per cell\\
Theorem~\ref{thm:exact}, $x^{\otimes n}$ & Exact & $T/n$ within $\eps$ of $C(x\to y)$ with high probability\\
\hline
\end{tabular*}
\end{center}
\medskip\pdfbookmark[2]{Entanglement cost and recovery rates}{rateskey} \noindent\textit{What the rates count}\par\smallskip \noindent Local operations and classical communication (LOCC) are free. One Bell pair can teleport one qubit. The first two rates count Bell pairs per copy. The others count qubits per copy or per memory cell.\par\smallskip \noindent\begin{tabular*}{\linewidth}{@{}l@{\extracolsep{\fill}}l@{}} \hline $E_{\mathrm C}(x)$ & Entanglement cost, the least rate needed to prepare $x$ by LOCC.\\ $E_{\mathrm D}(x)$ & Distillable entanglement, the greatest yield from $x$ by LOCC.\\ $C(x\to y)$ & Cost of converting $x^{\otimes n}$ to $y^{\otimes n}$ per copy as $n$ grows.\\ $R^x(M)$ & Rate for recovering the whole block with one independent copy of $x$ per cell.\\ $H=R^0(M)$ & The same rate without a shared state.\\ $g_M(x)=H-R^x(M)$ & Saving per cell when the readers share $x$ in advance.\\ $R_u^x(M)$ & Rate for passing at least a fraction $u$ of the tests, with $R_1^x(M)=R^x(M)$.\\ \hline \end{tabular*}\par\smallskip \noindent These rates allow vanishing error. The subscript $\exp$ requires exponentially small error. On a network count each link crossed. Appendix~\ref{sec:statements} gives the precise limits.
\par\clearpage
\section{The coin}\label{sec:exactI}

\subsection{The recovery experiment}\label{sec:statements}

Recovering Alice's qubit costs exactly as much as preparing a spare record of her coin. A classical record can suffice to undo an error~\cite{GW}. For the orthogonal errors below we show how to use a decoder to read the distributed record, relating recovery to state discrimination with shared entanglement~\cite{Cohen,BBKW,BHN}.

A cell encodes $L$ into Alice's and Bob's shares by a channel $M$ with a joint inverse $\mathcal D\circ M=\id$. The encoder may discard an environment. Related costs include network state preparation~\cite{YSM} and exact decoding of an isometry~\cite{YM}. We fix $M$, vary the assistance and charge only for quantum communication during recovery.

Each of $n$ inputs starts maximally entangled with its own inaccessible reference. For $d=\dim L$ let $\Phi_d$ project onto $\ket{\Phi_d}=d^{-1/2}\sum_{i=1}^d\ket i\ket i$. The entanglement fidelity is the probability that Alice's outputs and the references pass the test $\Phi_d^{\otimes n}$. We use finite dimensions, base-two logarithms, squared fidelity $F(\rho,\sigma)=\|\sqrt\rho\sqrt\sigma\|_1^2$ and trace distance $\tfrac12\|\rho-\sigma\|_1$.

The readers may process all cells together by local operations and unlimited two-way classical communication (LOCC), sending at most $T$ qubits in total on every branch. Equivalently they may use LOCC with $T$ paid Bell pairs. Sending one qubit distributes a pair, and one pair teleports a qubit either way~\cite{Bennett}.

Besides local ancillas and the encoded block, the readers may have a known independent supply $x^{\otimes n}$. Let $R^x(M)$ be the infimum of $\limsup_n T_n/n$ over decoders with entanglement fidelity tending to one. Write $H=R^0(M)$ for the unaided rate. The reduction in qubits per cell is the \emph{saving} from $x$,
\begin{equation}\label{eq:saving}
      \gM(x)=H-R^x(M).
\end{equation}
With vanishing block error, the \emph{entanglement cost} $\EC(x)$ is the infimum rate of Bell pairs needed to prepare $x^{\otimes n}$ by LOCC~\cite{HHT}. The \emph{distillable entanglement} $\ED(x)$ is the supremum rate obtainable in reverse. Distilled pairs can pay for the transmissions of an unaided decoder, while unaided readers can prepare the supply and run the assisted decoder. These two protocols bound the saving from below and above, respectively,
\begin{equation}\label{eq:first}
       \min\{H,\ED(x)\}\le \gM(x)\le\min\{H,\EC(x)\}.
\end{equation}
LOCC preserves positivity under partial transpose (PPT) on Bob's side~\cite{PPTstate}. A PPT state's overlap with $m$ Bell pairs is at most $2^{-m}$, the operator norm of the partially transposed target. Hence $\ED(x)=0$ for PPT states~\cite{Horo}.

\paragraph{Conversion, networks and fractions.}\leavevmode\phantomsection\label{sec:rates}
On a connected graph of laboratories each link crossed counts towards the total on every branch. The classical transcript may determine links and directions. For fidelity suprema and rates we allow limits of finite protocols with the same cap, since the output at any fixed length can be approximated arbitrarily closely. For rates it suffices to approximate the output on block $n$ within trace distance $2^{-n}$.

Define $C(x\to y)$ by the same rate infimum for converting $x^{\otimes n}$ to $y^{\otimes n}$ with vanishing trace distance.
For partial recovery let $Z_n$ be the fraction of individual Bell tests passed after joint decoding. These tests commute. We require $\Pr(Z_n\ge u)\to1$ for $R_u^x(M)$ and only $\liminf_n\E Z_n\ge u$ for $\bar R_u^x(M)$. Thus $R_1^x(M)=R^x(M)$. For $C_{\exp},R_{u,\exp}^x$ and $R_{\exp}^x=R_{1,\exp}^x$ the trace distance or failure probability must be at most $Ae^{-cn}$ with $A,c>0$ independent of $n$. Equality of rates allows arbitrarily small positive budget slack.

\subsection{Recovering a block and preparing its records}\label{sec:prepare-records}

\paragraph{Orthogonal records from an arbitrary memory.}
Encode half of a maximally entangled pair by $M$ and give the other half $R$ to Alice. Rotating $R$ in $\tau=(\id_R\otimes M)(\Phi_d)$ by the $d^2$ equiprobable Weyl operators $U_s$ gives records $\omega_s=U_s\tau U_s^\dagger$, whose supports are orthogonal because a joint inverse takes them to the Bell basis~\cite{DHT}. The rotations commute with decoding on the shares, and a Bell measurement after decoding reads each letter with probability equal to the entanglement fidelity.

Conversely, let \(F_s\) be the reader's effects on \(R,A,B\) after inserting the supply. Since the true reference \(T'\) is inaccessible, Alice prepares a local pair \(\Phi_{RC}\) and runs the reader with Bob on \(R,A,B\). On answer \(s\) she applies \(U_s^\T\) to her output \(C\). The identity
\[
 \bra\Phi_{T'C}(I\otimes U_s^\T)(\ket j_{T'}\otimes\ket\Phi_{RC})
     =d^{-1}U_s\ket j_R
\]
gives fidelity $d^{-2}\sum_s\Tr(F_s\omega_s)$, the mean reading probability~\cite{CL}. On a block Alice can translate any word to a uniform one by independent random Weyl rotations on the $R$ registers, subtracting the translation from the answer. Thus the optimal worst-word and uniform mean probabilities equal the optimal recovery fidelity with the same budget and supply.

By Corollary~\ref{thm:save}, the supremum saving for reading these alphabets is $\EC(x)$. The upper bound applies to any alphabet because the readers can prepare the supply in advance with an error bound independent of the word.

\paragraph{Orthogonal records of a unitary error.}
Let $Z_y$ be unitaries on $L$ satisfying $\Tr(Z_y^\dagger Z_z)=d\,\delta_{yz}$, and let nonzero orthogonal projectors $P_y$ sum to the identity on the record $AB$ of dimension $D$. Applying $\sum_y Z_y\otimes P_y$ to the input and a maximally mixed record, then giving $L,A$ to Alice and $B$ to Bob, defines the channel
\begin{equation}\label{eq:cell}
 \mathcal E(\rho)=D^{-1}\sum_y Z_y\rho Z_y^\dagger\otimes P_y .
\end{equation}
For the coin in \eqref{eq:qec} we have $Z_+=I$, $Z_-=Z$, $P_\pm=6\omega_\pm$ and $D=12$. In general, the rank $r_y=\Tr P_y$ determines both the probability $r_y/D$ of the error and the conditional record $\omega_y=P_y/r_y$.
By \eqref{eq:steer}, measuring $\{P_y\}$ on halves of local maximally entangled pairs prepares the transpose of the labelled record on the answer and retained halves. We transpose in fixed product bases. Exact measurement requires the correct probabilities on every input, with no constraint on the final state.

\begin{theorem}[Recovery and preparation]\label{thm:law}
For the trace-orthogonal unitary errors in \eqref{eq:cell} with mutually orthogonal record projectors $P_y$ summing to the identity in dimension $D$, let $\Omega=D^{-1}\sum_y\proj y_C\otimes P_y$ be the record with its label at Alice. Suppose LOCC converts $\Omega^\T$ exactly into $\omega$, and one copy of $\omega$ enables an exact LOCC measurement of $\{P_y\}$ on any input. For every $n,T$ and independent shared state $\xi$, the supremum entanglement fidelity for recovering all $n$ inputs with LOCC and at most $T$ qubits sent on every branch is
\begin{equation}\label{eq:fidequal}
 F_{\rm rec}(n,T;\xi)
 =\sup_{\Lambda\in{\rm LOCC}}
 F\bigl(\Lambda(\xi\otimes\Phi_{2^T}),\omega^{\otimes n}\bigr).
\end{equation}
\end{theorem}

\begin{proof}
The readers keep their shares of the records. To identify the error, Alice substitutes halves of fresh local pairs $\Phi=\Phi_d^{\otimes n}$ for the damaged registers. For a word $\mathbf y$ the original error $Z_{\mathbf y}$ on those halves acts equivalently as $Z_{\mathbf y}^\T$ on the references, where bold indices denote tensor products. This commutes with decoding, so the original test becomes projection onto $(I\otimes Z_{\mathbf y}^\dagger)\ket\Phi$ in the new experiment.

By trace orthogonality Alice can measure these projectors together, assigning unused outcomes arbitrary words. For the resulting effects $G_{\mathbf y}$ the guessing probability $p=D^{-n}\sum_{\mathbf y}\Tr(P_{\mathbf y}G_{\mathbf y})$ is at least the original fidelity. Conversely, correcting a guess gives fidelity exactly $p$, since every wrong correction leaves an orthogonal pair. This equivalence needs only orthogonal test vectors and holds for arbitrary records and priors.

If $\bar p$ is the supremum guessing probability, the Bell test bounds the worst-input fidelity (allowing a reference) above by $\bar p$ and the diamond norm error below by $2(1-\bar p)$. Guessing and correcting applies the identity with probability $p$. This gives fidelity at least $p$ even with a reference and diamond norm error at most $2(1-p)$. Both bounds are sharp as $p\to \bar p$.

Run the guesser on halves of local pairs. By \eqref{eq:steer} the state $\sigma$ of the answer and retained halves has weight $p$ on the support $\Pi$ of $(\Omega^\T)^{\otimes n}$,
\[
   \sigma=D^{-n}\sum_{\mathbf y}\proj{\mathbf y}_{C^n}\otimes G_{\mathbf y}^{\T},
   \qquad
   \Pi=\sum_{\mathbf y}\proj{\mathbf y}_{C^n}\otimes P_{\mathbf y}^{\T},
   \qquad \Tr(\Pi\sigma)=p .
\]
Any state supported on $\Pi$ is dominated by a multiple of $(\Omega^\T)^{\otimes n}$, so the stipulated conversion sends it into $S_n=\supp\omega^{\otimes n}$. Likewise every state on $S_n$ is dominated by a multiple of $\omega^{\otimes n}$ and gives zero probability of a wrong measurement outcome on each record space. These spaces span the input, forcing the effects to be $P_{\mathbf y}$. Measuring fresh local pairs and converting their labelled record thus maps every state on $S_n$ to $\omega^{\otimes n}$ by LOCC.

For $p>0$, projecting a purification gives $F(\sigma,\Pi\sigma\Pi/p)\ge p$. The two channels just described take the second argument to $\omega^{\otimes n}$, so by monotonicity their output on $\sigma$ attains at least $p$ without any projection. For $p=0$ this is automatic. Conversely ideal copies give perfect recovery, so monotonicity gives the reverse bound.
\end{proof}

The measurement can thus be implemented with $\omega$ and used in turn to prepare $\omega$ from local pairs, which makes it a resource-seizable channel~\cite{BDWW,Wilde}. Taking $\xi=x^{\otimes n}$ in \eqref{eq:fidequal} gives, by the trace distance bounds $1-\sqrt F\le \tfrac12\norm{\rho-\sigma}_1\le\sqrt{1-F}$ and Theorem~\ref{th:meanmain},
\[
 R^x(\mathcal E)=R_{\exp}^x(\mathcal E)=C(x\to\omega),\qquad R^0(\mathcal E)=\EC(\omega),\qquad R^\omega(\mathcal E)=0 .
\]
In particular, Theorem~\ref{thm:state} below verifies the hypotheses for Alice's coin, so $R^x(M_{\rm coin})=R_{\exp}^x(M_{\rm coin})=C(x\to\omega_+)$ for every supply $x$.

\paragraph{Schmidt coefficients without an additional supply.}
Testing the projector onto $S_n$ bounds the fidelity by the weight on $S_n$, and the channel just constructed attains at least that weight. With $T$ Bell pairs alone one can prepare precisely the states of Schmidt number at most $2^T$~\cite{TH}, the compact set of mixtures of vectors of Schmidt rank at most $2^T$. Product Kraus operators preserve this bound, and Alice can sample any such mixture and teleport Bob's compressed share.

For a unit vector $\psi$ let $\lambda_i(\psi)$ be the decreasing eigenvalues of $\psi_B=\Tr_A\proj\psi$, padded with zeros. The \emph{entanglement of formation} $\EF$ is the least mean entropy of entanglement in a pure decomposition. Both optimizations reduce to single vectors in $S_n$,
\begin{equation}\label{eq:spectrum}
 F_{\rm rec}(n,T)=\max_{\psi\in S_n,\ \|\psi\|=1}\sum_{i=1}^{2^T}\lambda_i(\psi),
 \qquad
 \EF(\omega^{\otimes n})=\min_{\psi\in S_n,\ \|\psi\|=1} S(\psi_B).
\end{equation}
For the first equality, maximize the squared overlap of $\psi\in S_n$ with a vector of Schmidt rank at most $2^T$, both normalized. Maximizing over $\psi$ first gives the projection weight, while maximizing for fixed $\psi$ retains its largest $2^T$ Schmidt terms. For the second, every pure state in a decomposition of $\omega^{\otimes n}$ lies in $S_n$. Conversely, the channel above converts any minimizing vector to $\omega^{\otimes n}$, so LOCC monotonicity of $\EF$~\cite{HashBell} gives equality. For a related use of subspaces in evaluating entanglement cost see Ref.~\cite{VDC}.

\paragraph{Keeping only the successful runs.}\leavevmode\phantomsection\label{sec:postselect}
Fix $0<a\le1$ and a budget $T$ on every run. Equation~\eqref{eq:fidequal} still holds if on both sides the readers may accept with probability at least $a$, without access to the reference, and we evaluate fidelity on the normalized accepted state.

Keep the same acceptance rule when guessing the word. The acceptance probability is unchanged because the damaged register is maximally mixed in both experiments. The accepted effects alone give the unnormalized $\sigma$ above, whose trace is again this probability since the record averaged over errors is $I/D^n$. After division by this trace the proof with $\Pi$ applies unchanged. Conversely, attempt to prepare $\omega^{\otimes n}$ and decode on acceptance.

Without assistance the accepted state still has Schmidt number at most $2^T$ and is therefore deterministically preparable. Hence the first equality in \eqref{eq:spectrum} holds at \emph{every} acceptance probability. With a pure supply of Schmidt rank $s$ and unrestricted positive acceptance probability, replace $2^T$ by $s2^T$. Local filtering equalizes the nonzero Schmidt coefficients with positive probability, allowing teleportation of a compressed share of any vector of rank at most $s2^T$. The upper bound holds also for mixed supplies of Schmidt number $s$.

Thus a pure supply permits certified perfect recovery with positive probability exactly when $s2^T$ reaches the least Schmidt rank in $S_n$. Giving the error words any strictly positive weights preserves both a positive success probability and a zero sum of nonnegative wrong-answer probabilities.

\paragraph{If the spare can be wrong.}\leavevmode\phantomsection\label{sec:wrongspare}
Suppose the decoder must be exact for every state of the supply registers. Let $t>0$ be the least unaided budget for perfect recovery. Give the decoder the maximally mixed supply, which the readers can prepare locally. Stop just before the $t$th transmission and accept only runs already completed. On the Bell test every accepted run must be perfect, since the total failure probability is zero. Any positive acceptance probability would then contradict the first equality in \eqref{eq:spectrum} at budget $t-1$.

The effect of early completion on the input and supply is positive and has zero expectation in their joint maximally mixed state. It therefore vanishes for every input and supply, including the promised spare.

For the coin, exact correction for every string of spare signs suffices, since their uniform mixture is $(I/12)^{\otimes n}$.

\subsection{Changing a label without reading it}\label{sec:translate}

For labels in a finite abelian group $G$, an exact comparison returns their difference. The orthogonal spaces for the answers span the two records, fixing the effects
\begin{equation}\label{eq:difference}
        L_g=\sum_{t\in G}P_{g+t}\otimes P_t,\qquad g\in G.
\end{equation}
Comparison with a known record reads the other label. To shift an unknown coin sign, compare it with halves of fresh local pairs as in Appendix~\ref{sec:threecase}. Since $P_\pm$ are real, \eqref{eq:steer} leaves the input sign on agreement and its opposite on disagreement. Alice preserves the sign by applying $Z$ to her first retained qubit on disagreement, or reverses it by applying $Z$ on agreement.

The general construction also covers complex projectors and unequal ranks.

\begin{theorem}[Shifting a record by comparison]\label{thm:translate}
Let the labels in \eqref{eq:cell} form a finite abelian group $G$, with records $\omega_s=P_s/\Tr P_s$. If LOCC can measure the difference of two labels as in \eqref{eq:difference}, then for every $a\in G$ the channel
\begin{equation}\label{eq:translate}
        \mathcal R_a(\rho)=\sum_{s\in G}\Tr(P_s\rho)\,\omega_{s+a}
\end{equation}
is implementable by LOCC using one comparison followed by random product isometries. In the recovery and preparation equality \eqref{eq:fidequal} one may use any prescribed word $\bigotimes_i\omega_{s_i}$ in place of $\omega^{\otimes n}$.
\end{theorem}

\begin{proof}
Choose a nonzero product subspace $U\otimes V$ of smallest dimension $d_0$ invariant under every $P_s$, with product inclusion $J$. The full space qualifies. The projectors $p_t=J^\dagger P_tJ$ are orthogonal and sum to the identity, though some may vanish.

Let $A,B$ denote Alice's and Bob's shares of the first record. Restricting the second record in $L_g$ to this subspace preserves separability across $AU:BV$. Decompose the restricted effect into rank-one product terms,
\[
 E_g=\sum_t P_{g+t}\otimes p_t=\sum_i |K_i\rangle\!\rangle\langle\!\langle K_i|,\qquad
 |K_i\rangle\!\rangle=\sum_b K_i\ket b\otimes\ket b .
\]
In a product basis each $K_i:U\otimes V\to A\otimes B$ is a nonzero product map. On the range of $E_g$ projecting the first input onto $P_{g+t}$ agrees with projecting the second onto $p_t$. Hence
\begin{equation}\label{eq:intertwine}
 P_{g+t}K_i=K_i p_t^\T .
\end{equation}
Multiplying \eqref{eq:intertwine} on the left by $K_i^\dagger$ gives a Hermitian operator, so $K_i^\dagger K_i$ commutes with every $p_t^\T$. Its top eigenspace is the product of those of its two positive factors. Conjugating this space and embedding it by $J$ gives a nonzero invariant product subspace, which by minimality fills $J(U\otimes V)$.

It follows that $K_i=c_i V_i$ with $c_i>0$ and $V_i$ a product isometry. Tracing out the first input of $E_g$ and transposing gives
\[
 C_g I=\sum_i K_i^\dagger K_i=\sum_t r_{g+t}p_t^\T,\qquad C_g=\sum_i c_i^2 .
\]
Orthogonality of the projectors gives $r_{g+t}=C_g$ whenever $p_t\ne0$. Sampling $V_i$ with probability $c_i^2/C_g$ implements
\begin{equation}\label{eq:expand-record}
 \mathcal B_g(u)=C_g^{-1}\sum_i K_i u K_i^\dagger=\sum_t\Tr(p_t^\T u)\,\omega_{g+t}.
\end{equation}
Contracting $E_g$ with $u^\T$ gives the last equality. The random isometry avoids measuring $p_t^\T$.

The laboratories now compare $\rho$ against halves of local maximally entangled pairs on $U,V$, embedded by $J$. By \eqref{eq:steer} the retained halves on answer $g$ have unnormalized state $d_0^{-1}\sum_t\Tr(P_{g+t}\rho)\,p_t^\T$. Applying $\mathcal B_{g+a}$ sends the term with $s=g+t$ to a multiple of $\omega_{s+a}$. Summing over the unreported outcome $g$ gives \eqref{eq:translate} since $\sum_t\Tr p_t=d_0$.

Knowing the label in $\Omega$ allows comparison to read another record. Conjugating the local Kraus operators of this protocol measures $\{P_s^\T\}$ with supply $\Omega^\T$, preparing $\Omega$ on fresh local pairs. This verifies the hypotheses of Theorem~\ref{thm:law} for $\Omega$. To prepare $\omega_t$ from $\Omega$, the readers obtain its label $s$ and apply $\mathcal R_{t-s}$. In the reverse direction they use $\omega_t$ to read fresh pairs, obtaining $\Omega^\T$ and hence $\Omega$. Both conversions work site by site for every prescribed word.
\end{proof}

\resultspace{9}
\subsection{Two signs}\label{sec:compare}

For two signs, agreement and disagreement occupy complementary subspaces. Perfect comparison of the normalized records $\omega_\pm$ thus fixes the effects even on coherent superpositions, giving $L_\pm=(I\pm Q\otimes Q)/2$ for $Q=P_+-P_-$.

\begin{theorem}[When two signs can be compared]\label{thm:comparison}
Let $\omega_\pm$ be uniform on two nonzero orthogonal subspaces spanning a bipartite record. If LOCC can tell with certainty whether two signs agree, either LOCC reads a single sign exactly and both records are separable, or both are bound entangled and their projectors have equal rank.
\end{theorem}
\begin{proof}
A product vector in either range would let the readers prepare a known sign locally. Comparing against it implements $\{P_+,P_-\}$ by LOCC, in which case both effects and hence both records are separable.

Otherwise both records are entangled. Since $L_-$ is separable, $Q^\Gamma\otimes Q^\Gamma\le I$. Each eigenvalue of $Q^\Gamma$ contributes its square to the tensor product, so $\|Q^\Gamma\|_\infty\le1$ and $P_\pm^\Gamma=(I\pm Q^\Gamma)/2\ge0$. Both records are therefore bound entangled. Both restrictions $p_\pm$ in Theorem~\ref{thm:translate} must be nonzero, since otherwise $U\otimes V$ lies in one sign space. The rank identity preceding \eqref{eq:expand-record} with group identity $+$ now gives $r_+=C_+=r_-$.
\end{proof}

A subspace of $\mathbb C^a\otimes\mathbb C^b$ without product vectors has dimension at most $(a-1)(b-1)$~\cite{Partha}. Applying this bound to two complementary subspaces without product vectors gives
\[
        ab\le2(a-1)(b-1),\qquad (a-2)(b-2)\ge2 .
\]
Thus the local dimensions are at least four and three, up to exchange. At $4\times3$ both ranges attain the maximum dimension six.

\subsection{The two records on \texorpdfstring{$4\times3$}{4 by 3}}\label{sec:threecase}

Borrowing the terminology of private states~\cite{HHHO,Shield}, we call Alice's two record qubits the key and the shield. With $W_0=I$, $W_1=X$, $W_2=Z$ and indices modulo three, the positive eigenspace $K$ of $Q$ in \eqref{eq:records} is the range of the isometry $V$ given by
\begin{equation}\label{eq:state}
 V\chi=(\ket0\chi+\ket1\mathsf D\chi)/\sqrt2,\qquad
 \mathsf D=\sum_x W_x\otimes\ket{x+1}\bra x,\qquad \omega=\omega_+=VV^\dagger/6 .
\end{equation}
Since the records are real, Alice converts $\Omega^\T$ into $\omega$ by applying $Z$ to the key on a minus label and discarding the label. For Theorem~\ref{thm:law} it remains to show that this spare lets the two readers distinguish the signs.

\resultspace{5}
\begin{theorem}[The four-by-three record]\label{thm:state}
For the $4\times3$ coin in \eqref{eq:records}, let $P_\pm$ be the sign projectors of $Q$. The record $\omega=\omega_+$ has positive partial transpose and its range contains no product vector. LOCC can measure $Q\otimes Q$, so one copy of $\omega$ enables an exact LOCC measurement of $\{P_+,P_-\}$.
\end{theorem}
\begin{proof}
An LOCC outcome that settled the sign would have a nonzero separable effect supported on one eigenspace. Its range would contain a product vector. To rule out such vectors in either space, suppose a vector in one of them has the form $(\ket0a_0+\ket1a_1)\otimes b$. Comparing coefficients gives
\[
           b_1a_1=\pm b_0 a_0,\qquad
           b_2a_1=\pm b_1 Xa_0,\qquad
           b_0a_1=\pm b_2 Za_0 .
\]
Unitarity of $\mathsf D$ excludes $a_0=0$ or $a_1=0$. One zero $b_i$ would force all three to vanish. Thus $a_1$ is proportional to $a_0$, which would have to be a common eigenvector of the anticommuting $X$ and $Z$. Neither space contains a product vector, so both records are entangled and no local outcome settles the sign.

Transposing Bob's system turns $\mathsf D$ into $\mathsf D^\dagger$, giving $Q^\Gamma=X_{\rm key}QX_{\rm key}$ and hence PPT. Measuring $R=Q\otimes Q$ against any state on $K$ reads the other sign. For instance Alice can prepare $(\ket{0,0,0}+\ket{1,0,1})/\sqrt2$ and send Bob the last qubit for levels $0,1$ of his qutrit.

Because $R$ flips both keys, Alice can measure their parity $s$ and announce it to Bob. In this sector $R$ takes $\kappa_0=\ket{0,s}$ to $\kappa_1=\ket{1,1-s}$ by $\mathsf D\otimes\mathsf D^{(-1)^s}$ and returns by the adjoint. Bob's labels $(x,y)$ move in the same or opposite directions according to $s$. Their combination $t=y-(-1)^sx$ is therefore conserved, so Bob can measure and announce it. Writing $\ket x$ for the pair of labels in this sector, the forward operator is
\[
 \sum_x U_x\otimes\ket{x+1}\bra x,\qquad U_x=W_x\otimes W_{t+(-1)^sx-s}.
\]
To separate the action on the shields from the shift at Bob, consider the two relative operators $U_0^\dagger U_1,U_0^\dagger U_2$. Their factors on each shield are distinct nonidentity Paulis up to phases. Interchanging the operators therefore contributes one minus sign on each shield, so they commute.

Let $a_j$ be a common eigenbasis and set $b_j=U_0a_j$. The three operators then satisfy $U_xa_j=\lambda_{xj}b_j$ for phases $\lambda_{xj}$. For each $j$ the tensor product of Alice's plane spanned by $e_j=\kappa_0\otimes a_j$ and $f_j=\kappa_1\otimes b_j$ with Bob's sector $t$ is invariant under $R$. Alice measures and announces the plane index $j$, preserving coherence between the two basis vectors. On this subspace,
\[
 R=\ket{f_j}\bra{e_j}\otimes\mathsf S_j+\text{adjoint},\qquad
 \mathsf S_j=\sum_x\lambda_{xj}\ket{x+1}\bra x .
\]
Bob measures $\mathsf S_j$ in an eigenbasis and sends Alice the eigenvalue $c$. The two eigenvectors Alice must now distinguish are $(e_j\pm c f_j)/\sqrt2$. Each projection commutes with the restriction of $R$ at that step, so grouping the outcomes by the final sign gives the effects $(I\pm R)/2$.
\end{proof}

\paragraph{Collective reading without quantum communication.}
The optimal probability of reading a whole word of signs factors even when each laboratory processes all sites jointly.

\begin{theorem}[Reading a block of coin tosses]\label{thm:bounds}
For the coin \eqref{eq:qec} let $F_{\rm rec}(n,T)$ be the supremum entanglement fidelity for $n$ cells with LOCC, no supply and at most $T$ qubits sent on every branch. Let $P_+$ project onto the support of $\omega_+$ and $a,b$ range over unit vectors on Alice's and Bob's respective $n$ record shares. Put $\kappa=\sqrt{2/3}$ and $m=(1+\kappa)/2$, the probability $p_*$ of Sec.~\ref{sec:back}. With classical communication alone the optimal fidelity factors over tosses. Sending $T$ qubits can raise it by at most a factor $2^T$,
\begin{equation}\label{eq:curve}
 F_{\rm rec}(n,0)=\max_{\|a\|=\|b\|=1}\langle ab|P_+^{\otimes n}|ab\rangle=m^n,\qquad
 F_{\rm rec}(n,T)\le 2^Tm^n .
\end{equation}
\end{theorem}
\begin{proof}
By \eqref{eq:spectrum}, $F_{\rm rec}(n,0)$ is the largest $\lambda_1(\psi)$ on $K^{\otimes n}$, equivalently the maximum of the indicated projection weight over product vectors. Each of the first $2^T$ eigenvalues is bounded by this maximum.

To bound the overlap, divide a local basis into $r$ sectors indexed by $i$. Let $\mathcal L$ consist of $I$ and $\sqrt c\,\ket{i,u}\bra{j,v}$ for all $i\ne j$ and all $u,v$, where $0\le c\le r$. For any vectors $a,b$,
\[
 \sum_{L\in\mathcal L^{\otimes n}}|\langle a|L|b\rangle|^2
 \le\|a\|^2\|b\|^2[1+c(1-1/r)]^n .
\]
We may take $a,b$ to be unit vectors and argue by induction from $n=0$. Write $a_{iu},b_{iu}$ for their components at the first site, $p_i=\sum_u\|a_{iu}\|^2$, $q_i=\sum_u\|b_{iu}\|^2$ and $z=\sum_i\sqrt{p_iq_i}\le1$. After division by the bound for $n-1$ sites, the contribution with $I$ at the first site is at most $(\sum_{iu}\|a_{iu}\|\|b_{iu}\|)^2\le z^2$, by the triangle inequality for the vector of amplitudes on the remaining words. The other terms give at most $c\sum_{i\ne j}p_iq_j\le c(1-z^2/r)$, since $z^2\le r\sum_i p_iq_i$. As $c\le r$, the sum of the two bounds is largest at $z=1$.

To apply the estimate, write $Q=\sum_x K_x\otimes E_x+\text{adjoint}$ with $K_x=\ket1\bra0\otimes W_x$ and $E_x=\ket{x+1}\bra x$. In the expansion of $(I+Q)^{\otimes n}$ we assign a factor $\sqrt\kappa$ to each $K_x$ or its adjoint and the reciprocal to each $E_x$ or its adjoint. Cauchy--Schwarz bounds the sum of products of Alice's and Bob's amplitudes by the product of their Euclidean norms. The $K_x/\sqrt2$ and their adjoints form an orthonormal subset of the operators off diagonal in the key. Completing this subset to a basis can only increase the sum of squares, which is invariant under a unitary basis change. Thus the local estimate applies with $(r,c)=(2,2\kappa)$ for Alice and $(3,1/\kappa)$ for Bob. Both give the factor $1+\kappa$, yielding $m^n$ after division by $2^n$.

\emph{Attainment.} Let $u=(\cos\frac\theta2,e^{i\pi/4}\sin\frac\theta2)$ with $\theta=\arccos(1/\sqrt3)$, $v=e^{i\pi/12}\bar u$, $b=(1,1,e^{i\pi/6})/\sqrt3$. Since $\tan^2\frac\theta2=2-\sqrt3=\tan\frac{\pi}{12}$,
\begin{equation}\label{eq:attainphase}
 (\langle v|W_x|u\rangle)_{x=0,1,2}=\kappa\,(1,e^{i\pi/6},e^{-i\pi/6}),\qquad
 a=\tfrac1{\sqrt2}(|0\rangle u+|1\rangle v).
\end{equation}
The phases of $b$ cancel those in \eqref{eq:attainphase}, giving $\langle ab|Q|ab\rangle=\operatorname{Re}\sum_x\bar b_{x+1}b_x\langle v|W_x|u\rangle=\kappa$. Tensor powers attain $m^n$.
\end{proof}

\paragraph{Perfect recovery and vanishing block error.}
Let $M=M_{\rm coin}$ and let $T_n$ be the least number of qubits required for perfect unaided recovery. We show that
\begin{equation}\label{eq:perfect}
 0<-\log_2 m\le R^0(M)=\EC(\omega)
 \le h_2\bigl((3-\sqrt5)/6\bigr)<\log_2(3/2)\le\lim_n T_n/n ,
\end{equation}
where $h_2$ is the binary entropy. The lower bound follows because \eqref{eq:curve} forces the fidelity to vanish at any rate strictly below $-\log_2 m$.

For the upper bound a reflection reduces the calculation to a $2\times2$ matrix. Write $J=XZ$, $\Theta=-(X+Z)/\sqrt2$ and $U=\Theta X=(J-I)/\sqrt2$, and take a real unit vector $u$ with $\Theta u=u$. For real $s,a,b$ put $v=au+bJu$ and take the three columns of $\chi$ proportional to
\[
       (su,v,Uv),\qquad N=s^2+2(a^2+b^2)>0 .
\]
Since $ZU=\Theta$ and $\Theta U=X$, applying $\mathsf D$ interchanges the first two columns and applies $\Theta$ to all three. Bob's reduced state in $V\chi$ is the average of the normalized Gram matrix and its reflection. The antisymmetric column $(su-v)/\sqrt2$ has weight $w=((s-a)^2+b^2)/(2N)$. In the basis $u,Ju$ the two remaining columns are
\[
 \frac1{\sqrt{2N}}\begin{pmatrix}s+a&-a-b\\ b&a-b\end{pmatrix}.
\]
Thus the two remaining probabilities have sum $1-w$ and product $[s(a-b)+a^2+b^2]^2/(4N^2)$. At $(s,a,b)=(1,1,0)$ they are $(3\pm\sqrt5)/6$, proving the upper bound in \eqref{eq:perfect} by \eqref{eq:spectrum} and $\EC\le\EF$~\cite{HHT}. The strict inequality follows from $(3-\sqrt5)/6<2/15$ and $10^{15}<4\cdot13^{13}$.

We can do better by allowing a small antisymmetric component. Taking $(s,a,b)=(12,11,2)$ gives $w=5/788$ and two probabilities $(783\pm\sqrt{395933})/1576$. With $p$ the larger of these two, we bound the entropy by the cross entropy against $(1,143,16)/160$,
\[
   4w+(1-p)\log_2 10+p\log_2(160/143)<129/250.
\]
For a hand check use $p>7061/7880$, $\log_2 10<3322/1000$ and $\log_2(160/143)<1621/10000$. The logarithms follow by writing $10=8(5/4)$ and using the first six terms of $\ln z=2\sum_{j\ge0}t^{2j+1}/(2j+1)$ with $t=(z-1)/(z+1)$ for $z=2,5/4,160/143$. The tail is at most $2t^{13}/[13(1-t^2)]$.

For perfect recovery, let $r_n$ be the least Schmidt rank of a nonzero vector in $K^{\otimes n}$, with $r_0=1$. Equation~\eqref{eq:spectrum} gives $T_n=\lceil\log_2 r_n\rceil$, so the limit exists by subadditivity. Theorem~\ref{thm:state} and the rank-two vector $V\ket{0,0}$ give $r_1=2$. It remains to prove $2r_{n+1}\ge3r_n$.

For a nonzero $\psi\in K\otimes K^{\otimes n}$ of Schmidt rank $t$, put $r=r_n$. On the minimal first-site local supports its coefficient matrix is an $a\times b$ array of blocks in $K^{\otimes n}$ with no zero block row or column. A zero block in any local bases therefore gives a submatrix $\left(\begin{smallmatrix}0&A\\ B&*\end{smallmatrix}\right)$ with $A,B$ of rank at least $r$, so $t\ge2r$.

A zero block exists if $a<4$ or $b<3$. The support of the first site lies in $K$ and has no product vector. By Appendix~\ref{sec:compare}, its orthogonal complement within $a\times b$ must then contain one. Choosing its factors as basis elements gives the zero block.

It remains to consider a $4\times3$ array with no zero block. For key zero we select the two shield rows and Bob's columns $0,2$, and for key one we select columns $1,0$ in that order. By \eqref{eq:state} the two submatrices differ in just one sign, since $\mathsf D$ shifts label $0$ by applying $I$ and label $2$ by applying $Z$,
\[
 \Psi_1=\begin{pmatrix}p&s\\ q&w\end{pmatrix},\qquad
 \Psi_2=\begin{pmatrix}p&s\\ q&-w\end{pmatrix}.
\]
In $\Psi_1\oplus\Psi_2$ we add the last two block columns to the first two and then subtract the first two block rows from the last two. The submatrix on rows $1,4,3$ and columns $1,2,3$ is
\[
 \begin{pmatrix}p&s&0\\ 0&-2w&q\\ 0&0&p\end{pmatrix}.
\]
Since each diagonal block has rank at least $r$, we obtain $2t\ge\operatorname{rank}\Psi_1+\operatorname{rank}\Psi_2\ge3r$. Minimizing over $\psi$ proves the recurrence and hence \eqref{eq:perfect}.

For any rate strictly between $\EC(\omega_+)$ and $\log_2(3/2)$ the error can therefore fall exponentially by Appendix~\ref{sec:prepare-records}, yet Appendix~\ref{sec:postselect} excludes even one certified perfect run.

\paragraph{Sending a message with the no-error record.}%
\leavevmode\pdfbookmark[3]{The two channels of the no-error record}{recordchannel}\ignorespaces\label{para:capacity}
The isometry $V$ in \eqref{eq:state} defines a channel $\NN$ to Bob's qutrit and its complement $\NN^c$ to Alice's two qubits. On pure inputs across $n$ uses their output entropies agree, with minimum $\EF(\omega^{\otimes n})$ by \eqref{eq:spectrum}. Concavity extends the bound to mixed inputs.

Pulling an optimal pure decomposition of $\omega^{\otimes n}$ back through $V^{\otimes n}$ gives mean input $I/6^n$. Since $\omega_A=I/4$ and $\omega_B=I/3$, this ensemble makes both mean outputs maximally mixed while minimizing the mean signal entropy. It thus attains the maximum Holevo information $\chi$ for either receiver~\cite{MSW},
\[
 n\log_2 3-\chi(\NN^{\otimes n})=2n-\chi((\NN^c)^{\otimes n})=\EF(\omega^{\otimes n}).
\]
Dividing by $n$ and taking the limit gives the classical capacity deficit of each channel~\cite{HSW,HHT} in terms of the unaided rate of \eqref{eq:qec},
\begin{equation}\label{eq:record-cap}
 \log_2 3-\CC(\NN)=2-\CC(\NN^c)=\EC(\omega)=R^0(M).
\end{equation}
For either channel the gain over its maximum one-use Holevo information is exactly $\EF(\omega)-\EC(\omega)$.

\subsection{Identical channels on every proper subset}\label{sec:proper}

Put $M=M_{\rm coin}$ from \eqref{eq:qec}. Replace $Z$ by $X$ only in $\mathsf D$ of \eqref{eq:records}, writing $M',\mathsf D',Q'$ for the modified memory, shift and observable. The phase flip on the logical qubit stays the same. For every input operator $u$,
\begin{equation}\label{eq:proper}
\begin{aligned}
  (M-M')(u)&=\tfrac1{24}(u-ZuZ)\otimes(Q-Q'),\\
  Q-Q'&=\ket1\bra0\otimes(Z-X)\otimes\ket0\bra2
          +\text{adjoint}.
\end{aligned}
\end{equation}
Every tensor factor in the difference is traceless, so discarding any one output makes the channels identical even with a reference. Purifying the initial mixed record of \eqref{eq:cell} by a local reference of dimension twelve gives complementary channels that both return its unchanged state $I/12$.

For $M'$ Alice measures her second record qubit in the $X$ basis and sends the result $r=\pm1$ to Bob. On this subspace $\mathsf D'$ reduces to the shift
\[
        S_r=\ket1\bra0+r\ket2\bra1+r\ket0\bra2 .
\]
Bob measures $S_r$ in an eigenbasis and sends Alice the eigenvalue $\lambda$. This leaves her with the observable $\lambda\ket1\bra0+\bar\lambda\ket0\bra1$ on her first qubit, whose sign tells her whether to apply $Z$ to the logical qubit. Without assistance or quantum transmission, the optimum block fidelity is $1$ for $M'$ and, by \eqref{eq:curve}, $m^n$ for $M$.

\subsection{The four Bell records}\label{sec:bellrecords}

Forgetting which error occurred can leave all the measures in agreement. Suppose the four Pauli errors $P=I,X,Y,Z$ occur with equal probabilities, where $Y=iXZ$. Write the error in a Bell pair $\Phi_P$ with $P$ applied on one half. With Alice's two qubits first and Bob's last, the symmetry of Smolin's state~\cite{Smolin} gives
\begin{equation}\label{eq:two-places}
  \frac14\sum_P P\rho P^\dagger\otimes\Phi_P
     =\frac14\sum_P\Phi_P\otimes P\rho P^\dagger .
\end{equation}
On the left Alice holds the damaged qubit and half the record. On the right she reads the record and tells Bob how to restore the qubit. Conversely, with the qubit at Bob, shared randomness produces the right side. Recovery therefore costs exactly as much as transfer.

For the Pauli errors indexed by $\mathbb Z_2^2$ up to phases, each reader measures the commuting observables $X\otimes X$ and $Z\otimes Z$ on their qubits from two Bell records. Multiplying corresponding outcomes across laboratories gives the two relative signs and implements \eqref{eq:difference}.

For $\rho=(I+aX+bY+cZ)/2$ both sides of \eqref{eq:two-places} equal
\[
 \tfrac18\bigl(I^{\otimes3}+a X^{\otimes3}-b Y^{\otimes3}+c Z^{\otimes3}\bigr).
\]
The Bell memory therefore allows an independent supply $x$ to save at least $\min\{1,\ED(x)\}$ by distillation and \eqref{eq:first}. This is optimal because transferring halves of Bob's local pairs creates shared pairs whose net yield, after deducting the pairs spent on teleportation, cannot exceed $\ED(x)$ by Appendix~\ref{sec:seed}.

A different record of the same error $X^uZ^v$ gives Alice the bit $u$ and uses $\omega_\pm$ for $v$. Undoing $X^u$ reduces this memory to \eqref{eq:qec}. Alice can simulate it from \eqref{eq:qec} as well by generating a fresh fair $u$, applying $X^u$ and attaching the flag.

To match unaided rates, the encoder chooses independently of the error in each cell whether to use a Bell record (probability $p=\EC(\omega_+)$) or reveal both bits. It announces the choice. The readers then have $j$ qubits at Bob and the rest at Alice. Since $j$ is binomial with mean $np$, sending those qubits and aborting if $j>np+n^{2/3}$ achieves rate $p$ with vanishing error.

Even the spares $\omega_+$ cannot lower this rate. Prepare each test pair in the laboratory that holds its input. The full test includes $j$ Bell projections across the cut. With $k$ paid pairs the trace norm after partial transpose is initially $2^k$, since the spares are PPT. It cannot increase under LOCC because conjugating an LOCC channel by partial transposition gives another channel. The overlap with $j$ Bell pairs is thus at most $2^{k-j}$ by $\|\Phi_{2^j}^\Gamma\|_\infty=2^{-j}$. Below rate $p$ this vanishes on typical flags. At the same unaided rate $p$ the spare therefore saves nothing here and the entire $p$ when $\omega_\pm$ records $v$.
\subsection{Teleporting through the inverse}\label{sec:inverse}
For the coin we fed a decoder local pairs and obtained a spare record. Here a related experiment prepares the Choi state of an inverse channel.\resultspace{15}
\begin{proposition}[Teleportation through the inverse]\label{prop:choi} Let
\[
  M(\rho)=U(\rho\otimes\tau_G)U^\dagger,\qquad
  D(\eta)=\Tr_G U^\dagger\eta U ,
\]
where $U$ is unitary from the logical register $L$ and auxiliary register $G$ onto the physical shares. Write $\pi$ for a maximally mixed state. To define the normalized Choi state $J$, apply $D$ to one half of each laboratory's local maximally entangled pair, with output at Alice.

Suppose the following two conditions hold.
\begin{enumerate}[label=(\roman*),nosep,leftmargin=2em]
\item Each laboratory has a basis of unitaries orthogonal in the trace inner product.
Every product $W$ of basis elements satisfies $U^\dagger WU=V_W\otimes G_W$ for unitaries $V_W$ on $L$ and $G_W$ on $G$.
\item The auxiliary state $\tau=\tau_G$ has a decomposition $\tau=\sum_\lambda p_\lambda\tau_\lambda$ where $b_\lambda=U(\pi_L\otimes\tau_\lambda)U^\dagger$ is a product across the laboratories for each $\lambda$.
\end{enumerate}
Fix a block length $n$, an independent shared state and a qubit budget on every branch. The supremum entanglement fidelity for recovery from $M$ equals the supremum squared fidelity for preparing $J^{\otimes n}$ with the same resources.

With supply $x^{\otimes n}$, the recovery rates for vanishing and exponentially small block error
both equal the conversion cost,
\[
 R^x(M)=R_{\exp}^x(M)=C(x\to J).
\]
The state $J$ does not depend on the choice of $\tau$ satisfying (ii).\end{proposition}
The first condition is automatic for a Clifford encoding of qubits with Pauli bases. The second includes a product physical average, even of deficient rank.
\begin{proof}

With $J$ the laboratories can teleport their shares through $D$~\cite{PLOB}. Choose local Bell bases giving errors $W$. Their only effect on the recovered register is $V_W$, which Alice undoes. Monotonicity of fidelity gives one inequality even for an imperfect resource.

Conversely, take any decoder for $M$, sample $\lambda$ publicly and prepare local canonical purifications of $b_\lambda$. Run the same decoder on the physical halves for every $\lambda$. To describe the retained halves, change their coordinates by $U^\T$ in the calculation. They now purify $\pi_L$ and $\tau_\lambda$ separately. Write $R,G'$ for the corresponding reference systems. In these coordinates
\[
  \Pi=\Phi_{RL}\otimes I_{G'},\qquad J=\Pi/\dim G .
\]
Thus the state $\sigma$ of the retained halves and the output, averaged over $\lambda$, has $\Tr\Pi\sigma$ equal to the decoder's fidelity. This uses only linearity in $\tau$.

Choose $W$ uniformly. Apply $W^\T$ locally to the retained halves in their physical bases and $V_W^\dagger$ at Alice. In the new coordinates $V_W^\T\otimes V_W^\dagger$ fixes the Bell vector and $G_W^\T$ acts on $G'$. Averaging these last rotations completely mixes $G'$. The uniform product basis completely mixes the physical space, so conjugating by $U$ and restricting to $I_L\otimes H$ gives the same assertion on $G$ for any $H$. Transposition preserves this property. The averaged state $\sigma'$ therefore satisfies
\[
  \Pi\sigma'\Pi=(\Tr\Pi\sigma)J,\qquad F(\sigma',J)=\Tr\Pi\sigma .
\]
Independent choices in each cell give this calculation with tensor powers for any joint decoder. No laboratory has acted on an inaccessible reference. The fidelity bounds in Appendix~\ref{sec:prepare-records} and Theorem~\ref{th:meanmain} give the equality of rates.
\end{proof}

\paragraph{Why condition (ii) alone does not suffice.}
Take a logical qubit and a maximally mixed auxiliary qutrit. For $i=0,1$ let $U\ket{i,0}=\ket{i,0}$ and $U\ket{i,j}=\ket{j-1,i+1}$ for $j=1,2$. Bob can tell whether the qubit stayed with Alice or came to him, with probabilities $1/3$ and $2/3$. The physical average is a product. In $J$ the same flag tells Bob whether the Bell pair is local to Alice or shared. Give the readers $J$ itself. They can prepare $J$ perfectly, yet without communication of qubits their recovery fidelity is $8/9$. With probability $(2/3)(1/3)$ Bob has the qubit and the independent spare is separable. The best Bell overlap then is $1/2$, attained by measuring and reporting a basis label. In every other case recovery is perfect.

\resultspace{10}

The next criterion gives equality of rates without identifying a state to prepare.
\begin{proposition}[Local logical rotations]\label{prop:rotations}
Let $V$ encode a logical input isometrically into the shares of a memory $M$ and a discarded environment. Suppose a random logical unitary $P$ sends every input to the maximally mixed state on average, and for each choice a product unitary $W_P$ on the shares satisfies
\[
  (W_P\otimes I_{\rm env})V=VP .
\]
Then the recovery rates for exponentially small and vanishing block infidelity agree, $R_{\exp}^x(M)=R^x(M)$, for every independent supply $x^{\otimes n}$ on every fixed connected network.
\end{proposition}
For example, a Clifford encoding implements the logical Paulis this way for \emph{any} auxiliary state, by conjugating $P\otimes I$ through the circuit.

\begin{proof}
Choose a finite decoder on $k$ cells with infidelity $\epsilon$ and rate at most $R^x(M)+\delta$ for fixed $\delta>0$. In a purification of the decoder and its input, let $E$ contain everything except the reference and the returned register, including copies of the classical transcript. Its entropy obeys $s=S(E)\le h_2(\epsilon)+2\epsilon k\log\dim L$, by pinching the reference and returned register into the Bell vector and its orthogonal complement. We will use coherent rotations before decoding to make the reference nearly independent of $E$ across many blocks.

Repeat the block $N$ times and write $D_*= (\dim L)^{kN}$. For the estimate only, project $E^N$ onto its typical subspace of rank $r\le2^{N(s+\delta)}$. For fixed $k,\delta>0$ the omitted probability is exponentially small by concentration of the log eigenvalues on their support. The resulting subnormalized state $\sigma$ on the joint reference $R$ and $E^N$ satisfies $\sigma_R\le I/D_*$. Pinching in a basis of the typical space gives $\|\sigma\|_\infty\le r/D_*$, since each diagonal block is bounded by $\sigma_R$ and a positive block matrix is bounded above by $r$ times its block diagonal by Cauchy--Schwarz.

Draw $m$ independent strings, each consisting of $kN$ independent rotations. In the purification their transposes act on the reference and completely mix it on average. If $\bar\sigma$ is the empirical average of the rotated states, independence gives
\[
 \E\norm{\bar\sigma-\pi_R\otimes\sigma_{E^N}}_1
 \le\sqrt{D_*r\,\Tr(\sigma^2)/m}\le r/\sqrt m .
\]
The mean squared Hilbert--Schmidt deviation is at most $\Tr(\sigma^2)/m$. Choose $m=\lceil2^{2N(s+2\delta)}\rceil$ and fix a list with trace norm deviation at most $r/\sqrt m\le 2^{-N\delta}$. Removing the typical projection changes the estimate only exponentially little by \eqref{eq:gentle}.

Alice prepares a uniform superposition of the $m$ indices and copies the index coherently along a tree. The laboratories apply the controlled product rotations and undo the distribution, leaving the index with Alice. They then run the original decoder independently on each block. By the transpose identity we can move the logical rotations to the inaccessible reference in the calculation. The marginal on the reference and $E^N$ is thus the rotation average estimated above. Alice holds the rest of the purification, namely the returned registers and the index. Uhlmann's theorem~\cite{Uhlmann} gives her a local correction with exponentially small error, adjoining a local ancilla if needed. On a tree with $a$ edges, distributing the index and undoing the distribution cost at most $2a\lceil\log m\rceil$ transmissions. The extra rate is at most $4a(s+2\delta)/k$ in the limit. Along an ordinary sequence with the chosen rate slack this vanishes as $k$ grows and $\epsilon\to0$. For each desired rate slack we choose $\delta$ and $k$ first, then increase $N$ and gather any bounded remainder.
\end{proof}\label{end:A}

\section{Independent copies}\label{sec:fresh}

Even when every site has state $y$, counting measurement outcomes can reveal correlations. We will correct the fluctuations of these counts. We first show why appending a small fraction of fresh copies at the end lets us check one observable at a time. To make all the corrections at once we read the totals jointly. The less precisely we read one total, the less we disturb the others. We choose the precision to leave room for the missing fluctuations. Lemma~\ref{lem:repair} handles errors in the mean itself.

Each laboratory holds a finite-dimensional share of each site. On our fixed connected network let $b$ bound the cost of gathering one site or distributing any one-site state. All budgets hold on every branch.

\begin{theorem}[Independent copies from a mean marginal]\label{fl:block}
On a fixed connected network let $\sigma$ be a state of $J$ sites with mean marginal
$y=J^{-1}\sum_{a=1}^J\sigma_a$. From $\sigma^{\otimes k}$,
the laboratories can prepare a state at vanishing trace distance
from $y^{\otimes Jk}$ using free classical communication and $o(k)$ qubit transmissions on every branch.
Here $J$ and $\sigma$ are fixed as $k$ grows.
\end{theorem}

For Bell inputs, earlier work~\cite{Schmitt,Wyderka,Lami,MRS,Parentin} showed that correlated outputs cannot lower the cost. For two laboratories Zhu's distributed decoupling~\cite{Zhu} also implies Theorem~\ref{fl:block}. Permute the $J$ sites independently and uniformly in each block and forget the permutations. Each column of $k$ sites then has state $y^{\otimes k}$. Decouple each column in turn from the others, leaving their joint marginal unchanged. With $h=\lceil k^{2/3}\rceil$, Zhu's cost is $O(h)$ pairs per column and the error $O(\e^{-ch^2/k})$ for some $c>0$, uniformly in the reference. The $J$ errors add by contractivity. Zhu also obtains the vanishing-error conversion statement for distillable inputs. An arbitrarily small positive rate of paid pairs makes the input distillable, and a random permutation equalizes the output marginals.

Our proof works on any connected network and need not preserve an outside reference.

\subsection{From fluctuations of the totals to trace distance}

Every one-site marginal is supported on $\cH=\supp y$, since its weight outside $\cH$ is nonnegative and averages to zero. Extend Hermitian generators by zero off $\cH$ so that no local projection onto this space is needed. If $d=\dim\cH=1$ the input is already a product. Henceforth take $d\ge2$.

Let $\mathcal V$ be the real space of traceless Hermitian operators
on $\cH$ with the Hilbert--Schmidt inner product, and $p=d^2-1$ its
dimension. For $T\in\mathcal V$ the centred total and its rotation are
\[
  X_n(T)=\frac{1}{\sqrt n}\sum_{a=1}^n\widehat T_a,\qquad
  W_n(T)=\exp(\ii X_n(T)),\qquad
  \widehat T=T-(\Tr yT)I .
\]
On independent copies of $y$ the totals become Gaussian,
\begin{equation}\label{eq:target}
 \Tr y^{\otimes n}W_n(T)
   =\big(\Tr y\,e^{\ii\widehat T/\sqrt n}\big)^n
   \longrightarrow \chi_y(T)=e^{-V(T)/2},\qquad V(T)=\Tr y\widehat T^2 .
\end{equation}
The quadratic form $V$ is positive definite because $y$ has full rank on
$\cH$. We now show that convergence in each fixed direction $T$ suffices
for convergence in trace distance after mixing in fresh copies, even
though the dimension of the output grows exponentially.

\begin{lemma}[Smoothing by a random permutation]\label{lem:smooth}
Let $\cH=\supp y$ and use the centred rotations $W_n(T)$ and Gaussian limit $\chi_y(T)$ of \eqref{eq:target}. For each $j$ let $\rho_{n,j}$ be states on $\cH^{\otimes n}$,
given for infinitely many $n$, such that for each fixed traceless Hermitian $T$ on $\cH$
\[
 \lim_{j\to\infty}\limsup_{n\to\infty}
   |\Tr\rho_{n,j}W_n(T)-\chi_y(T)|=0 .
\]
For fixed $\delta>0$ append $l=\lceil\delta n\rceil$ independent sites in
state $y$ and permute all $N=n+l$ sites uniformly, forgetting the
permutation. Let $\epsilon_j$ be the upper limit, over the available lengths $n$ at fixed $j$, of the trace distance between the resulting state and
$y^{\otimes N}$. Then $\epsilon_j\to0$ as $j\to\infty$. If the lengths and states do not
depend on $j$, the trace distance itself tends to zero.
\end{lemma}

\begin{proof}
Let $\tau=y^{\otimes N}$, let $\Delta$ be the permuted output minus
$\tau$, and put $f(U)=\Tr\Delta U^{\otimes N}$ on $SU(d)$ with normalized
Haar measure. Since the permutation commutes with $U^{\otimes N}$, for
$U=ze^{\ii T/\sqrt n}$ with $z$ central we have
\[
 |f(U)|=|\Tr\rho_{n,j}W_n(T)-\Tr y^{\otimes n}W_n(T)|\;|\Tr yU|^l .
\]
The factor supplied by the fresh copies localizes the integral of
$|f|^2$ near the centre of $SU(d)$. Equality in Cauchy--Schwarz
requires $U\sqrt y$ to be proportional to $\sqrt y$, so $|\Tr yU|=1$
only at the $d$ central elements. Since
$|\Tr y e^{\ii T}|^2=1-V(T)+O(\norm T_2^3)$ near the identity, in the
rescaled coordinates above we have $|\Tr yU|^l\le e^{-c\norm T_2^2}$
in fixed small neighbourhoods of these elements, with $c>0$ depending
on $\delta$ and $y$. Elsewhere the factor is exponentially small in $n$.
In each neighbourhood the volume element is at most $Cn^{-p/2}\dd T$
and the difference of the two traces is bounded by two. The limiting Gaussian is the one in \eqref{eq:target}. The Gaussian
majorant allows us to apply the reverse Fatou inequality in $n$ and
then dominated convergence in $j$, giving
\begin{equation}\label{eq:fourier}
  \lim_{j\to\infty}\limsup_{n\to\infty}\;n^{p/2}\int |f(U)|^2\dd U=0 .
\end{equation}

To pass from this integral to the trace norm, we use the permutation
invariance of $\Delta$. In the Schur--Weyl decomposition
$U^{\otimes N}=\bigoplus_\lambda U_\lambda\otimes I$, let
$d_\lambda=\dim U_\lambda$. The representations $U_\lambda$ of $SU(d)$ are
inequivalent at fixed $N$, since diagrams differing by full columns
have different sizes. For $A=\bigoplus_\lambda A_\lambda\otimes I$ put
$g_A(U)=\sum_\lambda d_\lambda\Tr(A_\lambda U_\lambda^\dagger)$.
Then $\int g_A(U)U^{\otimes N}\dd U=A$, and by Schur orthogonality
\begin{equation}\label{eq:schur}
 \Tr\Delta A=\int f\,g_A\dd U,\qquad
 \int|g_A|^2\dd U=\sum_\lambda d_\lambda\norm{A_\lambda}_2^2 .
\end{equation}
For an orthonormal basis $T_1,\ldots,T_p$ of $\mathcal V$ let
$P=\bigoplus_\lambda P_\lambda\otimes I$ project onto the eigenvalues
at most $K$ of $\sum_aX_N(T_a)^2$, and put
$L=\sum_\lambda d_\lambda\operatorname{rank}P_\lambda$. The sign $Q$ of
$P\Delta P$ commutes with permutations and thus has the form of $A$.
For $A=PQP$ we have $\norm{A_\lambda}_2^2\le\operatorname{rank}P_\lambda$,
and \eqref{eq:schur} with Cauchy--Schwarz gives
\begin{equation}\label{eq:lowtotals}
 \norm{P\Delta P}_1=\Tr\Delta A
    \le \sqrt L\left(\int|f|^2\dd U\right)^{1/2} .
\end{equation}

For $A=P$, \eqref{eq:schur} gives $\int|g_P|^2\dd U=L=g_P(I)$. On a unit vector $\eta$ in the range of $P$,
$\norm{(W_N(T)-I)\eta}\le\norm{X_N(T)\eta}\le\sqrt K\norm T_2$
by Cauchy--Schwarz and $|e^{\ii x}-1|\le |x|$. For $U=e^{\ii T/\sqrt N}$, $U^{\otimes N}=e^{\ii\sqrt N\Tr(yT)} W_N(T)$. Summing the diagonal entries of the adjoint with their weights gives
$|g_P(U)- e^{-\ii\sqrt N\Tr(yT)}L|\le L\sqrt K\norm T_2$.
Thus $|g_P|\ge L/2$ on a ball of Haar measure at least $c_KN^{-p/2}$. Integrating gives $L\ge c_KN^{-p/2}L^2/4$.

For each fixed $K$, $L=O_K(n^{p/2})$ in \eqref{eq:lowtotals} cancels the scale in \eqref{eq:fourier}, so $\norm{P\Delta P}_1$ vanishes in the successive
limits. In the state $\tau$ the mean of $\sum_aX_N(T_a)^2$ is the constant
$\sum_aV(T_a)$, so $\Tr\tau(I-P)\le C/K$ by Markov's inequality. Both states
have trace one, so the output has weight at most
$C/K+\norm{P\Delta P}_1$ outside $P$. For any state $\omega$, even
subnormalized, the gentle projection bound
\begin{equation}\label{eq:gentle}
 \norm{\omega-P\omega P}_1\le 2\sqrt{\Tr\omega(I-P)}
\end{equation}
follows by splitting the difference as $(I-P)\omega+P\omega(I-P)$
and applying Cauchy--Schwarz to the two factors of $\sqrt\omega$ in
each term. Applying \eqref{eq:gentle} to both states and then letting
$K$ grow proves the claim.
\end{proof}

\subsection{Rotating many sites with few qubits}

The rotation $W_n(T)$ acts on each site through an angle of order $1/\sqrt n$. We exploit this small angle by querying sites in superposition. For one query the first laboratory coherently copies the site index in the computational basis to the others. Each laboratory swaps the selected share into a port. The first laboratory gathers the ports, applies the desired unitary and returns the ports. The laboratories then undo the swaps and the copying. Each query costs $O(b+\log(2n))$ transmissions on the fixed network.

\begin{lemma}[Distributed rotations]\label{lem:rotate}
On a fixed connected network let $h$ act on one site of fixed dimensions and a register at the first laboratory.
The register's finite dimension may grow with $n$. Suppose $h$ is Hermitian with operator norm at most a fixed $\kappa>0$.
Let $h_a$ act as $h$ on site $a$ and the same register. The laboratories can
apply $\exp(\ii n^{-1/2}\sum_{a=1}^nh_a)$ with uniformly vanishing trace distance
on every input including a reference, using $O(\sqrt n\log^2(2n))$
transmitted qubits on every branch. In particular, they can apply the centred rotation $W_n(T)$ for fixed $T$,
also controlled by a qubit at the first laboratory.
\end{lemma}
\begin{proof}
The contraction $A=h/\kappa$ is the mean of the unitaries
$A\pm\ii\sqrt{I-A^2}$. Thus $G=n^{-1/2}\sum_a h_a$ is a positive
combination of $2n$ unitaries, each on the register and one site,
with total coefficient $\Lambda=\kappa\sqrt n$. Following Ref.~\cite{Berry},
we divide the evolution into $s=\lceil\Lambda/\ln 2\rceil$ segments.
Since $\Lambda/s\le\ln 2$, the exponential tail bounds the operator norm
error of the Taylor polynomial $T_r$ for $e^{\ii G/s}$ by $n^{-6}$ for
some $r=O(\log(2n))$. Its expansion into words of length at most $r$ has
sum of absolute coefficients at most two. We absorb phases into the
words and add cancelling identities to bring this sum to two.

The first laboratory prepares the word index with amplitudes equal
to the square roots of the normalized weights, applies the selected
word and undoes the preparation. The resulting unitary $U$ has block
$B=T_r/2$ at zero ancilla. If $\Pi$ projects onto zero ancilla, the same block of
$-U(I-2\Pi)U^\dagger(I-2\Pi)U$ is
$3B-4BB^\dagger B=e^{\ii G/s}+O(n^{-6})$.
By unitarity the amplitude outside this block is $O(n^{-3})$.
With fresh ancillas the errors add over the $s$ segments without
any measurement. The word index stays at the first laboratory. For each factor it sends the site address coherently to the other laboratories and uncomputes it after returning the shares. Padding
shorter words by identities allows each use of $U$ or $U^\dagger$
to fetch at most $r$ sites, for a total of $O(sr\log(2n))$ transmissions.
\end{proof}

\subsection{Reading all the totals at once}

Since the commutator of two totals is an average over sites, its
expectation depends only on the mean marginal through the form
\[
          \Omega(T,S)=-\ii\Tr y[T,S] .
\]
For independent copies of $y$, Gaussian fluctuations of such totals occur in
quantum local asymptotic normality~\cite{Kahn}. For the correlated runs we
need only the phase left when three rotations cancel to first order.

Let $n=Jk$ and $\rho_n=\sigma^{\otimes k}$. We reserve $s=\lceil\sqrt n\log(2n)\rceil$ extra sites for shifting the totals after we have read them. Use the final count $n'=n+s$ from the outset. Write $W(T)$ for the part of $W_{n'}(T)$ on the original sites, with one factor $\exp(\ii\widehat T/\sqrt{n'})$ per site. For fixed $u,v\in\mathcal V$
\begin{equation}\label{eq:words}
 \Tr\rho_n W(v+u)^\dagger W(u)W(v)\longrightarrow e^{\ii\Omega(v,u)/2} .
\end{equation}
Expanding the three exponentials to second order at one site gives
$I+[v,u]/(2n')+O(n^{-3/2})$. Its product over the sites of one $J$-site block
has expectation $1+\ii J\Omega(v,u)/(2n')+O(n^{-3/2})$, by the
definition of the mean marginal. The $k$th power gives \eqref{eq:words}.

We first describe the joint measurement using an ideal continuous
register at the first laboratory. Its finite approximation is given
below. The register starts in a smooth, rapidly decreasing real wave
function $\psi$ on $\mathcal V$ with $\int\psi^2\dd v=1$. The first
laboratory controls the rotation $W(v)$ by the register value $v$.
For a purification $\phi$ of $\rho_n$ this gives the joint wave function
$\Psi(v)=\psi(v)W(v)\phi$. Measuring the register in the Fourier basis
with outcome $m\in\mathcal V$ leaves the unnormalized vector
\[
 \widehat\Psi(m)=(2\pi)^{-p/2}\int e^{-\ii\Tr vm}\Psi(v)\dd v .
\]
Its squared norm is the probability density of $m$. If the totals all had definite values $\Tr xT$ for some $x\in\mathcal V$, the rotation
would imprint the phase $e^{\ii\Tr vx}$ on the register and $m$ would be
distributed around $x$. Thus $m$ is a rough reading of all the totals at
once.

In the characteristic function, compensation for the reading $m$ multiplies the expectation of $W(u)$ by
$e^{-\ii\Tr um}$. In the original coordinates this phase translates
$\Psi(v)$ to $\Psi(v-u)$. Writing
$\langle\,\cdot\,\rangle_m$ for the expectation in the state of the sites
after outcome $m$, Plancherel's identity gives
\begin{align}\label{eq:read}
 \E\big[e^{-\ii\Tr um}\langle W(u)\rangle_m\big]
 &=\int e^{-\ii\Tr um}\langle\widehat\Psi(m)|W(u)|\widehat\Psi(m)\rangle\dd m\notag\\
 &=\int\psi(v+u)\psi(v)\,\Tr\rho_nW(v+u)^\dagger W(u)W(v)\dd v\notag\\
 &\longrightarrow F(u)=\int\psi(v+u)\psi(v)e^{\ii\Omega(v,u)/2}\dd v .
\end{align}
By \eqref{eq:words} and dominated convergence, the limit depends on
$\sigma$ only through its mean marginal. We can therefore choose $\psi$
to control the noise left by the measurement independently of the
correlations within each run.

For $\psi$ proportional to $\chi_y=e^{-V/2}$ and $w=v+u/2$ we have
$V(v+u)+V(v)=2V(w)+V(u)/2$ and $\Omega(v,u)=\Omega(w,u)$. Under the
Gaussian density proportional to $e^{-V(w)}$ a linear functional $\ell$ has
variance $\frac12\max_{w\ne0}\ell(w)^2/V(w)$. Taking
$\ell=\Omega(\,\cdot\,,u)$ gives
\[
 F(u)=\exp\left(-\frac{V(u)}4-\frac{V_*(u)}{16}\right),\qquad
 V_*(u)=\max_{w\ne0}\frac{\Omega(w,u)^2}{V(w)} .
\]
Since $V_*$ is twice the variance of a linear functional depending
linearly on $u$, it is a quadratic form. The term $V(u)/4$ in the
exponent comes from the finite precision of the reading, while
$V_*(u)/16$ accounts for the disturbance due to noncommutativity.
Robertson's uncertainty relation $\Omega(w,u)^2\le4V(w)V(u)$ gives
$V_*\le4V$, so $V/4+V_*/16\le V/2$ in every direction. A centred
classical Gaussian vector $g\in\mathcal V$ with covariance form
$V/2-V_*/8\ge0$ supplies the difference,
\begin{equation}\label{eq:noise}
  F(u)\,\E\,e^{\ii\Tr ug}=\chi_y(u) .
\end{equation}
Sampling $g$ independently of the reading and displacing the totals
by $g-m$ gives the desired limiting characteristic function.

\begin{proof}[Proof of Theorem~\ref{fl:block}]
The register in \eqref{eq:read} is continuous and the displacement $g-m$ can be arbitrarily large. We show how to approximate both in a finite experiment.

\emph{Bounding the readings.} The Gaussian $\psi$ chosen above gives a reading of bounded second moment, uniformly in $n$. Plancherel gives $\E\norm m_2^2=\int\norm{\nabla\Psi(v)}^2\dd v$ for $\Psi(v)=\psi(v)W(v)\phi$. The contribution from differentiating $\psi$ is bounded independently of $n$.
For a unit direction $T$ put $X=(n')^{-1/2}\sum_{a\le n}\widehat T_a$.
Differentiating $W(v)$ along $T$ replaces $\widehat T$ in $X$ at each site by its average conjugate under $e^{\ii t\widehat v/\sqrt{n'}}$, $0\le t\le1$, and integrating the commutator gives
\[
 \norm{-\ii W(v)^\dagger\partial_T W(v)-X}_\infty
 \le \frac{n}{2n'}\norm{[v,T]}_\infty .
\]
As the runs are independent and the sum within each has mean zero, $\norm{X\phi}^2\le4J$. The remaining term grows at most linearly in $\norm v_2$ and has finite second moment under the Gaussian.

\emph{Shifting the totals.} Put $\alpha=s/\sqrt{n'}$, which tends to infinity. Round $m$ and $g$ to a finite net of mesh $1/\sqrt\alpha$ in the ball of radius $\sqrt\alpha$, setting readings outside the ball to zero. Write $D$ for the rounded difference $g-m$. The probability of either tail is $O(1/\alpha)$. Thus for fixed $u$ the phase $e^{\ii\Tr uD}$ differs in mean absolute error by $o(1)$ from the desired phase.

Since $\norm D_2\le2\sqrt\alpha$ and $y$ has full rank on $\cH$, the traceless perturbation $D/\alpha$ gives a state $y+D/\alpha$ for all large $n$. Prepare the $s$ reserved sites independently in this state, conditional on $D$. Their contribution to the characteristic function is
\[
 \big(\Tr[(y+D/\alpha)e^{\ii\widehat u/\sqrt{n'}}]\big)^s
 =\exp\big(\ii\Tr uD+O_u(s/n')\big).
\]
The estimate is uniform in $D$ by Taylor expansion, since $\Tr[(y+D/\alpha)\widehat u]=\Tr(uD)/\alpha$. Since $s/n'\to0$ and $g$ is independent of the reading, the assembled state $\rho'_{n'}$ satisfies
\[
 \Tr\rho'_{n'}W_{n'}(u)=\E[e^{\ii\Tr uD}\langle W(u)\rangle_m]+o(1)
 =\E e^{\ii\Tr ug}\,\E[e^{-\ii\Tr um}\langle W(u)\rangle_m]+o(1)
 \longrightarrow\chi_y(u)
\]
by \eqref{eq:read} and \eqref{eq:noise}.

\emph{A finite register.} Restrict $v$ to a cube of radius $\lceil\log(2n)\rceil$ in fixed orthonormal coordinates. The discarded Gaussian tail has vanishing norm. Divide the cube into cells $C$ of side $1/n$ and represent each level by $\mathbf1_C/\sqrt{|C|}$. Prepare amplitudes proportional to $\sqrt{|C|}\psi(v_C)$ and apply $W(v_C)$ at the centre $v_C$ of each cell, controlled by that level. This gives the normalized step approximation to $\Psi$. Its vector error vanishes since $\psi$ has bounded gradient, the volume grows only as a power of $\log n$ and
$\norm{W(v)-W(v')}_\infty\le2\sqrt n\norm{v-v'}_2$.
Compressing the rounded Fourier measurement to the span of the cell indicators gives a finite measurement with the same conditional states on this approximation. We used the second moment only for the ideal Gaussian. After rounding, trace distance controls the effect of replacing it by a step function.

For the controlled rotation take $h$ in Lemma~\ref{lem:rotate} block diagonal with block $\sqrt{n/n'}\,\widehat v_C$ on level $C$. Here $\kappa=O(\log(2n))$, so the same proof uses $O(\sqrt n\log(2n))$ segments and $O(\sqrt n\log^3(2n))$ transmissions. The sum of the segment errors still vanishes.

\emph{Finishing the preparation.} Append $\lceil\delta n'\rceil$ fresh copies of $y$, permute all sites uniformly and keep $n$. For fixed $\delta>0$ the trace distance tends to zero by Lemma~\ref{lem:smooth}, since contractivity bounds the additional error of the finite implementation by its vanishing input and simulation errors. The rotation and the reserved sites cost $o(n)$ qubits. As the cost per site is at most $b\delta+o(1)$ on every branch, we can let $\delta$ decrease to zero sufficiently slowly.
\end{proof}

\subsection{Repairing an approximate marginal}

A filter can turn $z$ into $y$ with high probability when the states are close. To save the cost of applying it separately at every site, we search for failures in overlapping groups. We choose the groups so that, except with exponentially small probability, every nonempty subset of failures meets some group just once. The search need only be certain to find a failure when the group contains exactly one. We use the mixture, filter and distributed phase test of Schmitt and Sutter~\cite[Lemmas~2.1, 3.1--3.3 and A.3]{SScont}.

\begin{lemma}[Repair]\label{lem:repair}
For states $z,y$ on the same registers of a fixed connected network put $t=\tfrac12\norm{z-y}_1$ and let $b$ be one plus the sum of the logarithms of the local dimensions. The qubit cost per copy of conversion with exponentially small trace distance satisfies
\[
  C_{\exp}(z\to y)\le c f(t), \qquad f(t)=\sqrt t,\qquad c=O(b).
\]
The implied constant depends only on the network. For two laboratories one can use $b=1+\log d$ with $d$ the smaller local dimension. For pairs of states at distances $t_i$ on the same spaces, averaging the costs with probabilities $q_i$ gives the bound $c f(\sum_i q_i t_i)$ by concavity.
\end{lemma}

\begin{proof}
At $t=0$ keep the input. For $t>1/32$ distribute fresh copies. Both gathering a site and distributing one cost $O(b)$ transmissions along a fixed tree. For two laboratories gather at the larger side. We take $0<t\le1/32$.

The filter uses a common upper bound $B$ of $z,y$ and a contraction $A$,
\[
 B=z+(y-z)_+=y+(z-y)_+,\qquad
 A=B^{-1/2}\sqrt{B^{1/2}y B^{1/2}}\,B^{-1/2}
\]
with the inverse taken on the support of $B$ and extended by zero.
Then $ABA=y$. Since $B^{1/2}y B^{1/2}\le B^2$ and the square root is operator monotone,
$0\le A\le I$. Replacing $z$ independently at each site by $(y-z)_+/t$ with
probability $t/(1+t)$ and forgetting the choices prepares $w=B/(1+t)$
at each site. With an extra qubit in $\ket0$ at one laboratory, we
realize $A$ by two projections. In the basis of the qubit the first is
\[
 S=\begin{pmatrix} A&\sqrt{A(I-A)}\\ \sqrt{A(I-A)}& I-A\end{pmatrix}
\]
which is an orthogonal projector. The upper left block of $S\xi S$ for
$\xi=w\otimes\proj0$ is $AwA=y/(1+t)$. Thus projecting onto $S$ and
then finding the qubit in $\ket0$ leaves exactly $y$ with probability $1/(1+t)$. The second check is
local. Since $S$ acts across the laboratories, we reduce the cost of
the first check by searching for the rare failures in groups of sites.

\paragraph{Four ways of grouping the sites.}
Put $L=\lfloor1/(16t)\rfloor$. Pad to a multiple $N$ of $L$ with fewer than $L$ fresh copies of $\xi$ and discard these outputs at the end. Imagine measuring the commuting projectors $S_i$ on all sites and calling site $i$ bad on the outcome $I-S_i$. The bad sites occur independently, each with probability at most $t$. More than $K=\lfloor2Nt\rfloor$ are bad with exponentially small probability.

A nonempty set that meets no group just once is called a stopping set in erasure decoding~\cite{Di}. We show that four partitions into groups of $L$ sites, fixed before seeing the input, suffice to make the probability of a stopping set among the bad sites exponentially small.

Choose the partitions independently and uniformly. Fix a set of $2\le s\le K$ sites. To avoid a singleton in one partition, these sites must lie in at most $g=\lfloor s/2\rfloor$ of the $m=N/L$ groups. This has probability at most
\[
 \binom mg\frac{\binom{gL}s}{\binom Ns}
 \le (em/g)^g(g/m)^s
 \le (eLs/2N)^{s/2}.
\]
By independence, taking the fourth power and counting sets gives the expected number of stopping sets of size $s$ at most
\[
 \binom Ns(eLs/2N)^{2s}\le (e^3 L^2s/4N)^s .
\]
For $s\le t^2N$ the base is at most $e^3/1024<1/4$. A singleton never forms a stopping set. Summing from $s=2$ shows that with probability greater than $1/2$ there is no stopping set this small. For $t^2N<s\le K$ include the factor $t^s$ bounding the probability that all $s$ sites are bad. The base is now at most $e^3/512<1/4$. Conditioning on the absence of small stopping sets at most doubles the bound for these larger sets. The conditional probability of a stopping subset among the bad sites in this range is thus at most $2\sum_{s>t^2N}(e^3/512)^s$, exponentially small in $N$. Fix partitions without small stopping sets that do at least as well as this conditional average. Here and below $t$ is fixed as $N$ grows.

\paragraph{Finding the failures.}
Begin with a queue of all $4N/L$ groups. Take the first group off the queue and search it for an unmarked bad site. The search succeeds with certainty if there is exactly one. If it reports a site, verify it by measuring $S_i$, and mark it only if it is bad and new. Each new mark puts its four groups at the back of the queue. Abort at the $(K+1)$st mark. There are at most $4N/L+4K$ visits on any branch.

When the queue empties without an abort, any unmarked bad sites form a stopping set. The last visit to each group saw precisely the unmarked bad sites it has at the end, since a later mark there would have put it back in the queue. A single remaining failure in that group would therefore have been found.

\paragraph{Searching without sending a long address.}
In a direct implementation of quantum search~\cite{Boyer} we would send an address of $\lceil\log L\rceil$ qubits at every query. We use the recursive idea of Aaronson and Ambainis~\cite{AAsearch} to pay for each digit only at its own level. Pad the group with good sites to the smallest power $81^h\ge L$. The laboratories hold coherent copies of the digits of a common address, in the computational basis. Once the address is distributed, a leaf query uses the same ports as for the rotations to flip a flag on $I-S_i$. Marked and dummy addresses count as good. The query costs $O(b)$ transmissions and on any fixed pattern of good and bad sites acts only on the flag and address.

Suppose $j$ digits remain. For $j=0$ use the leaf query. Otherwise let $U$ distribute a uniform next digit coherently and run the procedure for $j-1$ digits. Starting with $U$, do one amplitude amplification step~\cite{BHMT}. Change the sign on success, undo $U$, apply $2\Pi_0-I$ with $\Pi_0$ projecting the fresh registers onto zero, then apply $U$ again. The fresh registers exclude the site data and the prefix of digits already distributed. Each laboratory computes a local zero flag, and the laboratories gather these flags, apply the phase, return them and uncompute. The cost at level $j$ is therefore at most three times the preceding cost plus a network constant. 

To see that the search leaves the site data unchanged on each pattern, write $P_D=\bigotimes_i Q_i(D)$ for a set $D$ of bad sites, with $Q_i(D)=I-S_i$ on $D$ and $Q_i(D)=S_i$ elsewhere. Fix a prefix copied consistently at all laboratories. On this subspace the preparation sends $\ket0\phi$ to $\ket{u_D}\phi$ for every $\phi$ in the range of $P_D$, with a workspace state independent of $\phi$. This holds for the leaf query and is preserved at the next level because it implies
\[
 U\Pi_0 U^\dagger=\sum_D\proj{u_D}\otimes P_D .
\]
Thus on each pattern the conjugated reflection acts only on the workspace, regardless of how $U$ acts on other initial states.

With a unique unmarked bad site let $a_j$ be the success amplitude for $j$ digits. Before the amplification step it is $a_{j-1}/9$, since only one child contains the site. The two reflections triple its angle, giving
\[
 a_0=1,\qquad
 a_j=\sin(3\arcsin(a_{j-1}/9))
     =\frac{a_{j-1}}3\left(1-\frac{4a_{j-1}^2}{243}\right).
\]
Hence $a_j\le3^{-j}$ and $3^ha_h\ge1-(4/243)\sum_{j\ge0}9^{-j}=53/54$. Put $r=3^h$ and $\theta=\pi/(4r+2)$. At the root, on success, rotate an extra qubit to give $\ket1$ amplitude $\sin\theta/a_h\le1$. With this qubit as the flag, $r$ more amplification steps bring the success amplitude to $\sin((2r+1)\theta)=1$. Each step uses the full root preparation, including the flag rotation, and its inverse. When there is exactly one unmarked bad site, the successful part always has its address. We chose the base $81$ because a root preparation makes $3^h$ leaf calls and we amplify $r=3^h$ times. Since $3^h\cdot3^h=\sqrt{81^h}$, each visit costs $O(b\sqrt L)$ including verification, however many sites are bad.

\paragraph{What remains after the search.}
Let $P_*$ be the sum of the $P_D$ for which $|D|\le K$ and $D$ contains no stopping set. In the proof alone project $\xi^{\otimes N}$ onto $P_*$ without normalizing. By \eqref{eq:gentle} this changes the state by exponentially little in trace norm.

Resolve the final workspace in a basis and write $R_T$ for the site operator of a refined transcript $T$. On each pattern space it acts by a scalar, since the leaf queries leave the site data unchanged there and verification has a definite answer. The queue finds every bad site in each retained pattern. Thus only the pattern given by the final set of marks $D_T$ can contribute to $T$ on the projected input. Hence $R_TP_*=c_T P_{D_T}$, with $c_T=0$ for an impossible transcript, and
\[
 R_TP_*\xi^{\otimes N}P_*R_T^\dagger
       =|c_T|^2P_{D_T}\xi^{\otimes N}P_{D_T}.
\]
For each retained pattern the probabilities $|c_T|^2$ sum to one over its transcripts. The state conditioned on the pattern is thus exactly the product state obtained by measuring all the $S_i$.

Set aside the marked sites. On each other site measure the extra qubit and set the site aside if it reads one. All remaining sites already have state $y$. Abort if more than $K$ sites are set aside and otherwise replace each of them by a fresh copy of $y$. The tail of this count on the projected input is bounded by the tail for the original two successive checks, independent from site to site, with combined failure probability $t/(1+t)$. Likewise count the initial mixing choices before distribution and abort above $K$. Coupling to the uncapped mixture up to the first excess costs only its exponentially small tail. Return a fixed local output on abort. Contractivity now gives exponentially small trace error on the actual input. The cost on every branch is
\[
 O\bigl(b[(N/L+K)\sqrt L+K+L]\bigr)
   = O(bN\sqrt t)+O_t(b).
\]
\end{proof}

\begin{proof}[Proof of Theorem~\ref{th:meanmain}]
Partial trace gives one direction. For the other, suppose the mean marginal tends to $y$ while the laboratories send at most $r+o(1)$ qubits per site. Fix $\epsilon>0$. Choose a length $J$ at which the rate is at most $r+\epsilon$ and the mean marginal $z$ is so close to $y$ that Lemma~\ref{lem:repair} costs less than $\epsilon$ per site.

Repeat this fixed protocol independently $\lfloor n/J\rfloor$ times. Theorem~\ref{fl:block} turns the resulting blocks into independent copies of $z$ up to vanishing trace distance, at vanishing extra rate. By contractivity, applying the repair to the approximate and ideal copies of $z$ cannot increase their trace distance. Prepare the fewer than $J$ remaining sites directly. This proves ordinary achievability at any rate above $r+2\epsilon$ and hence $C(x\to y)\le r$.

We need no error exponent for the preceding step. Take an ordinary conversion of length $k$ at rate within $\epsilon$ of $C(x\to y)$ whose output $z$ is within trace distance $t$ of $y^{\otimes k}$. Repeating it independently $N=\lfloor n/k\rfloor$ times gives exactly $z^{\otimes N}$. Lemma~\ref{lem:repair} applied to these blocks has limiting cost $O(kb\sqrt t)$ per block, hence $O(b\sqrt t)$ per original site with a constant independent of $k$. As $t$ can be made arbitrarily small by increasing $k$, we fix $k$ with this cost below $\epsilon$. The error is exponentially small in $N$ and therefore in $n$, though its exponent may depend on $k$ and $t$. Preparing the bounded remainder directly proves $C_{\exp}=C$.
\end{proof}

\subsection{Correlations among different targets}\label{sec:cyclic}

If the laboratories have to deliver several different states, they
may be allowed to correlate the outputs provided each marginal is
correct. A local permutation reduces this case to the mean marginal
of a single composite site.

\begin{corollary}[Prescribed marginals]\label{fl:list}
Let $C$ be the qubit cost per copy of conversion with vanishing trace distance on a fixed connected network. For any supply $x$ and finite list of targets $\rho_1,\ldots,\rho_J$, the minimum over joint states $\zeta$ with these marginals satisfies
\begin{equation}\label{eq:cyclic}
 C\left(x\to\bigotimes_{j=1}^J\rho_j\right)
     =\min_{\zeta:\,\zeta_j=\rho_j\ \forall j} C(x\to\zeta).
\end{equation}
\end{corollary}
\begin{proof}
Arrange $J$ independent copies of $\zeta$ around a circle. Each
laboratory shifts its share of output $j$ forward by $j-1$ places.
Since the $J$ outputs at any one place now come from distinct copies,
their joint marginal is exactly $\bigotimes_j\rho_j$.

Repeating this fixed block and applying Theorem~\ref{fl:block} gives
$C(\zeta\to\bigotimes_j\rho_j)=0$ (prepare fewer than $J$ leftover outputs directly). Composing this conversion with
the preparation of any admissible $\zeta$ proves that the product
itself attains the minimum.
\end{proof}

For two laboratories, setting $x=0$ in \eqref{eq:cyclic} shows that correlations cannot reduce the cost of preparing prescribed marginals,
\begin{equation}\label{eq:marginal}
                 \EC\Big(\bigotimes_j\rho_j\Big)\le\EC(\zeta)
\end{equation}
for every joint state $\zeta$ of those marginals~\cite{Schmitt,Wyderka,Lami,MRS,Parentin}.\label{end:B}
\section{Measures of entanglement}\label{sec:measures}

The increase in any measure of entanglement gives a lower bound on the cost of a conversion. We prove this on any connected network and construct a measure attaining the bound whenever the cost is positive. Conversion to and from Bell pairs then gives the least and greatest values of a state shared by two laboratories.

Consider at least two laboratories joined by a finite connected graph with $\ell$ links. Each site consists of finitely many registers distributed among the laboratories, so several sites may be treated as one. Write $\Phi_e$ for a Bell pair on link $e$ and $0$ for the empty supply. A \emph{measure} is a real function $E$ on states of these sites satisfying
\begin{enumerate}[label=(\roman*),leftmargin=2.2em,itemsep=1pt]
\item $E(\Phi_e)\le1$ on every link, with equality on at least one.
\item $E(x\otimes y)=E(x)+E(y)$.
\item $E(\Lambda(x))\le E(x)$ for every LOCC channel $\Lambda$.
\item $E(\zeta)\ge E(\zeta_1)+E(\zeta_2)$ for every state $\zeta$ of two sites with marginals $\zeta_1,\zeta_2$.
\item $E$ is lower semicontinuous in each fixed finite dimension. Thus $\sigma_n\to y$ implies $E(y)\le\liminf_n E(\sigma_n)$.
\end{enumerate}
For two laboratories, (i) reduces to $E(\Phi)=1$. Squashed entanglement is a measure in this sense~\cite{CW}, with continuity from Ref.~\cite{AF}. On a network, squashed entanglement across a partition into two groups gives one to every link crossing the partition and zero to the others. We can thus choose a measure with value one on any given link.

Write $\mathfrak E$ for the set of measures and $\mathfrak D$ for all functions satisfying (ii)--(v) and $E(\Phi_e)\le1$ on every link, including $E=0$. Each has $E(0)=0$ by additivity and $E\ge0$ by discarding.

\subsection{No conversion costs less than a measure allows}\label{sec:certify}

Every $E\in\mathfrak D$ bounds the cost of conversion and averages exactly over locally readable labels,
\begin{equation}\label{eq:certify}
 E(y)-E(x)\le C(x\to y),\qquad
 E\Bigl(\sum_ip_i\proj i\otimes x_i\Bigr)=\sum_ip_iE(x_i),
\end{equation}
where the label $i$ is readable in a laboratory. Forgetting the label is an LOCC channel, which shows that $E$ is convex.

Fix a protocol on $n$ copies of $x$ with output $\sigma$ and budget $T$, and simulate its transmissions by teleportation. Since the use of a link can depend on the outcomes at other links, we reserve pairs separately for each link. Write $\mu_e$ for the mean number of qubits sent on link $e$. For $N$ independent runs put $\lceil N\mu_e+N^{2/3}\rceil$ pairs there, and on shortage stop and return a product state. The demands on a given link in different ideal runs are independent and bounded by $T$. Thus the chance of any shortage tends to zero, and each of the $N$ block marginals approaches $\sigma$ uniformly. Write $\sigma_{N,a}$ for simulated block $a$. Since $n$ is fixed, lower semicontinuity applies even to the minimizing block. By (ii)--(iv) the value of the input including the pairs bounds the sum of the block values, which gives
\[
 E(\sigma)\le\liminf_N\min_{a\le N}E(\sigma_{N,a})
 \le\liminf_N\frac1N\sum_{a=1}^N E(\sigma_{N,a})\le nE(x)+\sum_e\mu_e E(\Phi_e).
\]
By (iv) the block bounds the sum over its sites,
\begin{equation*}\tag{\theequation a}\label{eq:finite-budget}
 \sum_{j=1}^n E(\sigma_j)\le E(\sigma)\le nE(x)+\sum_e\mu_e E(\Phi_e)\le nE(x)+T .
\end{equation*}
By lower semicontinuity the bound by $nE(x)+T$ persists under limits at the same length and budget. Apply it after a uniform random cyclic shift of the output sites, forgetting the shift. Every site now has the mean marginal $\bar\sigma$, which gives $E(\bar\sigma)\le E(x)+T/n$. If $\bar\sigma\to y$, lower semicontinuity gives the first inequality of \eqref{eq:certify} on taking the infimum over conversions.

Let $\eta=\sum_i p_i\proj i\otimes x_i$. Fix $k$ and sort $nk$ independent labelled states, as in the two-label argument of Brand\~ao et al.~\cite[Proposition~1]{BHPV}. We can supply $n\lfloor kp_i\rfloor$ copies of each $x_i$ at zero rate. Conversely, from $n\lceil kp_i\rceil$ copies of each, draw $nk$ labels publicly and supply the indicated states. In either direction, stop if a count differs from its mean by more than $(nk)^{2/3}$ and otherwise fill shortages from scratch. Stopping has vanishing probability and every branch costs $o(n)$. The cost bound at zero and additivity bound $kE(\eta)$ between $\sum_i\lfloor kp_i\rfloor E(x_i)$ and $\sum_i\lceil kp_i\rceil E(x_i)$. Divide by $k$ and let $k$ grow.

Taking the empty supply as input gives $0\le E(x)\le C(0\to x)$. Using the cost bound in both directions, we obtain from Lemma~\ref{lem:repair} a common modulus of continuity for all functions in $\mathfrak D$,
\begin{equation}\label{eq:modulus}
 |E(x)-E(y)|\le\max\{C(x\to y),C(y\to x)\}\le c f\bigl(\tfrac12\norm{x-y}_1\bigr)
\end{equation}
in fixed dimensions. Under the other assumptions, (v) therefore implies continuity. The bound \eqref{eq:modulus} and the remaining conditions persist under pointwise limits, so $\mathfrak D$ is closed in a product of compact intervals. It is compact for pointwise convergence and convex by definition. Normalizing on a chosen link gives a compact convex subset.

\subsection{There are enough measures}\label{sec:enough}

Theorem~\ref{thm:duality} says that one of these lower bounds attains the conversion cost,
\begin{equation}\label{eq:duality}
             C(x\to y)=\max_{E\in\mathfrak D}\{E(y)-E(x)\}
\end{equation}
for all states on a connected network. If the cost is positive, every maximizer will turn out to be a measure.

We can count net changes in the numbers of states because any independent factor $s$ supplied and returned cancels,
\begin{equation}\label{eq:cancel}
                 C(x\otimes s\to y\otimes s)=C(x\to y).
\end{equation}
Leaving $s$ untouched gives the upper bound. For the reverse inequality, the laboratories prepare $n$ copies of $s$ once. They reuse the copies of $s$ in $j$ conversions on successive blocks of $n$ fresh copies of $x$. If one conversion has trace error $\epsilon_n$, contraction bounds the joint error by $j\epsilon_n$. For $N$ outputs take $n=\lfloor N/j\rfloor$ at fixed $j$ and prepare the fewer than $j$ remaining outputs directly. The initial cost per output is $O(1/j)$ and vanishes as $j$ grows.

For distinct states $s_1,\ldots,s_m$ including $x$, $y$ and the pairs $\Phi_e$, let $r_i\in\mathbb Z$ count the net copies of $s_i$ produced. With $r^\pm_i=\max\{\pm r_i,0\}$ the cost is
\[
 Q(r)=C\Bigl(\bigotimes_is_i^{\otimes r_i^-}\to\bigotimes_is_i^{\otimes r_i^+}\Bigr).
\]
Grouping gives $Q(kr)=kQ(r)$ for positive integers $k$, while running conversions in parallel and cancelling common factors by \eqref{eq:cancel} gives $Q(r+r')\le Q(r)+Q(r')$. Since direct preparation gives $Q(r)\le b\sum_i|r_i|$ for a constant $b$, the positively homogeneous extension to rational counts is Lipschitz and extends to a continuous convex positively homogeneous function on $\mathbb R^m$. At the point counting one $y$ and minus one $x$, a supporting plane through the origin has coefficients $E(s_i)$ satisfying
\begin{equation}\label{eq:values}
 \sum_ir_iE(s_i)\le Q(r)\quad\text{for all }r,\qquad E(y)-E(x)=C(x\to y).
\end{equation}

Testing single entries of either sign in \eqref{eq:values} gives $0\le E(s)\le C(0\to s)$. In the product of these intervals over all states, the functions satisfying \eqref{eq:values} for a given finite list form a nonempty closed set. For finitely many lists their intersection contains the set for the combined list. Tychonoff's theorem therefore gives one function $E$ satisfying \eqref{eq:values} for every list.

Regrouping factors of a product costs nothing in either direction, giving (ii), and an LOCC channel costs nothing, giving (iii). A single qubit suffices to make $\Phi_e$, which gives $E(\Phi_e)\le1$. By Corollary~\ref{fl:list} the cost of converting $\zeta$ into $\zeta_1\otimes\zeta_2$ vanishes, and additivity gives (iv). Finally, since $E(b)-E(a)\le C(a\to b)$ for all states, Lemma~\ref{lem:repair} yields continuity. We have thus constructed $E\in\mathfrak D$ attaining the bound in \eqref{eq:certify}, which proves \eqref{eq:duality}.

A maximizer at positive cost must assign one to some link. If all link values vanished, distributing states with Bell pairs would force $E=0$. If their maximum lay strictly between zero and one, dividing $E$ by that maximum would increase the difference in \eqref{eq:duality} within $\mathfrak D$. At zero cost every measure assigns $y$ at most the value of $x$, proving \eqref{eq:value}.\hfill$\square$

We used Theorem~\ref{th:meanmain} to obtain (iv). Conversely, \eqref{eq:duality} implies its vanishing-error part since each $E\in\mathfrak D$ bounds the cost of attaining the mean marginal. Fritz~\cite{Fritz} proved a general formula of this kind for ordered resources. For ratios of copies of arbitrary states, Vrana~\cite{Vrana} required additive functions to be monotone under every asymptotic conversion. Theorem~\ref{th:meanmain} allows us to impose (iii)--(v) on one or two sites to obtain this monotonicity.

\subsection{Returning a borrowed state}\label{sec:borrowed}

Even if the borrowed state $s$ in \eqref{eq:cancel} may become correlated with the output, it cannot reduce the cost for any input and target. This catalyst starts independently of the inputs and its joint state must return exactly on averaging over transcripts. Ganardi, Kondra and Streltsov~\cite{GKS} and Ao, Philip and Streltsov~\cite{Ao} relate such catalysis to conversion judged by the marginals. For preparation from Bell pairs see Refs.~\cite{Schmitt,Wyderka,Parentin}. That such catalysts cannot distil a bound entangled state of positive partial transpose was shown in Ref.~\cite{LRS}.

Suppose $N$ copies of $x$ and at most $T$ transmissions give $\lfloor qN\rfloor$ outputs $\sigma_j$ and return $s$. With $s$ and the $N$ copies as one block, \eqref{eq:finite-budget}, (ii) and (iv) show that every $E\in\mathfrak D$ satisfies
\[
      E(s)+NE(x)+T\ge E(s)+\sum_jE(\sigma_j).
\]
The value of the catalyst cancels even if its dimension grows with $N$. As the $\sigma_j$ approach $y$ uniformly in $j$, \eqref{eq:modulus} bounds $qE(y)-E(x)$ by $\liminf_{N\to\infty}T/N$. For $q=a/b$, grouping copies and applying \eqref{eq:duality} gives the same rate without borrowing,
\[
 b^{-1} C(x^{\otimes b}\to y^{\otimes a})=\max_{E\in\mathfrak D}\{qE(y)-E(x)\}\le\liminf_{N\to\infty}T/N .
\] For irrational ratios we may discard outputs to reach a slightly smaller rational ratio and prepare the missing fraction independently at arbitrarily small extra rate.

In particular, for a distillable bipartite input, correlated catalysts cannot increase the asymptotic LOCC conversion rate to any bipartite target, a case also covered by Zhu~\cite{Zhu}. A vanishing fraction of further inputs supplies the $o(n)$ paid pairs with vanishing error, so every ratio strictly below the catalytic output ratio $q$ is achievable without a catalyst. In fact one can have exponentially small error at each such ratio. Choose a slightly larger rational ratio below $q$ and group copies. Theorem~\ref{th:meanmain} gives exponential accuracy at any positive communication rate. Use a small fixed fraction of the inputs to pay for teleportation, choosing this fraction within the slack in the ratio. To obtain Bell pairs exponentially reliably at some positive yield, distil one sufficiently accurate pair from a fixed block, twirl it to Bell diagonal form and hash independent repetitions~\cite{HashBell}. At fixed slack the probability of an atypical error string and that of a collision on the typical set are both exponentially small.

\subsection{Distillation with an initial supply of Bell pairs}\label{sec:seed}

For two laboratories, finding the least value of $x$ will require a bound on the net yield of Bell pairs. Suppose $n$ copies of $x$ and $k=\lceil cn\rceil$ initial Bell pairs yield at least $k+\lfloor ns\rfloor$ Bell pairs by LOCC with vanishing error, where $c\ge0$ and $s>0$. We show that $s\le\ED(x)$.

If $\ED(x)=0$, every state $\sigma$ on two $D$-dimensional systems prepared from copies of $x$ alone by LOCC satisfies $\Tr(\Phi_D\sigma)\le1/D$. A larger overlap would give
\[
  \Tr[\Phi_D(\sigma_A\otimes I-\sigma)]=1/D-\Tr(\Phi_D\sigma)<0 .
\]
By the reduction criterion~\cite{Reduction} one could then distil $\sigma$, hence also $x$ by repeating the preparation. Replacing the $k$ initial Bell pairs by a uniform shared random label on $2^k$ values gives an output subject to this overlap bound, since the readers can generate the label by LOCC. As $\Phi_{2^k}\le\sum_{j=1}^{2^k}\proj{jj}$, the output's overlap with the target when starting from Bell pairs is at most $2^k$ times that with the label, hence at most $2^k/D$. For $D=2^{k+\lfloor ns\rfloor}$ this tends to zero, excluding a positive net yield.

When $\ED(x)>0$ we can distil the initial pairs from $\lceil n(c/\ED(x)+\eta)\rceil$ further copies of $x$ for any $\eta>0$. This adds at most the preparation error by trace distance contraction. The resulting unassisted rate must satisfy
\[
 c+s\le\bigl(1+c/\ED(x)+\eta\bigr)\ED(x).
\]
Letting $\eta$ decrease to zero gives $s\le\ED(x)$. The same bound holds for any initial count $k_n=O(n)$, since we can add unused pairs to both input and output to reach $\lceil cn\rceil$ initially. In particular, a sublinear supply leaves the distillable rate unchanged~\cite{Vrana}.

\subsection{The least and the greatest value}\label{sec:ends}

For two laboratories all measures are normalized on the same link, so $\mathfrak E$ is compact and convex. Conversion to and from Bell pairs determines the range of $E(x)$.

\begin{corollary}[The range of entanglement measures]\label{cor:ends}
Let $\mathfrak E$ consist of the additive, strongly superadditive functions on bipartite states that equal one on a Bell pair, cannot increase under LOCC channels and are lower semicontinuous in fixed dimensions. For any bipartite $x$, the values $E(x)$ fill the interval $[\ED(x),\EC(x)]$ from distillable entanglement to entanglement cost. For any finite list of bipartite states $x_i$,
\begin{equation}\label{eq:joint-values}
             \EC\Bigl(\bigotimes_ix_i\Bigr)=\max_{E\in\mathfrak E}\sum_iE(x_i).
\end{equation}
Entanglement cost is additive for all states if and only if it is itself a measure.
\end{corollary}
\begin{proof}
With empty input, \eqref{eq:duality} and additivity give \eqref{eq:joint-values}, including the case of one state. To determine the least value, choose an integer $k\ge\EC(x)$ so that $k-E(x)\ge0$ for every measure. Theorem~\ref{thm:duality} then gives
\[
       C(x\to\Phi^{\otimes k})=\max_{E\in\mathfrak E}\{k-E(x)\}=k-\min_{E\in\mathfrak E} E(x).
\]
Distilling $x$ and sending the missing pairs achieves the rate $k-\ED(x)$ in the limit. A cheaper conversion, with each transmission simulated by teleportation, would give a net yield above $\ED(x)$, excluded by Appendix~\ref{sec:seed}. Thus the minimum is $\ED(x)$, and every intermediate value occurs because the set of measures is convex.

By (ii) additivity is necessary for $\EC$ to be a measure and by \eqref{eq:marginal} it implies (iv). Bell-pair normalization and LOCC monotonicity give (i) and (iii), while Lemma~\ref{lem:repair} gives (v).
\end{proof}

M., P. and R. Horodecki~\cite{Limits} bounded suitable measures between these two endpoints. Vrana~\cite[Eqs.~(31), (32)]{Vrana} showed that his class attains the greatest value, and the least when $\ED(x)>0$. For a pure state $\psi$ the endpoints coincide~\cite{Pure}, so every measure assigns $\psi$ the entropy of either share.

To find the cost of one additional copy, write $f(r)=\max_E\sum_i r_iE(x_i)$ for real counts $r_i\ge0$. At integer counts this is the joint cost by \eqref{eq:joint-values}. Let $\mathcal E_r$ be the maximizing measures and $e_i$ the $i$th coordinate vector. Even when $r_i=0$,
\[
 \lim_{N\to\infty}\big[f(Nr+e_i)-Nf(r)\big]=\max_{E\in\mathcal E_r}E(x_i).
\]
A measure attaining the right side gives the lower bound. A maximizer $E_N$ at $r+e_i/N$ bounds the increment above by $E_N(x_i)$. By compactness every limit point of the vectors $(E_N(x_j))_j$ comes from a maximizer at $r$. The same bounds give the right derivative for real counts. At an interior point of differentiability all maximizers give the same slopes.\label{end:C}
\section{Channel capacity}\label{sec:total}

Represent the channel by an isometry with two outputs. The receiver gets one and the channel discards the other, the environment. We regard these as the two laboratories in the definition of $\mathfrak E$ in Appendix~\ref{sec:measures}.

\subsection{The same measures for channels}\label{sec:channels}

For a channel $\NN$, let $\chi(\NN)$ be the maximum, over input ensembles, of the entropy of the average output less the average output entropy. The coding theorem~\cite{HJSWW,HSW} gives the unassisted classical capacity as $\CC(\NN)=\lim_{m\to\infty}\chi(\NN^{\otimes m})/m$. Each signal for $m$ uses is one letter of the coding ensemble and may be entangled across all $m$ uses.

For each channel $\NN_i$ in a list, an isometric dilation $V_i$ gives the joint state $z_i(\rho)=V_i\rho V_i^\dagger$ of the receiver $A_i$ and environment $B_i$. The choice of dilation has no effect on the values below, since the isometries relating dilations act locally on the environment.

For a channel $\NN$ with dilation $V$, minimize the capacity bound over bipartite measures $E$,
\begin{equation}\label{eq:capvalue}
     \boxed{\quad\CC(\NN)=\min_E\max_\rho\,\bigl\{S(\NN(\rho))-E(V\rho V^\dagger)\bigr\}.\quad}
\end{equation}
Each fixed $E$ in \eqref{eq:capvalue} bounds the bits the receiver can decode per use, and squashed entanglement gives the upper bound of Ref.~\cite{BEHY}. For several channels, minimizing the sum over one \emph{common} measure gives the joint capacity.

\begin{theorem}[Capacity as a least bound]\label{thm:capacity}
For each channel $\NN_i$ in a finite list, let $z_i(\rho)$ be the joint state of receiver and environment in an isometric dilation on input $\rho$. With individual input states and a common bipartite measure $E\in\mathfrak E$ as in Corollary~\ref{cor:ends}, the unassisted classical capacity $\CC$ in bits per use satisfies
\begin{align}
 \CC\Bigl(\bigotimes_i\NN_i\Bigr)
 &=\min_{E\in\mathfrak E}\sum_i\max_\rho\bigl\{S(\NN_i(\rho))-E(z_i(\rho))\bigr\}\label{eq:dual-main}\\
 &=\max_{\{\rho_i\}}\left\{\sum_i S(\NN_i(\rho_i))-
                  \EC\Bigl(\bigotimes_i z_i(\rho_i)\Bigr)\right\}.\label{eq:joint-averages}
\end{align}
\end{theorem}
\begin{proof}
For a fixed measure $E$ we bound the Holevo information of an arbitrary ensemble of signals for $m$ uses of the product channel. By concavity of entropy, refining each signal into pure states cannot decrease the Holevo information. For a pure signal, the receiver and environment together are in a pure state, so $E$ equals the entropy at the receiver. Convexity of $E$ then bounds the mean receiver entropy from below by $E(z)$, where $z$ is the joint state for the average input.

Property (iv) bounds $E(z)$ from below by the sum of the values for the individual uses of the $\NN_i$, while subadditivity bounds the entropy of the average output from above by the sum of its marginal entropies. On subtracting, each use of $\NN_i$ contributes at most $\max_\rho\{S(\NN_i(\rho))-E(z_i(\rho))\}$. Dividing by $m$ and taking the coding limit gives the upper bound in \eqref{eq:dual-main} for every $E$~\cite{BEHY}.

For the lower bound we optimize the ensemble at a prescribed average input. Every pure decomposition of its image $z$ under the dilation comes from pure signals, since the support of $z$ lies in the range of the isometry. The least mean receiver entropy is therefore the entanglement of formation $\EF(z)$, and the largest Holevo information at this average is $S(z_A)-\EF(z)$~\cite{MSW}. For the average input $(\bigotimes_i\rho_i)^{\otimes m}$, the entropy per use is $\sum_i S(\NN_i(\rho_i))$ and the formation term per use tends to $\EC(\bigotimes_i z_i(\rho_i))$~\cite{HHT}. Maximizing over the $\rho_i$ gives \eqref{eq:joint-averages} as a lower bound.

To see why the bounds coincide, we use \eqref{eq:joint-values} to write the lower bound as
\[
 \max_{\{\rho_i\}}\min_{E\in\mathfrak E}\sum_i\bigl\{S(\NN_i(\rho_i))-E(z_i(\rho_i))\bigr\}.
\]
Both domains are compact and convex. The common continuity bound \eqref{eq:modulus} makes the sum jointly continuous, while entropy concavity and convexity of $E$ make it concave in the inputs. Since it is affine in $E$, the minimax theorem~\cite{Sion} allows us to exchange the extrema. The maximization then separates over $i$, giving \eqref{eq:dual-main}.
\end{proof}

For a single channel, setting $z_\rho=V\rho V^\dagger$ in \eqref{eq:joint-averages} gives the formula of Refs.~\cite{Schmitt,Lami},
\begin{equation}\label{eq:cap}
            \CC(\NN)=\max_\rho\{S(\NN(\rho))-\EC(z_\rho)\}.
\end{equation}
For two channels let $z$ be the dilated joint average, with marginals $z_i$ on output $A_i$ and environment $B_i$. For the $m$-fold product of this average input, the same pure decomposition argument gives $S(z_{A_1 A_2})-\EC(z)$ in the limit. Replacing the average input by the product of its marginals therefore changes the limiting maximum Holevo information per use at the prescribed average by
\[
 I(A_1:A_2)_z+\EC(z)-\EC(z_1\otimes z_2)\ \ge\ I(A_1:A_2)_z\ \ge\ 0
\]
by \eqref{eq:marginal} and entropy subadditivity. This is the comparison of Lami et al.~\cite[Eq.~(82)]{Lami}. If $\EC$ is a measure, it minimizes each summand in \eqref{eq:dual-main} by \eqref{eq:cap}, giving additivity of capacity~\cite{Schmitt}.

\subsection{Channels for a prescribed list of states}\label{sec:four}

To compare the additivity gaps of cost and of capacity we need a channel whose capacity depends on a prescribed state $x$. Shor's extension~\cite{Shor} favours selected average inputs by adding a reward to the information transmitted, an idea that Lami et al.~\cite[Lemma~12 and Eq.~(84)]{Lami} use for regularized capacity. Here the channel samples the input and replaces the block when the sample is atypical for $x$. This gives the rates in \eqref{eq:rates-match} with the same channel sequence for $x$ in every fixed list.

\paragraph{A local measurement that identifies a state.}\leavevmode\phantomsection\label{sec:tomography}
Each laboratory pads its dimension to $2^a$ for some integer $a\ge1$ and measures a uniformly chosen nonidentity Pauli string. The choices are independent across laboratories and sites. The outcome records all the settings and signs. At fixed settings the mean product of any subset of the signs gives the corresponding Pauli expectation, with identity factors on the omitted laboratories. Varying the settings thus determines all the Pauli coefficients of a state $y$. Its distribution $p_y$ on $k_0$ outcomes has a fixed linear reconstruction map, whose norm from $\ell_1$ to half the trace norm we bound by $\kappa\ge1$, also on unnormalized inputs.

\paragraph{The channel.}
For a state $x$ on $AB$ we apply this measurement to a random sample of the input pairs. For a related use of sampling see Ref.~\cite{MR}. For integers $j\ge2$ choose block length $n=n_j=j^5$ and sample size $k=j^4$, so the fraction tested tends to zero.

The map $\Lambda_x$ selects a uniform random $k$-subset $J$ of the $n$ pairs and measures each selected pair. If the empirical distribution is within $1/j$ of $p_x$ in $\ell_1$, the map replaces just the measured pairs with fresh copies of $x$. Otherwise it replaces the entire block by $x^{\otimes n}$. The channel delivers only the $A$ systems and announces neither the sample nor the verdict. On the intended average input the untested pairs remain jointly in $x^{\otimes(n-k)}$ for either verdict of positive probability, so
\begin{equation}\label{eq:sample-channel}
 T_{x,j}=\Tr_{B^n}\circ\Lambda_x,\qquad
 \Lambda_x(x^{\otimes n})=x^{\otimes n}.
\end{equation}

\paragraph{The mean output for arbitrary inputs.}
For every input $u$, the mean pair marginal $\bar u$ of $\Lambda_x(u)$ stays close to the prescribed state $x$,
\begin{equation}\label{eq:mean-pair}
 \tfrac12\norm{\bar u-x}_1\le \kappa\bigl(1/j+2\sqrt{k_0}/j^2\bigr).
\end{equation}
Only the untested pairs of an accepted block can contribute a discrepancy. To compute their mean measurement statistics we may imagine measuring them too, before any replacement. Since measurements on disjoint sites commute, we can first fix the full outcome string and then draw $J$. Write $p,\hat p,q$ for the frequencies on the whole block, the sample and its complement. Sampling without replacement gives $\operatorname{Var}_J(\hat p_a)\le p_a(1-p_a)/k$. Cauchy--Schwarz and $n\ge2k$ imply
\[
 \E_J\norm{\hat p-p}_1\le\sqrt{k_0/k},\qquad
 \norm{q-\hat p}_1=\frac n{n-k}\norm{\hat p-p}_1\le2\norm{\hat p-p}_1 .
\]
The replaced pairs contribute exactly $p_x$ per site, so linearity gives $p_{\bar u}-p_x=(1-k/n)\E[\mathbf1_{\rm acc}(q-p_x)]$. On acceptance $\norm{\hat p-p_x}_1\le1/j$, and \eqref{eq:mean-pair} follows from the triangle inequality and the reconstruction bound.

\paragraph{The capacity per site.}
For a fixed list $x_1,\ldots,x_L$, write $X=\bigotimes_i x_i$ and $T=\bigotimes_i T_{x_i,j}$. To apply \eqref{eq:cap} to $T$ we dilate each $\Lambda_{x_i}$ and include $B_i^n$ in the environment. Let $z$ denote the full dilated state at the maximizing input. Discarding the other environment systems leaves pairs $A_i^nB_i^n$ with mean marginals $\bar u_i$. Write $u_{ia}$ for the pair at site $a$ of channel $i$. We use \eqref{eq:joint-values} at both ends, with local discard, property (iv) and convexity from \eqref{eq:certify} in between,
\[
 \EC(z)=\max_E E(z)\ge\max_E\sum_{i,a}E(u_{ia})\ge n\max_E\sum_i E(\bar u_i)=n\EC\Bigl(\bigotimes_i\bar u_i\Bigr).
\]
Subadditivity and concavity bound the output entropy in \eqref{eq:cap}, giving
\[
 \frac{\CC(T)}n\le\sum_i S((\bar u_i)_A)-\EC\Bigl(\bigotimes_i\bar u_i\Bigr).
\]
By \eqref{eq:mean-pair} the $\bar u_i$ approach $x_i$ uniformly in the input. By continuity of entropy~\cite{Winter} and entanglement cost, the limit superior is at most $S(X_A)-\EC(X)$.

For the lower bound, take a pure-state ensemble with average $X^{\otimes n}$ whose mean entropy of the $A$ systems before the test equals $\EF(X^{\otimes n})$. By \eqref{eq:sample-channel} its mean output is $X_A^{\otimes n}$. To bound the entropy that the tests add to an individual signal $\varphi$, let $d$ be the joint dimension of the receivers at one site and $w_\varphi$ the probability of at least one rejection. We claim
\[
 S(T(\varphi))\le S(\varphi_A)+Lk\log n+1+2k\log d+w_\varphi n\log d .
\]
Mixing over the samples adds at most $Lk\log n$ bits of entropy. For fixed samples, mixing the two cases of acceptance by all tests and rejection by at least one adds at most one more bit. If any test rejects, the output entropy is bounded by $n\log d$, while on acceptance of all tests the fresh receiver systems contribute at most $k\log d$. Averaging over verdicts \emph{before replacement} restores the original marginal $\varphi_R$ on the untested receivers $R$. Concavity and the Araki--Lieb inequality give
\[
 \Pr(\text{all accept})\,S(\varphi_{R\mid\text{all accept}})
 \le S(\varphi_R)\le S(\varphi_A)+k\log d .
\]

Let $k_{0,i}$ denote the number of outcomes of the one-site measurement for $x_i$. On $X^{\otimes n}$ each sampled frequency of probability $p$ has variance $p(1-p)/k$ about $p$. The sum of the $k_{0,i}$ standard deviations is at most $\sqrt{k_{0,i}/k}$ by Cauchy--Schwarz. The test for $x_i$ therefore rejects with probability at most $j\sqrt{k_{0,i}/k}=\sqrt{k_{0,i}}/j$ by Markov's inequality. Linearity and the union bound give $\E_\varphi w_\varphi=o(1)$ for a fixed list. Since $k\log n=o(n)$, the mean output entropy is at most $\EF(X^{\otimes n})+o(n)$ and the Holevo information is at least $nS(X_A)-\EF(X^{\otimes n})-o(n)$. The coding theorem~\cite{HJSWW,HSW} and $\EF(X^{\otimes n})/n\to\EC(X)$~\cite{HHT} give the matching lower limit in \eqref{eq:rates-match}.

\subsection{Shared random bits}\label{sec:bits}

With one-way communication from Claire to Alice and Claire holding the purification of $x_i$ as in \eqref{eq:kw}, the Devetak--Winter formula~\cite{DW} calls for maximizing the Holevo information at Alice over Claire's measurements. Refining Claire's measurement to rank one cannot increase Alice's mean conditional entropy. On $m$ copies the resulting pure ensembles exhaust the pure-state decompositions of $x_i^{\otimes m}$~\cite{HJW}, so the optimum is $mS((x_i)_A)-\EF(x_i^{\otimes m})$. Dividing by $m$ and taking the limit~\cite{KW,HHT} gives \eqref{eq:kw} both for each entry and for the product of the list.

\subsection{Additivity of cost and of capacity}\label{sec:additive}
Shor~\cite{Shor} linked additivity of entanglement of formation to that of the maximum one-use Holevo information. Hastings~\cite{Hastings} disproved additivity of minimum output entropy and hence, by Shor's equivalence, of the one-use quantity. We compare the regularized rates.

Subtracting the individual rates from the joint rate cancels Alice's entropies in both \eqref{eq:kw} and \eqref{eq:rates-match}. For two entries the gain in shared random bits and the limiting gain in capacity per site therefore both equal $\Delta$ in \eqref{eq:loss}. Additivity of capacity for all channels would force $\Delta=0$ for every pair of states. Conversely, if cost is additive for all states, Corollary~\ref{cor:ends} makes it a measure and Theorem~\ref{thm:capacity} gives additivity of capacity.

Brand\~ao et al.~\cite{BHPV} showed that the cost is additive if and only if it cannot increase on average under LOCC. Schmitt~\cite[Eq.~(44)]{Schmitt} bounded the capacity gain by a saving in preparation, showing that additivity of cost implies additivity of capacity. Zhen and Wang~\cite{ZhenWang} report $\Delta=0$ whenever one state has rank at most two. The proof uses neither this claim nor the counterexamples reported in Refs.~\cite{WangCap,WangCost}.

The reverse implication can also be deduced from the argument of Lami et al.~\cite[Lemma~12 and Eq.~(84)]{Lami}. Choose an isometry onto the support of each $x_i$, followed by discarding Bob's share. Its input average corresponding to $x_i$ has full rank on the input space. A supporting plane to the regularized Holevo information there gives a linear reward making this average optimal. Adding a constant makes the reward positive. Use Shor's extension~\cite{Shor} on both channels. The two individual capacities are bounded above by the respective rates in \eqref{eq:kw} plus their rewards and vanishing errors. For the joint channel use the product average and independent extra labels in the lower-bound argument of Ref.~\cite{Lami}. With testing probabilities $p_i$ and output dimensions $d_i$ before testing, the loss from discarding tested outputs is at most $2\sum_i p_i\log d_i$ bits per use. The two expected rewards add. As the testing probabilities vanish, subtraction cancels the rewards and leaves a gain of at least $\Delta-o(1)$. The sampling channels in \eqref{eq:rates-match} give the individual and joint rates themselves, with the same sequence for each state in every fixed list.

The arguments in Appendices~\ref{sec:fresh}--\ref{sec:total} thus establish the preparation, common randomness and communication rows of Theorem~\ref{thm:four} and the equivalence of the two additivity statements in Corollary~\ref{thm:one} independently of the recovery construction. The recovery statements follow in Appendix~\ref{sec:loss}.\label{end:D}
\section{The output of the decoder}\label{sec:fullproof}

In Fig.~\ref{fig:reverse} the laboratories prepared the reader's input and obtained a spare on the halves they kept. A collective reader may give a good approximation only on a rare outcome. Repeating until then could exhaust the supply, so we keep every run and bound the error of the mean site.

\subsection{The cost of a labelled output}\label{sec:family}

Let $\mathcal Y=(y_1,\ldots,y_L)$ be a finite list of states on the same laboratories, padded locally if needed. To bound the cost per cell from below in all proportions, define
\begin{equation}\label{eq:cheapest}
 G_z(\mathcal Y)=
 \inf_{k\ge1,\ i_1,\ldots,i_k}\frac1k
 C\left(z^{\otimes k}\longrightarrow\bigotimes_{j=1}^k y_{i_j}\right).
\end{equation}
Repetitions are allowed. By \eqref{eq:duality} a list with proportions $p_i$ costs $\max_{E\in\mathfrak D}\{\sum_i p_iE(y_i)-E(z)\}$ per entry. Boundedness on the finite list lets us pass from rational proportions to the full simplex. Minimax~\cite{Sion} gives
\begin{equation}\label{eq:menu}
 G_z(\mathcal Y)=\max_{E\in\mathfrak D}\{\min_i E(y_i)-E(z)\}.
\end{equation}
One $E\in\mathfrak D$ certifies the bound for all entries. At positive cost it is a measure. At zero cost we may need $E=0$, as for a Bell pair converted to a product.

\resultspace{13}
\begin{lemma}[One memory for a choice of supplies]\label{lem:record}
Fix a connected network, a state $z$, a finite list $\mathcal Y=(y_1,\ldots,y_L)$, $0<u\le1$ and $\epsilon>0$. Let $G_z(\mathcal Y)$ be the infimum cost per entry of preparing nonempty lists drawn from $\mathcal Y$ with repetitions, using one copy of $z$ per entry. There is a finite memory $M$ with
$R_u^z(M)\ge G_z(\mathcal Y)-\epsilon$ qubits per cell, where $R_u^z$ is the infimum rate for passing at least a fraction $u$ of the pair tests with probability tending to one on $z^{\otimes n}$.
Given labels $i_1,\ldots,i_n$ and a product supply whose $j$th factor lies within trace distance $\rho_0$ of $y_{i_j}$, the readers meet this threshold without sending qubits, with exponentially small failure uniformly over the labels and products. One may choose $\rho_0>0$ from the dimensions, network and $\epsilon$ before specifying the family.

If $G_z(\mathcal Y)\ge\epsilon$, every sequence of readers using $z^{\otimes n}$ with budget at most $G_z(\mathcal Y)-\epsilon$ per cell on every branch satisfies $\limsup_n\Pr\{\text{threshold met}\}\le1-\eta$ for some $\eta>0$. The gap $\eta$ is uniform at fixed dimensions, network, list length, $u$ and $\epsilon$.
\end{lemma}

Preparing a list and using its free reader gives $R_u^z(M)\le G_z(\mathcal Y)$. For the converse the reader may choose which state to produce, provided it labels its choice. Without labels even two Bell states can average to a separable mixture.

Give Alice orthogonal labels $i$. For $\sigma=\sum_i q_i\proj{i}\otimes\sigma_i$, the mean error $a=\sum_i q_i\,\tfrac12\norm{\sigma_i-y_i}_1$ bounds the extra cost,
\begin{equation}\label{eq:flags}
 G_z(\mathcal Y)\le C(z\to\sigma)+c f(a)
\end{equation}
with the function and constant of Lemma~\ref{lem:repair} on the \emph{unlabelled} spaces. To see this, take a maximizer in \eqref{eq:menu}. The label identity \eqref{eq:certify}, the modulus \eqref{eq:modulus} and concavity of $f$ give
\[
  E(\sigma)=\sum_i q_i E(\sigma_i)
     \ge \sum_i q_i E(y_i)-c f(a)\ge E(z)+G_z(\mathcal Y)-c f(a).
\]
The cost bound in \eqref{eq:certify} gives $E(\sigma)\le E(z)+C(z\to\sigma)$, as required.

\paragraph{Tolerance for the supplies.}
For the local measurement of Appendix~\ref{sec:tomography} with $k_0$ outcomes and $\kappa$ enlarged to at least one, choose $0<4\kappa k_0\rho_0<1$ with $c f(4\kappa k_0\rho_0)<\epsilon/3$. For $u<1$ a change in mean score suffices (Appendix~\ref{sec:price}). Here $u=1$ and one error can spoil the block.

\subsection{States attainable on average}\label{sec:average}

Let $\mathcal A_r$ be the closure of the mean one-site states $\bar\sigma=n^{-1}\sum_j\sigma_j$ produced from $x^{\otimes n}$ at budget $\lfloor rn\rfloor$, over all $n$ on fixed output spaces. The set is compact, and convex because a shared coin can choose between two protocols repeated to a common length. By Appendix~\ref{sec:certify}, $E(\bar\sigma)\le E(x)+r$. Continuity and Theorem~\ref{thm:duality} then give $C(x\to y)\le r$ for every $y$ in $\mathcal A_r$. Conversely any rate above $C(x\to y)$ puts $y$ in this set by partial trace. Hence
\begin{equation}\label{eq:meanprice}
           C(x\to y)=\inf\{r:y\in\mathcal A_r\}.
\end{equation}

\subsection{Whole-block recovery}
To correct the halves of local Bell pairs we keep, we must infer the word $h$ even if the reader never computes it. The small overlap of the two readings gives a short list of address sequences for each transcript (Appendices~\ref{sec:rows} and~\ref{sec:list}). The checks select one sequence and tell us how to infer $h$ on each ordinary page. We use \eqref{eq:pay} to bound the mean error by combining the test on the corrected halves with the same test in the written record.

\subsection{The experiment}\label{sec:experiment}
Write $\pi$ for the maximally mixed state on the indicated factors. Each of the $J\ge2$ laboratories holds a share of the states and hints. The first two receive all two-party records.

\begin{center}\small
\begin{tabular}{@{}ll@{}}
$l,\ n,\ m$ & total cells, cells selected by the encoder, sites tested on each selected cell\\
$i,\ \iota$ & page index and type of the state $y_\iota$\\
$D,\ d=D^m$ & dimensions of one padded site and one group of sites\\
$h=(\iota,h'),\ h_j$ & word choosing the test and Pauli correction, and its $j$th bit\\
$v,\ t$ & address choosing the lines and reply giving the logical shift
\end{tabular}
\end{center}

Pad each local dimension to a power of two at least two. The independent local Pauli measurements of Appendix~\ref{sec:tomography} on $m$ sites give empirical frequencies $\hat p$. For an outcome $o$ chosen uniformly and independently of the data, the test $T_{\iota,o}$ accepts if $|\hat p(o)-p_{y_\iota}(o)|\le a_0/k_0$, with $a_0$ fixed in Appendix~\ref{sec:finish}. Put $T_\iota=k_0^{-1}\sum_o T_{\iota,o}$.
On a product of sites each within trace distance $\rho_0$ of $y_\iota$, Hoeffding's inequality bounds rejection by $2\exp[-2m(a_0/k_0-\rho_0)^2]$ for $a_0>k_0\rho_0$.
Conversely, for any group state $\xi$, even with correlated sites,
\[
 \E_\xi\norm{\hat p-p_{y_\iota}}_1
 \le a_0+\sum_o\Pr_\xi\{|\hat p(o)-p_{y_\iota}(o)|>a_0/k_0\}
 =a_0+k_0\Tr[(I-T_\iota)\xi].
\]
Each frequency contributes at most $a_0/k_0$ within tolerance and at most one otherwise.

Duplicating types to make $L$ a power of two preserves \eqref{eq:cheapest}, and duplicate labels can be merged on output by convexity of trace distance. A word
\[
 h=(\iota,h'),\qquad w=\log L+2\log d
\]
has $w$ bits. The reader holding $y_\iota$ knows the prefix. The suffix, which names a product $U_{h'}$ of local Paulis, will be the result of local Bell measurements.

An address $v=(v_0,\ldots,v_w)\in\F_q^{w+1}$, $q=2^b$, has $B=(w+1)b$ bits. Each bit selects one of two lines carrying a $K$-bit reply $t_j$, and together the replies give the $BK$-bit word $t$ (Fig.~\ref{fig:page}).

The record operators include the priors.
\begin{itemize}[leftmargin=1.5em]
\item On an ordinary page every pair of lines agrees, giving the joint record $\mathcal D_t=\bigotimes_{j=1}^B D_{t_j}$.
The other registers, called the primary record, are maximally mixed.
\item On a special page the primary record $X_v$ carries a uniform hidden address, so $\Tr X_v=2^{-B}$.
The address chooses one line for each part $t_j$ of the reply, leaving the other line independently uniform. With $Q_{a,t_j}$ the projection onto reply $t_j$ on line $a$, the reply record is $\mathcal U_{v,t}=\pi\bigotimes_{j=1}^B Q_{v_j^{\rm bit},t_j}$, where $v_j^{\rm bit}$ is the $j$th of the $B$ bits of $v$.
Averaging over the address gives the joint record
$\mathcal G_t=\sum_v X_v\otimes\mathcal U_{v,t}$.
\end{itemize}
The encoder makes each page special independently with probability $\delta$ and does not announce this choice. We will need the sum over addresses
\[
  \mathcal V_t=\sum_v\mathcal U_{v,t}
  =\bigotimes_{j=1}^B\big(U_{0,t_j}+U_{1,t_j}\big),
\]
where $U_{a,t_j}=\pi Q_{a,t_j}$ is a reply operator, distinguished by its two indices from a Pauli $U_{h'}$.

The encoder adds $t$ bitwise modulo two to Alice's logical basis index. A joint reader can follow a reserve address in the primary record. It is correct on special pages and any address works on ordinary ones, giving an exact left inverse.

Conversely a whole-block decoder yields a guess of all shifts with probability at least its entanglement fidelity (Appendix~\ref{sec:prepare-records}). Alice feeds it \emph{unshifted} halves of local Bell pairs. Moving the true shifts across the pairs puts their transposes on the references. The binary shifts are self-inverse, and inverse-shift Bell projections on the output and references give the guesses.

We use the same decoder to prepare output sites in Appendix~\ref{sec:moment}.

\subsection{Two readings of one record}\label{sec:rows}

Local measurements give $K$ bits per line. We need products of parities from opposite lines to be small under partial transposition and the two tests at either laboratory to have small overlap even after fixing the other's outcomes.

\paragraph{One mask.}
Let $k\ge2$, $V=\F_2^k\oplus\F_2^k$, $d_0=|V|=2^{2k}$ and
$[(r,s),(u,v)]=r\cdot v+s\cdot u$. On a $d_0$-level system put
\[
 X_z\ket{x}=\ket{x+z},\qquad C_z\ket{x}=(-1)^{[z,x]}\ket{x+z}.
\]
On a pair of these systems define
\[
 \mathsf M_0=d_0^{-1/2}\sum_z X_z\otimes C_z,\qquad
 \mathsf M_1=d_0^{-1/2}\sum_z C_z\otimes X_z .
\]
Both $X_z$ and $C_z$ are real symmetric. The translations $X_z$ commute, and so do the $C_z$ since $C_z C_w=(-1)^{[z,w]}C_{z+w}$.
Either sum can therefore be read in a product of local common eigenbases.
The coefficient of $X_r\otimes C_r$ in $\mathsf M_0^2$ is
$d_0^{-1}\sum_z(-1)^{[z,r]}=\mathbf1_{r=0}$, and likewise $\mathsf M_1^2=I$.
The two signs from commuting $X_z$ through $C_w$ cancel across the
laboratories, so $\mathsf M_0,\mathsf M_1$ commute. Their product $\mathsf J$ satisfies
\[
 \mathsf J\ket{x,y}
 =d_0^{-1}\sum_{r,z}(-1)^{[z,x+y+r]+[r,y]}\ket{x+r,y+r}
 =(-1)^{[x,y]}\ket{y,x}.
\]
The diagonal entries give $\Tr \mathsf J=d_0$. Under partial transpose $\Gamma$ on Alice,
$\mathsf J^\Gamma$ is supported on the span of the $\ket{x,x}$, with matrix
$((-1)^{[x,y]})_{x,y}$ whose square is $d_0 I$ there. Consequently,
\begin{equation}\label{eq:mask-pt}
 \norm{\mathsf J^\Gamma}_1/d_0^2=2^{-k},\qquad \mathsf M_0^\Gamma=\mathsf M_0,\quad \mathsf M_1^\Gamma=\mathsf M_1 .
\end{equation}

\paragraph{Writing two lines.}
Use $K$ qubit pairs and one independent mask pair for each single position and each pair of positions, labelled by
$g\in\{e_i:1\le i\le K\}\cup\{e_i+e_j:1\le i<j\le K\}$.
Here $e_i$ are the binary coordinate vectors. On qubit pair $i$ we use the Pauli products $L_{0,i}=Z\otimes Z$
and $L_{1,i}=X\otimes X$.
Writing $C_{a,g}$ for $\mathsf M_a$ on mask pair $g$, we set
\[
 R_{a,i}=L_{a,i}\prod_{g:g_i=1}C_{a,g},\qquad
 R_a(u)=\prod_i R_{a,i}^{u_i},\qquad
 Q_{a,t}=2^{-K}\sum_{u\in\F_2^K}(-1)^{u\cdot t}R_a(u).
\]
These observables commute on the joint system. The projector $Q_{a,t}$
tests whether reading line $a$ gives $t$. Write $\pi$ for the normalized
identity on the record. Every $R_0(u)R_1(v)$ apart from the identity is
traceless by its qubit factors, so
$\Tr(\pi Q_{a,t})=2^{-K}$ and $\Tr(\pi Q_{0,t}Q_{1,t'})=2^{-2K}$.
For $u,v\ne0$, some $g$ satisfies $g\cdot u=g\cdot v=1$. Take $e_i$ at a common support coordinate,
or $e_i+e_j$ with one coordinate from each support if they are disjoint. This mask contributes $\mathsf J$ and the qubit Pauli products have normalized partial-transpose trace norm one.
By \eqref{eq:mask-pt} and multiplicativity,
\begin{equation}\label{eq:row-pt}
 \big|\pi R_0(u)R_1(v)\big|=\pi,\qquad
 \norm{(\pi R_0(u)R_1(v))^\Gamma}_1\le 2^{-k}.
\end{equation}

\begin{lemma}[Overlap of two readings]\label{lem:row-overlap}
For each line $a=0,1$ of the masked record with $k\ge2$, fix a $K$-bit reply $t_a$ and one outcome $\ket{b_a}$ in Bob's reading basis for that line.
Alice's conditional projectors $P_a=\bra{b_a}Q_{a,t_a}\ket{b_a}$ satisfy
$\norm{P_0P_1}_\infty\le\cos(\pi/12)^K$. The same holds with the
laboratories exchanged.
\end{lemma}
\begin{proof}
In the local basis
$\ket{p,q}=2^{-k/2}\sum_u(-1)^{p\cdot u}\ket{u,p+q}$ one has
\begin{align*}
 X_{(r,s)}\ket{p,q}&=(-1)^{p\cdot r}\ket{p,q+s},\\
 C_{(r,s)}\ket{p,q}&=(-1)^{(q+s)\cdot r}\ket{p+s,q}.
\end{align*}
In the product of these bases, summing over $r$ forces $s=p_A+q_B$ in $\mathsf M_0$ and $s=q_A+p_B$ in $\mathsf M_1$. Each mask operator therefore acts as a permutation.

On one mask, Bob's specified eigenvalues for $C_{(r,s)},X_{(r,s)}$
respectively are $(-1)^{r\cdot s+u\cdot r+v\cdot s}$ and
$(-1)^{u'\cdot r+v'\cdot s}$ for some $u,v,u',v'$, by the multiplication
laws. Centre Alice's coordinates at $P=p+u$, $Q=q+u'$. Summing over
$r$ again gives the two conditional involutions $S,T$ at Alice,
\[
 S\ket{P,Q}=(-1)^{v\cdot P}\ket{P,Q+P},\qquad
 T\ket{P,Q}=(-1)^{v'\cdot Q}\ket{P+Q,Q}.
\]
Their product sends $(P,Q)$ to $(P+Q,P)$ with a linear sign exponent.
The three successive points sum to zero, so $(ST)^3=I$.

Put $S(a)=\prod_g S_g^{g\cdot a}$, $T(b)=\prod_g T_g^{g\cdot b}$.
Conjugating Alice's qubits by Paulis absorbs the two required replies
and Bob's qubit signs independently. The conditional projectors then
test the joint $+1$ eigenspaces of $Z_i S(e_i)$ and of $X_i T(e_i)$,
respectively. Isometries onto these spaces are
\[
 2^{-K/2}\sum_a\ket{a}_X\otimes S(a),\qquad
 2^{-K/2}\sum_b\ket{b}_Z\otimes T(b),
\]
as each generator shifts its own index. Taking the trace shows that each space has the dimension of Alice's masks. The required norm is that of their overlap
$M=2^{-3K/2}\sum_{a,b}(-1)^{a\cdot b}S(a)T(b)$.

In $M^\dagger M$ put $z=a+a'$. Summing over $a$ forces $b=b'$.
Using $T_g S_g T_g=S_g(S_g T_g)^2$ gives
\[
 M^\dagger M
 =2^{-K}\sum_z S(z)\,
       \E_b\,(-1)^{z\cdot b}
       \prod_{g:g\cdot z=1}(S_g T_g)^{2(g\cdot b)} ,
\]
where binary inner products in the powers are lifted to $0,1$.
In a common eigenbasis the commuting products $S_gT_g$ have eigenvalues that are powers of $\mu=\exp(2\pi i/3)$. For $I=\{i:z_i=1\}$, only singletons in $I$ and edges crossing from $I$ to its complement contribute. With $b$ fixed off $I$, each surviving binary form in $b$ is $b_i$ or $1-b_i$ for one $i\in I$. Averaging over $b$ on $I$ gives, up to phase,
$2^{-|I|}\prod_{i\in I}(1-\mu^{c_i})$ for integers $c_i$.
Its modulus is at most $(\sqrt3/2)^{|I|}$. Summing the resulting
norm bounds over $z$ gives
$\norm{M^\dagger M}_\infty\le [(1+\sqrt3/2)/2]^K=\cos(\pi/12)^{2K}$.
Exchanging laboratories swaps the masks and local Hadamards swap the qubit bases.

\end{proof}

\paragraph{Preparing pairs of lines.}
Prescribing both lines costs at most $2K$ Bell pairs, independently of $k$.

For a joint line projector $Q=Q_{0,t}Q_{1,t'}$, sample a product basis vector $\ket b$ with probability $\|Q\ket b\|^2/\Tr Q$, using the mask bases above and computational qubit bases. By the permutation and Pauli actions $Q\ket b$ is a sum of at most $2^{2K}$ product vectors. Alice normalizes this vector, prepares it and teleports the second share compressed to at most $2K$ qubits. Completeness gives the mixture $Q/\Tr Q=2^{2K}\pi Q$.

If the two lines need only agree, a superposition of $k$ points suffices to prepare each mask sign at cost $O(\log k/k)$. Consider the one-mask states
$\tau_\epsilon=(I+\epsilon \mathsf J)/(d_0^2+\epsilon d_0)$,
$\epsilon=\pm1$. Let $\Pi_{\rm diag}=\sum_x\ket{x,x}\bra{x,x}$ and
\[
 O_\epsilon=\frac1{d_0(d_0-1)}\sum_{x\ne y}
 \left(\ket{x,y}\bra{x,y}
   +\epsilon(-1)^{[x,y]}\ket{x,y}\bra{y,x}\right).
\]
We have $\tau_-=O_-$ and
$\tau_+=(1-2/(d_0+1))O_++(2/(d_0+1))\Pi_{\rm diag}/d_0$, so it suffices to prepare $O_\epsilon$.
Choose $k$ points $W$ with $(-1)^{[x,y]}=\epsilon$ for distinct
$x,y\in W$. For the positive sign use $(e_i,0)$ and for the negative
sign use $(e_i,\sum_{j<i}e_j)$. Start from
\[
 \ket{\psi_W}=[k(k-1)]^{-1/2}\sum_{x\ne y\in W}\ket{x,y}.
\]
Apply the same random diagonal unitary at both laboratories with
independent uniform fourth roots of unity along the diagonal. Only
terms with equal unordered pairs of indices survive. Next apply the
same uniform symplectic permutation of $V$ on both sides, then translate
both indices by uniform $a$, first multiplying Alice's $\ket{x}$ by
$(-1)^{[a,x]}$. These operations preserve $\mathsf J$ since
$[x+a,y+a]=[x,y]+[a,x+y]$. They send every ordered pair of distinct
indices uniformly to all such pairs since any nonzero vector extends
to a symplectic basis. The resulting mixture is $O_\epsilon$.
The coefficient matrix on $W$ is proportional to the all-ones matrix
minus the identity. Its squared Schmidt coefficients are
$(k-1)/k$ and $1/[k(k-1)]$ with multiplicity $k-1$ for the latter.
Standard pure-state dilution prepares either sign at asymptotic
cost at most $c_k=h_2(1/k)+\log_2(k-1)/k$ Bell pairs per mask.

\paragraph{The weights for one address bit.}
For a reply $t\in\F_2^K$ separate the contributions from each line and the terms involving both,
\begin{align*}
 U_{a,t}&=\pi Q_{a,t},\qquad D_t=2^K\pi Q_{0,t}Q_{1,t},\\
 D_t&=U_{0,t}+U_{1,t}-2^{-K}\pi+\Delta_t,\\
 \Delta_t&=2^{-K}\pi\sum_{u,v\ne0}
    (-1)^{(u+v)\cdot t}R_0(u)R_1(v).
\end{align*}
The second line follows by expanding in parities and subtracting the constant term counted in both single-line operators. Both $U_{a,t}$ and $D_t$ have trace $2^{-K}$, and the former are
separable by the local reading. Equation~\eqref{eq:row-pt} gives
$|\Delta_t|\le2^K\pi$ and $\norm{\Delta_t^\Gamma}_1\le 2^{K-k}$, while the difference of the
positive terms gives $\norm{\Delta_t}_1\le4\cdot 2^{-K}$.
The average record for uniform equal answers is
\[
 \overline D=\sum_tD_t=\pi\prod_i(I+R_{0,i}R_{1,i}).
\]
To prepare it, independently sample mask signs $\epsilon_g$ with
probabilities $(1+\epsilon_g/d_0)/2$ and prepare $\tau_{\epsilon_g}$.
Conditioned on these signs, qubit pair $i$ needs the normalized
projector of $(Z\otimes Z)(X\otimes X)=-Y\otimes Y$ with sign
$\prod_{g:g_i=1}\epsilon_g$. This is a separable mixture in local
$Y$ bases. The ranks are equal for both signs, giving precisely
$\overline D$ on averaging. Its asymptotic preparation cost is
at most $K(K+1)c_k/2$. For polynomial $K$ any inverse polynomial
cost can be reached with polynomial $k$, since $c_k=O(\log k/k)$.

\resultspace{24}
\subsection{A list from the reader's transcript}\label{sec:list}

The replies need not identify the lines read. We use the full classical transcript to obtain one list valid for every subset of pages.

Each page has $B$ address bits, each selecting a line of $K$ bits.
Fix a transcript $\omega$ with replies $t_i$.
For a subset $I\subseteq[n]$ of pages and
an address word $a\in(\{0,1\}^B)^I$ put
\[
  Q^I_{a,t}=\bigotimes_{i\in I}\bigotimes_{j=1}^B
                  Q_{a_{ij}^{\rm bit},t_{ij}},
\]
with identities on untested registers and $t_{ij}$ the reply for bit $j$ on page $i$. For opposite readings of a bit the conditional projections have product norm at most $\cos(\pi/12)^K$ in either laboratory, even when the conditioning outcomes differ.

\par\penalty-150\relax
\begin{lemma}[A list of addresses for each transcript]\label{lem:transcript-list}
For $n\ge1$ pages with $B\ge1$ address bits per page and $K$ reply bits per address bit, fix a transcript $\omega$ giving replies $t$. Let $m\ge1$ be the group size, $c\ge0$, $\lambda>0$, $\gamma=\cos(\pi/12)$ and suppose
\[
  B\gamma^{K/2}\le\tfrac12 .
\]
Suppose the positive effect $M_\omega$ is a sum of at most
$2^{cmn}$ rank-one positive operators whose vectors each have
Schmidt rank at most $2^{cmn}$ across the two laboratories.
There is a list $\mathcal L_\omega$ of full address words in $(\{0,1\}^B)^n$, with
\[
 |\mathcal L_\omega|\ \le\ 2^{(2cm+\lambda+3)n},
\]
such that, simultaneously for every $I\subseteq[n]$,
\begin{equation}\label{eq:list-tail}
 \sum_{a\notin\mathcal L_\omega|_I}
       \Tr(M_\omega Q^I_{a,t})
 \ \le\ 2^{-\lambda n}\Tr M_\omega .
\end{equation}
Here $Q^I_{a,t}$ tests the replies $t$ on the lines selected by $a$ on pages $I$, and $\mathcal L_\omega|_I$ denotes the restrictions of the listed
words.  The sum counts all contributions, even if several of the
projections pass on the same vector.
\end{lemma}

\begin{proof}
For fixed $I$ write $Q_a=Q^I_{a,t}$. These projectors can overlap. To control the sum of the squared lengths discarded in forming the list, we first bound the sum of the lengths for a unit product vector $u\otimes v$,
\begin{equation}\label{eq:sumlengths}
  \sum_a\|Q_a(u\otimes v)\|\le (1+\gamma^{K/2})^{B|I|}\le 2^n .
\end{equation}

For each nonzero $Q_a(u\otimes v)$ let $\psi_a$ be its normalization, with marginals $\rho_a,\sigma_a$. In Bob's reading basis $Q_a=\sum_b P^A_{a,b}\otimes P^B_{a,b}$ with mutually orthogonal projections on his side. Thus $\rho_a$ is a mixture of states in Alice's conditional spaces, and likewise for $\sigma_a$ by symmetry. If $a,c$ differ in $s$ \emph{bits}, tensoring Lemma~\ref{lem:row-overlap} bounds the overlap of unit vectors in the corresponding spaces by $\gamma^{Ks}$ for every pair of conditioning outcomes. Averaging squared overlaps gives
\[
  \Tr(\rho_a\rho_c),\ \Tr(\sigma_a\sigma_c)\ \le\ \gamma^{2Ks}.
\]

To bound $\sum_a\sqrt{\rho_a}$ by $L_0 I_{\rm A}$ with $L_0=(1+\gamma^{K/2})^{B|I|}$, consider the block row with entries $\rho_a^{1/4}$. The blocks of its Gram matrix satisfy
\[
 \|\rho_a^{1/4}\rho_c^{1/4}\|_\infty^2
 \le \|\sqrt{\rho_a}\sqrt{\rho_c}\|_\infty
 \le \sqrt{\Tr(\rho_a\rho_c)} .
\]
Cycling the factors in $\rho_c^{1/4}\sqrt{\rho_a}\rho_c^{1/4}$ preserves the nonzero eigenvalues and gives the first inequality. The second follows from the Hilbert--Schmidt norm. Summing the block norms across any row gives at most $\sum_s {B|I|\choose s}\gamma^{Ks/2}=L_0$.
In the quadratic form, $2\|x_a\|\|x_c\|\le\|x_a\|^2+\|x_c\|^2$ gives the same bound on the Gram norm. The reversed product $\sum_a\sqrt{\rho_a}$ has the same norm. The argument for $\sigma_a$ is identical.

In the Schmidt basis of $\psi_a$, Cauchy--Schwarz gives
\[
 \|Q_a(u\otimes v)\|=|\langle\psi_a|u\otimes v\rangle|
 \le\sqrt{\langle u|\sqrt{\rho_a}|u\rangle
            \langle v|\sqrt{\sigma_a}|v\rangle}.
\]
Summing over $a$ and applying Cauchy--Schwarz to the two factors gives the bound $L_0$ in \eqref{eq:sumlengths}. Since $B\gamma^{K/2}\le1/2$, we have $L_0\le e^{n/2}\le 2^n$.

For a unit vector $\psi$ of Schmidt rank $R$, its Schmidt coefficients sum to at most $\sqrt R$, so $\sum_a\|Q_a\psi\|\le2^n\sqrt R$ by the triangle inequality. If the lengths sum to $A$, each beyond the largest $k$ is at most $A/(k+1)$ and their squares sum to at most $A^2/(k+1)$. Keeping the largest $\lfloor 2^{(2+\lambda)n}R\rfloor$ lengths, or all if fewer, loses at most $2^{-\lambda n}$ in squared length.

Extend each retained address by zeros outside $I$. Over $2^n$ subsets and at most $2^{cmn}$ vectors of $M_\omega$, each giving at most $2^{(2+\lambda)n}2^{cmn}$ choices of lines, the list has size at most $2^{(2cm+\lambda+3)n}$. The squared norms weighting the tails sum to $\Tr M_\omega$, giving \eqref{eq:list-tail}. For a zero effect take a singleton.
\end{proof}

\subsection{Writing the address}\label{sec:primary}
Before any measurement the encoder can predict how each Bell outcome would change each Pauli sign.

The encoder privately draws local settings, $Jm$ independent fair signs and an independent uniform outcome $o$ to check. Together these choices form $g$. If $\Pi_g$ is the product projection for the settings and signs, the encoder supplies the hint $H_g=\Pi_g^\T/\Tr\Pi_g$.
Let $a_g(\iota,h')$ indicate whether the signs corrected by $U_{h'}$ pass $T_{\iota,o}$.
For fixed $h$ and settings each sign projection has weight $1/d$, its probability $2^{-Jm}$ divided by its rank $d/2^{Jm}$. Correcting the signs conjugates the acceptance effect. Averaging over $o$ gives $T_\iota$. The mean hint and the contribution from acceptance are
\begin{equation}\label{eq:hint}
 \E H_g=\pi,\qquad P_h=\E[a_g(h)H_g]=(U_{h'}T_\iota U_{h'}^\dagger)^\T/d\le\pi .
\end{equation}
For a group $\xi$, local Bell outcome $h'$ has effect $(U_{h'}\xi U_{h'}^\dagger)^\T/d$ on the hint by \eqref{eq:steer}. Contracting with $P_h$ gives $\Tr(T_\iota\xi)/d^2$. For a reader who fixes $\iota$, summing over the $d^2$ outcomes therefore gives acceptance probability $\Tr(T_\iota\xi)$. In the converse $\iota$ may depend on the measurement, so we average hint and acceptance together by \eqref{eq:hint} for each word before conditioning on the transcript.

\paragraph{Encoding a formula.}%
\leavevmode\pdfbookmark[3]{Encoding a formula}{readersteps1}\ignorespaces
For randomized encodings~\cite{Kilian,IK} we use the finite-ring construction of Applebaum, Ishai and Kushilevitz~\cite{AIK}. The encoder can keep the affine coefficients secret while revealing the operations and leaf indices.

\begin{lemma}[Encoding of a formula]\label{lem:encoding}
Let $\varphi$ be a formula over $\F_q$, $q=2^b$, built from bits $h_j\in\{0,1\}\subset\F_q$ by sums, products and affine maps $\varphi\mapsto\vartheta\varphi+\vartheta'$ with private coefficients $\vartheta,\vartheta'\in\F_q$. Size $\Lambda$ counts label pairs. A bit costs one pair, an affine map adds none, a sum adds the two sizes and a product doubles their sum. For any \(s\in\F_q\), the encoder can choose random pairs \((y_{\mu,0},y_{\mu,1})\in\F_q^2\), \(1\le\mu\le\Lambda\), with a public assignment \(\mu\mapsto j(\mu)\) to bits and a public decoder \(\mathrm{Dec}:\F_q^\Lambda\to\F_q\). For each fixed \(h\) the selected labels \((y_{\mu,h_{j(\mu)}})_\mu\) are uniform on the \(q^{\Lambda-1}\) strings decoding to \(s\varphi(h)\).
\end{lemma}

\begin{proof}
We encode a request for \(\alpha\varphi+\beta\), initially \((\alpha,\beta)=(s,0)\). A bit needs just \((\beta,\alpha+\beta)\). An affine map changes the request to \((\alpha\vartheta)\varphi+(\alpha\vartheta'+\beta)\). At a sum the encoder draws \(r\) uniformly and requests \(\alpha\varphi_1+r\) and \(\alpha\varphi_2+\beta+r\). The two answers are uniform over the \(q\) pairs with the required sum, which the decoder obtains by addition.

At a product the encoder draws independent uniform \(r_1,r_2,r_3\) and makes four requests,
\begin{equation}\label{eq:product}
 \begin{aligned}
 c_1&=\alpha\varphi_1+r_1,&c_2&=\varphi_2+r_2,\\
 c_3&=\alpha r_2\varphi_1+r_1r_2+r_3,&c_4&=r_1\varphi_2+\beta+r_3 .
 \end{aligned}
\end{equation}
In \eqref{eq:product} the masks cancel in characteristic two, giving \(c_1c_2+c_3+c_4=\alpha\varphi_1\varphi_2+\beta\). The first three answers determine the three masks bijectively, so the tuple is uniform over the \(q^3\) possibilities.
Each recursive request uses fresh independent randomness. At either gate with \(d'=2\) or \(4\) requests of sizes \(\Lambda_j\), induction gives equal probability to all
\(q^{d'-1}\prod_j q^{\Lambda_j-1}=q^{\Lambda-1}\)
strings for the requested answer. Neither the decoder nor the assignment uses the private coefficients.
\end{proof}

\paragraph{Counting one outcome.}
Let $e_\tau$ indicate the corrected outcome $o$ at site $\tau$. It is the product of the $J$ sign indicators and a private constant enforcing the setting match. A Pauli flips a sign by a binary inner product, so each indicator is affine in the local correction bits over $\F_q$. Private coefficients, including zeros, give every $o$ the same public layout of correction bits.

The integer count $n_o=\sum_\tau e_\tau$ reduces to its parity in characteristic two. Choose $\alpha_0\in\F_q^\times$ of order greater than $m$, possible since $q-1>m$. For type $r$ the accepted counts are $\mathcal N_r=\{a\in\{0,\ldots,m\}:|a/m-p_{y_r}(o)|\le a_0/k_0\}$. Encode $n_o$ in the exponent and interpolate at $\alpha_0^n$, $0\le n\le m$,
\begin{equation}\label{eq:count}
\begin{aligned}
 \prod_{\tau=1}^m\bigl[1+(\alpha_0^{\varrho}+1)e_\tau\bigr]&=\alpha_0^{\varrho n_o},\\
 1[n_o\in\mathcal N_r]&=\sum_{\varrho=0}^m t_{r,\varrho}\,\alpha_0^{\varrho n_o}.
\end{aligned}
\end{equation}
The prefix selects the required interval,
\begin{equation}\label{eq:formula}
 a_g(h)=\sum_{r=1}^{L}1[\iota=r]\,1[n_o(h')\in\mathcal N_r] .
\end{equation}
The selector multiplies $\log L$ affine bit factors and is omitted for $L=1$. In a balanced product of $N$ factors each is copied at most $2^{\lceil\log N\rceil}\le2N$ times. Thus \eqref{eq:count} needs $O_J(m^3\log D)$ labels per type and \eqref{eq:formula} needs $O_J(L[m^3\log D+(\log L)^2])$, or $O(m^3)$ for a fixed family.

\paragraph{The two checks.}

For each bit $h_j$ the encoder writes two pairs of lines. Given all the labels and pads it prepares the pairs independently. A pair of length $s$ with values $u,u'$ has state $2^{2s}\pi Q_{0,u}Q_{1,u'}$ ($K=s$ in Appendix~\ref{sec:rows}).
The labels encoding $v_0a_g(h)$ are distributed over the first pairs. For bit $j$, line $a$ carries the labels $y_{\mu,a}$ with $j(\mu)=j$. For fixed $v,g,h$ the selected labels are uniform over strings decoding to this value by Lemma~\ref{lem:encoding}. The encoder appends independent uniform pads $u_{j,0},u_{j,1}$ to these lines and writes $v_j-u_{j,0}$ and $v_j-u_{j,1}$ on the second pair.

Reading line $h_j$ of both pairs gives $v_j$ by addition. A crossed choice uses different pads and gives independent uniform symbols. Write $z_j^a$ for the sum of the two check symbols on lines $a$, and $D_h$ for the decoded formula value. The selected lines on a special page, excluding the reserve, have density relative to uniform
\[
 q\,\mathbf1\{D_h=v_0a_g(h)\}
       \prod_{j=1}^w q\,\mathbf1\{z_j^{h_j}=v_j\}.
\]
The reserve uses a fresh pair of length $B$. The encoder draws one line uniformly and adds the address bitwise to obtain the other. The density above is evaluated before any Bell measurement. On ordinary pages the primary lines and the hint are all maximally mixed.

The assigned type and Bell outcome give $h=(\iota,h')$. If $D_h\ne0$, the readers use $D_h$ and the $w$ sums $z_j^{h_j}$ as the address. Otherwise they gather the reserve and add its lines. On ordinary pages any address works and uniform lines give zero with probability $1/q$. On special pages a nonzero value gives the correct address, while zero requires a failed test in \eqref{eq:formula} or $v_0=0$. Thus the reserve is needed with probability at most $1/q+1-\Tr(T_\iota\xi)$.

\paragraph{An operator bound.}
Write $z$ for the full array of line values in their common spectral resolution, $f_h(z)$ for the decoded formula value and the $w$ checks, and
\[
 e_v(z)=\mathbf 1\{\exists h:f_h(z)=v\},\qquad
 h_j(v,z)=\mathbf 1\{z_j^0\ne v_j\}.
\]
Including the address prior, we separate the contribution of a consistent pass from two remainders,
\begin{equation}\label{eq:one}
 X_v\le
 \pi_R e_v(z)\otimes P_{h(v,z)} + B_0 + W_v,\qquad
 \epsilon_0:=\Tr B_0\le\frac{2^{4w}+(1+w)2^w}{q}.
\end{equation}
Here $\pi_R$ covers all primary registers except the hint and multiplies functions of $z$ in the common spectral resolution. The first term bounds the contribution from consistent choices that pass in the absence of coincidences. We bound crossed or missing choices, coincidences and failures by a positive $B_0$ independent of $v$, bounded by $2^{O(w)}\pi$ for our choice of $b$. We control the signed remainder $W_v$ by partial transpose.

Expand a pair of lines in characters. The constant term occurs in both single-line states, so we subtract it once,
\[
 2^{2s}\pi Q_{0,u}Q_{1,u'}=\pi(2^sQ_{0,u}+2^sQ_{1,u'}-I)+W_{u,u'} ,
\]
where $W_{u,u'}$ contains just the mixed parities, those using both lines. For the reserve the first line $r$ is uniform and the second is $r+v$ bitwise, so
$\E_r(-1)^{u\cdot r+u'\cdot(r+v)}=\mathbf1_{\{u=u'\}}(-1)^{u'\cdot v}$.
Every surviving nonconstant parity therefore uses both lines and gains the factor $2^{-k}$ in \eqref{eq:row-pt}. We collect all products containing a mixed parity in $W_v$. Replacing each remaining $-\pi$ by $\pi$ gives an upper bound with $3^{2w}\le2^{4w}$ selections of line zero, line one or neither from the $2w$ pairs.

A missing or crossed bit leaves its retained check symbols jointly uniform. Each intact bit contributes a factor $q$, giving density at most $q^{w-1}$. Independently the formula labels have density at most $q$, since any selection of these labels extends to one for some $h$. With the address prior, each term at fixed $g$ costs at most $q^{w-1}q/q^{w+1}=1/q$ times the reference density with hint $H_g$. Averaging gives at most $2^{4w}\pi/q$ in total.

A consistent choice on a pass contributes $\pi_R\mathbf 1\{f_h=v\}\otimes P_h$. Unless two sums $z_j^0,z_j^1$ coincide, only $h(v,z)$ can contribute. At coincidences the sum of all passing contributions is at most $2^w\pi\sum_j\mathbf1\{z_j^0=z_j^1\}$, and under $\pi$ each equality has probability $1/q$. On a failure the formula reads zero. Bounding the check densities by $q^w$ leaves at most $\pi_R\mathbf 1\{(f_h)_0=0\}\otimes\pi$, of trace $1/q$ for each $h$. These errors are covered by
\[
 B_0=\pi\left[\frac{2^{4w}}{q}+2^w\sum_j\mathbf1\{z_j^0=z_j^1\}
               +\sum_h\mathbf1\{(f_h)_0=0\}\right].
\]
This proves \eqref{eq:one}, with equality in the trace bound for $B_0$.
The entire right side of \eqref{eq:one} is positive because it dominates $X_v\ge0$.
When $e_v=1$, the word $h(v,z)$ satisfies every check $z_j^{h_j(v,z)}=v_j$, because a word giving $v$ must use the one line wherever the zero line misses. At a coincidence $h(v,z)$ need not give the right formula value $v_0$, but only the checks will be used in \eqref{eq:change-count}.

\paragraph{Sizes and partial transposes.}
We take $b=m^5$. The primary length, counting each pair once, is $b(\Lambda+2w)+B=O(m^8)$.
Every fixed address and choice of the encoder's coins can be simulated for $O(m^8)$ Bell pairs by the product-basis decomposition of Appendix~\ref{sec:rows}, including the reserve by sampling its two values.
The hint is separable. The prior-weighted $X_v$ is bounded by $2^{O(m^8)}\pi$, by the uniform rank fractions of the line projections and $H_g\le d\pi$.
Every parity has normalized partial-transpose trace norm at most one, and mixed parities have the extra factor $2^{-k}$.
These estimates give
\[
 |W_v|\le 2^{O(m^8)}\pi,\qquad
 \norm{W_v^\Gamma}_1\le 2^{O(m^8)-k}.
\]
The same Fourier expansion bounds the partial-transpose trace norm of any spectral multiplier of modulus at most one against $\pi_R$ by $2^{O(m^8)}$. Tensoring a hint operator of trace norm at most one costs at most a further factor $d$.
These estimates count the \emph{line values} only. No factor grows with the dimension of a mask.

\subsection{From the list to a mean test}\label{sec:moment}

\paragraph{The reverse experiment.}
On $n$ pages a reader may use LOCC and an independent supply $\sigma$ whose log dimension, including paid pairs, is at most $cmn$ for fixed $c$. We absorb local pure ancillas into the operations and approximate the fidelity experiment of a limiting protocol to $o_n(1)$ by a finite one. The laboratories record which local operation occurred at each step (the Kraus index), measure discarded outputs in local bases and exchange the outcomes. The refined transcript $\omega$ consists of these records and the guessed replies $t^n$.

Before inserting $\sigma$ the effects $N_\omega$ are rank-one product effects. The supply acts on a space of dimension at most $2^{cmn}$, which bounds both its rank and the Schmidt rank of each eigenvector. Contracting a product bra with such a vector cannot increase the latter rank. Thus the resulting effects $M_\omega$ satisfy Lemma~\ref{lem:transcript-list}. We will also use a bound valid for any fixed Hermitian $\Xi$ on the records,
\begin{equation}\label{eq:pt-group}
 \sum_\omega|\Tr M_\omega \Xi|
 \le\sum_\omega\Tr N_\omega^\Gamma|\Xi^\Gamma\otimes\sigma^\Gamma|
 \le 2^{cmn}\|\Xi^\Gamma\|_1 .
\end{equation}
The transposed effects $N_\omega^\Gamma$ are positive and sum to the identity, while $\|\sigma^\Gamma\|_1\le 2^{cmn}$. The same bound holds on any subset of outcomes, so we can group all transcripts using the same operator.

The laboratories keep the reader's instrument fixed and the preparation coins private. On special pages they supply the average input $\sum_t\mathcal G_t$. On ordinary pages they supply $\sum_t\mathcal D_t$ and use halves of local Bell pairs for the maximally mixed primary registers. After the reader has finished, the laboratories consult the page pattern. On each ordinary page $i$ they read the transposed zero lines of the retained checks to obtain the $w$ sums $z_{ij}=z_{ij}^0$ of Appendix~\ref{sec:primary}.

From the list, which depends only on $\omega$, the laboratories choose the word $\hat v$ with the most matches $z_{ij}=\hat v_{ij}$ over all ordinary pages and all $1\le j\le w$, breaking ties by a fixed rule. A match gives $\hat h_{ij}=0$ and a miss gives $\hat h_{ij}=1$. From $\hat h_i=(\iota,h')$ each laboratory knows which local factor of $U_{h'}^\dagger$ to apply to its share of the retained hint. The corrected group supplies $m$ output sites of label $\iota$. Special pages contribute $\pi$ with a fixed label. The preparation retains all groups on every run. To assess the mean output we consider a test on a uniformly chosen group.

\paragraph{Choice of scales.}
We take $n\to\infty$ at fixed large $m$. For each pair of listed words, possibly equal, we allow fewer than $\epsilon_* n$ double matches on the pages in $N$ defined below, where $\epsilon_*=m^{-2}$. The choice $\lambda=m^2$ dominates $w=O(m)$ and $b=m^5$ makes $b\epsilon_*$ larger in order than the logarithm of the list size per page. We take the least $K$ with $B\gamma^{K/2}\le1/2$ as in Lemma~\ref{lem:transcript-list}. Since $\gamma^8>1/2$ and $B$ is of order $m^6$, this gives $K=O(\log m)$ and $2^{-K}\le(2B)^{-16}$. We use
\[
 \delta=m^{-9},\quad \beta=\frac1{4(w+1)},\quad
 p_0=m^9,\quad \alpha=m^{-22},\quad k=m^{32}.
\]
The expected cost of simulating the special records is $O(\delta m^8)$ pairs per page. The purpose of $\beta$ is to pay for $w$ comparisons at once. The last three choices control signed terms.

\resultspace{5}
\begin{lemma}[Acceptance of the retained group]\label{lem:mean}
At the stated scales, fix a sufficiently large group size $m$. Suppose LOCC readers with independent supply $\sigma$ of log dimension at most $cmn$, including paid pairs, get all $n$ replies right with probability tending to one as $n\to\infty$. In the reverse experiment choose an output group uniformly and apply $T_\iota$ for its label $\iota$. The acceptance probability has limit inferior at least $1-O(m^{-2})$, uniformly for bounded $c$.
\end{lemma}

\begin{proof}
For the analysis the ensemble of inputs carries a private label specifying the true replies. Let $P$ be the event that the reader gets every reply right. We imagine testing each corrected ordinary hint with fresh randomness and let $N_{\rm f}$ count the failures. The guesses and the test results may be correlated. We bound the signed remainders and the contributions from assignments missing from the list or with too many double matches. For the remaining assignments we count how many tests must change to use a canonical word on each consistent page. Once the addresses and line values are fixed, this word stays the same as we vary the set $S$ of special pages in $N$, so we can sum the two contributions in \eqref{eq:pay}.

In the moment $Z$ each failed test receives a weight $\zeta>1$. We choose it so that $(1-\delta)(\zeta-1)=\delta\beta$, namely
\[
 \zeta=1+\frac{\delta\beta}{1-\delta},\qquad a_\zeta=(1-\delta)\zeta,\qquad
 Z=\E[\mathbf1_P\zeta^{N_{\rm f}}].
\]
To see why this weight is useful, write $F_h=dP_h\le I$ for the effect on a hint. If the inferred word agrees with the canonical word on a consistent page, the ordinary and special terms together contribute
\begin{equation}\label{eq:pay}
 \underbrace{a_\zeta I-\delta\beta F_h}_{\text{ordinary}}
 +\underbrace{\delta F_h}_{\text{special}}
 =I-\delta(1-\beta)(I-F_h)\le I .
\end{equation}
We will use this addition even though changing a single page can change \emph{all} the inferences.

\paragraph{The two contributions to the test.}
Write $[\Xi]=\sum_\omega\Tr M_\omega\Xi_\omega$. The indicator of $P$ restricts each transcript to the replies $t_i$ it gives. An effect $E$ on the retained half of a local pair of dimension $u$ leaves $E^\T/u$ on the input. Reading the transposed zero lines therefore selects the corresponding input sums. In the common spectral resolution $z$ of the input lines, each ordinary page contributes
\begin{equation}\label{eq:ord}
 \pi\big[a_\zeta I-\delta\beta F_{\hat h_i}\big]\otimes\mathcal D_{t_i} .
\end{equation}
Here $\pi$ includes the hint and the bracketed factor is
$(1-\delta)[F_{\hat h_i}+\zeta(I-F_{\hat h_i})]$ by \eqref{eq:hint}. The inferred words use all ordinary zero sums together. Each special page contributes $\delta\mathcal G_{t_i}$. Applying the functional $[\cdot]$ to these products and summing over page patterns gives $Z$.

To sum over addresses we need a bound independent of the reply. Let $P_{\rm eq}=\sum_sQ_{0,s}Q_{1,s}$. On a common eigenvector the same answer can be counted twice only when both lines agree, so
\begin{equation}\label{eq:normalize}
 U_{0,t}+U_{1,t}\le Y:=\pi(I+P_{\rm eq}),\qquad
 \Tr Y=1+2^{-K},\qquad \mathcal V_t\le Y^{\otimes B}.
\end{equation}
After summing addresses we can therefore sum the effects once, even if all guesses depend on the transcript.

On an ordinary page adding $2^{-K}\pi$ to each $D_{t_j}$ and expanding as in Appendix~\ref{sec:rows} gives $\mathcal D_t\le\mathcal V_t+W'_t$, where $W'_t$ collects the terms containing a $\Delta_{t_j}$. On special pages we use \eqref{eq:one}. Both upper bounds are positive, so we can multiply them over the pages. On expanding the product we mark each page carrying a signed remainder $W'_t$ or $W_v$.

Let $r_{D'}$ be the sum of all terms with marked set exactly $D'$, including the sums over page types and transcripts. We enlarged positive factors before expanding, so $Z\le\sum_{D'}r_{D'}\le\sum_{D'}|r_{D'}|$. We use the following estimate both here and for double matches. Suppose for $j=|D'|$ that
\begin{equation}\label{eq:remainder}
 |r_{D'}|\le \mathcal B\,2^{p_0 j},\qquad |r_{D'}|\le 2^{p_0 n-kj},
 \qquad \mathcal B\ge 2^{-p_0 n}.
\end{equation}
Multiplying the first bound to power $1-\alpha$ by the second to power $\alpha$ gives $\mathcal B^{1-\alpha}2^{\alpha p_0 n}2^{[(1-\alpha)p_0-\alpha k]j}$. Since $\mathcal B^{-\alpha}\le 2^{\alpha p_0 n}$, summing over the $\binom nj$ sets of each size gives
\begin{equation}\label{eq:interpolate}
 \sum_{D'}|r_{D'}|\le \mathcal B\,2^{\xi n},\qquad
 \xi=2\alpha p_0+\log_2(1+2^{p_0-\alpha k})=O(m^{-13}).
\end{equation}

\paragraph{Accidental matches on both lines.}
The maximization can favour a wrong address when the two lines match symbols from the same or different listed words. Under the maximally mixed input the two line sums are independent and uniform. We need a bound even when the proposed symbols depend on the transcript. To estimate this event separately, we take all primary registers in state $\pi$ and on each page use either $\mathcal V_{t_i}$ or $\pi$ for the reply. At $\ell_*=\lceil\epsilon_* n\rceil$ prescribed distinct check positions we require
\begin{equation}\label{eq:double}
  z^0_{ij}=u_{ij},\qquad z^1_{ij}=v'_{ij},
\end{equation}
where the two symbols can be functions of the transcript. For their indicators $X,X'$ write
\[
 XX'=\big[q^{-1}(X+X')-q^{-2}\big]+(X-q^{-1})(X'-q^{-1}).
\]
The first term has modulus at most $2/q$. Every character in the second uses both lines. A character of either sum acts by the same character on the corresponding line of each pair and trivially on the formula coordinates. Different positions use disjoint pairs. For this estimate alone a page is marked if at least one of its positions uses the second term.

For $j$ marked pages we lose at most $wj$ factors $2/q$ and have at most $2^{wj}$ choices on those pages, a total factor of at most $2^{wj}(q/2)^{wj}\le 2^{p_0j}$. Taking absolute values in the common line basis and using \eqref{eq:normalize} gives the first bound of \eqref{eq:remainder} with
\[
  \mathcal B=(1+2^{-K})^{Bn}(2/q)^{\ell_*} .
\]
The lower bound on $\mathcal B$ follows from $\ell_*\le n$ and $b=m^5\le p_0$.

For the second bound we expand in characters before selecting any maximizing word. Each marked page contains a mixed parity on an intact pair, contributing a factor $2^{-k}$ in transposed trace norm by \eqref{eq:row-pt}. The check values and reply projectors require $O(m^8+BK)$ bits per page, as do their characters, with coefficients bounded by one. Even specifying the indices and values of two listed words costs at most $2^{O((cm+\lambda+B)n)}$ choices. Grouping by the required symbols and replies, we apply \eqref{eq:pt-group} once per fixed operator. The total factor apart from $2^{-kj}$ is at most $2^{p_0n}$ for large $m$. Equation~\eqref{eq:interpolate} now bounds the contribution meeting these requirements by $\mathcal B\,2^{\xi n}$, uniformly in the two functions.

\paragraph{The moment for a collective reader.}
We return to the original marks $D'$ in $Z$. For the second bound of \eqref{eq:remainder} we keep the maximization rule and expand before imposing any list or double-match restriction. Fix the page types and expansion indices. For each value $z$ of the ordinary zero sums, group the transcripts by their replies $t$ and inferred words $\hat h$. The sum has the form
\[
  \sum_{z,t,\hat h}\ \sum_{\omega\in\Omega(z,t,\hat h)}
                \Tr M_\omega\Xi(z,t,\hat h).
\]
Here $\Omega(z,t,\hat h)$ contains the transcripts giving $t$ and returning $\hat h$ on that particular $z$. This lets us apply \eqref{eq:pt-group} to one fixed operator per group. We count values of the rule at $z$, with no need to enumerate functions. On a marked ordinary page the zero sums act only on the checks, leaving the mixed parity in the reply untouched. On a marked special page no zero sum is read, so the mixed parity in the primary record also survives. The line values and characters require $O(m^8+BK)$ bits per page. Including absolute coefficients, page types, addresses, guesses and hint dimensions costs $2^{O(m^8+BK)}$ per page by Appendix~\ref{sec:primary}. With $2^{-k}$ per marked page we obtain $2^{p_0 n-kj}$.

For the first bound we fix the marked pages and their types. In each common spectral block the absolute contribution of each marked factor is bounded by $2^{O(m^8+BK)}\pi$, including the sum over its own address when present, by Appendix~\ref{sec:primary} and $|\Delta_t|\le2^K\pi$. The other factors are positive and act on separate registers. Since the marked ordinary zero sums enter the maximization, we retain them until we have removed the dependence on the maximizing word.

Let $E$ be the special pages contributing $\delta B_0\otimes\mathcal V_{t_i}$, and $N=[n]\setminus(D'\cup E)$. Expanding the replies over addresses on $I=N\cup E$ gives the same factor $\mathcal U_{v_i,t_i}$ for each assignment $v$ on either kind of page in $I$.

For this assignment and fixed primary spectral values on $N$, let $S\subseteq N$ be the remaining special pages. Relative to the maximally mixed densities write $A_S$ for the following product of hint factors on $N$,
\begin{equation}\label{eq:choices}
 \bigotimes_{i\in S}\delta e_i F_i\ \otimes\
 \bigotimes_{i\in N\setminus S}\big[a_\zeta I-\delta\beta F_{\hat h_i(S)}\big],
 \qquad e_i=e_{v_i}(z_i),\quad F_i=F_{h(v_i,z_i)} .
\end{equation}
The ordinary factor in \eqref{eq:choices} comes from \eqref{eq:ord}. To sum over $S$ by \eqref{eq:pay}, both terms for page $i$ must use the same test. Only ordinary pages enter the maximization, so changing $S$ can change every $\hat h_i(S)$. We first exclude two exceptional events defined independently of $S$.

For both events we bound the primary densities by multiples of $\pi$, at most one on $N$ and $2^{O(w)}$ on $E$. The pages have $2^{O(n)}$ possible assignments of roles. We state both bounds apart from the cost $2^{O(m^8+BK)j}$ of the marked pages.

For assignments outside $\mathcal L_\omega|_I$ the reply condition is $Q^I_{v,t}$ against the maximally mixed density. By \eqref{eq:list-tail} their total contribution summed over transcripts is at most $2^{[-\lambda+O(1+w)]n}$, since $\sum_\omega\Tr M_\omega\pi=1$ on the whole input. For an individual transcript the omitted fraction could be large.

The other exception occurs if any two listed words, possibly equal, satisfy \eqref{eq:double} at $\ell_*$ or more positions on $N$. We retain the double-match indicators in the primary bounds but can sum over all addresses, restoring $\mathcal V$ on $I$. The estimate for double matches applies to each pair of list indices and set of positions. Padding short lists by repeating the first entry gives the following upper bound on the logarithm per page,
\[
  2(2cm+\lambda+3)+O(1+w)+B\log_2(1+2^{-K})+\xi
     -(b-1)\epsilon_* .
\]
This includes the $2^{wn}$ choices of positions. Since $b\epsilon_*=m^3$, both exceptions together cost at most $2^{-\Omega(m^2)n}$ for large $m$.

\paragraph{Summing over the page types.}
Outside the two events, fix a listed extension of $v$. A page in $N$ is consistent if $e_i=1$. On such a page the extension gives the word $h_i=h(v_i,z_i)$, which we call canonical. Let $s_0$ count inconsistent pages. As the winner can change with the set $S$ of special pages, we need a bound valid for every $S$.

On the consistent ordinary pages let $n_+$ count the matches gained by the winner over the extension and $n_-$ those lost. At each gain the extension missed the zero line, so $h_{ij}=1$. By Appendix~\ref{sec:primary} the assigned symbol then matches the one line. Each gain is a double match, and excluding the second exceptional event gives $n_+\le\epsilon_* n$. Since the winner scores at least as well overall, losses in excess of gains must be made up on ordinary pages that are inconsistent or marked. There are at most $s_0+j$ of these, as all pages in $E$ are special, and each has $w$ checks. Hence the number of bits changed on consistent ordinary pages is
\begin{equation*}\tag{\theequation a}\label{eq:change-count}
           n_++n_-=2n_++(n_--n_+)\le 2\epsilon_* n+w(s_0+j).
\end{equation*}
This also bounds the number of pages on which we must change the test. The two-page example after the proof shows why we must make these changes before summing over $S$.

Put $C=\{i\in N:e_i=1\}$. Terms with $S\not\subseteq C$ vanish. Every ordinary factor lies between $(1-\delta)I$ and $a_\zeta I=\zeta(1-\delta)I$. Thus on a consistent page we may replace an inferred test by the canonical one at a cost of at most $\zeta$, even when the tests do not commute. By \eqref{eq:change-count} a single bound on this cost holds for every $S$. Taking it outside the sum leaves a product,
\[
 \sum_{S\subseteq N} A_S
 \le \zeta^{2\epsilon_* n+w(s_0+j)} a_\zeta^{s_0}
 I_{N\setminus C}\otimes\bigotimes_{i\in C}
 \big[a_\zeta I+\delta(1-\beta)F_i\big]
 \le \zeta^{2\epsilon_* n+wj} I_N .
\]
Each bracket is at most $I$ by \eqref{eq:pay}. Each inconsistent page pays for $w$ comparisons because
$a_\zeta\zeta^w=(1-\delta)\zeta^{w+1}\le1$ by
$(w+1)\ln\zeta\le\delta/[4(1-\delta)]\le-\ln(1-\delta)$.

The remaining terms are positive, so we can drop the restrictions and sum over addresses. This restores $\mathcal V$, to which \eqref{eq:normalize} applies. Each page in $E$ has primary weight $\delta\epsilon_0$. Summing over $E$ gives at most $(1+\delta\epsilon_0)^{n-j}$. The cost of the $j$ marked factors, their roles and $\zeta^{wj}$ fits in $2^{p_0j}$. The first bound of \eqref{eq:remainder} holds with
\[
 \mathcal B=\zeta^{2\epsilon_* n}(1+\delta\epsilon_0)^n(1+2^{-K})^{Bn}
        +2^{-\Omega(m^2)n}.
\]
Applying \eqref{eq:interpolate} gives $Z\le \mathcal B\,2^{\xi n}$.

The chosen powers satisfy $m^8+BK=o(p_0)$, $p_0=m^9<\alpha k=m^{10}$ and $\alpha p_0=m^{-13}=o(\epsilon_*\ln\zeta)$. Since $\epsilon_0\le 2^{O(m)-m^5}$, $B2^{-K}=O(m^{-90})$ and $\ln\zeta$ is of order $m^{-10}$, we have
$Z\le2\exp\{n[2m^{-2}\ln\zeta+O(m^{-13})]\}$.
For sufficiently large $m$ the last error is at most $\tfrac12 m^{-2}\ln\zeta$.
On a correct guess with $N_{\rm f}\ge 3n/m^2$ the weight is at least $\zeta^{3n/m^2}$. Consequently,
\begin{equation}\label{eq:upper}
 \Pr\{P,\ N_{\rm f}\ge 3n/m^2\}\le 2\zeta^{-n/(2m^2)} .
\end{equation}
The joint event in \eqref{eq:upper} is used only in the analysis. Averaging over all replies and charging every special page as a failure bounds the unconditional mean failure fraction by
\[
  \delta+\Pr(P^c)+3m^{-2}+2\zeta^{-n/(2m^2)}.
\]
As $n\to\infty$ at fixed $m$ with $\Pr(P)\to1$, only $\delta+3m^{-2}$ remains.
\end{proof}

\emph{Example (two pages).}
Take two pages with one check symbol each and leave out $v_0$. A two-digit word lists the values on the first and the second page. Before excluding double matches, let the listed words in tie order be $11,00$ and the assigned word $00$. The line-zero sums are $01$ and the line-one sums $10$, so the canonical bits are $01$. With both pages ordinary the candidates tie and $11$ wins. Making just the second special gives $00$ the win and changes the inferred bit on the first.

Take $F_h=\proj h$ on a hint qubit and evaluate on $\ket{01}$ across the pages. Write $\bar\delta=1-\delta$. With neither, just the first, just the second or both pages special, the contributions are $a_\zeta^2,\delta a_\zeta,\bar\delta\delta,\delta^2$. They sum to more than one, since $a_\zeta=\bar\delta\zeta>\bar\delta$. With the canonical tests both bits pass and the sum is $(\bar\delta+\delta)^2=1$. The change costs at most a factor $\zeta^2$.
\subsection{Paying for the experiment}\label{sec:finish}

\begin{proof}[Conclusion of Lemma~\ref{lem:record} for whole blocks]
We first prove free recovery for the family, then the rate bound for another supply. With the tolerance $\rho_0$ of Appendix~\ref{sec:family}, we take $\nu=m^{-1/2}$ and
\[
 a_0=k_0\big(\rho_0+10\sqrt{(\ln m)/m}\big).
\]
For sufficiently large fixed $m$ the encoder activates each cell independently with probability $(1-2\nu)/m$.

Only activation is announced. Inactive registers stay at Alice. Each active cell includes one page of Appendix~\ref{sec:experiment} and one Bell pair regardless of the supply. In $l$ cells the active count $n$ satisfies
\begin{equation*}\tag{\theequation a}\label{eq:activation-window}
           (1-3\nu)l\le mn\le (1-\nu)l
\end{equation*}
except with probability exponentially small in $l$.

Sorting supplies by assigned type and forming complete groups of $m$ loses fewer than $Lm$ sites. Thus on this event each active page has a group for large $l$.

Bob's reserve has at most $B+2k B(B+1)/2=O(m^{44})$ qubits. By Appendix~\ref{sec:primary} it is needed with probability at most $2m^{-200}+1/q$, so the mean demand per page is below $1/2$ for large fixed $m$. Independence makes exhaustion of the $n$ included Bell pairs exponentially unlikely. The readers abort on atypical activation, too few groups or demand above $n$. Otherwise recovery is exact, proving free recovery for the entire family.

\paragraph{The communication budget across a cut.}

For the estimate we group all laboratories except the first together, which leaves the two readers of the lines on opposite sides and makes the internal links local. A stock of Bell pairs equal to the branch budget can then teleport every crossing in either direction. The refined transcript includes the teleportation outcomes and a computational-basis measurement of each unused pair. To obtain a complete measurement before inserting the stock, we retain even the unequal outcomes, which have probability zero after insertion.

In the actual experiment each crossing costs one qubit. The endpoints create a Bell pair on demand by sending that qubit along the requested link and use the pair for teleportation. Internal links run as prescribed. For each unused pair the laboratories append two copies of a fresh fair bit, which reproduces the refined effects after insertion at the original budget. In the cut calculation the terminal readings are rank one on all unused stock registers. Thus Lemma~\ref{lem:transcript-list} and \eqref{eq:pt-group} apply with $c$ depending only on the supply dimensions and a rate bound.

\paragraph{The state prepared by the reader.}

Let a decoder with $x$ use at most $T_l$ transmissions on every branch, with $r_l=T_l/l$ bounded and whole-block fidelity $p_l$. By averaging, some typical activation pattern has conditional fidelity at least $p_l-o_l(1)$. We fix it and supply the inactive registers locally in the shift-to-guess experiment. Across the cut the supply $\sigma$ then consists of $x^{\otimes l}$, at most $T_l$ paid pairs and the $n$ included pairs. By \eqref{eq:activation-window},
\[
 \log\dim\sigma\le l\log\dim x+2T_l+2n
 \le mn\left[\frac{\log\dim x+2r_l}{1-3\nu}+\frac2m\right],
\]
as required by Lemma~\ref{lem:transcript-list} and \eqref{eq:pt-group}.

Each laboratory corrects its own hints. To supply the $n$ included pairs and the records we route each pair over at most $J-1$ links. On special pages $\sum_t\mathcal U_{v,t}=\pi$ makes the average reply record independent of the primary record. Simulating the primary record costs $O(m^8)$ pairs per special page. We budget for $2\delta n$ such pages and abort on overflow.

For ordinary pages we prepare $n$ average reply records in advance at asymptotic cost $BK(K+1)c_k/2$ pairs each. The two states $\ket{\psi_W}$ in Appendix~\ref{sec:rows} differ only by local relabelling and have entropy $c_k$. For $N$ copies the typical Schmidt strings have probability tending to one and cardinality at most $2^{N(c_k+o(1))}$. Teleporting the compressed share and applying the prescribed local random operations gives vanishing trace error on the \emph{whole} product. Since the moment weights grow exponentially, we compute the moment on the ideal product with private reply labels and transfer only the bounded mean score to the simulation. With all budgets capped on every branch, the extra cost per original cell is at most

\[
 (J-1)\frac{1+O(\delta m^8)+BK(K+1)c_k/2+o_l(1)}{m},
\]
which vanishes with $m$ since $BK^2=O(m^6\log^2 m)$ and $k=m^{32}$.

\paragraph{Keeping the name of the state.}
The estimate after \eqref{eq:upper} bounds the mean fraction of failed groups by $\delta+1-p_l+3m^{-2}+o_l(1)$. For a uniformly chosen group, the laboratories infer its type $\hat\iota$ before drawing a fresh outcome to test. By Appendix~\ref{sec:experiment} and convexity,
\begin{equation*}\tag{\theequation b}\label{eq:label-test}
 \sum_\iota\big\|\E[\mathbf1_{\hat\iota=\iota}(\hat p-p_{y_\iota})]\big\|_1
 \le \E\norm{\hat p-p_{y_{\hat\iota}}}_1
 \le a_0+k_0\Pr(\text{failure}).
\end{equation*}
Conditional on the label, the expected frequency is the outcome probability at a uniformly chosen site, even for correlated sites. The left side therefore compares the labelled distributions at that site.

We apply the linear inverse with constant $\kappa$ from Appendix~\ref{sec:tomography} to the \emph{unnormalized} blocks and sum. The laboratories remove the padding by local channels, which cannot increase trace distance, and fill the $l-mn$ unused sites locally with a fixed label. The resulting mean site $\sigma_l=\sum_i q_i\proj i\otimes\sigma_i$ satisfies
\begin{equation}\label{eq:finite-error}
 a_l:=\sum_i q_i\,\tfrac12\norm{\sigma_i-y_i}_1
 \le\kappa\big[a_0+k_0(\delta+3m^{-2}+1-p_l)\big]+3\nu+o_l(1).
\end{equation}
The use of unnormalized blocks keeps this estimate uniform even for labels of arbitrarily small probability.

The finite bound of Appendix~\ref{sec:average} gives $C(x\to\sigma_l)\le r_l+O(1/m)+o_l(1)$ directly. Inserting this in \eqref{eq:flags} gives
\begin{equation}\label{eq:finite-price}
 G_x(\mathcal Y)\le r_l+O(1/m)+o_l(1)+c f(a_l).
\end{equation}
Here $c$ is the constant in Lemma~\ref{lem:repair}. For sufficiently large fixed $m$, if $p_l\ge1-\rho_0$ then $a_l\le4\kappa k_0\rho_0$ for large $l$. The last three terms together are then less than $\epsilon$. Hence a budget at most $G_x(\mathcal Y)-\epsilon$ forces $\limsup_l p_l\le1-\rho_0$. This also proves the asserted rate bound. The rates needed here are bounded uniformly by distributing one target along a spanning tree.
\end{proof}

\paragraph{A common accuracy estimate.}\leavevmode\phantomsection\label{sec:allnet}
For exact supplies set $\rho_0=0$. As $p_l\to1$ the upper limit in \eqref{eq:finite-error} is $O(\sqrt{(\ln m)/m})$. Using $f(t)=\sqrt t$ in \eqref{eq:finite-price} and preparing a list for the opposite bound gives
\begin{equation}\label{eq:converge}
  0\le G_x(\mathcal Y)-R^x(M_m)
       \le O\!\left(((\log m)/m)^{1/4}\right).
\end{equation}
At fixed dimensions and list size this is uniform in the input, targets and connected graph. The dimensions fix the number of outcomes and reconstruction map. The finitely many graphs admit a common transmission bound, and routing affects only simulation. The memory, including the reserve pairs, depends only on the targets and $m$.

For $\mathcal Y=\{y\}$, $G_x(\mathcal Y)=C(x\to y)$ by grouping. This proves \eqref{eq:ordinaryprice} at $u=1$, including the assertion about the same sequence of memories.

For exponential accuracy the ordinary lower bound still applies. Fix a list costing within $\epsilon'$ per entry of $G_x(\mathcal Y)$. Repeat this grouping, prepare it by Theorem~\ref{th:meanmain}, apply the free reader of Lemma~\ref{lem:record} and gather the bounded remainder. Both errors decay exponentially at fixed grouping, and $\epsilon'>0$ is arbitrary. At any threshold, exponential conversion followed by exponential recovery gives the upper bound in \eqref{eq:ordinaryprice}. Lemma~\ref{lem:record} supplies matching memories with zero transmissions for the promised supplies.

If every $y_i$ has least eigenvalue at least $\lambda>0$ before padding, the error is $O_\lambda(\sqrt{(\ln m)/m})$. After removing the padding, for $t_i=\tfrac12\norm{\sigma_i-y_i}_1<\lambda/2$ we have $\sigma_i\ge\lambda I/2$ and $\norm{\sigma_i-y_i}_\infty\le t_i$. It follows that $y_i\ge(1-2t_i/\lambda)\sigma_i$. If $t_i=0$ the laboratories keep the copy. For $0<t_i<\lambda/2$ they replace each copy independently by the normalized remainder with probability $2t_i/\lambda$, allowing vanishing slack for the count. For $t_i\ge\lambda/2$ they replace every copy. The mean replacement fraction is at most $2a_l/\lambda$, at bounded cost per replacement.

\paragraph{Size of a cell.}
A pair of lines of length $s$ uses $s+k s(s+1)$ qubits per side. In \eqref{eq:count} each correction bit occurs at one site, is copied $O(m)$ times per balanced product and appears in $m+1$ powers. The selector in \eqref{eq:formula} sits outside the sum. At fixed dimensions and family length each bit thus has $O(m^2)$ labels. Primary lengths have maximum $O(m^7)$ and sum $O(m^8)$ including the reserve, so their squares sum to $O(m^{15})$. With $k=m^{32}$ this gives $O(m^{47})$ physical qubits per cell, including $O(kBK^2)$ for replies, $O(m)$ for the hint and $BK$ for the logical register.

\paragraph{A finite collection chosen in advance.}
Fix the dimensions, list length $L$, $m$, duplication rule, formula structure and masks. Only the acceptable count intervals in $\{0,\ldots,m\}$ change, one possibly empty interval per outcome and type. Keeping tests realized by at least one list gives a collection $\mathcal M_m$ of at most $(m+2)^{2k_0L}$ memories chosen before the input, list or graph is known.
For a single target, in particular,
\[
  0\le C(x\to y)-
  \max_{M\in\mathcal M_m}\big[R^x(M)-R^y(M)\big]
  \le O\!\left(((\log m)/m)^{1/4}\right).
\]
The collection is finite, but each rate in it is still a limit over block lengths at fixed $m$.

\paragraph{Vanishing conversion cost.}
If $x$ permits recovery at vanishing rate on every memory that $y$ can correct without sending qubits, applying this to the memories for $y$ gives $C(x\to y)=0$. Conversely, one can first convert $x$ into $y$ at vanishing rate and then use the free reader.

\subsection{When the readers spend less}\label{sec:less}

Consider two laboratories without a shared supply. Suppose every list of targets costs at least $G$ per entry. Fix $0\le r<G$. For sufficiently small tolerance $\rho_0$ and sufficiently large fixed $m$, every reader satisfies

\[
  \Pr\{\text{the whole block passes and }T\le lr\}\le A\e^{-cl}
\]
for some $A,c>0$ independent of reader and block length $l$. For dilution the exponential strong converse was proved by Schmitt~\cite[Theorem~3.1]{Schmitt}, Wyderka et al.~\cite[Theorem~8]{Wyderka} and Parentin and Ganardi~\cite[Corollary~S4.4]{Parentin}. Stopping before the next transmission would exceed $\lfloor lr\rfloor$ preserves every run counted on the left. We bound the stopped protocol's fidelity by testing the groups it leaves behind.

Fix a typical pattern with $n$ active groups. In the reverse experiment let $p$ be the probability that at most a fraction $\gamma_m=3/m^2+2\delta$ fail, counting every special group as a failure. By \eqref{eq:upper} and the tail bound on the special count, the conditional fidelity is at most $p+\e^{-\Omega_m(n)}$, a bound that no longer involves the private event $P$.

Replacing $p$ by its value in the physical simulation changes this bound by at most $\exp[-\Omega_m(n)]$. Indeed one extra Bell pair per group in the dilution budget gives positive slack per factor at fixed $m$, hence exponentially small trace error by Hoeffding's inequality on typical Schmidt strings. We approximate limiting readers to this precision and count overflow as failure on every group. The reverse experiment then starts without entanglement and uses at most $T'=\lfloor lr\rfloor+O(l/m)+O_m(1)$ qubits, including the pairs and records from the encoding.

Test the groups in a fresh random order, failing every special group. Write $q_j$ for the probability the first $j$ pass, with $q_0=1$, and put $s=\lfloor\nu n\rfloor$, $\nu=m^{-1/2}$. We claim that $q_{j+1}\le(1-\nu)q_j$ for $j<s$. If the inequality fails for some $j$, then $q_j>0$ and, given the first $j$ passes, a uniformly chosen remaining group fails with probability below $\nu$.

The laboratories can prepare the conditional state with certainty. In a pure refinement each transmission at most doubles the Schmidt rank. Since the tests are local, the remaining state, including the labels, is a mixture of vectors of Schmidt rank at most $2^{T'}$. Alice samples directly from that conditional ensemble and teleports Bob's compressed share.

The laboratories fill the tested groups and the $l-mn$ unused sites locally. These account for at most a fraction $4\nu$ of the block. We apply \eqref{eq:label-test} to a uniformly chosen remaining group in the conditional state, using the bound $\nu$ on its failure probability. For large $l$ the reconstruction used in \eqref{eq:finite-error} gives $a\le\kappa(a_0+k_0\nu)+4\nu=O(\rho_0+\sqrt{(\ln m)/m})$. Equations \eqref{eq:flags} and \eqref{eq:meanprice} would give $G\le r+O(1/m)+o_l(1)+c f(a)$, with the repair constant of Lemma~\ref{lem:repair}. Choose $\rho_0$ small in terms of the dimensions and the gap, then $m$ large enough to exclude this.

Since the tests on disjoint groups commute, we can fix the string of results before drawing the order. For any string with $f\le\gamma_m n$ failures, sampling without replacement gives
\[
 \Pr(\text{first }s\text{ pass}\mid f)=
 \frac{\binom{n-f}s}{\binom ns}
 =\prod_{a=0}^{s-1}\left(1-\frac f{n-a}\right)
 \ge\left(1-\frac{\gamma_m}{1-\nu}\right)^s .
\]
Averaging over the strings gives
\[
 p\left(1-\frac{\gamma_m}{1-\nu}\right)^s\le q_s\le(1-\nu)^s .
\]
Since $\gamma_m<\nu(1-\nu)$, $p$ is exponentially small. Atypical activation patterns have exponentially small probability too.

\paragraph{Prescribing the unaided rate.}\leavevmode\phantomsection\label{sec:prescribe}
For Corollary~\ref{thm:save} take the single target $x$ and $G=\EC(x)$. At $H=0$ Alice simply keeps the register. For $H>0$ fix $0\le r<H<G$ and choose $0<\eta<\min\{G-H,(H-r)/3\}$. Applying the preceding bound at the cutoff $G-\eta$, we obtain a memory whose unaided rate $H'$ satisfies $H<G-\eta\le H'\le G$, the last inequality by preparing $x$. Include an independent pure pair of entropy $H'-H$ in each cell. Concentration and dilution~\cite{Pure} reduce the rate to $H$ by \eqref{eq:pure-shift}. The exact reader of Appendix~\ref{sec:unknown} ignores this pair. Any unaided reader capped at $lr$ on the new memory could be run on the old one by preparing these pairs to exponentially small trace error at rate $H'-H+\eta$. The total rate is at most $r+H'-H+\eta<G-2\eta$, so the exponential bound survives.

To recover the dilution bound, run the exact reader and test whether the whole block passes with no qubits sent during recovery. On $x^{\otimes l}$ the acceptance probability $p$ is exponentially close to one. If $\sigma_l$ is prepared with at most $\lfloor lr\rfloor$ qubits, preparation followed by reading is an unaided protocol whose acceptance probability $q$ is exponentially small. Fidelity cannot decrease under this binary test, so
\[
  F(\sigma_l,x^{\otimes l})\le
  \big(\sqrt{pq}+\sqrt{(1-p)(1-q)}\big)^2
  \le \big(\sqrt q+\sqrt{1-p}\big)^2 .
\]

\subsection{Exact recovery without knowing the supply}\label{sec:unknown}

When the Bell pairs run out in Appendix~\ref{sec:finish}, the readers can still recover exactly by sending the missing reserve shares. For correctness the supply need only be independent of the data and the encoding. We use independent copies of $x$ to predict the cost.

To see why that prediction requires an assumption on the supply, allow an unknown Bell sign in each cell. A saving guaranteed for every sign string would persist for independent fair signs, whose average pair $\tfrac12(\proj{00}+\proj{11})$ is free by classical communication. The guaranteed saving is zero.

\paragraph{Reading the reserve.}
For each choice of encoder coins on a special page, $D_h=v_0a_g(h)$ and $z_j^{h_j}=v_j$ for \emph{every} $h$, whatever the distribution of Bell outcomes. A nonzero $D_h$ gives the correct address. On zero, including $v_0=0$, the readers use the reserve. On ordinary pages any address works.

Before touching reserves or replies, the readers decide which reserves to gather, using all of them on atypical activation or too few groups. They spend the included Bell pairs first and send missing shares to Alice along fixed paths, costing at most $B_m l$ transmissions. Given typical activation and $y_i^{\otimes l}$, complete groups of type $i$ have mean demand below $1/2$ per page by Appendix~\ref{sec:finish}. Demands on disjoint groups are independent and bounded at fixed $m$, so Hoeffding's inequality makes any payment exponentially unlikely.

\paragraph{Mean communication.}
Let $W_M(x)$ be the infimum of $\E T/l$ on $x^{\otimes l}$ over finite blocks and readers exact on every supply of those dimensions, with a finite cap on every branch. For any fixed supply the maps on the data associated with the different costs sum to the identity channel, whose Choi operator has rank one. Hence each map is a probability times the identity.

Repetitions on independent groups therefore have independent costs even for entangled inputs. The readers gather any incomplete group. With any positive slack above the mean, Hoeffding's inequality gives exponentially small overflow probability. If the readers stop at the budget, the omitted map is the identity times this probability and the diamond norm error is at most twice that probability. This proves $R^x(M)\le W_M(x)$. The same lower bound $R^x(M)$ on the mean rate holds for readers exact only on $x^{\otimes l}$ and, by the weak law, even at unbounded cost of finite mean.

For a list $t_1,\ldots,t_k$, preparing the list first bounds the mean cost of exact recovery,
\begin{equation*}\tag{\theequation a}\label{eq:mean-list}
  kW_M(x)\le C\Big(x^{\otimes k}\to\bigotimes_i t_i\Big)+\sum_i W_M(t_i).
\end{equation*}
Fix a finite reader for each $t_i$. For $N$ a common multiple of the reader lengths, prepare $N$ approximate copies of the list and repeat each reader on its groups. After encoding, each reader acts on data and supply $S$ as $\id\otimes\Tr_S$ on product inputs, hence on all inputs by linearity. Correlations therefore cannot spoil recovery. For fixed readers the total reading cost is at most $B'N$ with $B'$ constant, and trace distance $\delta_N$ from the ideal supply changes its mean by at most $B'N\delta_N$. We divide by $N$, take the limit along a conversion with $\delta_N\to0$ and then optimize the readers.

With $y_i$, sending even one qubit is exponentially unlikely and the budget is linear, so $W_{M_m}(y_i)=0$. Preparing a list and applying \eqref{eq:converge} gives, for any $\eta>0$ and all sufficiently large fixed $m$, uniformly in $x$ of the given dimensions,
\[
 G_x(\mathcal Y)-\eta\le R^x(M_m)\le W_{M_m}(x)\le G_x(\mathcal Y).
\]
For $\mathcal Y=\{y\}$ this approaches $C(x\to y)$. Conversely, \eqref{eq:mean-list} with $k=1$ gives $W_M(x)-W_M(y)\le C(x\to y)$ for every $M$. Thus $C(x\to y)=\sup_M[W_M(x)-W_M(y)]$.

\paragraph{Choosing a reader from a sample.}
Fix $\eta=\eps/8$ and such an $m$. Applying \eqref{eq:mean-list} in both directions and using Lemma~\ref{lem:repair} gives continuity of $W_{M_m}(x)$. Each finite reader's mean cost per cell is also continuous on product supplies, and hence a reader strictly within $\eta$ of the infimum at $x$ remains so in a neighbourhood. By compactness finitely many readers suffice.

Apply the local measurement of Appendix~\ref{sec:tomography} to $\lfloor\lambda l\rfloor$ supply copies, leaving memory cells intact. Choose $0<\lambda<\nu/2$ so that gathering the corresponding cells costs at most $\eta l$. Invert the frequencies and take a nearest state $\hat x$ in trace norm. By uniform continuity and the frequency bound, except with exponentially small probability all the finite readers' mean costs per cell change by less than $\eta$ between $x$ and $\hat x$. Likewise, for every type $i$ the expected reserve demand $d_i(x)$ per page on $x^{\otimes m}$ changes by less than $1/8$.

If some $d_i(\hat x)\le5/8$, use type $i$ throughout. On typical activation, $mn\le(1-\nu)l$ ensures enough copies remain after sampling. An accurate estimate gives $d_i(x)<3/4$, and the remaining copies are independent of the estimate, making payment exponentially unlikely. Using this type without sampling on $x$ gives $W_{M_m}(x)=0$ and hence $G_x(\mathcal Y)\le\eta$. Every $y_i$ triggers this procedure on an accurate estimate.

Otherwise gather the sampled cells and repeat the finite reader of least mean cost at $\hat x$ on the rest. On an accurate estimate its mean per cell on $x$ lies between $W_{M_m}(x)$ and $W_{M_m}(x)+3\eta$. Gathering the sampled cells and any incomplete group adds at most $\eta+o(1)$ to the rate. It costs at least $W_{M_m}(x)$ per gathered cell, since gathering alone is an exact reader. All caps and group sizes are bounded over the finite choice, so the repeated costs concentrate within $\eta$ of their mean per cell except with exponentially small probability. Thus for constants $A,c>0$ independent of $x$,
\[
 \Pr_{x^{\otimes l}}\{\abs{T/l-G_x(\mathcal Y)}>\eps\}\le A\e^{-cl},
 \qquad
 \max_i\Pr_{y_i^{\otimes l}}\{T>0\}\le A\e^{-cl}.
\]
An inaccurate estimate can affect only the cost, because the selected reader is exact even if the unmeasured supply conditioned on the estimate is an arbitrary correlated state. For $\mathcal Y=\{y\}$ and $n=l$ this proves the two probability bounds of Theorem~\ref{thm:exact}. Its last sentence follows from the lower bound $R^x(M_m)\ge C(x\to y)-\eta$ on the mean rate.\label{end:E}
\section{Values of a memory}\label{sec:joint}
\setlength{\abovedisplayskip}{4.5pt plus 2pt minus 1.5pt}
\setlength{\belowdisplayskip}{4.5pt plus 2pt minus 1.5pt}

Fix a connected network, a starting state $z$ and $0<u\le1$. For nonnegative integer counts $r_i$ with $|r|=\sum_i r_i>0$, write \eqref{eq:purchase} as

\begin{equation}\label{eq:buy}
 \sum_i r_i\big[R_u^z(M)-R_u^{x_i}(M)\big]\le f(r),\qquad
 f(r)=C\Bigl(z^{\otimes|r|}\to\bigotimes_ix_i^{\otimes r_i}\Bigr).
\end{equation}
Prepare the list jointly and run a decoder on each of the $|r|$ equal groups. Gather the bounded remainder. If every group passes at least a fraction $u$ of its tests, so does the whole block. Preparation adds at most its trace error to the sum of the failure probabilities. Theorem~\ref{th:meanmain} gives exponential accuracy for preparation at any positive rate slack, so \eqref{eq:buy} also holds with $R_{u,\exp}$ throughout.
\subsection{The cost of correcting a fixed memory}\label{sec:onemeasure}

\paragraph{One measure for a set of inequalities.}
Several proofs below need one measure satisfying many inequalities at once. Let $\mathcal D$ be a convex set of functions, compact for pointwise convergence, and $l_i$ continuous affine functions on $\mathcal D$. A single $E\in\mathcal D$ satisfies $l_i(E)\ge b_i$ for all $i$ if and only if
\begin{equation}\label{eq:finite-separation}
    \max_{E\in\mathcal D}\sum_i r_i l_i(E)\ \ge\ \sum_i r_i b_i
\end{equation}
for every choice of nonnegative integer counts with finite support. If some finite set of inequalities fails jointly, the compact convex set of vectors $(l_i(E))_i$ is disjoint from the closed orthant above $(b_i)_i$. Strict separation gives nonnegative weights violating \eqref{eq:finite-separation}. The violation persists for nearby rational weights, which we can scale to integers. Compactness then passes from all finite sets to the full family.

\paragraph{From a decoder to a sufficient state.}
For two laboratories fix $x,M,u$ and put $r=R_u^x(M)$. Take a pure pair $\psi_b$ of entropy $b>r$ and a decoder of rate strictly between $r$ and $b$. Measuring the Schmidt type of $n$ pairs gives a maximally entangled state of log rank $nH(\mathrm{type})-O(\log n)$~\cite{Pure}. Except with exponentially small probability this pays for every transmission by teleportation. On shortage the readers abort without sending qubits. Thus $x\otimes\psi_b$ suffices, and letting $b\downarrow r$ gives $E_u(M)\le E(x)+r$ for every measure.

For the reverse bound suppose $r>0$ and let $y_1,\ldots,y_k$ be any list of states that suffice. By \eqref{eq:purchase} and Theorem~\ref{thm:duality},
\[
 kr\le C\bigl(x^{\otimes k}\to\bigotimes_i y_i\bigr)
      =\max_{E\in\mathfrak E}\sum_i [E(y_i)-E(x)] .
\]
Since $kr>0$, we can drop the positive part. Repeating entries and applying \eqref{eq:finite-separation} gives one $E$ with $E(y)-E(x)\ge r$ for every sufficient $y$. This proves \eqref{eq:worth}, including $r=0$ by the first bound. The same proof with exponentially small failure uses \eqref{eq:buy} in that convention. In either case the infimum defining the value is unchanged if we include all states of rate zero, by the first bound. Thus two memories have the same rates for all supplies exactly when all their measure values agree.

Since every measure evaluates a pure pair $\psi_s$ of entropy $s$ at $s$, \eqref{eq:worth} gives the exact rate shift
\begin{equation}\label{eq:pure-shift}
 R_u^{x\otimes\psi_s}(M)=[R_u^x(M)-s]_+ .
\end{equation}
This holds in either convention, also when the encoder includes the pair independently of the logical input.

\paragraph{Comparing two tasks.}
For two laboratories, the largest extra cost of memory $B$ over $A$ can be approached with supplies sufficient for $A$,

\begin{equation}\label{eq:taskcomparison}
 \sup_x\big[R^x(B)-R^x(A)\big]
 =\sup_{x:\, A\in\mathcal F_1(x)} R^x(B)
 =\sup_E [E(B)-E(A)]_+ .
\end{equation}
Indeed for $b>R^x(A)$ the supply $x\otimes\psi_b$ suffices for $A$ and by \eqref{eq:pure-shift} costs at least $R^x(B)-b$ on $B$. Let $b\downarrow R^x(A)$. The reverse inequality is immediate. Interchange the two suprema in \eqref{eq:worth} and use the defining infimum for $E(A)$ to get the last equality.

Each task can have its own threshold and error requirement, with sufficiency defined accordingly. Either task may also be preparation of $y$, with cost $C(x\to y)$ and value $E(y)$ by monotonicity and the choice of $y$ itself. In particular a memory has equal ordinary and exponential rates for all supplies exactly when every supply sufficient at vanishing error gives zero rate at exponential accuracy. Zero rate allows sublinear communication.

\paragraph{Realizing a prescribed recovery rate.}\leavevmode\phantomsection\label{sec:profiles}
The characterization of uniformly approximable functions in Theorem~\ref{thm:measure} extends to a network if we use the least common cap $R_{u,\square}^x$ on the links. On one link $R_{u,\square}^x=R_u^x$. Let $\mathcal X$ be a nonempty family of states padded to fixed local dimensions. We normalize by $\sum_e E(\Phi_e)=1$ and let $\Psi_s$ consist of a pure pair of entropy $s$ on each link, which gives $E(\Psi_s)=s$.

By \eqref{eq:worth}, or \eqref{eq:loads} below for separate caps, each cost is a supremum of functions $[h-E(x)]_+$. For a bounded nonnegative function $b$ on $\mathcal X$ the largest such supremum below $b$ is
\[
  [q_b(x)]_+,\qquad q_b(x)=\sup_E\bigl(\inf_{y\in\mathcal X}\{E(y)+b(y)\}-E(x)\bigr).
\]
Indeed the inner infimum is the largest admissible $h$ for that $E$. Changing $b$ by at most $\delta$ uniformly changes the display by at most $\delta$, so the class is closed under uniform limits.

For two laboratories, $[q_b(x)]_+$ is the infimum cost per entry of converting copies of $x$ into a list of states $y$, each accompanied by a pure pair of entropy $b(y)$.
\begin{equation}\label{eq:profile-list}
 [q_b(x)]_+=\inf_{k\ge1,\ y_1,\ldots,y_k\in\mathcal X}
 \frac1k\, C\left(x^{\otimes k}\longrightarrow
             \bigotimes_{i=1}^k(y_i\otimes\psi_{b(y_i)})\right).
\end{equation}
If all lists cost at least $s>0$ per entry, \eqref{eq:menu} gives one $E$ on each finite subfamily with $E(y)+b(y)-E(x)\ge s$ throughout. Compactness gives a single $E$ for all $y$. Conversely any such $E$ certifies the price by \eqref{eq:certify}. The construction below shows that $b=[q_b]_+$ also suffices for uniform approximation.

At any fixed accuracy one list length in \eqref{eq:profile-list} suffices for every $x$. By \eqref{eq:modulus} partition $\mathcal X$ into $N$ sets on each of which every $E$ varies by at most $\eta$. Replace the entries in each set by a representative with $b$ within $\eta$ of its infimum there. Round each proportion down to a multiple of $1/K$. Among the entries that lost weight, give one unit of $1/K$ each to those with the smallest $b$ until the weights sum to one. The discarded fractions already allocated the same total with this cap, so the mean of $b$ cannot increase. The proportions change by at most $N/(2K)$ in total variation. Since $0\le E(y)\le\log d$ for the smaller local dimension $d$, \eqref{eq:value} bounds the total increase per entry by $2\eta+N\log d/(2K)$, uniformly in $x$.

\emph{Realization.}
Fix $\eta>0$ and suppose $r(x)=\sup_j[h_j-E_j(x)]_+$ with bounded $h_j\ge0$. By \eqref{eq:modulus} and Lemma~\ref{lem:repair}, choose a finite net $x_i$ in $\mathcal X$ such that every $x$ has a centre with $C(x\to x_i), |r(x)-r(x_i)|<\eta$. Give the construction of Appendix~\ref{sec:fullproof} the list
\[
                  y_i=x_i\otimes\Psi_{r(x_i)} .
\]
Each $E_j(y_i)$ is at least $h_j$. For any $s\ge0$, applying \eqref{eq:certify} to every list in \eqref{eq:cheapest} gives
\[
            G_{x\otimes\Psi_s}(\mathcal Y)\ge [r(x)-s]_+ .
\]
With $\Psi_s$ in common finite dimensions for $0\le s\le\sup r+1$, choose one memory $M'$ with error below $\eta$ in \eqref{eq:converge} uniformly for these inputs. If $R_{1,\square}^x(M')<s$, concentrating $\Psi_s$ on each link lets the readers teleport every transmission except on an exponentially rare shortage. Hence $R^{x\otimes\Psi_s}(M')=0$, so the list cost $G_{x\otimes\Psi_s}(\mathcal Y)$ is at most $\eta$. Letting $s$ approach the cap from above gives $R_{1,\square}^x(M')\ge r(x)-\eta$ whenever the cap is below $r(x)$. Conversely, convert $x$ to $x_i$, prepare the pairs on every link and use the free decoder. This costs at most $r(x)+2\eta$ per link.

\emph{An exact reader.}\leavevmode\phantomsection\label{sec:countvalue}
The last protocol also gives a finite exact reader with mean traffic on every link at most $r(x)+3\eta$ per cell. Prepare the approximate supply as above, then use the exact reserve procedure of Appendix~\ref{sec:unknown}. On the ideal supply the probability of additional communication is exponentially small. On the approximation the change in mean per cell is bounded by the fixed cap per cell times the preparation error. The reserve keeps the answer exact for every supply independent of the data and the encoding.

For any finite exact reader the largest of the link means per cell is at least $R_{1,\square}^x(M')$. Repeat this reader independently and stop at slightly above each mean, as in Appendix~\ref{sec:unknown}. Conversely, each of the readers just constructed works near its chosen $x$ by continuity of its link means. If the family is not closed, first extend the supremum defining $r$ to the closure by the common modulus and do the construction there. Compactness gives finitely many readers. Estimate $x$ on a small fixed fraction of copies and choose the reader minimizing the largest estimated mean. Gather the corresponding fraction of cells and any incomplete final group. As in Appendix~\ref{sec:unknown}, for every prescribed $\eps>0$, choosing $\eta$ and the sampling fraction small enough gives
\[
 \Pr_{x^{\otimes n}}\!\left\{\left|\max_e T_e/n-r(x)\right|>\eps\right\}
     \le A e^{-cn}
\]
uniformly on $\mathcal X$, where $T_e$ counts transmissions on link $e$. Exactness holds for every supply independent of the data and the encoding, even with correlations among its sites. If $r$ was itself the rate of some memory, the memory constructed here can differ from it.

When $r(x)=0$, the reader sends at most $n\eps$ qubits per link except with exponentially small probability. To make even one transmission exponentially rare, let the encoder supply a Bell pair with probability $3\eps<1/2$ independently per cell and link, announcing its presence. Each link gets at least $\lceil2n\eps\rceil$ pairs except with exponentially small probability. Teleport the first $\lceil2n\eps\rceil$ qubits on each link, sending directly thereafter or on shortage. Recovery stays exact, and each count $T_e$ falls by at most $\lceil2n\eps\rceil$. The required rate per link drops by at most $3\eps$, since $3n\eps+n^{2/3}$ pairs per link simulate the flags and pairs with vanishing error. Starting with a smaller $\eps$ gives the requested accuracy in Theorem~\ref{thm:measure}.

We also get the best uniform error for any bounded nonnegative proposal $b$. Since $q_{b+\delta}=q_b+\delta$, the largest limiting function below $b+\delta$ is $[q_b+\delta]_+$. Requiring it to be at least $b-\delta$ gives the infimum error
$\sup_x\min\{b(x),(b(x)-q_b(x))/2\}$.

To vary the link budgets separately, let $\Psi_a$ consist of pure pairs of entropies $a_e$ on the respective links. With $\sum_e E_j(\Phi_e)=1$, the function on $x\otimes\Psi_a$ is $\sup_j[h_j-E_j(x)-\sum_e a_eE_j(\Phi_e)]_+$. By concentration and dilution the common cap is the extra allowance per link above $a$. Bounded $a$ require only bounded dimensions, and the approximation is uniform on each bounded box.

In two laboratories include the empty supply and approximate $[H+2\eta-E(x)]_+$ within $\eta$. The unaided cost $H'$ lies in $[H+\eta,H+3\eta]$. Adding a pair of entropy $H'-H$ to every cell restores $H$ by \eqref{eq:pure-shift}, changing any rate by at most $3\eta$. Increasing $H$ and the dimension bound lets the savings approach $E(x)$ for every finite $x$.

\paragraph{How often must the readers pay?}\leavevmode\phantomsection\label{sec:payment}
At a prescribed unaided rate, zero asymptotic cost need not make every transmission exponentially rare.
\begin{proposition}[Exponent for exceeding a budget]\label{prop:payment}
Fix a memory $M$, $0<u\le1$, $t\ge0$ and one sequence of readers for all supplies in given dimensions. On $x^{\otimes n}$ let $a_n(x)$ be the probability of sending more than $nt$ qubits or passing fewer than a fraction $u$ of the pair tests. With $R_u^y(M)$ the infimum rate in qubits per cell for meeting the threshold with probability tending to one on $y^{\otimes n}$,
\begin{equation}\label{eq:payment}
 \liminf_n -\frac1n\log a_n(x)
 \ \le\ \inf_{y:\,R_u^y(M)>t} D_{\rm rel}(y\Vert x),
 \qquad D_{\rm rel}(y\Vert x)=\Tr y(\log y-\log x).
\end{equation}
\end{proposition}
If \eqref{eq:payment} failed, the product-state estimate in Appendix~\ref{sec:escape} applied to the event $a_n$ would force $a_n(y)\to0$ for some $y$ with $R_u^y(M)>t$. Stopping before exceeding the budget would then give rate at most $t$.

Let $x_p$ give $k$ pairs with probability $p$ and a product state otherwise, with a flag at each end. Every measure gives $kp$, so $R^{x_p}(M)=[H-kp]_+$ in two laboratories at unaided rate $H$. For $0<H<k$ and $p\ge H/k$ let $y=x_q$, $q\uparrow H/k$, in \eqref{eq:payment} with $u=1,t=0$. For an exact reader the liminf exponent of paying anything is at most $D_{\rm bin}(H/k\Vert p)$, the binary relative entropy. At the boundary, where the rate first vanishes, this is zero. For $H=1,k=2$, store one qubit at Bob and teleport as many as the pairs permit. The readers pay only when fewer than half the flags announce pairs, and the largest term of this binomial tail gives the stated exponent.

\subsection{Networks, signed changes and an exact starting rate}\label{sec:corollaries}

\resultspace{12}
\begin{theorem}[Prescribing the individual savings]\label{th:fixed}
Fix a connected network, states $z,x_1,\ldots,x_k$, $0<u\le1$, $H>0$ and real promises $p_i\le H$. Let $R_u^x$ be the infimum total rate in qubits per cell, capped on every branch, for passing at least a fraction $u$ of the pair tests with probability tending to one on $x^{\otimes n}$. There is a measure $E$ of Appendix~\ref{sec:measures}, normalized by $\max_e E(\Phi_e)=1$ on link Bell pairs, with
\begin{equation}\label{eq:one-link}
             E(x_i)-E(z)\ge p_i\qquad\text{for every }i
\end{equation}
if and only if for every $\eta>0$ there is one finite memory with $R_u^z=H$ and $R_u^z-R_u^{x_i}\ge p_i-\eta$ for every $i$.
For nonnegative promises with a positive entry it suffices that some $E\in\mathfrak D$ satisfies \eqref{eq:one-link}, with the weaker normalization $\max_e E(\Phi_e)\le1$.
\end{theorem}

For the last claim scale $E$ until its largest link value is one. A zero promise can matter when $z$ is nonempty. For instance, if $z$ is a Bell pair between two laboratories, then \eqref{eq:pure-shift} shows that removing it raises a positive rate by one. At $H=0$ leaving the register with Alice meets all promises $p_i\le0$.

For $H>0$ the equivalent cost criterion requires a link $e$ such that, for all nonnegative integer counts $r$ and $t$, making the list together with $t$ Bell pairs on $e$ from $|r|$ copies of $z$ costs at least $\sum_i r_i p_i+t$. Necessity follows from a measure with $E(\Phi_e)=1$. For sufficiency use \eqref{eq:finite-separation} on $\mathfrak D$ with the extra inequality $E(\Phi_e)\ge1$.

\paragraph{Building the memory.}
Choose $0<2\epsilon<\eta$. On a link $e$ with $E(\Phi_e)=1$ we supplement $x_i$ with a pure pair of entropy $H'-p_i$, where $H'=H+2\epsilon$. Concentration and dilution~\cite{Pure} exchange pure pairs for Bell pairs at their entropies, so this pair is worth $H'-p_i$. Each enlarged state is worth at least $E(z)+H'$. By \eqref{eq:certify} every list of them costs at least $H'$ per entry from $z$. Lemma~\ref{lem:record} gives a memory with $R_u^z\ge H'-\epsilon$, free with each enlarged supply. Buying the missing pair gives $R_u^{x_i}\le H'-p_i$.

To set $R_u^z=H$ exactly, we include in each encoded cell an additional pure pair on every link and increase their common entropy continuously from zero until the readers can gather all the original shares. Every rate is nonincreasing and continuous, since changing the entropy by $t$ costs at most $|t|$ per link by pure state conversion. At the point where $R_u^z=H$, each $R_u^{x_i}$ is still at most $H'-p_i$, so the savings are at least $p_i-2\epsilon$.

\paragraph{Separate budgets on the links.}\leavevmode\phantomsection\label{sec:traffic}
A single transmission may use different links on different branches. Reserving one Bell pair on each possible link would overcharge the readers. We first treat a general budget, then specialize to the total cost in Theorem~\ref{th:fixed}.

For $\ell$ links write $\Phi_e$ for a Bell pair on link $e$. For a measure $E$ and a nonempty compact set $B$ of allowed link rates in qubits per cell, put
\[
  e(E)=(E(\Phi_e))_e,\qquad h_B(v)=\max_{a\in B}a\cdot v .
\]
For a total budget $r$, $h_B(e(E))=r$ for every normalized measure. For separate caps $a_e$ it is $\sum_e a_e E(\Phi_e)$.

To value recovery without quantum communication, allow a finite set $Y$ of states and let the readers choose one according to block length. Among sets sufficient for recovery at threshold $u$, put
\[
 V_E=\inf_{Y\ {\rm sufficient}}\ \max_{y\in Y} E(y).
\]
This choice lets the proportions of traffic on the links vary with block length.

\resultspace{7}
\begin{proposition}[Network budgets]\label{prop:budgets}
Fix a memory on a connected network, $0<u\le1$ and a nonempty compact convex set $B$ of nonnegative link rates closed under coordinatewise decreases. With $x^{\otimes n}$, $B$ suffices if the readers pass at least a fraction $u$ of the pair tests with probability tending to one and the counts in qubits per cell lie in $B$ up to vanishing slack per link on every branch. The vector may vary by branch. For each measure $E$, let $V_E$ be the infimum of $\max_{y\in Y} E(y)$ over finite sets allowing this recovery without sending qubits using $y_n^{\otimes n}$ with $y_n\in Y$ determined by $n$ alone. The criterion for $B$ is
\begin{equation}\label{eq:loads}
 \boxed{\quad B\text{ suffices with }x
 \quad\Longleftrightarrow\quad V_E\le E(x)+h_B(e(E))\quad\text{for every }E.\quad}
\end{equation}
Here $h_B(e(E))=\max_{a\in B}\sum_e a_eE(\Phi_e)$ for Bell pairs $\Phi_e$ on the links. For separate caps the test remains equivalent if we restrict the infimum to singletons. This includes the two-laboratory formula \eqref{eq:worth}.
\end{proposition}

\emph{Necessity.}
For a vector $a$ let $\Psi_a$ supply a pure pair of entropy $a_e$ on each link, with zero denoting a product state. Thus $E(\Psi_a)=a\cdot e(E)$ by concentration and dilution~\cite{Pure}. For separate caps $a$, add $\Psi_{a+\delta\mathbf1}$ to $x$ for any $\delta>0$. Concentrating these pairs and teleporting every transmission simulates the protocol for all large blocks. Stop on shortage. This proves necessity with a single state by letting $\delta$ decrease to zero.

For a general budget, independent repetitions make the traffic on each link concentrate around its mean. Choose a finite decoder at each length $n$ and let $a(n)$ be its mean traffic per cell on the prescribed input. Convexity puts $a(n)$ in $B$ up to vanishing slack. Round each coordinate up to a multiple of $\delta$ and add $2\delta$, obtaining one of finitely many vectors $v(n)$. Discard finitely many early lengths so that $v(n)\le b+4\delta\mathbf1$ for some $b\in B$.

For $N$ cells fix $K$ in advance and use $K$ independent runs of length $n=\lfloor N/K\rfloor$ with supply $x$. Fewer than $K$ cells remain to be gathered. The traffic on each link in an ideal run is bounded by a constant times $n$. The probability that the $K$ runs together exceed their mean by $\delta N$ on any link is at most $\ell e^{-cK}$ by Hoeffding's inequality. Let $T_e$ be the total traffic of the ideal runs on link $e$ and $c_0$ the cost of gathering one cell. Outside this event, for $K=o(N)$,
\[
 T_e+c_0K\le Kn\,a_e(n)+\delta N+c_0K\le N[v_e(n)-\delta/2]
\]
for large $N$. The readers concentrate $N$ copies of $\Psi_{v(n)}$ to this last budget on each link and teleport every transmission, including those for the remainder. They abort on any shortage. For fixed $K$ the concentration error and the sum of the $K$ failure probabilities vanish as $N$ grows. Write $\varepsilon_n$ for one run's failure probability. Taking $K\to\infty$ in stages with $K=o(N)$ and $K\varepsilon_{\lfloor N/K\rfloor}\to0$ gives a sufficient finite set of states $x\otimes\Psi_{v(n)}$. Each has value at most $E(x)+h_B(e(E))+4\ell\delta$ under $E$. Let $\delta$ decrease to zero.

\emph{Sufficiency.}
For this proof we normalize by $\sum_e E(\Phi_e)=1$, which gives a compact convex set by Appendix~\ref{sec:certify}. Every nonzero ray is represented, and both sides of the test scale together. Fix $\delta>0$. If the test holds, for each such $E$ some sufficient finite set $Y$ satisfies
\[
       \max_{y\in Y}E(y)<E(x)+h_B(e(E))+\delta .
\]
This strict inequality persists in a neighbourhood. A finite cover gives sets $Y_1,\ldots,Y_k$. For \emph{any} choice $y_i\in Y_i$ there is consequently, for each $E$, some $i$ for which the displayed inequality holds with $E(y_i)$ on the left. Minimize over a probability vector $p$ and a vector $b\in B$. By the minimax theorem~\cite{Sion},
\[
 \min_{p,b}\max_E\left\{\sum_i p_iE(y_i)-E(x)-b\cdot e(E)\right\}
 =\max_E\{\min_i E(y_i)-E(x)-h_B(e(E))\}\le\delta .
\]
There are only finitely many tuples. Round the proportions for each tuple to a common denominator $L$ at a further cost at most $\delta$, uniformly in $E$. The rounded tuple satisfies
\[
 L^{-1}E\Big(\bigotimes_i y_i^{\otimes Lp_i}\Big)-E(x\otimes\Psi_{b+2\delta\mathbf1})
 =\sum_i p_iE(y_i)-E(x)-b\cdot e(E)-2\delta\le0
\]
since $\sum_e E(\Phi_e)=1$. Rescaling gives the inequality on every ray of $\mathfrak D$, so \eqref{eq:duality} gives
\[
 C\left((x\otimes\Psi_{b+2\delta\mathbf1})^{\otimes L}
             \longrightarrow\bigotimes_i y_i^{\otimes Lp_i}\right)=0 .
\]

Now take $n=\lfloor N/L\rfloor$. From each set choose its prescribed state at length $n$. This tuple fixes $p$ and $b$ before decoding. The readers make the corresponding stock by dilution on each link, perform the conversion on $n$ copies as one block at cost $o(N)$ and run the $L$ free decoders on groups of $n$ cells. If all groups pass, their union passes. Trace distance bounds the loss from the preparation, and the finitely many choices make the errors uniform. Gathering the remainder costs $o(N)$. The budget is $B$ with slack $2\delta+o(1)$ per link. Letting $\delta$ tend slowly to zero proves \eqref{eq:loads}.

\paragraph{Finding the measure.}
Return to $\max_e E(\Phi_e)=1$. For a total budget, \eqref{eq:loads} gives $R_u^x(M)=\max_E[V_E-E(x)]_+$. The maximum is attained because $V_E$, an infimum of continuous functions, is upper semicontinuous on the compact set of normalized measures. If $R_u^z(M)=H>0$, a maximizing $E$ at $z$ gives $E(x)-E(z)\ge H-R_u^x(M)$ simultaneously for all $x$. By compactness these inequalities pass to the limiting promises, which proves necessity in Theorem~\ref{th:fixed}.\hfill$\square$

One may replace $V_E$ in the total rate formula by $\inf_y[E(y)+R_u^y(M)]$, which lies between $V_E$ and $E(x)+R_u^x(M)$. For $u<1$ singletons suffice even in $V_E$. Repeat one sufficiently good block from a sufficient set and use a small extra supply of pairs to gather a positive fraction perfectly. This raises the mean strictly above $u$ (Appendix~\ref{sec:price}). For whole blocks on several links we retain the finite choice.

\paragraph{The total saving.}\leavevmode\phantomsection\label{sec:total-saving}
In the example following \eqref{eq:purchase} the two savings add to the joint cost. We prove that a suitable memory can approach equality for any list.

For any list, \eqref{eq:buy} bounds the sum from above under either error requirement. For whole blocks the same bound holds for the mean cost $W_M$ of Appendix~\ref{sec:unknown}. At zero joint cost leave the register with Alice. Otherwise take a maximizing measure $E$ in \eqref{eq:duality} and put $p_i=E(x_i)-E(z)$. Choose $H>\max\{0,p_1,\ldots,p_k\}$. On one link valued at one attach a pure pair of entropy $H-p_i$ to $x_i$, obtaining $y_i$. For $\mathcal Y=(y_1,\ldots,y_k)$ we have
\[
 G_z(\mathcal Y)=H,\qquad G_{x_i}(\mathcal Y)=H-p_i .
\]
The identity $E(y_i)=E(z)+H$ gives both lower bounds. Starting with $x_i$, make just its pair. Starting with $z$, make the entire list of original states together and then all the pairs. The total cost is $\sum_i p_i+\sum_i(H-p_i)=kH$.

By Lemma~\ref{lem:record} the ordinary rate with $z$ is at least $H-\epsilon$. With $x_i$, prepare its pair at any rate above $H-p_i$ with exponentially small error by Theorem~\ref{th:meanmain}, then use the free reader of the lemma. Thus even the exponential rate with $x_i$ is at most $H-p_i$. The sum loses at most $k\epsilon$ under either requirement. For whole blocks \eqref{eq:converge} and Appendix~\ref{sec:unknown} put the ordinary, exponential and mean costs all within the same interval $[G-\epsilon,G]$ for each starting state, with $G$ its corresponding list cost.

For $u=1$ fix the dimensions and list length. Take $H$ above the cost of distributing any single state in these dimensions on any connected graph. Then $|p_i|<H$, so the enlarged lists fit in common finite spaces. The polynomial collection after \eqref{eq:converge}, together with the trivial memory, works for every list, starting state and graph. The error per signed saving is $O(((\log m)/m)^{1/4})$ for all three costs, since each rate falls short of its corresponding $G$ by between zero and this bound.

\paragraph{What does the last entry cost?}\leavevmode\phantomsection\label{sec:last}
Theorem~\ref{thm:order} and exponential conversion give a second proof for either error convention. Put $f(0)=0$ in \eqref{eq:buy}. For $|r|=t>0$, fix one memory free with the target list and costing at least $f(r)-\epsilon$ with $z^{\otimes t}$. Include $t-1$ copies of $z$ in each cell. Supplying $x_i$ leaves only the other entries to prepare. Thus for $r_i>0$ the saving $g_i$ on replacing $z$ by $x_i$ in this memory is at least $f(r)-f(r-e_i)-\epsilon$, with $e_i$ one entry of type $i$.

Shuffle $N/k$ copies of each of the $k$ entries. Given the counts $r$ in the first $t$ places, the last of these has law $r/t$. Averaging over the counts, the expected $\ell_1$ distance of $r/t$ from uniform is at most $\sqrt{k/t}$ by the sampling variance and Cauchy--Schwarz. Replacing this law by uniform changes the expected saving by at most $B\sqrt{k/t}$, since conversion in either direction bounds every $|g_i|$ by a common $B$. Sum over $1\le t\le N$. Before division by $N$ the increments telescope to $(N/k)f(\mathbf1)$ by grouping. Some memory therefore has mean saving at least $f(\mathbf1)/k-\epsilon-2B\sqrt{k/N}$. Let $N$ grow, then send $\epsilon$ to zero.

\subsection{A family of states and a known sequence}\label{sec:known}

\resultspace{12}
\begin{corollary}[One memory for many states]\label{thm:many}%
\leavevmode\pdfbookmark[2]{One memory for many states}{manyresult}\ignorespaces
Let $0\le p(x)\le H$ be promised savings on a family of bipartite states of bounded local dimensions. Write $R^x$ for the infimum rate in qubits per cell for vanishing block error with $x^{\otimes n}$. For every $\delta>0$ one finite memory of unaided rate $R^0=H$ can achieve $H-R^x\ge p(x)-\delta$ for every known $x$ if and only if a single measure of Appendix~\ref{sec:measures} satisfies $E(x)\ge p(x)$ throughout. Equivalently, for every finite list, allowing repetitions, the joint entanglement cost $\EC$ obeys
\begin{equation}\label{eq:law}
             \sum_i p(x_i)\le\EC\Bigl(\bigotimes_i x_i\Bigr).
\end{equation}
In particular, one memory saves at least $\min\{H,\Esq(x)\}-\delta$ qubits per cell with every known state $x$ of these dimensions, where $\Esq$ is squashed entanglement.
\end{corollary}

Squashed entanglement is positive on every entangled state~\cite{BCY}. For a known sequence of independent, possibly different states the same memory gives the mean promised saving up to $\delta$.

More generally, fix a starting state $z$ on a network and promises $p(x)\le H$ on a family of bounded dimensions, with $H>0$. Suppose every finite subfamily admits a measure with $E(x)-E(z)\ge p(x)$ throughout. Compactness gives one $E$ for the whole family. Then $\hat p(x)=\min\{H,E(x)-E(z)\}$ is continuous by \eqref{eq:modulus} and dominates $p$. For Corollary~\ref{thm:many} take $z$ empty.

Fix $\delta>0$, set $\epsilon=\delta/5$ and $H'=H+2\epsilon$. The pure pairs of entropy $H'-\hat p(x)$ on a link $e$ with $E(\Phi_e)=1$ fit in fixed dimensions. Lemma~\ref{lem:record} thus fixes a radius $\rho_0$ before we choose the centres. We select finitely many centres $y$ so that each state $x$ is within $\rho_0$ of some $y$ with $|\hat p(y)-\hat p(x)|\le\epsilon$. We apply the lemma to the centres enlarged by pairs $\psi_y$ of entropy $H'-\hat p(y)$ and calibrate the memory to $H$ as above. With a known product sequence $x_1,\ldots,x_l$, the readers supply the corresponding $\psi_{y_i}$. Each actual input $x_i\otimes\psi_{y_i}$ is close enough for the lemma.

The total entropy of these pairs is at most $l(H+3\epsilon)-\sum_i\hat p(x_i)\le l(H+3\epsilon)-\sum_i p(x_i)$. A budget of
\[
           \Big\lfloor l(H+\delta)-\sum_i p(x_i)\Big\rfloor
\]
qubits suffices with exponentially small error. Since only finitely many supplements occur, the negative log probability of a Schmidt string is a sum of independent bounded variables. By Hoeffding's inequality all but exponentially small weight is carried by strings whose negative log probability is at most the budget. The readers prepare the normalized truncation and send the compressed share. The square root of the omitted weight bounds the trace distance. The resulting failure probability is exponentially small uniformly in the sequence.

This proves the existence of the memory in Corollary~\ref{thm:many} and the assertion following it. Conversely, \eqref{eq:buy} with $z$ empty bounds the total saving on any list by its joint cost. Letting $\delta$ decrease to zero gives \eqref{eq:law}, and \eqref{eq:joint-values} with the separation of Appendix~\ref{sec:onemeasure} then gives the measure. At $H=0$ all promises in the corollary vanish. More generally the unchanged register meets any nonpositive promises.

\paragraph{What a Bell experiment tells the readers.}\leavevmode\phantomsection\label{sec:bellinfo}
Alice and Bob know the statistics $P(a,b|s,t)$ of a finite Bell experiment~\cite{Moroder}. They receive fresh independent copies of one state realizing $P$.

\resultspace{9}
\begin{corollary}[Saving certified by a Bell experiment]\label{cor:bell}
Let $\mathcal X(P)\ne\varnothing$ consist of all finite-dimensional states realizing the Bell statistics $P$ by local measurements without communication, including all shared resources. For each local dimension bound admitting a realization, choose one memory and one reader for all such $x$ within the bound. The supremum saving in qubits per cell from the unaided rate, guaranteed at every such bound with $x^{\otimes n}$ and vanishing block error, is
\[
 c(P)=\inf_{x\in\mathcal X(P)}\EC(x),
\]
where $\EC$ is the entanglement cost and the infimum includes all finite dimensions. This saving is positive exactly when $P$ is nonlocal.
\end{corollary}

Christandl, Ferrara and Horodecki~\cite{CFH} took an infimum over realizations to quantify entanglement from the observed statistics. Arnon-Friedman and Yuen~\cite{AY} bounded entanglement cost using the advantage in a two-player nonlocal game.

For any memory the saving on a realization $x$ is at most $\EC(x)$ by \eqref{eq:single}. Every $x$ satisfies some dimension bound. For the reverse inequality fix $0\le H<c(P)$ and a bound admitting a realization. We construct one memory of unaided rate above $H$ and one exact reader for which the probability of sending any qubits falls exponentially, uniformly over realizations within the bound.

For any list $x_1,\ldots,x_k$ in $\mathcal X(P)$ pad to common spaces and give each laboratory a copy of the label in
\[
 \eta=\frac1k\sum_i\proj i\otimes\proj i\otimes x_i .
\]
They can use the measurements for the indicated state, so $\eta$ realizes $P$ too. A measure takes the mean of its values on labelled states (Appendix~\ref{sec:certify}). Hence
\[
 c(P)\le\EC(\eta)=\max_E\frac1k\sum_i E(x_i)
       =\frac1k\EC\Big(\bigotimes_i x_i\Big).
\]
The labels can enlarge the dimensions. This is why the infimum defining $c(P)$ is unrestricted. Allowing repetitions and separating as in Appendix~\ref{sec:onemeasure} gives $c(P)=\max_E\inf_{x\in\mathcal X(P)}E(x)$.

Pad the local spaces to the given dimensions. Choose $0<\eps<c(P)-H$ and a tolerance $\rho_0>0$ small enough for Lemma~\ref{lem:record} with this $\eps$ and for Appendix~\ref{sec:less} with $G=c(P)$ and $r=H$. Take a finite net of realizations of radius below $\rho_0/3$. Every list of centres costs at least $c(P)$ per entry, so the lemma at $u=1$ gives a memory of unaided rate above $H$ that is free for all of them. As in Appendix~\ref{sec:unknown}, estimate the state on fewer than $\nu l/2$ copies, with $\nu=m^{-1/2}$, using a fixed positive fraction of the block. Except with exponentially small probability the nearest centre lies within $\rho_0$ of the true state. Enough copies remain to read the whole block. The reserve bound of Appendix~\ref{sec:finish} holds throughout this neighbourhood, and a wrong choice of centre cannot spoil exact recovery.

Without a supply the probability of passing the block within $lH$ transmissions is exponentially small by Appendix~\ref{sec:less}. For an exact reader this is the probability of sending at most $lH$ qubits on any input, by the rank-one argument in Appendix~\ref{sec:unknown}.

Choose settings independently of the source with a full-support law $\pi$. For this fixed choice of $\pi$, the relative entropy distance to the local distributions~\cite{Gill,Murta} bounds the cost from below,
\[
 c(P)\ge\min_{Q\ {\rm local}}D(\pi P\Vert\pi Q)
\]
in bits. To see this, compare $x^{\otimes r}$ with any separable state across the two laboratories. Test the copies in succession with fresh settings. Conditional on the past, the remaining comparison state is separable, so its next distribution is local. The chain rule and data processing give at least $r$ times the displayed minimum for the quantum relative entropy~\cite{PianiRE}. For an ensemble of $x^{\otimes r}$ attaining $\EF$, dephase each vector in its Schmidt basis and mix with the same weights. This separable comparison gives at most $\EF(x^{\otimes r})$ by joint convexity. Divide by $r$ and use Ref.~\cite{HHT}. The local polytope is closed, and every local distribution can be realized with a shared classical label. Thus $c(P)>0$ exactly for nonlocal $P$.

Suppose a pure state $\psi$ realizes $P$ and Alice and Bob can extract $\psi$ locally from every realization. Then $c(P)=\EC(\psi)$. The state itself gives the upper bound and local extraction gives the lower bound. The extraction may depend on the realization, since the decoder never has to perform it. For example, let $P$ attain the maximum quantum value of
\[
 \langle A_0B_0\rangle+\langle A_0B_1\rangle+\langle A_1B_0\rangle-\langle A_1B_1\rangle
 +\alpha\bigl(\langle A_0\rangle+\langle B_0\rangle\bigr),\qquad 0<\alpha<1 .
\]
This value certifies a two-qubit pure state~\cite[Theorem~1]{Gigena}. Local ancillas make the measurements of any realization projective without changing its cost. The local isometries that extract the state depend on the measurements alone. They also work on a mixed realization. The Bell operator is bounded above by the maximum times the identity, so every vector in the support must attain the maximum. If the smaller squared Schmidt coefficient is $p$, the pure-state formula~\cite{Pure} gives $c(P)=h_2(p)$.

\subsection{The loss on using one memory}\label{sec:loss}

Give the bipartite states $x_i$ weights $v_i>0$. Let $\EC(s)$ denote their joint preparation cost at real counts $s_i$, by homogeneous and continuous extension from integer counts. At unaided rate $H>0$ the greatest weighted saving $\sum_i v_i\gM(x_i)$, as a supremum over memories, is
\begin{equation}\label{eq:capped}
 \sup_{M:R^0(M)=H}\sum_i v_i \gM(x_i)
  =\max_{E\in\mathfrak E}\sum_iv_i\min\{H,E(x_i)\}
  =\min_{0\le s\le v}\Bigl\{\EC(s)+H\sum_i(v_i-s_i)\Bigr\}.
\end{equation}
The first equality is Theorem~\ref{thm:measure} with the exact rate of Theorem~\ref{th:fixed}. For the second write $\min\{H,e\}$ as the least value of $\lambda e+(1-\lambda)H$ for $0\le\lambda\le1$ and set $s_i=v_i\lambda_i$ for the choice $\lambda_i$ at entry $i$. Minimax on the box $0\le s\le v$ and the compact convex set of measures exchanges the two extrema. The savings on the part $s$ of the list cannot exceed its joint cost, and every remaining entry saves at most $H$. Compactness gives a minimizing $s$, and finite memories approach the resulting bound arbitrarily closely.

Since $E(x_i)\le\EC(x_i)$, the cap in \eqref{eq:capped} has no effect when $H\ge\max_i\EC(x_i)$, and the supremum is the joint cost $\EC(v)$. For two states of unit weight the separate suprema are the individual costs. The loss on using one memory is therefore $\Delta$ of \eqref{eq:loss}, which completes Theorem~\ref{thm:four}. Under the same hypothesis $H\ge\max_i\EC(x_i)$, setting $H=0$ forces both costs and all four differences to vanish.

If one memory in fixed dimensions saves every state its cost to accuracy $\delta$, the measure that covers its savings is within $\delta$ of $\EC$ there. Let $\delta$ decrease to zero. By compactness $\EC$ agrees with a measure on these dimensions. Choosing them to hold $x$, $y$ and $x\otimes y$ shows that cost is additive. Conversely, if $\EC$ is a measure, Theorem~\ref{thm:measure} supplies the memories. This completes Corollary~\ref{thm:one}.

Take $H\ge\max_{i,\rho}\EC(z_i(\rho))$. For each measure $E$ approximate $[H-E(x)]_+$ uniformly on the states $z_i(\rho)$ and the empty state by Theorem~\ref{thm:measure}. The savings then approximate $E(z_i(\rho))$ uniformly. Conversely a single measure bounds the savings of any memory from above. Replacing each measure by the qubits saved per cell, $\gM(x)=R^0(M)-R^x(M)$, gives the capacity formula from \eqref{eq:dual-main},
\begin{equation}\label{eq:memory-capacity}
 \CC\Bigl(\bigotimes_i\NN_i\Bigr)=
 \inf_M\sum_i\sup_{\rho}\bigl\{S(\NN_i(\rho))-\gM(z_i(\rho))\bigr\}.
\end{equation}
The two shares of $z_i(\rho)$ enter the auxiliary recovery experiment in \eqref{eq:memory-capacity}. The channel receiver still has access only to the channel output.\label{end:F}
\section{The range of savings}\label{sec:environment}

\paragraph{The values of the memory.}
Let $\tau_{RAB}$ be the encoded test of Sec.~\ref{sec:forget}, purified by the discarded system $W$. Write $L=\log_2d$, $s=S(AB)-S(A)$ and $C_\tau=\EC(\tau_{A:BR})$. Joint recovery restores a pure pair with $R$ while leaving $RW$ unchanged. Hence $\tau_{RW}=\tau_R\otimes\tau_W$ and $S(AB)=L+S(W)$.

If $y$ suffices for whole blocks, run the decoder on $n$ copies of $y\otimes\tau_{A:BR}$ with Bob holding $R^n$ and leaving it untouched. The output and $R^n$ approach $n$ maximally entangled pairs of rank $d$ in trace distance, so \eqref{eq:certify} gives $E(y)+E(\tau_{A:BR})\ge L$. Conversely a pure pair of entropy above $[s]_+$ suffices by state merging~\cite{HOW}. Taking the infimum proves \eqref{eq:memorybounds}.

By \eqref{eq:kw}, the gap between the bounds in \eqref{eq:memorybounds} before taking positive parts is at most
\[
  w=S(W)-S(A)+C_\tau=S(W)-D_\leftarrow(\tau_{AW}),
\]
where $D_\leftarrow$ counts net shared random bits with messages from $W$ to Alice and is nonnegative. Indeed $E(\tau_{A:BR})\le C_\tau$, and merging $BR$ to Alice gives $C_\tau\ge\ED(\tau_{A:BR})\ge S(A)-S(W)$. Thus $0\le w\le S(W)$. With $H=R^0(M)=\max_E E(M)$ the saving beyond distillation is bounded by the width $w$,
\begin{equation}\label{eq:excess-env}
 0\le \gM(x)-\min\{H,\ED(x)\}
 \le H-\inf_E E(M)\le w .
\end{equation}
The first inequality is \eqref{eq:first}. For the second, choose a measure with $E(x)=\ED(x)$ in \eqref{eq:worth}. For the last, apply \eqref{eq:memorybounds} and use that taking positive parts cannot widen the interval. Appendix~\ref{sec:yield} shows that $w$ also bounds the extra cost of exponential accuracy.

\paragraph{When correcting costs as much as merging.}\leavevmode\phantomsection\label{sec:escape}
Merging preserves all correlations with $W$. Recovery can cost less because only the logical register must be restored.

\resultspace{11}
\begin{proposition}[Environmental correlations]\label{prop:corr}
Let $W$ purify $\tau_{RAB}$, obtained by encoding half a maximally entangled pair in a jointly reversible memory $M$ with shares $A,B$ and reference $R$. Put $X=BR$ and $s=S(AB)-S(A)$. For a bipartite state $z$ let $E_R^\infty(z)$ be the infimum of $D_{\rm rel}(z^{\otimes k}\Vert\sigma)/k$ over $k\ge1$ and separable $\sigma$, with $D_{\rm rel}(y\Vert z)=\Tr y(\log y-\log z)$. Define $b(z)$ by allowing any $\sigma$ with distillable entanglement $\ED(\sigma)=0$.
For every bipartite supply $x$ per cell the qubit rates for vanishing and exponentially vanishing block error satisfy
\begin{equation}\label{eq:mergebound}
 [s-E_R^\infty(\tau_{X:W})-b(x)]_+
 \ \le\ R^x(M)\ \le\ R_{\exp}^x(M)\ \le\ [s-\ED(x)]_+ .
\end{equation}
At any fixed rate below the left endpoint the probability of passing the whole test decays exponentially.
\end{proposition}
For a nondistillable supply $b(x)=0$, so the saving cannot exceed $E_R^\infty(\tau_{X:W})$. If $X$ and $W$ are separable and $b(x)=\ED(x)$, both rates equal $[s-\ED(x)]_+$. The condition on $x$ holds for every nondistillable or pure supply. Indeed, store a register with $L>\ED(x)$ entirely at Bob. Then $s=L$ and $W$ is trivial, so \eqref{eq:mergebound} forces $b(x)\ge\ED(x)$ for every $x$. Dephasing a pure $x$ in its Schmidt basis gives the reverse bound.

For the upper bound, state merging transfers $B$ to Alice with exponentially small error at any fixed slack~\cite{HOW}. To pay for it, choose positive integers $a,k$ with $a/k<\ED(x)$. By distillation $C(x^{\otimes k}\to\Phi^{\otimes a})=0$. By Theorem~\ref{th:meanmain} the readers can therefore obtain these pairs with exponentially small error at arbitrarily small extra rate. Use them for merging and pay any deficit, including a bounded remainder. Take $a/k$ up to $\ED(x)$ and the slack to zero. If $\ED(x)=0$, merge directly.

For the converse place $R$ at Bob without giving the decoder access to it. Reserve $T$ Bell pairs to teleport the $T$ paid qubits. Compare blocks of $\tau_{A:X}$ with a separable state and blocks of $x$ with one fixed nondistillable state. Use a common multiple of the block lengths and compare the bounded remainder with maximally mixed states. Apart from the $T$ paid pairs, the comparison input consists of separable factors and copies of a single nondistillable state. Appendix~\ref{sec:seed} therefore bounds the output overlap with a pair of rank $d^n$ by $2^T/d^n$, without assuming closure under products of different nondistillable states.

To compare the two success probabilities we use the strong converse to quantum Stein's lemma~\cite{ON}. For the test effect $0\le A\le I$ write $a(y)=\Tr Ay$. Choose product eigenbases $(p_i,\ket i)$ and $(q_j,\ket{j'})$ for the true and comparison inputs $y,z$. Under the law $p_i|\langle i|j'\rangle|^2$~\cite{NS}, the mean of $\log(p_i/q_j)$ is $D=D_{\rm rel}(y\Vert z)$. Choose comparators of finite divergence. The log ratio adds over independent fixed blocks. By Hoeffding's inequality the probability $\eta_n$ of exceeding $D+n\delta$ is exponentially small for fixed $\delta>0$. Splitting there gives
\[
 a(y)=\sum_{ij} p_i\langle i|j'\rangle\langle j'|A|i\rangle
 \le\sqrt{\eta_n}+\sqrt{2^{D+n\delta}a(z)} .
\]
Indeed Cauchy--Schwarz on the exceptional part uses $\Tr yA^2\le1$. On the rest use $p_i\le 2^{D+n\delta}q_j$ in the second squared factor and $A^2\le A$. Choosing the two comparators within $\delta$ per cell of their infima gives $D/n\le E_R^\infty(\tau_{A:X})+b(x)+2\delta+o(1)$. Thus success decays exponentially at every fixed rate below $L-E_R^\infty(\tau_{A:X})-b(x)$.

To express this threshold through the discarded system we use an identity known for separable complements~\cite{CDF,Coles}. In general it follows from Gu, Wang and Qiu~\cite[Eq.~(S295)]{Gu} and reads
\begin{equation}\label{eq:balance}
 S(W)+E_R^\infty(\tau_{A:X})=S(A)+E_R^\infty(\tau_{X:W}).
\end{equation}
We give the argument using exact eigenspaces. Compare the pure state $\psi_{AXW}$ with a fully separable state $\Omega$. Since $\Omega\le\Omega_{AX}\otimes I_W$, the divergence is at least $S(W)+D_{\rm rel}(\tau_{AX}\Vert\Omega_{AX})$. We prove equality for the regularized minimum with $E_R^\infty$ in place of the divergence. Interchanging $A$ and $W$ then proves \eqref{eq:balance}.

Choose a full-rank separable comparator $\sigma=\sum_i q_i\proj{v_i}$ on $AX$, with unit product vectors $v_i$. Split $\ket\psi$ by the distinct eigenvalues $\lambda$ of $\sigma$ on $AX$. Write $\ket{u_\lambda}$ for each normalized nonzero component. Put
\[
  \ket{w_i}=\lambda^{-1}(\bra{v_i}\otimes I_W)\ket{u_\lambda},
  \qquad
  \sum_i q_i\ket{v_i}\ket{w_i}=\ket{u_\lambda},
  \qquad \sum_i q_i\|w_i\|^2=1/\lambda .
\]
Thus $\lambda\sum_i q_i\proj{v_i}\otimes\proj{w_i}$ is a fully separable state dominating $\lambda\proj{u_\lambda}$ by Cauchy--Schwarz. Average these states over the $J$ occupied eigenvalues. Calling the average $\Omega$, we use orthogonality of the $u_\lambda$ and operator monotonicity of the logarithm to get
\[
  D_{\rm rel}(\psi\Vert\Omega)\le\log J-\Tr\tau_{AX}\log\sigma
       =\log J+S(W)+D_{\rm rel}(\tau_{AX}\Vert\sigma).
\]
One may add a positive multiple of the identity before taking logarithms and then let it tend to zero. Use this argument on repetitions of any fixed block comparator. Its tensor powers have only polynomially many distinct eigenvalues, so $\log J$ costs zero per copy in the limit. Taking the infimum over blocks proves the claim, since mixing in an arbitrarily small amount of white noise permits full rank. By \eqref{eq:balance} and $S(AB)=L+S(W)$ we have $L-E_R^\infty(\tau_{A:X})-b(x)=s-E_R^\infty(\tau_{X:W})-b(x)$. This proves \eqref{eq:mergebound}.

To vary the encoding at fixed unaided rate we must account for the pairs one recovery can supply to another.

\subsection{Counting the pairs returned by a decoder}\label{sec:range}

On $n$ cells let the laboratories start with $k_n$ paid Bell pairs, use only LOCC and return $b_n$ pairs. Both counts are fixed in advance and are $O(n)$. We require vanishing trace distance from the product of the ideal recovered block, including its references, and the $b_n$ Bell pairs. With one independent copy of $x$ per cell define the net cost
\[
 K^x(M)=\inf\limsup_{n\to\infty}\frac{k_n-b_n}{n}.
\]
Write $K^0(M)$ when no state is supplied. Teleporting Bob's share gives a finite upper bound. The encoded tests and supplies themselves can be prepared across the laboratories for at most $cn$ pairs for some fixed $c$. Each pure branch then has Schmidt rank at most $2^{k_n+cn}$, so its overlap with $b_n$ returned pairs is at most $2^{k_n+cn-b_n}$, even after discarding all other systems. Since the overlap must approach one, $b_n-k_n\le cn+o(n)$.

The pairs returned on one block can pay for recovery on the next. The qubit rate is the positive part of the net cost,
\begin{equation}\label{eq:range-recycle}
 R^x(M)=[K^x(M)]_+ .
\end{equation}
Taking $b_n=0$ gives $[K^x(M)]_+\le R^x(M)$, since one transmitted qubit and one Bell pair can replace each other. In reverse, $j$ successive blocks need only
\[
 k_n+(j-1)[k_n-b_n]_+
\]
paid pairs. These counts are fixed in advance. If one block has trace error $\delta_n$, replacing each return in turn by the ideal one bounds the joint error by $j\delta_n$. For $N$ cells we take $n=\lfloor N/j\rfloor$. Since for each fixed $j$ the error eventually falls below $1/j^2$, we can increase $j$ in stages with $n\to\infty$ and $j\delta_n\to0$. Bob sends his share of the fewer than $j$ remaining cells directly. The initial payment costs $O(1/j)$ per cell, proving \eqref{eq:range-recycle}.

When both input and output are trivial the task is empty and its net cost is $-\ED(x)$. Direct distillation approaches this limit. Conversely, any $0<y<\liminf_n(b_n-k_n)/n$ is a net yield covered by Appendix~\ref{sec:seed}, which permits padding $k_n$ with unused pairs.

In the recovery experiment we may distil $x$ and add the proceeds to the pairs returned by an unaided decoder. We can also start without assistance, prepare $x$ and run the assisted decoder. These two protocols bound the reduction $V_M(x)=K^0(M)-K^x(M)$ in net cost,
\begin{equation}\label{eq:net-value}
 \ED(x)\le V_M(x)\le\EC(x),\qquad
 \gM(x)=\min\{R^0(M),V_M(x)\},
\end{equation}
where substituting \eqref{eq:range-recycle} into the saving \eqref{eq:saving} gives the equality. If $K^0(M)\le0$, both rates vanish. Otherwise the saving stops growing once $V_M(x)$ reaches $K^0(M)$.

\subsection{What the reference yields}\label{sec:yield}

With Bob holding $R$ the laboratories can prepare the encoded test at rate $C_\tau$. Running the assisted decoder without touching $R$ gives, besides its explicit returns, $L$ Bell pairs per cell from Alice's output and $R$.

To obtain whole Bell pairs, we set $D=d^n$ and $J=2^{\lfloor nL\rfloor}$ and arrange the $D$ Schmidt labels on a circle. For each of the $D$ starting points let $\Pi_j$ project onto the next $J$ consecutive labels. Each label occurs $J$ times, and Alice can measure her recovered register with operators $\Pi_j/\sqrt J$. Whatever the outcome, the ideal pair is maximally entangled on the selected interval. Alice announces $j$ and both sides relabel, obtaining $\lfloor nL\rfloor$ Bell pairs. Trace distance cannot increase in this step.

This gives the empty task a net cost of at most $C_\tau+K^x(M)-L$, so the net yield $L-C_\tau-K^x(M)$ cannot exceed $\ED(x)$. In the other direction, without assistance Bob can merge $B$ into Alice's laboratory while preserving $RW$, after which she applies the joint inverse. Counting the pairs returned by state merging~\cite{HOW} when the conditional entropy is negative, we obtain the two bounds
\[
 K^x(M)\ge L-C_\tau-\ED(x),\qquad K^0(M)\le S(AB)-S(A).
\]
Since $S(AB)=L+S(W)$ and $S(A)-C_\tau=D_\leftarrow(\tau_{AW})$ by \eqref{eq:kw}, we obtain
\begin{equation}\label{eq:env}
 0\le V_M(x)-\ED(x)\le K^0(M)-L+C_\tau
 \le S(W)-D_{\leftarrow}(\tau_{AW}).
\end{equation}
The same width $w$ occurs in \eqref{eq:excess-env} and \eqref{eq:env}. The latter bounds the extra saving even before we cap it at $R^0(M)$ in \eqref{eq:net-value}.

\paragraph{When a second memory has a fixed cost.}
Correct a second memory $U$ alongside $M$ with one supply $x$ per joint cell. Subscripts $U$ refer to its encoded test. With $s_U=S(A_UB_U)-S(A_U)$ the extra cost satisfies
\begin{equation}\label{eq:iso-add}
 L_U-C_{\tau_U}\ \le\ K^x(M\otimes U)-K^x(M)\ \le\ s_U .
\end{equation}
For the upper bound merge $B_U$ separately, keeping any pairs gained. Conversely, given actual cells of $M$, prepare the tests for $U$ at cost $C_{\tau_U}$ with Bob holding their references and run the joint decoder. The $\lfloor n L_U\rfloor$ Bell pairs obtained from those references are jointly correct with the recovered registers of $M$ and all explicit returns. Subtracting these pairs from the preparation cost gives the lower bound.

This interval has width $w_U=S(W_U)-D_\leftarrow(\tau_{A_UW_U})$. If it vanishes, $U$ adds exactly $s_U$ to the net cost of every memory. In this case take $M$ trivial, so $K^x(M)=-\ED(x)$. Equations~\eqref{eq:range-recycle} and \eqref{eq:mergebound} give
\begin{equation}\label{eq:isometric}
 R^x(U)=R_{\exp}^x(U)=[s_U-\ED(x)]_+ .
\end{equation}
For an isometry the width vanishes, as $s_U=L_U-S(A_U)$ and $C_{\tau_U}=S(A_U)$ by pure-state dilution~\cite{Pure}.

More generally, suppose $U$ chooses isometry $j$ with probability $p_j$ independent of the input, and the readers can learn $j$ by LOCC without changing the branch. Copying the label to both laboratories costs nothing and discarding the copies restores $U$. Hence the flagged memory $U^{\rm fl}$ has the same net costs and rates, and the flag entropies cancel in $s_{U^{\rm fl}}=L_U-\sum_jp_j S(A_U)_j$. Sampling the labels and preparing the conditional pure tests gives $C_{\tau_{U^{\rm fl}}}\le\sum_jp_j S(A_U)_j$ by dilution on typical counts, with an arbitrarily small allowance and abort on atypical counts. Thus $U^{\rm fl}$ has zero width and both rates for $U$ equal $[s_{U^{\rm fl}}-\ED(x)]_+$. Over all such encodings the largest saving on replacing $x$ by $y$ is exactly $[\ED(y)-\ED(x)]_+$. Store a large register at Bob for a positive difference and leave it at Alice otherwise.

\paragraph{A one-copy criterion for zero width.}
Combining the lower bound on $K^x$ with \eqref{eq:range-recycle} and \eqref{eq:mergebound} gives
\[
 [L-C_\tau-\ED(x)]_+\le R^x(M)\le R_{\exp}^x(M)\le[s-\ED(x)]_+ .
\]
Taking positive parts shows that exponential accuracy raises the rate by at most $w$. For nondistillable $x$, \eqref{eq:mergebound} bounds both the increase and the saving by $E_R^\infty(\tau_{X:W})$. By \eqref{eq:balance} and $E_R^\infty(\tau_{A:X})\le C_\tau$, the upper bound $E_R^\infty(\tau_{X:W})$ is at most $w$. It vanishes exactly for separable $\tau_{X:W}$~\cite{PianiRE}.

The width $w$ is the regularized discord of $XW$ for measurements on $W$~\cite{CDF}. See Wu~\cite{WuDiscord} for related additivity results. If $w=0$, then $C_\tau=S(A)-S(W)\le\ED(\tau_{A:X})$ and the test is reversible. Dong et al.~\cite[Theorem~1]{DongRev} show that entanglement cost equals entanglement of formation for reversible states. The following one-copy test for $w=0$ has a direct proof.

\resultspace{11}
\begin{proposition}[Zero width]\label{prop:discord}
For the encoded Bell test $\tau_{RAB}$ purified by $W$, put $X=BR$ and $w=S(W)-S(A)+\EC(\tau_{A:X})$. Let any informationally complete measurement on $X$ give outcome $Z$ and ensemble $\mathcal B$ on $W$.
Let $\chi(\mathcal B)=I(Z:W)$ be the Holevo information and $I_{\rm acc}(\mathcal B)$ the supremum of $I(Z:Y)$ over measurements of $W$ with outcome $Y$. Then
\[
 w\ \ge\ \chi(\mathcal B)-I_{\rm acc}(\mathcal B),\qquad
 w=0\quad\Longleftrightarrow\quad
 \text{the states in $\mathcal B$ commute}.
\]
\end{proposition}

To prove the bound, measure $W^n$ to realize an optimal pure ensemble of $(AX)^n$~\cite{HJW}, writing $Y$ for the result. The mean entropy on $X^n$ in this ensemble is the entanglement of formation. Purity of $\psi_{AXW}$ then gives
\[
 n[S(W)-S(A)]+\EF(\tau_{A:X}^{\otimes n})
 = I(X^n:W^n)-I(X^n:Y)
 \ge n\chi-I(Z^n:Y).
\]
For the inequality, represent the measurement by an isometry to $Y$ and an apparatus $D$. The difference of mutual informations becomes $I(X^n:D|Y)$, which cannot increase when we measure $X^n$. The chain rule gives $I(Z^n:Y)\le n I_{\rm acc}$. In each term condition on the earlier letters and average the later ones. The states at all these sites are then fixed ancillas, and the joint measurement induces an ordinary measurement on the remaining letter. Dividing by $n$ and taking the limit proves the bound.

The supremum $I_{\rm acc}$ is attained by compactness. Indeed we can refine the effects to rank one and use Carath\'eodory's theorem to preserve their sum and the information in a bounded number of outcomes. If $w=0$, equality in the Holevo bound~\cite{HolevoBound,Ruskai} forces the conditional states to commute. Conversely, suppose the states commute. In their common basis every off-diagonal block of $\tau_{XW}$ has zero pairing with every effect of the chosen measurement on $X$, hence vanishes by informational completeness. Thus $\tau_{XW}=\sum_i p_i\tau_X^i\otimes\proj i_W$. Purify each $\tau_X^i$ on a separate orthogonal sector of $A$. The coherent sum of these purifications with labels $\ket i_W$ and amplitudes $\sqrt{p_i}$ agrees with the original purification up to an isometry on Alice's support. These orthogonal sectors give
\[
 C_\tau\le \sum_i p_i S(\tau_X^i)=S(A)-S(W),
\]
so $w=0$. Since $RW$ is a product, each $\tau_R^i=\pi_R$. Each conditional pure vector is therefore the Choi vector of an isometry, and Alice can read its label without disturbing it. This characterizes zero width for the original test. A label available only to Bob can still give equality of the rates by the argument with flags.

\paragraph{A separate state in each branch.}
Return to the encoding $U$ above, whose label $j$ the readers can learn by LOCC without changing the branch. Suppose branch $j$ also supplies a bipartite state $\nu_j$ on separate registers, independent of the data given $j$. Denote this memory by $U'$ and set
\[
 y=\sum_j p_j\proj{jj}\otimes\nu_j,\qquad
 h=L_U-\sum_j p_j S(A_U)_j ,
\]
where the entropy concerns only the pure encoded test in branch $j$. For any first memory $M$,
\[
 K^x(M\otimes U')=K^{x\otimes y}(M)+h,\qquad
 R^x(U')=R_{\exp}^x(U')=[h-\ED(x\otimes y)]_+ .
\]
Starting with $y$ we can prepare the conditional pure tests at the same average cost as before, retaining every $\nu_j$. Running the joint decoder gives the lower bound as in \eqref{eq:iso-add}.

Conversely, copy the flags and use $x$ and the flagged auxiliary shares to decode $M$ first. Their joint marginal is exactly the required independent supply across cells. This operation leaves the marginal of the data, their references and the untouched flags unchanged. To bound correlations with the output, let $P$ project onto the ideal pure state of the recovered test and returned pairs. Write $D$ for the untouched data, references and flags, and $\rho$ for their joint state with the output. If $\Tr(P\rho)=1-\delta$, then $P\rho P=P\otimes\sigma_D$ with $0\le\sigma_D\le\rho_D$ and $\Tr\sigma_D=1-\delta$. Thus \eqref{eq:gentle} gives $\|\rho-P\otimes\rho_D\|_1\le 2\sqrt\delta+\delta$. We can now merge the flagged data at net cost $h$. This proves the first equality. With trivial $M$ the first step is distillation. Using the exponential version from the proof of \eqref{eq:mergebound} and merging the flagged data at fixed slack preserves exponential accuracy, since taking a square root preserves exponential decay.

Thus a nondistillable $x$ can help here only by increasing the distillable entanglement of $y$. If both have positive partial transpose, so does their product and there is no saving.

\subsection{Keeping the unaided rate fixed}\label{sec:path}

For any memory $M$ we can set the unaided rate to $H\ge0$ while keeping the reduction $V_M(x)$ in net cost for every $x$. We store an additional register of dimension $d_U$ at Bob and include a pure pair of entropy $s$ in the encoding. The resulting isometry $U$ has $S(A_U)=s$, so by \eqref{eq:iso-add} it adds $\log d_U-s$ to every net cost. Taking $d_U$ sufficiently large allows us to set $s=K^0(M)+\log d_U-H\ge0$. Equations~\eqref{eq:range-recycle} and~\eqref{eq:net-value} give
\begin{equation}\label{eq:set-rate}
 R^0(M\otimes U)=H,\qquad
 g_{M\otimes U}(x)=\min\{H,V_M(x)\}\quad\text{for every }x .
\end{equation}

For each $H$ Theorem~\ref{thm:measure} gives a measure that is at least $\min\{H,V_M(x)\}$ for every $x$. Letting $H$ increase and using compactness gives one measure at least as large as $V_M(x)$ for every $x$.

\paragraph{Varying the saving.}
Fix $x$ and $\epsilon>0$. For $H<\EC(x)$ choose $M$ saving $H$ at unaided rate $H$ by Corollary~\ref{thm:save}. For $H\ge\EC(x)$ use the same corollary to choose $M$ saving at least $\EC(x)-\epsilon$ at some unaided rate. The encoder of $P_t$ uses $M$ with probability $t$ and otherwise leaves the register at Alice. It makes this choice independently in each cell and announces it.

We can simulate $P_{t'}$ from $P_t$ by coupling the two choices to disagree with probability $|t-t'|$. The readers draw the other choice conditionally on the one they observe. When the choices differ, they send Bob's share of $M$ once, either to Alice to undo $M$ or to Bob after Alice applies it. If this share takes $B$ qubits, the readers reserve $B\lfloor n|t-t'|+n^{2/3}\rfloor$ pairs for teleportation. On shortage they abort with outputs of the prescribed dimensions. The abort probability vanishes. Simulating each encoding from the other at this same cost gives
\[
 |K^x(P_t)-K^x(P_{t'})|\le B|t-t'|
\]
and likewise for $K^0$. Since $K^0(P_t)$ is continuous on $[0,1]$, one $d_U$ suffices for all $t$ in \eqref{eq:set-rate}. The required entropies are bounded, so the pairs also fit in fixed dimensions.

On this fixed register the saving $\min\{H,V_{P_t}(x)\}$ is continuous. At $t=0$ Alice can simulate the tests locally, so the empty task gives $V_{P_0}(x)=\ED(x)$. The saving starts at $\min\{H,\ED(x)\}$. At $t=1$ it is at least $\min\{H,\gM(x)\}$ by \eqref{eq:net-value}. It therefore reaches $H$ if $H<\EC(x)$ and comes within $\epsilon$ of $\EC(x)$ otherwise. As $\epsilon$ is arbitrary, every interior value in \eqref{eq:first} is attained. If $H\le\ED(x)$ both endpoints equal $H$, including at $H=0$.

\paragraph{An explicit lower endpoint.}
On any register of dimension $d$ with $\log d\ge H$, an isometry attaining the lower endpoint is
\begin{equation}\label{eq:path-iso}
 U\ket i=\bigl(\sqrt{1-u}\ket0+\sqrt u\ket i\bigr)_A\ket i_B,
 \qquad 1\le i\le d .
\end{equation}
Here $\ket0$ is orthogonal to the other labels. Bob's labels in \eqref{eq:path-iso} make the images orthogonal. Alice's test marginal has the spectrum of the Gram matrix of her vectors divided by $d$, up to zeros. Its eigenvalues $1-u+u/d$ and $u/d$ with multiplicities $1$ and $d-1$ let us choose the entropy $\log d-H$ by varying $u$ from zero to one. Equation~\eqref{eq:isometric} then gives the lower endpoint.

\subsection{Keeping every proper reduced channel fixed}\label{sec:same-marginals}

We include the announced choice in the shares, pad the outputs of the calibrated family to common dimensions and apply the local randomization of Appendix~\ref{sec:hide}. With the local classical labels included in the enlarged shares, the savings in \eqref{eq:first} can vary over the same interval to arbitrary accuracy while the unaided rate and all proper reduced channels stay fixed.\label{end:G}
\section{Partial recovery}\label{sec:order}

\resultspace{12}
To prove \eqref{eq:ordinaryprice} and Lemma~\ref{lem:record} for $0<u<1$, consider first a single trial.
\begin{proposition}[Single-trial conversion]\label{prop:single}
For a jointly reversible memory $M$, let $f_M(x)$ be the supremum entanglement fidelity for recovering one cell by LOCC with one copy of $x$. For states $x,y$ on the same laboratories,
\begin{equation}\label{eq:order}
       x\xrightarrow{\rm LOCC}y\quad\Longleftrightarrow\quad
          f_M(x)\ge f_M(y)\quad\text{for every }M,
\end{equation}
where the arrow denotes conversion to arbitrary accuracy in trace norm.
\end{proposition}
If $y$ lies outside the closure of the LOCC outputs from $x$, some effect has strictly greater expectation on $y$ than on this convex set. We turn that effect into states and ask the readers to identify a random rotation. The local pairs of Fig.~\ref{fig:reverse} turn their answers back into a state preparation. Orthogonal records of the rotations allow exact joint recovery while contributing arbitrarily little to the local score.

For $0<u<1$ we group several sites into each question and reveal some answers to place the two mean scores on opposite sides of $u$. Repetition then controls the fraction correct. At $u=1$ even a single error per block defeats this argument (Appendix~\ref{sec:fullproof}).

\subsection{Single-trial conversion and recovery}\label{sec:question}

For a supply $x$, possibly including paid pairs, define the optimal conversion fidelity and expectation of an observable $O$ on the target space by
\[
 c_y(x)=\sup_{\Lambda\in{\rm LOCC}}F(\Lambda(x),y),\qquad
 v_x(O)=\sup_{\Lambda\in{\rm LOCC}}\Tr(O\Lambda(x)).
\]
Buscemi~\cite{Buscemi} compared states by semiquantum games with shared randomness. Comparison by positive effects follows on equal spaces from Ref.~\cite[Corollary~11]{TR} applied to the closure of LOCC, and for bipartite states from Jen\v{c}ov\'a's channel comparison with trivial inputs~\cite[Theorem~7]{Jencova}. We realize $v_x(O)$ by discrimination. The same scores give the conversion fidelity in \eqref{eq:exactconversion} and the largest fidelity ratio in \eqref{eq:factor}. Take the target dimension $D\ge2$, since a one-dimensional target is free.

For nonzero $O\ge0$, let $U_h$ run over the $D^2$ products of local Weyl operators. The readers must guess a uniform $h$ from the following state, which we call the question,
\[
          \theta_h(O)=(U_h O U_h^\dagger)^\T/\Tr O .
\]
The optimal success probability is $v_x(O)/(D\Tr O)$. To approach it, the readers prepare $\sigma=\Lambda(x)$ and measure $\sigma\otimes\theta_h(O)$ in the basis $(U_g^\dagger\otimes I)\ket{\Phi_D}$. These local Bell measurements give $g=h$ with probability $\Tr(O\sigma)/(D\Tr O)$.

Conversely, let $E_h$ be the guessing effects after inserting $x$. When halves of local pairs replace the question, \eqref{eq:steer} leaves $E_h^\T/D$ on the retained halves on answer $h$. Applying $U_h^\dagger$ and averaging prepares $\sigma=\sum_h U_h^\dagger E_h^\T U_h/D$. The original success probability is exactly $\Tr(O\sigma)/(D\Tr O)$, which is at most the stated value.

To make the questions fully separable, we can replace $O$ by
\[
                 W=O+cI,\qquad c=D\Tr O .
\]
Expand $O=\sum_j t_j A_j$ in products of local Hermitian Hilbert--Schmidt orthonormal bases. Each $I\pm A_j$ is positive and diagonal in a product basis since $\|A_j\|_\infty\le1$. As $\sum_j|t_j|\le D\sqrt{\Tr O^2}\le c$, these operators and $I$ generate $W$ by nonnegative combination. The shift adds $c$ to every $v_x(O)$.

\subsection{Orthogonal records for exact joint recovery}\label{sec:orthogonal}

The questions can overlap. We append an orthogonal record of $h$ and bound its contribution even when the readers measure it jointly with the question and their entire supply.

Alice and one other laboratory share the two-qutrit records of Ha and Kim~\cite[Example 1, Eqs.~(62)--(67)]{HK}. In the diagonal subspace let $\Phi$ project onto the maximally entangled vector and $R$ onto its orthogonal complement. In the off-diagonal subspace let $S,A$ project onto the symmetric and antisymmetric parts. The four ranks are $1,2,3,3$, respectively. With $\Gamma$ denoting partial transpose at Alice, we use
\[
 \chi_0=\Phi/3+2S/9,\quad \chi_1=R/4+A/6,\qquad
 J_0=\Phi/6-5R/48+S/72,\quad J_0^\Gamma=-R/48+7S/72-A/12 .
\]
The state $\chi_0$ is the uniform average of $\proj{v}\otimes\proj{v}$ for $v=(1,\pm1,\pm1)/\sqrt3$. Similarly, $\chi_1$ averages $\proj{u_+}\otimes\proj{u_-}$ and its swap over the three unordered pairs $i,j$, where $u_\pm=(\ket i\pm\ket j)/\sqrt2$. These decompositions show that both records are separable. For $\pi=(\chi_0+\chi_1)/2$, the coefficients above give
\[
 \Delta_q=(\chi_0-\chi_1)/2=J_0+J_0^\Gamma,\qquad
 \|J_0\|_1=5/12,\quad \|J_0^\Gamma\|_1=7/12 .
\]

Encode each $h$ by a distinct $\ell$-bit string, $\ell=\lceil\log D^2\rceil$. For a full row rank binary $\ell\times N_q$ matrix $\mathsf C$, average $\bigotimes_j\chi_{s_j}$ uniformly over $\mathsf C s=h$. The resulting records $\tau_h$ are separable and mutually orthogonal because distinct labels use disjoint sets of strings. Fourier expansion gives
\[
 \tau_h=\pi^{\otimes N_q}+\sum_{a\ne0}(-1)^{a\cdot h}
       \bigotimes_{j=1}^{N_q} L_{(a\mathsf C)_j},\qquad (L_0,L_1)=(\pi,\Delta_q).
\]
Here $a$ runs over binary row vectors of length $\ell$.

For an LOCC effect $E$, both $2E-I$ and its partial transpose are contractions since $E$ and $I-E$ are PPT. Tensor a nonconstant Fourier term with a state $z$ and expand each $\Delta_q=J_0+J_0^\Gamma$. The absolute expectation of $2E-I$ on each word is bounded by the geometric mean of its trace norms before and after partial transpose. Since $\pi$ is separable, its factors contribute one. Summing over the words gives
\[
   \sqrt{\|z^\Gamma\|_1}\, b^{|a\mathsf C|},\qquad b=2\sqrt{(5/12)(7/12)}<1,
\]
where $|a\mathsf C|$ is the Hamming weight. The unexpanded term has trace zero, so the bound for $E$ is half as large. If the matrix entries are independent fair bits, each nonzero $a$ gives a uniform word $a\mathsf C$. Averaging over the matrix thus yields a choice with
\[
 \sum_{a\ne0} b^{|a\mathsf C|}\le (2^\ell-1)((1+b)/2)^{N_q}=:\epsilon_{N_q} .
\]
For $\epsilon_{N_q}<1$ the matrix necessarily has full row rank, since a nonzero left null vector would contribute one.

Take $z=x\otimes\theta_h(W)$. Since the question is separable, replacing $\tau_h$ by $\pi^{\otimes N_q}$ changes the success probability by at most $\epsilon_{N_q}\sqrt{\|x^\Gamma\|_1}/2$. The replacement is free and the readers may ignore the record, so the optimum approaches $v_x(W)/(D\Tr W)$ from above.

The memory $M_{O,N_q}$ applies a uniform Weyl error $h$ to a register of dimension $D$ at Alice and supplies $\theta_h(W)\otimes\tau_h$. A joint inverse reads $\tau_h$ and undoes the error. The encoder at Alice can prepare the separable records by LOCC and discard its private data.

\paragraph{The view from fewer laboratories.}\leavevmode\phantomsection\label{sec:hide}
We mask $r$ shares by a variant of hybrid secret sharing~\cite{FG}. For bipartite masking see Ref.~\cite{LieJeong}. Write $U_g$ for the product of shifts and phases $X_i^{a_i}Z_i^{b_i}$ indexed by $g\in\mathsf G=\prod_i\mathbb Z_{d_i}^2$, where $d_i$ are the share dimensions. Uniform phases remove the off-diagonal entries and uniform shifts equalize the diagonal, leaving a maximally mixed state independent of any reference.

The encoder draws independent uniform $g_1,\ldots,g_r\in\mathsf G$, applies $U_{g_1+\cdots+g_r}$ and appends $g_i$ to share $i$. Given any proper subset of the labels the sum remains uniform, so the corresponding shares, labels included, are maximally mixed. All laboratories together can exchange the labels and undo the mask. Since the readers can both apply and undo the mask by LOCC, either experiment simulates the other at the same fidelity and cost.

Masking the record shares of $M_{O,N_q}$ this way makes every proper subset maximally mixed independently of $h$. If it includes Alice, the uniform Weyl error also depolarizes her input. The full records remain separable and orthogonal. Since the local pairs in Theorem~\ref{thm:law} identify optimal guessing probability with recovery fidelity,
\begin{equation}\label{eq:finish}
 v_x(O)=\inf_{N_q}\big[D\Tr(W)f_{M_{O,N_q}}(x)-c\big],
\end{equation}
where $v_x(W)=v_x(O)+c$ and the infimum ranges over the preceding choices with $\epsilon_{N_q}<1$. For $O\le I$ it suffices to use $N_q=\mathcal O(\log D+\log d_x+\log(1/\epsilon))$ qutrit pairs for additive error $\epsilon$ in \eqref{eq:finish}. This estimate follows from $D\Tr W\le D^2(1+D^2)$ and $\|x^\Gamma\|_1\le d_x$, the smaller dimension of $x$ across the cut separating Alice from all other laboratories. The Schmidt decomposition on pure states and convexity give the latter bound.

\subsection{Determining the error of conversion}\label{sec:accuracy}
\paragraph{Proof of Proposition~\ref{prop:single}.}
The closure $\mathcal C_x$ of LOCC outputs on the target space is compact in finite dimensions and convex by shared randomness. Minimax applied to the variational formula for trace distance gives
\[
  d(x\to y):=\min_{\sigma\in\mathcal C_x}\tfrac12\|\sigma-y\|_1
   =\sup_{0<O\le I}\{\Tr(Oy)-v_x(O)\}.
\]
Strictly positive effects suffice by approximation. If $f_M(x)\ge f_M(y)$ for every memory, \eqref{eq:finish} gives $v_x(O)\ge v_y(O)\ge\Tr(Oy)$ and thus $d(x\to y)=0$. Conversely preparing $y$ to arbitrary accuracy before decoding loses at most the trace distance in Bell test probability. This proves \eqref{eq:order}.

\resultspace{10}
\begin{proposition}[Conversion fidelity]\label{prop:convfid}
Let $c_y(x)$ be the supremum squared fidelity for converting $x$ to $y$ by LOCC on the same laboratories. For $O>0$ on the $D$-dimensional target, $D\ge2$, put $c=D\Tr O$ and $W=O+cI$. The memory $M_{O,N_q}$ applies a uniform Weyl error $h$ at Alice and supplies $\theta_h(W)=(U_h W U_h^\dagger)^\T/\Tr W$ and $N_q$ qutrit pairs recording $h$ as in Appendix~\ref{sec:orthogonal}. With $f_M(x)$ the supremum one-cell LOCC recovery fidelity using one copy of $x$ and $N_q$ restricted to $\epsilon_{N_q}<1$,
\begin{equation}\label{eq:exactconversion}
 c_y(x)=\inf_{O>0,\,N_q}
 \Tr(yO^{-1})\big[D\Tr(W)f_{M_{O,N_q}}(x)-c\big].
\end{equation}
\end{proposition}
Cauchy--Schwarz gives $F(\sigma,y)\le\Tr(\sigma O)\Tr(yO^{-1})$. For faithful states choose $O>0$ with $O\sigma O=y$ for equality. Regularization gives the infimum in the singular case. Rescale to impose the convex constraint $\Tr(yO^{-1})\le1$ and minimize $\Tr(\sigma O)$. Minimax allows us to maximize first over $\sigma\in\mathcal C_x$. Now use \eqref{eq:finish}.

\paragraph{A single memory for a target.}\leavevmode\phantomsection\label{sec:support}
Let $P$ project onto the support of $y$. For a memory with $f_M(y)=1$, the best probability of passing the support test lies between the two fidelities,
\begin{equation}\label{eq:suppchain}
             c_y(x)\le v_x(P)\le f_M(x).
\end{equation}
Testing $P$ gives the first inequality. Take decoder success effects $E_j$ with $\Tr(E_j y)\to1$. A convergent subsequence has limit $E$ with $(I-E)P=0$, hence $E\ge P$. Preceding these decoders by any LOCC preparation $\Lambda$ gives $f_M(x)\ge\Tr[E\Lambda(x)]\ge\Tr[P\Lambda(x)]$ in the limit. Taking the supremum over $\Lambda$ gives the second inequality.

The first inequality in \eqref{eq:suppchain} is tight for all $x$ precisely when every state supported on $P$ can be converted arbitrarily closely to $y$. Necessity follows by taking that state as $x$. Conversely, for any available $\rho$ with $q=\Tr(P\rho)>0$, projection of a purification gives $F(\rho,P\rho P/q)\ge q$. Apply the conversion for $P\rho P/q$ directly to $\rho$ and use monotonicity and continuity of fidelity. The coin has this property even on blocks (Appendix~\ref{sec:prepare-records}).

If $y\ge t\sigma$ with $t>0$ and $\sigma$ separable, positivity of the failure effect gives $1-f_M(y)\ge t[1-f_M(\sigma)]$. Thus the uniform error in approximating $c_y$ by one $f_M$ is at least $t[1-c_y(\sigma)]/(1+t)$.

\subsection{The largest factor by which a state can help}\label{sec:factor}

\resultspace{9}
\begin{proposition}[Relative advantage]\label{prop:ratio}
For any two supplies $x,y$ on the same laboratories, let $\mathcal C_x$ be the closure of LOCC outputs from $x$ on the target space of $y$. Let $a(x,y)$ be the least $a$ for which $y\le a\sigma$ with $\sigma\in\mathcal C_x$. It exists since $\mathcal C_x$ is compact and contains the maximally mixed state.
With $f_M$ the supremum one-cell LOCC recovery fidelity for a jointly reversible memory $M$ and $v_x(O)=\sup_{\sigma\in\mathcal C_x}\Tr(O\sigma)$,
\begin{equation}\label{eq:factor}
              \sup_M\frac{f_M(y)}{f_M(x)}
                = a(x,y)
                = \sup_{O>0}\frac{\Tr(Oy)}{v_x(O)}.
\end{equation}
\end{proposition}
Positivity gives $f_M(y)\le a f_M(x)$ whenever $y\le a\sigma$ with $\sigma\in\mathcal C_x$. Returning a maximally mixed logical state makes the denominator positive. Testing $y\le a(x,y)\sigma$ against $O>0$ gives $\Tr(Oy)\le a(x,y)v_x(O)$. For $0<a<a(x,y)$ separate $y$ from the closed convex set $a\mathcal C_x-\{B:B\ge0\}$. The separating functional must be positive to be bounded above there. A small identity shift makes it definite, proving the second equality.

For the lower bound allow arbitrary records and use $\theta_h(O)$ without the shift. The hiding error still vanishes, gaining only the fixed factor $\sqrt{\|\theta_h(O)^\Gamma\|_1}$. The ratio tends to $v_y(O)/v_x(O)\ge\Tr(Oy)/v_x(O)$. For separable $x$, writing $a\sigma=y+(a-1)\tau$ identifies the optimum with one plus the generalized robustness, as in channel and subchannel discrimination~\cite{Bae,Takagi} and distributed state discrimination with local measurements~\cite{Lipka}.

\subsection{A fixed fraction of correct answers}\label{sec:price}

For $0<u<1$ we have $R_{u,\exp}^x=R_u^x=\bar R_u^x$. The mean rate is the least, since $\E Z_n\ge u\Pr(Z_n\ge u)$. Conversely, gathering a small positive fraction of cells for perfect recovery and using a sufficiently long finite block of the mean protocol on the others raises the mean strictly above $u$ at arbitrarily small extra rate. Independent repetitions give exponentially small failure by Hoeffding's inequality, and gathering the bounded remainder costs a vanishing rate. For the promised supplies in Lemma~\ref{lem:record} we need this margin without a single paid transmission.

\paragraph{Separating the allowed supplies.}
For the list in Lemma~\ref{lem:record} we write $x=z$ and set $r=G_x(\mathcal Y)-\epsilon$. If $r<0$ it suffices to leave the register at Alice. Otherwise we include Alice's label in the output space and take $\mathcal K$ to be the convex hull of
\[
  \proj{i}\otimes\sigma_i,\qquad \tfrac12\norm{\sigma_i-y_i}_1\le\rho_0 .
\]
The average error $a$ in \eqref{eq:flags} is at most $\rho_0$ for every member of $\mathcal K$, so its cost exceeds $r$. By \eqref{eq:meanprice} the compact convex sets $\mathcal K$ and $\mathcal A_r$ are disjoint. For a single exact target we can take $\mathcal K=\{y\}$ and any $0\le r<C(x\to y)$.

An observable $B$ on this $D$-dimensional output space therefore separates the allowed supplies from all the mean states the readers can prepare at rate $r$. Subtracting a multiple of the identity makes $B$ traceless and preserves the gap
\begin{equation}\label{eq:direction}
 h_+=\min_{\sigma\in\mathcal K}\Tr B\sigma,\qquad
 h_*=\max_{\sigma\in\mathcal A_r}\Tr B\sigma,\qquad
 \lambda=h_+-h_*>0 .
\end{equation}
Here $D\ge2$ because $B$ is traceless and nonzero, and $h_*\ge0$ because the readers can prepare the maximally mixed state.

\subsection{Groups of \texorpdfstring{$m$}{m} sites}\label{sec:threshold}

Revealing some answers lets the readers concentrate their supply on the remaining questions. We therefore ask about $m$ sites at once with probability $1/m$ per cell. For an integer $m\ge1$ put
\[
 B'=\frac1m\sum_{j=1}^m B_j,\qquad D'=D^m,\qquad N_e=(D')^2,
\]
where $B_j$ acts on site $j$ alone. In each cell the encoder applies one of $N_e$ equiprobable Weyl errors $h$ to a register of dimension $D'$ at Alice and supplies the orthogonal record $\tau_h$ of Appendix~\ref{sec:orthogonal}. An independent public flag specifies the additional information. With probability $1/m$ the readers receive a question in the state
\[
 \pi'_0+tQ_h,\qquad \pi'_0=I/D',\qquad Q_h=(U_hB'U_h^\dagger)^\T ,
\]
where the $U_h$ are the products of local Weyl operators of Appendix~\ref{sec:question}. With probability $v$ they receive $h$ itself, and with probability $1-1/m-v$ they receive no further information. We choose $0\le v\le1-1/m$ and a sufficiently small $t>0$ below.

Reading and recovery have the same optimal mean score. In the test with local pairs in Appendix~\ref{sec:prepare-records}, tracing out the other references removes their rotations, leaving the individual pass probability at each site. Conversely, every wrong Weyl correction gives an orthogonal test vector.

\paragraph{Reading with the promised supplies.}
The readers attach the known labels locally. For each question they use local Bell measurements against a group of supplies in state $\xi$, ignoring $\tau_h$. The probability of a right answer is
\begin{equation}\label{eq:benchmark}
     \frac1{N_e}+\frac{tD'}{N_e}\Tr(B'\xi)\ \ge\ \frac1{N_e}+\frac{tD'}{N_e} h_+ .
\end{equation}
The expectation averages the $m$ individual expectations even for unequal supplies. The readers use disjoint groups until supplies run out, report public answers and guess uniformly elsewhere. The binomial question count $N$ satisfies $\E N=n/m$ and $\E|mN-n|\le\sqrt{n(m-1)}$. Thus the expected fraction lacking supplies vanishes uniformly over allowed products, giving
\begin{equation}\label{eq:yscore}
 \liminf_n\E Z_n\ge b_0(v)+\frac{tD'}{mN_e}h_+,\qquad b_0(v)=v+\frac{1-v}{N_e}.
\end{equation}

\paragraph{A private choice of product states.}
To analyse a collective reader, choose a finite spanning family of product states $\theta_j$ with $\sum_jp_j\theta_j=\pi'_0$ and all $p_j>0$. Perturb each local maximally mixed state slightly in both directions along a basis of traceless Hermitian matrices, retaining the sole state on any one-dimensional factor. Products of these states with equal weights suffice. A fixed linear right inverse of the spanning map gives
\[
 Q_h=\sum_j p_j a_{hj}\theta_j,\qquad
 \sum_h a_{hj}=0,\qquad \sum_j p_j a_{hj}=0 .
\]
The cancellations follow from Weyl averaging and tracelessness, respectively. If $A\ge1$ bounds all $|a_{hj}|$ and $0<t<1/A$, the encoder can privately draw $j$ with probability $p_j$, prepare $\theta_j$ and choose $h$ with law $w_j(h)=(1+t a_{hj})/N_e$. The encoder discards the private record of $j$. This gives uniform $h$ and conditional state $\pi'_0+tQ_h$.

\subsection{The contribution of the orthogonal records}

Suppose a reader has $x^{\otimes n}$ and a budget of $\lfloor rn\rfloor$ transmissions. For the analysis alone, condition on the flags, the public answers and the private indices $j_i$ of all questions, collectively denoted by $\mathcal D$. The errors are then independent with laws $\nu_i$ given by $w_{j_i}$ on questions, point masses on public answers and the uniform distribution otherwise. For guesses $g_i$ let $P$ be the expected fraction right. The estimate we need, uniform in $n$ and the reader, is
\begin{equation}\label{eq:center}
 \left|P-\frac1n\sum_i\E \nu_i(g_i)\right|\le\delta_{N_q},\qquad
 \delta_{N_q}\to0\ \text{along the lengths chosen below} .
\end{equation}

For fixed $\mathcal D$, inserting all inputs except the orthogonal records leaves effects $M_g$ on those records for guesses $g=(g_1,\ldots,g_n)$. Let $F_a=\bigotimes_j L_{(a\mathsf C)_j}$ denote the Fourier terms of Appendix~\ref{sec:orthogonal}, including $F_0=\pi^{\otimes N_q}$. For a word of Fourier indices set $F=\bigotimes_i F_{a_i}$ and $d=\sum_i|a_i\mathsf C|$. We claim that
\begin{equation}\label{eq:signsum}
 \sum_g|\Tr(M_g F)|\le\min\{1,\sqrt\mu\, b^d\},\qquad
 \mu=(2^r\|x^\Gamma\|_1)^n .
\end{equation}
Completeness and $\|F\|_1=1$ give the first bound. For the second, combine the effects with signs attaining the absolute sum. Group all laboratories other than Alice together for this estimate only. At most $\lfloor rn\rfloor$ Bell pairs simulate every crossing of the cut in either direction. Before inserting the inputs, the signed sum $E$ and $E^\Gamma$ are contractions since the positive and negative groups are complementary LOCC effects. Inserting a state $z$ gives a contraction $M$ with $\Tr(M^\Gamma H)=\Tr[E^\Gamma(H\otimes z^\Gamma)]$ for every Hermitian $H$. Thus $\|M^\Gamma\|_\infty\le\|z^\Gamma\|_1\le\mu$ by trace norm duality. The conditional questions are product states, each paid pair contributes two and each copy of $x$ contributes $\|x^\Gamma\|_1$. Expanding each $\Delta_q=J_0+J_0^\Gamma$ and taking the geometric mean of the two bounds as in Appendix~\ref{sec:orthogonal} gives \eqref{eq:signsum}.

The reader can spend the whole budget on one guess. To incur $\sqrt\mu$ only once, we apply \eqref{eq:signsum} to a product. Let $X_i=\mathbf1[g_i=h_i]-\nu_i(g_i)$. For fixed $g_i$ and $0<s\le1/2$, the operator
\[
 \sum_h \nu_i(h)\big[1\pm s(\mathbf1[g_i=h]-\nu_i(g_i))\big]\tau_h
\]
is a convex combination for either sign since the bracket is nonnegative with mean one. Use the same sign at every site. The Fourier coefficients are
\[
 c_{i,a}(g)=\sum_h\nu_i(h)[1\pm s(\mathbf1[g=h]-\nu_i(g))](-1)^{a\cdot h},\qquad |c_{i,a}(g)|\le1.
\]
Thus $\E[\prod_i(1\pm sX_i)\mid\mathcal D]$ equals
$\sum_{a^n,g}\big(\prod_i c_{i,a_i}(g_i)\big)\Tr(M_g\bigotimes_i F_{a_i})$.
Sum over $g$ by \eqref{eq:signsum} once for each word $a^n$. For $0<\alpha\le1$,
\[
 \E\left[\prod_i(1\pm sX_i)\,\middle|\,\mathcal D\right]
 \le\sum_{a^n}\min\{1,\sqrt\mu\, b^d\}
 \le\mu^{\alpha/2}\left(1+\sum_{a\ne0} b^{\alpha|a\mathsf C|}\right)^n .
\]
The last inequality uses $\min\{1,z\}\le z^\alpha$ for $z\ge0$. Average over $\mathcal D$. Since $\ln(1+w)\ge w-w^2$ for $|w|\le1/2$, Jensen's inequality gives
\[
 \pm s\sum_i\E X_i-ns^2\le\E\ln\prod_i(1\pm sX_i)\le\ln\E\prod_i(1\pm sX_i).
\]
Using both signs and dividing by $ns$ gives
\[
 \frac1n\left|\sum_i\E X_i\right|
 \le s+\frac1s\left[
 \frac{\alpha}{2}\ln(2^r\|x^\Gamma\|_1)
 +\ln\left(1+\sum_{a\ne0} b^{\alpha|a\mathsf C|}\right)\right].
\]
Here we need only full row rank and the Fourier expansion. Let $\mathsf C$ consist of $a_0$ copies of the $\ell$-bit identity side by side, with $\ell=\lceil\log_2 N_e\rceil$ and $N_q=a_0\ell$. The last logarithm is then exactly $\ell\ln(1+b^{\alpha a_0})$ by the binomial theorem. For large $a_0$ take $\alpha=\ln a_0/(a_0|\ln b|)$, so $b^{\alpha a_0}=1/a_0$. With $s=\sqrt{\ln a_0/a_0}$ this proves \eqref{eq:center} with $\delta_{N_q}=O(\sqrt{\ln a_0/a_0})$ at fixed $\ell,r,x$.

\subsection{State preparation from the collective reader}\label{sec:collective-reader}

The prediction $\nu_i(g_i)$ in \eqref{eq:center} is at most one on a public answer and equals $1/N_e$ on a cell with neither question nor answer. On a question the excess over $1/N_e$ is $t a_{g_i j_i}/N_e$. To evaluate its expectation we need only the joint law of the guesses and the private indices. We may therefore average the record over the hidden error conditional on $j$ and split off the part independent of $j$,
\begin{equation}\label{eq:residue}
 \sum_h w_j(h)\tau_h=(1-At)\bar\tau+At\,\tau'_j,\qquad
 \bar\tau=\frac1{N_e}\sum_h\tau_h,\quad
 \tau'_j=\frac1{N_e}\sum_h(1+a_{hj}/A)\tau_h .
\end{equation}
Both states are separable mixtures of the orthogonal records.

The laboratories simulate the flags and cells without questions by shared randomness and local preparations. At each question a private independent coin selects a term of \eqref{eq:residue}. For the first term they substitute halves of local Bell pairs for the question and supply $\bar\tau$. For the second they draw $j$ with law $p_j$ and supply $\theta_j\otimes\tau'_j$. They run the reader once with its original supply and the same cap on every branch. In the first case they apply $U_{g_i}^\dagger$ to the retained halves. In the second they output $\pi'_0$.

Conditional on the flags and coins, the reader sees $\pi'_0=\sum_jp_j\theta_j$ at a first-case question. Inserting the other inputs and summing over the other guesses gives a measurement $\{E_g\}$ on this slot. Tracing out the other outputs removes their corrections, so \eqref{eq:steer} gives the corrected group state $\sigma_i=\sum_g U_g^\dagger E_g^\T U_g/D'$. Evaluating the prediction with the classical decomposition of this same input yields
\[
 \E[a_{g_i j_i}\mid\text{flags and coins}]
 =\sum_{g,j}p_j a_{gj}\Tr(E_g\theta_j)
 =\sum_g\Tr(E_g Q_g)=D'\Tr(B'\sigma_i).
\]
In the second case $\Tr(B'\sigma_i)=0$ and $|a_{g_i j_i}|\le A$. Since this case has probability $At$, its contribution to the error in the prediction is quadratic in $t$. The set $Q$ of questions has $\E|Q|=n/m$, so
\begin{equation}\label{eq:scorecost}
 P\le b_0(v)+\frac{tD'}{nN_e}\E\sum_{i\in Q}\Tr(B'\sigma_i)
                  +\frac{A^2t^2}{mN_e}+\delta_{N_q} .
\end{equation}

The $N$ groups give $mN$ sites. Padding with maximally mixed states or discarding excess sites leaves exactly $n$ and changes the sum of the $B$ expectations by at most $\|B\|_\infty |mN-n|$. After this adjustment the unconditional mean state belongs to $\mathcal A_r$, so the expected sum is at most $nh_*$. Each expectation of $B'$ is the average over $m$ sites. Applying the binomial deviation bound for $N$ to \eqref{eq:scorecost} thus gives
\begin{equation}\label{eq:xscore}
 P\le b_0(v)+\frac{tD'}{mN_e}h_*+\frac{A^2t^2}{mN_e}+\delta_{N_q}+
       \frac{tD'\|B\|_\infty}{mN_e}\sqrt{\frac{m-1}{n}} .
\end{equation}

\paragraph{Prescribing the fraction.}
For $0<u<1$ we can choose $m$ so large that $1/N_e<u<1-1/m$, placing $u$ inside the range of $b_0(v)$. Subtracting the limiting bound in \eqref{eq:xscore} from \eqref{eq:yscore} cancels the public answers. The gap $\lambda$ in \eqref{eq:direction} leaves a margin in the mean fraction correct,
\[
 \gamma=\frac{tD'\lambda-A^2t^2}{mN_e}-\delta_{N_q} .
\]
We choose $0<t<\min\{1/A,D'\lambda/(2A^2)\}$ so small that $tD'h_+/(mN_e)<u-1/N_e$, and then $N_q$ so large that $\delta_{N_q}<tD'\lambda/(4mN_e)$. This ensures $\gamma>0$. To place the threshold midway between the two bounds, we set
\[
  b_0(v)=u+\gamma/2-tD'h_+/(mN_e).
\]
Since $\lambda\le h_+$, the right side lies between $1/N_e$ and $u$, which gives $v\in[0,1-1/m]$. A sufficiently long fixed block then has mean at least $u+\gamma/4$ on every allowed product, with no paid transmissions. Independent repetitions, with arbitrary guesses on the bounded remainder, give exponentially small failure probability by Hoeffding's inequality even when the block means differ. With $x$ the upper limiting mean is at most $u-\gamma/2$. By $\E Z_n\ge u\Pr(Z_n\ge u)$, the limiting upper probability of passing is at most $1-\gamma/(2u)$, hence $R_u^x(M)\ge r$.

For the list in Lemma~\ref{lem:record} the gap can be made uniform. By \eqref{eq:flags} every member of $\mathcal K$ costs more than $r+2\epsilon/3$, whereas every member of $\mathcal A_r$ costs at most $r$. Lemma~\ref{lem:repair} on the labelled space therefore bounds the trace distance between the two sets below by $d_*=(2\epsilon/(3c))^2$, where $c$ is the repair constant on that space. Otherwise we could convert a member of $\mathcal A_r$ into one of $\mathcal K$ for less than the cost gap. Minimax applied to $\Tr E(\sigma-\tau)$ over effects $0\le E\le I$ and pairs $(\sigma,\tau)\in\mathcal K\times\mathcal A_r$ gives a single effect separating them by $d_*$. Subtracting its normalized trace times the identity gives $B$ with $\|B\|_\infty\le1$ and $\lambda\ge d_*$. The fixed linear inverse now gives a common bound $A$. At fixed dimensions, network, list length, $u$ and $\epsilon$, we may take the same $m,t,N_q$ because \eqref{eq:signsum} uses only bounded $r$ and $\|x^\Gamma\|_1$. This gives a common positive lower bound on $\gamma$ even though the separating observable can depend on $x$.

This proves Lemma~\ref{lem:record} for $0<u<1$. After padding to common dimensions we can mask the records, flags included, as in Appendix~\ref{sec:hide}. The records for distinct errors are orthogonal and fully separable. Since the uniform error depolarizes the register, every proper subset of the laboratories has maximally mixed output, while all laboratories together can exchange the labels of the masks for free.

For a single target, let $r$ increase to $C(x\to y)$ in the lower bound. Preparing $y$ before decoding gives the opposite inequality in \eqref{eq:ordinaryprice}, also at exponential accuracy by Theorem~\ref{th:meanmain}. At zero cost, leaving the register at Alice attains equality.

\paragraph{A threshold determined by one trial.}
For a single exact target, $m=1$ and $v=0$ make \eqref{eq:benchmark} a one-cell score bounded above by $f_M(y)$, and the last term of \eqref{eq:xscore} vanishes. We can again choose $t,N_q$ to make $\gamma>0$. At every length the mean score with $x$ at rate $r$ falls below $f_M(y)$ by at least $\gamma$, so $\bar R_{f_M(y)}^x(M)\ge r$. Letting $r$ increase to $C(x\to y)$ gives
\begin{equation}\label{eq:singlebench}
 C(x\to y)=\sup_M \bar R_{f_M(y)}^x(M)
          =\sup_{M,\,0\le w\le1}\big[\bar R_w^x(M)-\bar R_w^y(M)\big].
\end{equation}
Since repeating successively better one-cell readers gives $\bar R_{f_M(y)}^y(M)=0$, the last supremum in \eqref{eq:singlebench} is at least the first. It is at most $C(x\to y)$ because preparing $y$ before any mean-score decoder loses at most the trace distance in the score. At zero cost a locally readable memory realizes zero.
\subsection{Putting the errors into the spare record}\label{sec:puterrors}

When the readers compare a true label $s$ with a spare of label $e$, the answer $g=s-e$ makes the guessing error $s-g$ equal to $e$. A positive coin spare gives the correct sign and a negative one reverses it. Conversely, a collective reader can prepare spares with the joint law of its errors.

\resultspace{16}
\begin{theorem}[The distribution of errors]\label{thm:errorlaw}
In two laboratories let $M$ apply the trace-orthogonal unitary errors of \eqref{eq:cell} to Alice's register. The record projectors $P_s$ resolve the identity in dimension $D$. Error $s$ has probability $r_s/D$ and record $\omega_s=P_s/r_s$, where $r_s=\Tr P_s>0$. Suppose LOCC can measure the difference \eqref{eq:difference} of two labels in a finite abelian group $G$.
For a distribution $p$ on $G$ write $\omega(p)=\sum_s p_s\omega_s$. For strings $\mathbf e\in G^n$ put $P_{\mathbf e}=\bigotimes_iP_{e_i}$, and let $P_{\ge k}$ sum these projectors over strings with at least $k$ zeros.
Let $Z_n$ be the fraction of individual Bell tests passed. For $n$ cells, integers $0\le k\le n$ and $T\ge0$, independent bipartite supply $\xi$ and a budget of $T$ qubits per branch,
\begin{equation}\label{eq:errortail}
 \sup_{\rm dec}\Pr(nZ_n\ge k)
   =\sup_{\Lambda\in{\rm LOCC}}
          \Tr\!\left[P_{\ge k}\Lambda(\xi\otimes\Phi_{2^T})\right].
\end{equation}
For each $0\le u\le1$ and each bipartite input $x$ supplied independently per cell, the qubit rates for $\Pr(Z_n<u)$ to vanish exponentially or simply tend to zero both equal the least cost of converting $x$ to independent copies of a mixture $\omega(p)$ with $p_0\ge u$,
\begin{equation}\label{eq:errorlaw}
     R_{u,\exp}^x(M)=R_u^x(M)=\min_{p:\,p_0\ge u} C(x\to\omega(p)).
\end{equation}
\end{theorem}

\begin{proof}
For guesses $\mathbf g$ of the true labels $\mathbf s$, write $\mathbf e=\mathbf s-\mathbf g$. Comparing the records site by site with any preparation on the right of \eqref{eq:errortail} gives each error $\mathbf e$ with probability equal to the expectation of $P_{\mathbf e}$, including all correlations.

Conversely, suppose the reader receives halves of local maximally entangled pairs. If its effects after inserting the supply are $G_{\mathbf g}$, the unnormalized retained state on answer $\mathbf g$ is $G_{\mathbf g}^{\T}/D^n$, with $D$ the record dimension in \eqref{eq:cell}. Testing $P_{\mathbf s}^{\T}$ on this state would give
\[
  D^{-n}\Tr(P_{\mathbf s}G_{\mathbf g})=\Pr(\mathbf s,\mathbf g).
\]
Comparison lets us encode $\mathbf s-\mathbf g$ in fresh spares even when the test itself is unavailable by LOCC.

At a site with guess $g$, the readers compare the retained state $\rho$ against fresh local halves, using the complex conjugates of the local Kraus operators in the comparison protocol. Its effects are then $L_d^\T$. On outcome $d$ the new retained halves have unnormalized state
\[
            D^{-1}\sum_t\Tr(P_{d+t}^\T\rho)\,P_t .
\]
The channel $\mathcal R_{d-g}$ of Theorem~\ref{thm:translate} takes $P_t$ to $r_t\omega_{d+t-g}$. Summing over $d$ and grouping terms with $d+t=s$ gives, since $\sum_t r_t=D$,
\[
         \rho\longmapsto\sum_s\Tr(P_s^\T\rho)\,\omega_{s-g}.
\]
The transpose comes from the local comparison operators. The readers use the supply as given. Applying these channels site by site and averaging the answers prepares the mixture of $\bigotimes_i\omega_{e_i}$ with the actual error law.

To relate correct guesses to $nZ_n$, Alice repeats the measurement from Theorem~\ref{thm:law} on each local pair, using a basis containing the orthogonal test vectors. Conditional on the true word, moving the errors to the references identifies the correct-answer projectors with the original pass projectors, jointly for all subsets of sites. Assigning unused outcomes arbitrary guesses can only increase the number correct. Conversely, undoing the guessed errors gives exactly one pass for each correct guess. This proves \eqref{eq:errortail}.

Choose decoders with failure tending to zero and $\limsup_n T_n/n=R_u^x(M)$ by switching to successively better sequences at increasing lengths. For the error law $p^{(n)}$ at a uniform site, $\liminf_n p^{(n)}_0\ge u$ and the mean prepared marginal is $\omega(p^{(n)})$. Take a subsequence converging to a law $p$ with $p_0\ge u$. For every $r>R_u^x(M)$ the budgets eventually fit within $\lfloor rn\rfloor$. Closure gives $\omega(p)\in\mathcal A_r$, so \eqref{eq:meanprice} yields $C(x\to\omega(p))\le R_u^x(M)$ for this same $p$.

For achievability, preparing independent spares with any feasible law $p$ and comparing gives limiting mean at least $u$. For $0<u<1$ the mean and both threshold rates agree by Appendix~\ref{sec:price}. At $u=1$ the ideal spares give certainty on the entire block. By Theorem~\ref{th:meanmain} we can prepare them with exponentially small trace distance at any rate above the conversion cost, and that distance bounds the failure probability. At $u=0$ the weights $p_s=r_s/D$ give the free maximally mixed record. Together with the feasible limit in the converse this proves \eqref{eq:errorlaw}, including attainment.
\end{proof}

\paragraph{Alice's coin.}
For two signs write $\omega(p)=p\omega_++(1-p)\omega_-$, with $p$ now the probability of the positive sign. For $p\ge u\ge1/2$, a random sign reversal can reduce the positive weight from $p$ to $u$ by LOCC. The minimum in \eqref{eq:errorlaw} is therefore attained at $p=u$, proving \eqref{eq:coinprice}.

For \eqref{eq:records}, let $m=(1+\sqrt{2/3})/2$. By Theorem~\ref{thm:bounds}, every separable $\sigma$ obeys $\Tr(P_+\sigma)\le m$. The readers can prepare $\omega(m)$ locally by applying $\mathcal R_0$ to a product vector attaining $m$. Mixing it with $I/12$ gives every $\omega(p)$ on $[1/2,m]$, proving separability throughout this interval. On $(m,1]$ the mixture violates the separable bound and inherits positive partial transpose from both records, so it is bound entangled. With no supplied entanglement $R_u^0(M)=\EC(\omega(u))$ for $1/2\le u\le1$. This rate vanishes for $u\le m$. Below $m$ no qubit at all is needed, since a product vector attaining $m$ serves as the spare at every site.

\paragraph{How likely is a better score?}
For $m\le u\le1$ let $d_u=D_{\rm bin}(u\Vert m)$ be the relative entropy of the sign law of $\omega(u)$ to that of $\omega(m)$. Write $E_R$ for the minimum relative entropy to a separable state. For every $n$, with no shared assistance in the recovery experiment,
\begin{equation}\label{eq:coin-tail}
 E_R(\omega(u)^{\otimes n})=n d_u,\qquad
 \sup_{\rm dec}\Pr(Z_n\ge u)\le 2^{T-nd_u}
\end{equation}
at a budget of $T$ qubits. Both statements follow by comparing the odds of each sign under $\omega(u)$ and $\omega(m)$. The likelihood ratio is
\[
 L=\frac{u}{m}P_++\frac{1-u}{1-m}P_-=aI+bP_+,\qquad a,b\ge0,\quad a+bm=1 .
\]
A separable block state $\sigma$ has separable reduced states, whose all-plus probability on any $j$ sites is at most $m^j$ by \eqref{eq:curve}. Expanding the product gives $\Tr(\sigma L^{\otimes n})\le(a+bm)^n=1$.

Measure all signs and let $P,Q$ be their laws under $\omega(u)^{\otimes n}$ and $\sigma$. Write $\lambda$ for the eigenvalue of $L^{\otimes n}$ on the observed string. Data processing and the log-sum inequality give
\[
 D_{\rm rel}(\omega(u)^{\otimes n}\Vert\sigma)
 \ge D_{\rm rel}(P\Vert Q)\ge\E_P\log\lambda-\log\E_Q\lambda\ge n d_u .
\]
Equality holds for $\sigma=\omega(m)^{\otimes n}$ by orthogonality. Allowing a different $u_i\ge m$ at each site gives the same proof with $\sum_i d_{u_i}$.

On strings with at least $nu$ plus signs, $\lambda\ge2^{n d_u}$, and Markov's inequality bounds the separable tail by $2^{-n d_u}$. In \eqref{eq:errortail} dephasing the $T$ paid pairs gives a separable input that dominates the original input divided by $2^T$. This proves \eqref{eq:coin-tail}, including $u=1$ where $L=P_+/m$. For $u>m$, success with probability tending to one requires $T\ge nd_u-o(1)$, and hence $R_u^0(M)\ge d_u>0$. At $T=0$ independent comparisons with $\omega(m)$ attain the exponent $d_u$, since the binomial term at $\lceil nu\rceil$ alone is $2^{-n d_u+o(n)}$.
For a single use with $1/2\le u\le1$ let $f=f_{M_{\rm coin}}(x)$ and $q=\min(u,f)$. The optimal conversion error and fidelity are
\[
 d(x\to\omega(u))=u-q,\qquad
 c_{\omega(u)}(x)=\big(\sqrt{uq}+\sqrt{(1-u)(1-q)}\big)^2 .
\]
For one site, \eqref{eq:errortail} identifies $f$ with the largest attainable positive weight, allowing closure. Measuring the sign bounds the trace distance from below and the fidelity from above by the corresponding binary quantities, both optimized at $q$. Applying $\mathcal R_0$ and randomly reversing the sign gives $\omega(q)$ in the limit, attaining both bounds by orthogonality of the sign spaces.\label{end:H}
\section{Purity of the coin}\label{sec:purity}
The sum of the largest Schmidt probabilities in \eqref{eq:spectrum} is hard to maximize. Bounding each probability separately gave \eqref{eq:curve}. We now bound the sum of the squares of all Schmidt probabilities. This is the purity of Bob's output, including correlations between copies. We use the representation of purity by a swap~\cite{ZL,GLR}. The point of the proof is to replace the compressed swap by a separable operator without increasing the largest product expectation.
\resultspace{15}
\begin{theorem}[Maximum output purity of the coin channel]
Alice holds the key and shield qubits, and Bob holds a label $j$ modulo three. For the Pauli operators $(W_0,W_1,W_2)=(I,X,Z)$ and a shield vector $\ket u$ let
\[
 V\ket{j,u}=\frac{\ket{0}\ket{u}\ket{j}+\ket{1}W_j\ket{u}\ket{j+1}}{\sqrt2},
 \qquad \NN(\rho)=\Tr_A V\rho V^\dagger,\qquad \omega_+=VV^\dagger/6.
\]
Put
\[
 m=\frac{1+\sqrt{2/3}}2,\qquad \ell=\frac{1-m}2,\qquad
 M=m^2+2\ell^2=\frac{5+2\sqrt{2/3}}8.
\]
We order the six input coordinates by label, then shield.

For every $n\ge1$, maximizing over all states $\rho$
of the $n$ six-dimensional inputs gives
\[
 \max_\rho \Tr\bigl[\NN^{\otimes n}(\rho)^2\bigr]=M^n .
\]
Equality holds precisely for products of the $24$ maximizing input rays for one use. Each factor has output spectrum $(m,\ell,\ell)$.
\end{theorem}

Consequently the minimum output R\'enyi entropy of order two is exactly
$-n\log_2 M$. For the coin \eqref{eq:spectrum}, \eqref{eq:curve} and Cauchy--Schwarz give
\[
 F_{\rm rec}(n,T)\le\min\{1,\,2^T m^n,\,\sqrt{2^T M^n}\},
 \qquad \EC(\omega_+)\ge-\log_2 M>\tfrac14 .
\]
For each unit vector in the support of $\omega_+^{\otimes n}$, Bob's reduced state is an output of the channel. The sum of its largest $2^T$ eigenvalues is at most the square root above. The strict comparison uses $M<5/6$ and $2\cdot5^4<6^4$. In fact if $s=2^T<3^n$, centering the indicator of the largest $s$ entries and the probability vector about their respective means gives
\[
 F_{\rm rec}(n,T)\le s/3^n+\sqrt{s(1-s/3^n)(M^n-3^{-n})}.
\]
The purity maximizers cannot minimize von Neumann entropy at any block length. Each factor has entropy $h_2(m)+1-m>h_2(10/11)+1/11>129/250$ since $m<10/11$, while tensor powers of the vector constructed in Appendix~\ref{sec:threecase} have entropy below $129/250$ per copy. The numerical inequality follows from $\log_2 11>3459/1000$ and the bound on $\log_2 10$ there.

\subsection{The product bound}
\begin{lemma}[A product bound for the modified swap]
For the coin isometry $V$, let $F$ interchange the two inputs, $P_\pm=(I\pm F)/2$, and $F_B$ interchange Bob's two outputs. Put
\[
 B=(V\otimes V)^\dagger F_B (V\otimes V),\qquad
 L=BP_++(cI+dB)P_-,\qquad c=\tfrac{11}{20},\quad d=\tfrac3{20}.
\]
Let $M$ denote the maximum output purity for one use. For unit input vectors $x,y$ we have $\langle xy|L|xy\rangle\le M$, with equality only on coincident maximizing rays.
\end{lemma}
\begin{proof}
The operators $B,F$ commute. After bounding the product expectation of $L$ we show that $L\ge |B|$ and that $L$ is separable across the two input copies. We verify the value of $M$ at the end.
We need only $M>33/40$, which holds because the largest eigenvalue $m$ is attainable and an equal split of the rest gives the least purity $m^2+(1-m)^2/2$.

Choose phases so $\langle x|y\rangle\ge0$. Write $x=\sqrt p\,u+\sqrt q\,v$, $y=\sqrt p\,u-\sqrt q\,v$, with $p+q=1$, $p\ge q$, and $u,v$ orthonormal. The case $q=0$ is immediate. Write $U,W$ for the coefficient matrices of $Vu,Vv$ with Alice indexing rows. Let $\alpha,\beta$ be their output purities and put
\[
 a=\|U^\dagger W\|_2^2,\qquad b=\|WU^\dagger\|_2^2,\qquad
 k=|\Tr[(U^\dagger W)^2]|\le\min(a,b).
\]
Here the norm is Hilbert--Schmidt. The last inequality follows by cyclicity and Cauchy--Schwarz in either matrix size. We have $\langle uv|B|uv\rangle=b$, $\langle uv|B|vu\rangle=a$, and $|\langle uu|B|vv\rangle|=k$. Separating the symmetric and antisymmetric parts of $xy$ gives
\begin{equation}
 \langle xy|L|xy\rangle\le
 p^2\alpha+q^2\beta+2pq\,[k+c+d(b-a)] . \label{eq:product-upper}
\end{equation}
Choose a phase $\varphi$ so $e^{2i\varphi}\langle uu|B|vv\rangle=k$. Average the purities of the two unit inputs $\sqrt p\,u\pm e^{i\varphi}\sqrt q\,v$. The terms odd in $v$ cancel, giving
\begin{equation}
 p^2\alpha+q^2\beta+2pq\,[k+a+b]\le M. \label{eq:purity-upper}
\end{equation}
If $a+b>c+d(b-a)$, the right side of \eqref{eq:product-upper} is strictly below the left side of \eqref{eq:purity-upper}. Otherwise
\[
 2[k+d(b-a)]\le a+b-|b-a|+2d(b-a)
 \le a+b-d(b-a)\le c ,
\]
since $3d\le1$. The bracket in \eqref{eq:product-upper} is then at most $3c/2=33/40<M$, and with $\alpha,\beta\le M$ the right side is again below $M$.
\end{proof}

\subsection{The two swap sectors}

Replace $B$ by $(R\otimes R)B(R\otimes R)^\dagger$ and likewise for $L$ with $R=\operatorname{diag}(Y,e^{-i\pi/6}I,e^{i\pi/6}Z)$.
On the shields take Bell vectors with coefficient matrices $D_i/\sqrt2$,
$(D_0,D_1,D_2,D_*)=(I,X,Z,\mathrm iY)$. For $k=j+1,\ l=j-1$ use the basis
\[
 |jj\rangle,\quad (|kl\rangle+|lk\rangle)/\sqrt2,\quad
 (|kl\rangle-|lk\rangle)/\sqrt2
\]
on the labels with sum $2j$. In these coordinates $4B$ is diagonal in the Bell index. Its label blocks are
\[
 \begin{pmatrix}2&\epsilon\sqrt2\\\epsilon\sqrt2&1+h\end{pmatrix}\oplus (1-h),
 \qquad
 (\epsilon,h)=
 \begin{cases}
 (-1,2)& i=j,\\
 (1,0)& i=k,l,\\
 (-1,-2)& i=* .
 \end{cases}
\]
For a direct check the shield blocks before conjugation are
\[
 (4B)_{ab,ef}=\sum_{r,s=0}^1
 {\bf1}_{a+r=f+s}\,{\bf1}_{b+s=e+r}
 (W_a^r)^\dagger W_e^r\otimes (W_b^s)^\dagger W_f^s
\]
with congruences modulo three. After conjugation the entries from $jj$ to $kl$ or $lk$ for the three $j$ are $Y\otimes Y,Z\otimes Z,X\otimes X$, respectively. These give $\epsilon$. The entry between $kl$ and $lk$ is diagonal on the Bell lines with values $h$ above. The diagonal entries at $jj,kl,lk$ are $2I,I,I$.

The first two coordinates are symmetric for a triplet and antisymmetric for the singlet. The last coordinate has the opposite sign. Thus $B$ is nonnegative on $P_+$, and its spectrum on $P_-$ is $\{-1/4,1/4,(1\pm\sqrt{17})/8\}$. At each of these four numbers $t$, $c+dt>|t|$. This proves $L\ge |B|$.

\subsection{A separable certificate with nine product vectors}

Write $(a,b,z,h')$ for the matrix
$\left(\begin{smallmatrix}a&\sqrt2 z\\\sqrt2 z&2b\end{smallmatrix}\right)\oplus h'$.
The three rows of $160L$ in the transformed basis are
\begin{equation}
 \begin{array}{c|rrrr}
 i=j&80&60&-40&82\\
 i=k,l&80&20&40&94\\
 i=* &100&41&-6&120
 \end{array} . \label{eq:purityrows}
\end{equation}
For an unnormalized product $x\otimes y$ let $\mathcal T(x,y)$ be the following average of its projector.

\begin{enumerate}
\item Apply the same random Pauli to each shield and the same label phases $|j\rangle\mapsto\zeta^j|j\rangle$ to each copy with $\zeta^3=1$. These independent uniform averages remove terms between Bell indices and between label sums.
\item Average over exchange of the copies and over complex conjugation. Both take products to products. The label block now has the indicated real form.
\item Average over simultaneous permutations of the three triplets and the three labels. These permutations preserve products. A Hadamard on each shield interchanges the $X,Z$ Bell lines, and $\operatorname{diag}(1,\mathrm i)$ on each interchanges $I,Z$ up to phases. Use the same permutation on the labels. Both generators preserve the singlet line.
\end{enumerate}

In the transformed basis we have the exact identity
\[
 L=\frac{1}{22077440}\sum_r w_r\mathcal T(x_r,y_r)
\]
with the following integer weights and vectors, where $\mathrm i=\sqrt{-1}$.
\[
 \begin{array}{r|rrrrrr|rrrrrr}
 w_r&\multicolumn{6}{c|}{x_r}&\multicolumn{6}{c}{y_r}\\\hline
 2178288&0&1&-2&1&2&1&1&1&-1&0&0&-1\\
 140889&0&1&0&-1&0&-1&0&0&0&1&0&-1\\
 96972&0&1&0&0&0&-1&1&0&-1&0&1&0\\
 3233640&0&1&0&1&0&0&1&0&-1&0&1&0\\
 173523&0&2&-1&0&1&-2&3&2&-3&2&5&2\\
 1680&0&2&0&-3&0&2&2&0&5&0&2&0\\
 32016&0&2&0&-2&0&3&5&0&2&0&-2&0\\
 12768&1&-3&1&2&-2&1&2&1&0&5&4&-3\\
 3104640&0&1&1&-1&\mathrm i&0&2&1-\mathrm i&2\mathrm i&-1-\mathrm i&0&1+\mathrm i
 \end{array}
\]

To verify the identity, write $x_j,y_j$ for the two shield components at label $j$ and $g_{ab}=x_a^{\mathsf T}D_i y_b$. For each $i,j$ set $u=g_{jj}$, $v=g_{kl}+g_{lk}$, $w=g_{kl}-g_{lk}$. Before the last permutation average the tuple is
\[
 \left(\frac{|u|^2}{2},\frac{|v|^2}{8},
       \frac{\operatorname{Re}(\bar u v)}4,\frac{|w|^2}{4}\right).
\]
For integer arithmetic multiply the tuple by eight and sum it over the $3,6,3$ choices of $(i,j)$ in the three rows. The averages are these sums divided by $24,48,24$. For example, the first pair of vectors gives $(u,v,w)=(1,-3,1)$ at $i=j=0$ and the sum $(12,27,-18,38)$ over the three choices $i=j$. The averages weighted by $w_r$ add up to $137984$ times the integer rows \eqref{eq:purityrows}, and $22077440=160\cdot137984$. All weights are positive, which proves separability.

\subsection{Passing to tensor powers}

For a pure input $\chi$ the purity equals the expectation of $B^{\otimes n}$ on $\chi\otimes\chi$. We have
\[
 B^{\otimes n}\le |B|^{\otimes n}\le L^{\otimes n}.
\]
Resolve $L$ on the first sites of two unit block inputs $x,y$ into rank-one products. Each term leaves a product on the remaining blocks. The weights sum to $\Tr[L(\rho_x\otimes\rho_y)]\le M$ by the lemma applied to pure decompositions of the first-site marginals. Induction gives $M^n$, attained on products.

Equality requires every pair in the two decompositions to saturate the lemma, so both first sites are in the same pure maximizing state. They factor out and we proceed by induction. Convexity extends the bound to mixed states. Equality would require every ray in the support to maximize, since each can occur in a pure decomposition. Only finitely many rays maximize, so the support has dimension one.

\subsection{The maximum for one copy}

We can take $U_0=I,U_1=\mathrm i X,U_2=\mathrm i Z$. A phase on the key supplies the common phase and diagonal label phases supply the remaining three phases of product one. Thus in the new bases
\[
 2\NN^*(H)=I_2\otimes H+D^\dagger (I_2\otimes H)D,\qquad
 D=\sum_j U_j\otimes\ket{j+1}\langle j|
\]
in shield-first order. For $H=bb^\dagger$ a unit projector this sums two rank-two projections. If the overlap of their frames has singular values $\sigma_1\ge\sigma_2$, the Gram matrix gives eigenvalues $1\pm\sigma_1,1\pm\sigma_2$ and two zeros. The overlap $\sum_j b_j\bar b_{j+1} U_j$ (up to adjoint) has squared Hilbert--Schmidt norm $2\sum_{j<k}|b_j b_k|^2\le2/3$, so $\sigma_1\le\sqrt{2/3}$ and $\sigma_2\le1/\sqrt3$.

By the determinant of the overlap, $\sigma_1=\sqrt{2/3}$ exactly when $|b_j|^2=1/3$ and $\sum_j r_j^2=0$ for $r_j=3b_j\bar b_{j+1}$. Since $\prod_jr_j=1$, the squares are the three cube roots of unity. Six orders and four sign choices give $24$ rays $b$, each with a unique top input ray. These attain $m$ and give the lower bound on $M$.

For a qutrit output $\rho$, $\Tr\rho^2=1/3+\|\rho-I/3\|_2^2$, where the norm is the maximum of $\Tr H\rho$ over traceless Hermitian $H$ with $\Tr H^2=1$. Put $u=1/\sqrt6$, $t=(1+u)/2$, for which $1/3+t^2=M$. It suffices to prove
$\NN^*(H)\le tI$ for every such $H$. Write $h_1\ge h_2\ge h_3$ for its eigenvalues and $b$ for a unit top eigenvector. Since $H\le h_2 I+(h_1-h_2)\proj b$, the projection bound limits the second eigenvalue of $\NN^*(H)$ to $a h_1+(1-a)h_2$ with $a=(1+1/\sqrt3)/2$. Centering $(a,1-a,0)$ and applying Cauchy--Schwarz bounds this by $1/\sqrt3<t$. Thus at least five eigenvalues of $\NN^*(tI-H)$ are positive. To check the last one it suffices to prove $\det(2\NN^*(tI-H))\ge0$.

For Hermitian $C$ set $f(C)=(C_{12},C_{20},C_{01})$ and $z=f(C)$. With $z'=f(\operatorname{adj}C)$ and $G=\det((\Tr C)I-C)$ the needed identity is
\[
 \det(2\NN^*(C))=
 (G+2\Re z^\dagger z')^2
 -4\|\Im(z'\times\bar z)\|^2-16(\Im(z_0z_1z_2))^2.
\]
For this calculation set $x=C_{01},y=C_{12},w=C_{20}$, $a=C_{00}+C_{11},b=C_{11}+C_{22},d=C_{22}+C_{00}$, and $J_j=U_j^\dagger U_{j+1}$. In label order the three diagonal blocks are $aI,bI,dI$ and the cyclic off-diagonal blocks are $L=xI+yJ_0$, $P=yI+wJ_1$, $Q=wI+xJ_2$. With $A=abI-L^\dagger L$, $T=adI-QQ^\dagger$, $R=aP-L^\dagger Q^\dagger$, block elimination gives
\[
 a^2\det(2\NN^*(C))=\det A\det T+|\det R|^2-
 \Tr[(\operatorname{adj}A)R(\operatorname{adj}T)R^\dagger].
\]
For $Z=\lambda I+\sum_j v_jJ_j$, the rules $J_j^2=-I$ and $J_jJ_{j+1}=-J_{j+2}$ give $\operatorname{adj} Z=\lambda I-\sum_jv_jJ_j$, $\det Z=\lambda^2+\sum_j v_j^2$ and $\Tr Z=2\lambda$. In particular,
\[
 R=(ay-\bar x\bar w)I+\bar y\bar w J_0+(aw-\bar x\bar y)J_1+\bar x^2J_2 .
\]
Substituting in the block determinant gives the identity using
$z'_i=\bar z_{i+1}\bar z_{i+2}-C_{ii}z_i$. Continuity includes $a=0$.

Apply this to $C=tI-H$. Write $J=H^2-I/3$, $x=f(H)$, $y=f(J)$,
$W=\|x\|^2$, $c=\Re x^\dagger y$ and let $d,e$ be the diagonals of $H,J$.
Then $\|J\|_2=u$ by $\Tr H^4=1/2$, and $z=-x,z'=tx+y$.
Now $G=\det(2tI+H)=8t^3-t+\Tr(HJ)/3$ since $3\det H=\Tr HJ$. Also $2\Re z^\dagger z'=-2tW-2c$. Using $2W=1-\|d\|^2$ and $\Tr(HJ)=d\cdot e+2c$, the expression inside the first square equals
\[
 8t^3-2t+t\|d\|^2+\tfrac13 d\cdot e-\tfrac43 c
 \ \ge\ 8t^3-2t-\tfrac23 u=t+u .
\]
Here $\|d\|\|e\|+2\|x\|\|y\|\le u$. Since $\Im x^\dagger y=-3\Im(x_0x_1x_2)$, the sum of the subtractions is at most
\[
 4W(t^2W+2t|c|+1/12)+\tfrac{16}{9}(W/12-c^2)\le(t+u)^2 .
\]
The left side uses $\|y\|^2\le1/12$ and Cauchy--Schwarz. After increasing $W$ to $1/2$ its derivative in $|c|$ is $4t-32|c|/9>0$ up to $|c|=u/2$, where the left side equals $(t+u)^2$. This proves the determinant sign.

By duality all outputs have Hilbert--Schmidt distance at most $t$ from $I/3$, giving purity at most $1/3+t^2=M$. At equality the maximizing $H$ makes the determinant vanish. The first estimate then forces $d=0$ and $c=u/2$, so $e=0$ and $y=ux$ by equality in Cauchy--Schwarz. It follows that $J=uH$, which gives $H=\sqrt{3/2}(bb^\dagger-I/3)$. The output $I/3+tH$ therefore has largest eigenvalue $m$. Conversely, each of the $24$ input rays attaining $m$ has output purity at least $m^2+(1-m)^2/2=M$. The upper bound forces the two remaining eigenvalues to coincide, giving the spectrum $(m,\ell,\ell)$. \hfill$\square$

\end{document}